\documentclass[11pt]{article}
\usepackage[T1]{fontenc}
\usepackage[margin=1.04in]{geometry}
\usepackage{amsmath,amssymb,amsthm,mathtools}
\usepackage{mathrsfs}
\usepackage[hidelinks]{hyperref}
\hypersetup{pdftitle={Capacity, Optimal Inputs, and Support Transitions for the Peak-Constrained Discrete-Time Poisson Channel},
 pdfauthor={Luyao Fan, Jiayang Zou, Jiayang Gao, Jun Chen, Jia Wang}}
\newtheorem{theorem}{Theorem}[section]
\newtheorem{lemma}[theorem]{Lemma}
\newtheorem{proposition}[theorem]{Proposition}
\theoremstyle{remark}
\newtheorem{remark}[theorem]{Remark}
\numberwithin{equation}{section}
\allowdisplaybreaks[2]
\newcommand{\R}{\mathbb R}
\newcommand{\E}{\mathbb E}
\newcommand{\ind}{\mathbf 1}
\newcommand{\dd}{\,\mathrm d}
\newcommand{\supp}{\operatorname{supp}}
\newcommand{\dist}{\operatorname{dist}}
\newcommand{\ML}{\mathrm{ML}}
\newcommand{\qf}{\mathfrak f}
\title{Capacity, Optimal Inputs, and Support Transitions\\
for the Peak-Constrained Discrete-Time Poisson Channel}
\author{Luyao Fan\textsuperscript{1}, Jiayang Zou\textsuperscript{2}, Jiayang Gao\textsuperscript{1}, Jun Chen\textsuperscript{3}, and Jia Wang\textsuperscript{1}\\[0.5ex]
\small \textsuperscript{1}Shanghai Jiao Tong University, Shanghai, China; \texttt{\char123 fanluyao, gjy0515, jiawang\char125 @sjtu.edu.cn}\\
\small \textsuperscript{2}Stanford University, Stanford, CA, USA; \texttt{jyangzou@stanford.edu}\\
\small \textsuperscript{3}McMaster University, Hamilton, ON, Canada; \texttt{chenjun@mcmaster.ca}}
\date{}
\begin{document}
\maketitle

\begin{abstract}
We establish finite-parameter support transitions, high-order optimal input laws, high-peak support asymptotics and the complete algebraic capacity expansion of the peak-constrained discrete-time scalar Poisson channel with input intensity \(x\in[0,A]\) and fixed dark current \(a\ge0\), under Sibson's \(\alpha\)-mutual information for every fixed finite order \(\alpha>0\) (including Shannon mutual information at \(\alpha=1\)). Let \(N_\alpha(A,a)\) denote the number of atoms of the optimal input law. For every \(1/2\le\alpha\le2\) and \(a\ge0\), we establish the exact support counting law
\[
 N_\alpha(A,a)\sim\left(\frac{81\alpha^2}{128\pi^2}\right)^{1/3}A^{2/3}
 \qquad (A\to\infty),
\]
independent of the dark current, together with the unique macroscopic counting density \(p_*(d)=(3/(16\pi^2))^{1/3}\min(d,1-d)^{1/3}\) in normalized square-root coordinates and mean-square convergence of the local spacing and free-mass profiles. Across the wider range \(1/3<\alpha\le3\), we prove the matching order \(N_\alpha(A,a)=\Theta(A^{2/3})\), and on \(1/2\le\alpha<3\) we obtain the sharp universal lower counting constant and exact right-half density. Underlying these results are uniqueness, finite discreteness, and endpoint occupancy of the optimal input for all \(\alpha>0\), an exact equivalence to the peak-constrained scalar Gaussian channel at the same order \(\alpha=1/2\), and uniform \(\exp(-cR^{2/3})\) bulk localization at square-root depth \(R\) relative to an explicit Mittag--Leffler reference, which yields \(N_\alpha(A,a)=\Omega(A^{2/3})\) at every finite order.

We further establish the complete high-peak capacity expansion
\[
 C_\alpha(A,a)=\log(k_\alpha L)+\sum_{n=1}^{N}c_{\alpha,a,n}L^{-n}+o(L^{-N}),
 \qquad L=2\sqrt{A+a},
\]
to every fixed order \(N\ge1\) for all \(\alpha>0\) and \(a\ge0\), where \(k_\alpha=(2\pi)^{-1/2}\alpha^{-1/(2(\alpha-1))}\) with the continuous value at \(\alpha=1\). In the free mass \(e^{C_\alpha(A,a)}\), the dark current enters only the constant boundary-excess term, whereas every higher \(L^{-n}\) (\(n\ge1\)) coefficient is independent of \(a\) and is generated explicitly by a Bernoulli bulk symbol, a single fixed Gaussian half-line equilibrium, and finite rooted-tree sums built from one critically stable Hilbert-space projection, without assuming analyticity of the moving support. At zero dark current for every finite order, and at \(\alpha=1\) for every dark current, the first transition is unique and transverse with no binary reentry. For a fixed finite intensity interval, at sufficiently high orders the support consists of one atom near each interior integer and both endpoints. We also prove failure of dark-current monotonicity at \(\alpha=1\) and every order \(\alpha>1\), and construct genuine transverse four-to-three peak transitions at sufficiently high finite orders. The same coefficients give the capacity derivative to every algebraic order, including at support transitions.
\end{abstract}
\setcounter{tocdepth}{2}
\tableofcontents

\section{Introduction and main results}\label{sec:intro}

The discrete-time scalar Poisson channel maps a nonnegative input intensity \(x\in[0,A]\), shifted by a fixed dark current \(a\ge0\), to a Poisson count \(Y\in\mathbb N_0\) with conditional probabilities
\[
 W_y(s)=\frac{e^{-s}s^y}{y!},
 \qquad y=0,1,\ldots,
 \qquad s=x+a\in[a,b],
 \qquad b=A+a.
\]
In contrast to the continuous-time Poisson channel, whose peak-constrained capacity is attained by on--off signaling \cite{kabanov,davis,wyner}, the discrete-time Poisson channel generally requires multi-atom input laws. Early work on the photon-counting channel \cite{mceliece} studied the fundamental limits and signaling trade-offs of direct-detection optical communication. Following Smith's discreteness theorem for amplitude-constrained Gaussian channels \cite{smith} and related results for quadrature, fading, conditionally Gaussian, and general additive channels \cite{shamaibardavid,aboufaycal,tchamkerten,huangmeyn,chanhk,fahs}, Shamai \cite{shamai} established uniqueness and finite discreteness for the discrete-time Poisson channel at Shannon order, including nonzero dark current. Cao, Hranilovic, and Chen established endpoint occupancy under a pure peak constraint \cite{cao1}, gave necessary and sufficient conditions for binary optimality under peak and average constraints \cite{cao2}, and developed numerical methods for optimal nonuniform signaling \cite{cao0,cao1}.

For Shannon capacity, high-input asymptotics and bounds were developed in \cite{bradyverdu,shamailapidoth,martinez,lapidothmoser}, including the duality approach of \cite{lapidothmoser03}. In particular, for fixed dark current and a pure peak constraint, \cite{lapidothmoser} gives the leading asymptotic \(C_1(A,a)=\tfrac12\log A+\tfrac12\log(2/(\pi e))+o(1)\). Capacity upper bounds under average-power constraints, including positive dark current, were studied in \cite{cheraghchi,cheraghchipositive}; see \cite{lapidothlow,wangwornell} for low-power asymptotics and \cite{atarweissman,dytsopoor} for estimation-theoretic identities. For the number of optimal input atoms, Dytso, Barletta, and Shamai \cite{dytsobarletta} obtained bounds of orders \(\sqrt A\) and \(A\log^2 A\) at zero dark current. Barletta, Dytso, and Shamai \cite{barletta} improved the zero-dark-current upper bound to order \(A\), obtained bounds for nonzero dark current, and further constrained the location of interior atoms.

For the analogous Gaussian channel, see \cite{thangaraj} for capacity bounds, \cite{dytsoyagli,wangawgn,firdaus} for support-cardinality bounds, and our companion work \cite{gaussianshannon,gaussian} for exact counting and transition results. The present work addresses the exact high-peak counting law, macroscopic support density, and all algebraic capacity coefficients for the discrete-time Poisson channel, including general Sibson orders.

In this paper we treat the pure peak constraint \(s\in[a,b]\) across all finite Sibson orders \(\alpha>0\). For a probability measure \(\pi\) on \([a,b]\), Sibson's \(\alpha\)-mutual information \cite{sibson,arimoto,csiszar,verdu15,hoverdu,verdu21} is given by
\[
 I_\alpha(\pi)=\frac{\alpha}{\alpha-1}\log
 \sum_{y\ge0}\left(\int W_y(s)^\alpha\dd\pi(s)\right)^{1/\alpha},
 \qquad C_\alpha(A,a)=\max_{\pi} I_\alpha(\pi),
\]
where \(I_1(\pi)\) denotes the continuous extension to Shannon mutual information and all logarithms are natural. Write \(W(s)=(W_y(s))_{y\ge0}\) for the conditional output law and \([t]_+=\max(t,0)\). Let \(\pi_*\) denote the maximizing input law and \(N_\alpha(A,a)=|\supp\pi_*|\) the number of its positive-mass atoms (unoccupied zeros of the optimality inequality are excluded from this count). In the high-peak results the order \(\alpha>0\) and dark current \(a\ge0\) are held fixed while \(A\to\infty\); the finite-parameter and high-order results will specify their own parameter regimes.

It is convenient to work with two square-root coordinates:
\[
 u=2\sqrt{s},\quad L=2\sqrt b,\quad t_y=2\sqrt y,
 \qquad\text{and}\qquad
 v=\sqrt\alpha\,u,\quad \ell=\sqrt\alpha\,L.
\]
The unscaled coordinate \(u\) is natural for the free-mass formulation and boundary equilibria, whereas \(v\) normalizes the powered Gaussian smoothing kernel to unit variance. We also set
\[
 k_\alpha=(2\pi)^{-1/2}\alpha^{-\frac{1}{2(\alpha-1)}},
 \qquad k_1=(2\pi e)^{-1/2},
 \qquad c_*=\left(\frac{3}{16\pi^2}\right)^{1/3}.
\]

Our first result establishes basic structural regularity for all finite orders and identifies the exact reduction to the Gaussian channel at \(\alpha=1/2\).

\begin{theorem}[Finite optimal law and half-order transfer]\label{thm:finite}
For every \(A>0\), \(a\ge0\), and finite \(\alpha>0\), the maximizing input law \(\pi_*\) is unique, has finite support, and places positive mass at both endpoints \(a\) and \(b\). Moreover, at \(\alpha=1/2\), the change of variable \(s\mapsto 2\sqrt s-\sqrt b-\sqrt a\) transforms the optimization problem identically into the order-\(1/2\) Sibson optimization for the unit-noise scalar Gaussian channel with peak amplitude \(\sqrt b-\sqrt a\).
\end{theorem}

\begin{proposition}[Parameter-prescribed finite closure]\label{thm:finiteclosure}
For every \(A>0,a\ge0,\alpha>0\) a finite integer \(M\) bounding \(N_\alpha(A,a)\) can be specified from these parameters alone, before solving for the optimal law. A system on \(M\) pairs of mass and location variables gives an exact global optimality certificate. Moreover finite-dimensional quadratures and a moment pencil of dimension at most \(M\) give the exact capacity, occupied count, locations and probabilities without an unknown support budget.
\end{proposition}

We also determine the exact support at sufficiently high order for every fixed interval, and the entire first-transition boundary at zero dark current and at Shannon order.

\begin{theorem}[High-order optimal law]\label{thm:highorder}
Fix \(0\le a<b<\infty\). For all sufficiently large finite \(\alpha\), the occupied count is
\[
 N_\alpha(b-a,a)=1+\lceil b\rceil-\lfloor a\rfloor.
\]
There is exactly one occupied point near each member of \(S=\{a,b\}\cup(\mathbb Z\cap(a,b))\), with the endpoints fixed and each interior point converging exponentially to its integer. Put \(c_y=\min(b,\max(a,y))\), \(M_y=W_y(c_y)\), \(V=\sum_yM_y\), and \(\omega_c=V^{-1}\sum_{y:c_y=c}M_y\). The input probabilities converge to \((\omega_c)_{c\in S}\), and
\[
 C_\alpha=\log V+\alpha^{-1}\bigl(\log V-H(\omega)\bigr)+o(\alpha^{-1}),
\]
where \(H\) is discrete Shannon entropy. For sufficiently large \(\alpha\) all contacts are occupied and strictly nondegenerate (strict inward endpoint decrease and quadratic interior maxima).
\end{theorem}

\begin{theorem}[Complete first transition]\label{thm:firsttransition}
For every \(\alpha>0\) at \(a=0\), and for \(\alpha=1\) at every \(a\ge0\), there is a unique threshold \(A_2(\alpha,a)>0\) such that \(N_\alpha(A,a)=2\) exactly for \(0<A\le A_2(\alpha,a)\). The count is three immediately to its right. The third mass is born transversely, capacity is \(C^1\), and its second peak derivative has a strictly upward jump there. The map \(\alpha\mapsto A_2(\alpha,0)\) is real analytic and strictly decreasing from \(+\infty\) to \(1\); at \(\alpha=1\), \(a\mapsto A_2(1,a)\) is real analytic for \(a>0\). For every fixed \(A>1\), the zero-current first transition in the order parameter is likewise a transverse two-to-three birth with a strictly upward capacity second-derivative jump in \(\alpha\).
\end{theorem}

\begin{theorem}[Contact classification]\label{thm:contactclassification}
For every \(A>0,a\ge0\) and \(1/2\le\alpha\le2\), all occupied interior contacts are quadratic and there are no dormant contacts, except for at most one of the following two alternatives: one additional quadratic dormant contact, or one occupied quartic contact. In particular no simultaneous birth and split, multiple dormant contacts or higher-order flat maximum occurs. At each fixed parameter, every sufficiently nearby optimal law in this order band has either the same count, or at most one extra atom in the exceptional contact neighborhood; away from the exceptional contact set the count is locally constant.
\end{theorem}

\begin{theorem}[Failure of support monotonicity]\label{thm:reverse}
For each fixed \(\alpha\ge1\) there are a peak \(A>0\) and positive currents \(a_1<a_2<a_3\) with
\(N_\alpha(A,a_1)=N_\alpha(A,a_3)=2\) and \(N_\alpha(A,a_2)=3\).
Moreover, for every positive integer \(j\), at every sufficiently large finite order there is a fixed positive current near \(j\) at which increasing the upper intensity through a value near \(j+1\) produces a transverse four-to-three support loss. Such currents include an open interval of width asymptotic to a strictly positive constant times
\[
 \alpha^{-1/2}\exp[-\alpha(1-j\log(1+1/j))].
\]
In particular peak monotonicity fails for general finite Sibson orders, even though the first Shannon transition is always upward.
\end{theorem}

\begin{theorem}[Large-current Shannon staircase]\label{thm:largecurrent}
Let \(g_n\) be the \(n\)-to-\((n+1)\) unit-noise Gaussian thresholds in the symmetric half-amplitude convention of \cite{gaussianshannon}. For each finite \(B_0>0\), at all sufficiently large dark currents \(a\), the exact Shannon Poisson count is nondecreasing for \(0<A\le B_0\sqrt a\), with exactly one upward transition near each Gaussian threshold \(A/\sqrt a=2g_n\) in the interior of this range (and no others away from its ends). Each has the smaller count at equality. In particular each fixed-index threshold satisfies \(A_n(a)/\sqrt a\to2g_n\). More strongly, for sufficiently large \(a\) depending on \(B_0\), no pair \(0<A_1\le B_0\sqrt a<A_2\), or \(A_1<A_2\le B_0\sqrt a\), can have \(N_1(A_2,a)<N_1(A_1,a)\).
\end{theorem}

To analyze the high-peak regime for every fixed \(\alpha>0\), we pass to the free-mass measure \(\mu_L=e^{C_\alpha}\pi_*\) pushed forward to the \(u\) coordinate, with powered output \(p_y=\int W_y(u^2/4)^\alpha\dd\mu_L(u)\). Comparing \(p_y\) against an explicit Mittag--Leffler reference output \(r_{\alpha,y}\) defined in \eqref{eq:ML} yields stretched-exponential bulk localization at the critical \(R^{2/3}\) scale, and hence a universal \(A^{2/3}\) lower bound on the support cardinality.

\begin{theorem}[Critical localization and lower count]\label{thm:loc}
For the explicit reference sequence \(r_{\alpha,y}\) in \eqref{eq:ML}, there exist constants \(c,C>0\) depending only on \(\alpha\) and \(a\) such that
\begin{align*}
 E_L(R)
 &:=\sum_{R\le t_y\le L-R} r_{\alpha,y}\,
    \mathcal L_\alpha\!\left(\frac{p_y}{r_{\alpha,y}^{\alpha}}\right)
 \le C e^{-cR^{2/3}},
\end{align*}
where \(\mathcal L_\alpha(z)=(z-\alpha z^{1/\alpha}+\alpha-1)/(\alpha-1)\) for \(\alpha\ne1\) and \(\mathcal L_1(z)=z\log z-z+1\). The bound holds uniformly for \(L\ge2R\), with the same decay for the left half-line equilibrium on \(t_y\ge R\). Consequently, \(N_\alpha(A,a)\ge c_{\alpha,a}A^{2/3}\) for all sufficiently large \(A\).
\end{theorem}

To state our macroscopic counting and spacing laws, write \(N=N_\alpha(A,a)\) and enumerate the occupied nodes in the unit-variance coordinate as \(v_0<\cdots<v_{N-1}\), with \(u_i=v_i/\sqrt\alpha\). Set \(d_i=v_i/\ell\), \(g_i=v_{i+1}-v_i\), and \(h=\ell^{1/3}\). Define the normalized empirical count and squared-gap measures
\[
 \mathsf n_\ell=\ell^{-4/3}\sum_{i=0}^{N-1}\delta_{d_i},
 \qquad
 \mathsf q_\ell=\ell^{-2/3}\sum_{i=0}^{N-2} g_i^2\,\delta_{d_i}.
\]

A localized spectral-energy transfer, a two-barrier positive-energy contradiction, and sharp left and right determinant budgets identify the full density on the closed middle order interval.

\begin{theorem}[Exact middle-order counting law]\label{thm:shannon}
For every fixed \(1/2\le\alpha\le2\) and \(a\ge0\), the full-sequence weak limits
\[
 \mathsf n_\ell\Rightarrow p_*(d)\dd d,\qquad
 \mathsf q_\ell\Rightarrow G_*(d)\dd d
\]
hold with \(p_*(d)=c_*\min(d,1-d)^{1/3}\) and \(G_*=1/p_*\).
In particular,
\[
 N_\alpha(A,a)\sim
       \left(\frac{81\alpha^2}{128\pi^2}\right)^{1/3}A^{2/3}.
\]
Moreover, on every compact subinterval of \((0,1)\), the unweighted site averages of
\[
 (hg_i-G_*(d_i))^2,\qquad
 \left(\frac{h\mu_L\{u_i\}}{k_\alpha/\sqrt\alpha}
                  -G_*(d_i)\right)^2
\]
vanish as \(A\to\infty\), with the first average taken over complete gaps in the subinterval.
\end{theorem}

Across general continuous orders, different sign and integral representations of the Mittag--Leffler source are needed in different order ranges. Combining positive quadrature, rank-shift determinant comparisons, and a fractional coherent frame extends the matching \(A^{2/3}\) scaling throughout \((1/3,3]\) and selects the exact right-half density on \([1/2,3)\).

\begin{theorem}[Continuous-order counting]\label{thm:orders}
For every fixed \(1/3<\alpha\le3\) and \(a\ge0\), one has \(N_\alpha(A,a)=\Theta_{\alpha,a}(A^{2/3})\). Furthermore, for \(1/2\le\alpha<3\), every joint weak limit of \((\mathsf n_\ell,\mathsf q_\ell)\) admits densities \((p,q)\) satisfying
\[
 q=1/p,\qquad p\ge p_*,\qquad p(d)=p_*(d)\quad (1/2<d<1)
\]
almost everywhere, whence
\[
 \liminf_{A\to\infty}\frac{N_\alpha(A,a)}{A^{2/3}}
 \ge \left(\frac{81\alpha^2}{128\pi^2}\right)^{1/3}.
\]
\end{theorem}

The next main theorem resolves the complete high-peak algebraic expansion of capacity at every finite order \(\alpha>0\) and every fixed dark current \(a\ge0\).

\begin{theorem}[All algebraic capacity coefficients]\label{thm:capacity}
For every fixed finite \(\alpha>0\), fixed \(a\ge0\), and integer \(N\ge1\),
\begin{equation}\label{eq:maincap}
 C_\alpha(A,a)=\log(k_\alpha L)
               +\sum_{n=1}^{N} c_{\alpha,a,n} L^{-n}
               +o(L^{-N})
 \qquad (A\to\infty).
\end{equation}
The coefficients are generated simultaneously by
\[
 c_{\alpha,a,n}=[\epsilon^n]\log
               \!\left(\frac{\epsilon\,\mathscr M_\alpha(\epsilon;a)}{k_\alpha}\right),
 \qquad \epsilon=L^{-1},
\]
where the formal logarithm is expanded around constant term \(1\), and the formal free mass \(\mathscr M_\alpha(\epsilon;a)\) is defined in \eqref{eq:allmass} from the explicit Bernoulli bulk symbol, the fixed left-wall constant, the fixed Gaussian right-wall equilibrium, and a single augmented Hilbert-space projection. At every degree, the response-dependent part of \(\mathscr M_\alpha\) is an explicit finite rooted-tree sum. In particular,
\[
 \mathscr M_\alpha(\epsilon;a)=
 k_\alpha\!\left(\epsilon^{-1}+B_\alpha(a)+\gamma_\alpha\epsilon\right)
 +K_{3,\alpha}\epsilon^2+K_{4,\alpha}\epsilon^3+\cdots,
\]
where \(B_\alpha(a)\) is the sum of the physical Poisson left-wall and Gaussian right-wall excess lengths, and every positive-power free-mass coefficient is independent of the dark current \(a\).
\end{theorem}

\begin{remark}
At \(\alpha=1/2\), exact Gaussian transfer yields a stronger one-constant formula with an exponentially small remainder. For general \(\alpha>0\), Theorem~\ref{thm:capacity} is an asymptotic expansion at each fixed order \(N\) rather than a convergence claim for the infinite series.
\end{remark}

\begin{theorem}[Differentiable all-order capacity expansion]\label{thm:capderivative}
For every fixed \(\alpha>0\) and \(a\ge0\), \(C_\alpha(A,a)\) is continuously differentiable for \(A>0\). With the coefficients of Theorem~\ref{thm:capacity}, for every \(N\ge1\),
\[
 \partial_A C_\alpha(A,a)=\frac{2}{L^2}
 -2\sum_{j=1}^{N}j c_{\alpha,a,j} L^{-j-2}
 +o(L^{-N-2}).
\]
This holds also along sequences of support transitions.
\end{theorem}

\paragraph{Organization.} Section~\ref{sec:free} develops the free-mass formulation, boundary equilibria, and the finite-parameter and high-order results (Theorem~\ref{thm:finite}, Proposition~\ref{thm:finiteclosure}, and Theorems~\ref{thm:highorder}, \ref{thm:firsttransition}, \ref{thm:reverse}, and~\ref{thm:largecurrent}). Section~\ref{sec:localization} proves bulk localization and the lower support bound (Theorem~\ref{thm:loc}). Section~\ref{sec:quadrature} establishes the contact classification (Theorem~\ref{thm:contactclassification}) and the matching upper count bound, and Section~\ref{sec:density} proves the sharp counting constant and macroscopic density (Theorems~\ref{thm:shannon} and~\ref{thm:orders}). Sections~\ref{app:gaussianwall} and~\ref{sec:response} develop the Gaussian wall geometry and critical weighted projection (Theorem~\ref{thm:CP}), and Section~\ref{sec:allorder} completes the all-order capacity expansion and its derivative (Theorems~\ref{thm:capacity} and~\ref{thm:capderivative}).

\section{Free-mass formulation and boundary equilibria}\label{sec:free}

\subsection{Free mass and exact discreteness}

To remove the normalization constraint, we pass to an unconstrained free-mass variational functional. For any finite positive measure \(\mu\) on \([2\sqrt a,L]\), set \(m=\mu([2\sqrt a,L])\), \(p_y=T_\alpha\mu(y)=\int W_y(u^2/4)^\alpha\dd\mu(u)\), and \(q_y=p_y^{1/\alpha}\), and define
\[
 J_\alpha(\mu)=\frac{\alpha\sum_y q_y-m}{\alpha-1}
 \qquad (\alpha\ne 1),
\]
with the continuous Shannon limit \(J_1(m\pi)=m(1+I_1(\pi)-\log m)\). For each fixed probability law \(\pi\), maximizing over \(m>0\) attains its unique maximum \(m=e^{I_\alpha(\pi)}\) with optimal value \(m\). Consequently,
\begin{equation}\label{eq:free}
 \max_{\mu\ge0}J_\alpha(\mu)=e^{C_\alpha},\qquad
 \mu_L=e^{C_\alpha}\pi_*.
\end{equation}
By concavity of \(J_\alpha\), a measure \(\mu_L\) is optimal if and only if its directional derivative (or contact row) satisfies
\[
 R_L(u)=\frac{\sum_y W_y(u^2/4)^\alpha q_y^{1-\alpha}-1}{\alpha-1}
       \le 0,
 \qquad R_L|_{\supp\mu_L}=0,
\]
where at \(\alpha=1\) the contact row reads \(\sum_y W_y(u^2/4)\log(W_y(u^2/4)/q_y)\) for the unnormalized output \(q\). At every positive interior point of \(\supp\mu_L\), the derivative \(R_L'(u)\) vanishes as well.

\begin{proof}[Proof of Theorem~\ref{thm:finite}]
For \(\alpha\ne1\), set \(h_y=\int e^{-\alpha s}s^{\alpha y}\dd\pi(s)\). Since the output terms \(h_y^{1/\alpha}/y!\) are dominated by \(b^y/y!\), weak compactness and dominated convergence yield the existence of a maximizer. At Shannon order, write the mutual information as output entropy minus mean conditional entropy. Both entropy series have uniformly summable tails, since the probabilities are bounded by \(b^y/y!\) and \(-t\log t\le C\sqrt t\) on \([0,1]\). Thus the same compactness argument gives existence. Every binary law with two distinct intensities and positive weights achieves strictly positive information at every finite order, so no singleton can be optimal. For any nondegenerate law, there exist \(c,d>0\) such that \(c d^{\alpha y}\le h_y\le b^{\alpha y}\) for all \(y\ge0\), and these moments uniquely determine the pushforward of \(e^{-\alpha s}\dd\pi(s)\) under \(s\mapsto s^\alpha\) on a compact interval. Uniqueness of \(\pi_*\) therefore follows from strict concavity of the root sum \(\sum_y h_y^{1/\alpha}/y!\) for \(\alpha>1\) and its strict convexity for \(\alpha<1\).

Consider next the probability-normalized contact row
\[
 G(s)=e^{-\alpha s}\sum_{y\ge0}\frac{h_y^{1/\alpha-1}s^{\alpha y}}{y!},
\]
which takes the constant value \(\sum_y h_y^{1/\alpha}/y!\) on \(\supp\pi_*\). The power series \(e^{\alpha s}G(s)\), viewed as a function of \(s^\alpha\), is entire, and \(G\) is real analytic on \(s>0\). Moreover, \(G(s)\ge e^{-\alpha s+b^{1-\alpha}s^\alpha}\) for \(\alpha>1\), with the reverse inequality for \(\alpha<1\), so \(G\) cannot be identically constant. Analyticity thus rules out any accumulation of contact points at positive intensity. At \(s=0\), multiplying the contact difference by \(e^{\alpha s}\) produces an absolutely convergent generalized power series supported on the locally finite exponent set \(\alpha\mathbb N_0\cup\mathbb N_0\), whose leading nonzero term precludes zeros accumulating at \(0\). At Shannon order (\(\alpha=1\)), the contact row is \(s\log s-s-e^{-s}\sum_y s^y\log(h_y)/y!\) with \(h_y=\int e^{-s}s^y\dd\pi(s)\); here the \(s\log s\) singularity excludes accumulation at zero, and \(h_y\le b^y\) gives the lower row bound \(s\log(s/b)-s\), which diverges as \(s\to\infty\). Strict concavity of output entropy together with compact moment determinacy yields uniqueness.

To verify endpoint occupancy, note that if \(\min\supp\pi_*>a\), shifting the input law downward and adding independent Poisson noise recovers the original channel; likewise, if \(\max\supp\pi_*=M<b\), rescaling the intensity by \(b/M\) gives an admissible law, and binomial thinning with probability \(M/b\) recovers the original conditional output law. Because the input is nondegenerate, both postprocessings mix nonproportional likelihood vectors (in particular the count-zero and count-one vectors of the more informative channel), and both data-processing inequalities are strict---by strict Minkowski (or reverse Minkowski for \(\alpha<1\)) and strict conditional Jensen at \(\alpha=1\). Hence both endpoints \(a\) and \(b\) must carry positive mass.

Finally, direct summation gives the affinity identity \(\sum_y\sqrt{W_y(s)W_y(t)}=e^{-(\sqrt s-\sqrt t)^2/2}\). At \(\alpha=1/2\), the objective equals minus the logarithm of the quadratic affinity average, and the bijection \(s\mapsto 2\sqrt s-\sqrt b-\sqrt a\) transforms it identically into the unit-noise Gaussian kernel \(e^{-(z-z')^2/8}\). Writing \(R_{ij}=e^{-(z_i-z_j)^2/8}\) for the affinity matrix of the distinct transformed occupied nodes, the optimal weights are given by \(R^{-1}\mathbf1/(\mathbf1^\top R^{-1}\mathbf1)\) and the capacity by \(\log(\mathbf1^\top R^{-1}\mathbf1)\).
\end{proof}

\subsection{An a priori finite-dimensional formulation}

\begin{proof}[Proof of Proposition~\ref{thm:finiteclosure}]
Use the intensity coordinate \(s\in[a,b]\), and a binary trial law assigning mass \(1/2\) to each endpoint. Let \(f\) denote its root sum \(F_\alpha=\sum_y(\int W_y^\alpha\dd P)^{1/\alpha}\) if \(\alpha\ne1\), or its information if \(\alpha=1\). Thus \(f>1\) above order one, \(f<1\) below it, and \(f>0\) at Shannon. Choose
\[
 d=\tfrac12\min(A,1,|f-1|)\quad(\alpha\ne1),\qquad
 d=\tfrac12\min(A,1,f)\quad(\alpha=1).
\]
For a Poisson interval of length \(D\), the sum of pointwise likelihood maxima is at most \(1+D\), and the sum of minima at least \(1-D\): integrate \(W_y'=W_{y-1}-W_y\), whose positive and negative parts each sum to at most one. If \(p=P_*(s>a+d)\), then for \(\alpha>1\) subadditivity of the root gives \(f\le1+d+(1+A)p^{1/\alpha}\); for \(\alpha<1\) the lower interval gives \(f\ge(1-p)^{1/\alpha}(1-d)\). At Shannon the reference output \(\operatorname{Pois}(a+d)\) bounds information by the expected divergence from it; on the lower interval the divergence is at most \(d\), and on the upper interval it is at most \(D_b=D(W(b)\|W(a+d))\). Hence \(f\le d+p\max(1,D_b)\). In all cases a strictly positive parameter-only lower bound is
\[
 \rho=\begin{cases}
 ((f-1-d)/(1+A))^\alpha,&\alpha>1,\\
 1-(f/(1-d))^\alpha,&\alpha<1,\\
 (f-d)/\max(1,D_b),&\alpha=1.
 \end{cases}
\]
With \(c=a+d,\ k_0=\rho e^{-\alpha b}\), the moment sequence \(h_y=\int e^{-\alpha s}s^{\alpha y}\dd P_*\) satisfies \(k_0c^{\alpha y}\le h_y\le b^{\alpha y}\).

For \(\alpha\ne1\), put \(r=1/\alpha-1,\ M_0=\max(1,k_0^r),\ K=\max(b^{1-\alpha},c^{1-\alpha})\). The contact row \(G(s)=e^{-\alpha s}H(s^\alpha)\), \(H(z)=\sum_y h_y^r z^y/y!\), satisfies \(|H(z)|\le M_0e^{K|z|}\), \(|H'(z)|\le KM_0e^{K|z|}\). For Shannon \(G=s\log s-s-e^{-s}\sum_y\log h_y\,s^y/y!\), with \(|\log h_y|\le J_0+yJ_1\), \(J_0=-\log k_0,\ J_1=\max(|\log c|,|\log b|)\). Choose \(0<\delta<\min(1,b/2)\) so small that, according to the three cases,
\[
 \delta^{\alpha-1}KM_0e^K<1/2\quad(\alpha>1),\qquad
 \delta^{\alpha-1}k_0^rc^{1-\alpha}>2M_0e^K\quad(\alpha<1),
\]
or \(\log\delta+2J_0+3J_1<-1\) at Shannon. Differentiating the row proves strict monotonicity on \((0,\delta]\) (use \(H\ge1\) above one and \(H'\ge k_0^rc^{1-\alpha}\) below one). Thus there is at most one contact below \(\delta\).

The constant contact height is \(F_\alpha(P_*)\) or \(C_1\). Above order one the height is at most \(1+A\); below one it is at least \(e^{-b}\) by count zero; at Shannon it lies in \([0,b]\) by the divergence to \(W(b)\). Choose \(S>b+1\) from the parameters alone such that
\[
 \begin{cases}
 e^{-\alpha S+b^{1-\alpha}S^\alpha}>2+A,&\alpha>1,\\
 e^{-\alpha S+b^{1-\alpha}S^\alpha}<e^{-b}/2,&\alpha<1,\\
 S\log(S/b)-S>b+1,&\alpha=1.
 \end{cases}
\]
Such \(S\) exists in each case by the indicated limits. The moment upper bound implies the appropriate lower or upper row bound at \(S\); hence the contact difference has modulus at least \(\eta=e^{-b}/2\) there. On the complex disk about \(S\) of radius \(S-\delta/2\), it is holomorphic with principal powers and logarithms. It is bounded in modulus by the parameter-only number
\[
 B=2+A+b+
 \begin{cases}
 M_0e^{K(2S)^\alpha},&\alpha\ne1,\\
 2S(1+\Lambda)+(J_0+2SJ_1)e^{2S},&\alpha=1,
 \end{cases}
\]
where \(\Lambda=\max(|\log(\delta/2)|,|\log(2S)|)+\pi/2\). The disk has positive real part, so \(|e^{-\alpha s}|\le1\). Its concentric subdisk of radius \(S-\delta\) contains \([\delta,b]\). Jensen's formula and the small-intensity monotonicity give the prescribed budget
\[
 M=1+\left\lceil\frac{\log(B/\eta)}
                  {\log((S-\delta/2)/(S-\delta))}\right\rceil .
\]

For a trial table of \(M\) locations \(x_i\in[0,A]\), masses \(p_i\ge0\), \(\sum p_i=1\), allow repetitions and zero masses. Evaluate its own row \(G\) as above, and set \(R=\operatorname{sgn}(\alpha-1)(G-F_\alpha)\) off Shannon, \(R=G-I_1\) at Shannon. Exclude the constant zero-intensity law, which cannot be optimal. The single condition \(\int_0^A[R(a+x)]_+\dd x=0\) is equivalent by continuity to the full row inequality; integrating it against the input gives equality at every occupied point. Concavity of the signed root objective or mutual information makes this necessary and sufficient.

There is also an exact parameter-only integral form. Let \(\mathcal T\) be the compact table simplex times the location cube, and \(\mathcal T_j(t)\) its subset with \(\sum p_i x_i^j\le t\). For either domain \(D\) define
\[
 \mathcal V(D)=\int_0^{\log M}
 \ind_{\{\int_D[I_\alpha(P)-v]_+\dd p\,\dd x>0\}}\dd v .
\]
For \(t>0\) every feasible table can be approximated by interior tables in \(\mathcal T_j(t)\) (shrink the locations, then perturb inward the positions and probabilities). Thus a nonempty strict superlevel has positive volume, and \(\mathcal V(D)\) equals the maximum information on the indicated domain. The upper integration limit follows from the finite input alphabet. Uniqueness and the bound \(M\) give
\[
 C_\alpha=\mathcal V(\mathcal T),\qquad
 m_j^*=\int_0^{A^j}\ind_{\{\mathcal V(\mathcal T_j(t))<C_\alpha\}}\dd t,
 \quad 1\le j\le2M-1,\qquad m_0^*=1 .
\]
Indeed the strict comparison holds exactly for \(t<m_j^*\), the actual raw input moment. The occupied count is \(N=\operatorname{rank}(m_{i+j}^*)_{0\le i,j<M}\); its locations are the generalized eigenvalues of \((m_{i+j+1}^*)_{0\le i,j<N}\) against \((m_{i+j}^*)_{0\le i,j<N}\), and the masses follow by the Vandermonde system. These assertions follow by factoring the Hankel matrices through the Vandermonde at the distinct occupied points and the positive diagonal mass matrix. The finite-dimensional integrals use the convergent Poisson output series.
\end{proof}

\subsection{Finite-parameter support transitions and high-order limits}

In this subsection all locations are in the intensity coordinate \(s\). For \(\alpha>1\) write \(F_\alpha(P)=\sum_y m_y^{1/\alpha}\), \(m_y=\int W_y^\alpha\dd P\), and \(G(s)=\sum_y m_y^{1/\alpha-1}W_y(s)^\alpha\). The optimality test is \(G\le F_\alpha\), with equality on occupied points.

\begin{proof}[Proof of Theorem~\ref{thm:highorder}]
Write \(r_y=W_y/M_y\le1\). Each row has the unique maximizer \(c_y\), and each \(c\in S\) has positive group weight. For a law on \(S\) with strictly positive probabilities \(p_c\), dominated convergence gives
\[
 \alpha(V-F_\alpha(P))\to-\sum_c V\omega_c\log p_c.
\]
Indeed \(u_y=\int r_y^\alpha\dd P\ge p_{c_y}\), \(u_y\to p_{c_y}\), and \(0\le\alpha(1-u_y^{1/\alpha})\le-\log p_{c_y}\). For any sequence of optimal laws \(P_\alpha\) tending weakly to \(P\), uniqueness of the row maximizer gives \(\limsup\int r_y^\alpha\dd P_\alpha\le P\{c_y\}\): bound the integrand on the complement of a fixed neighborhood by an exponentially decaying constant and then shrink the neighborhood. Fatou thus gives the lower limit \(-\sum_c V\omega_c\log P\{c\}\), allowing infinity. Its unique minimizer over all probabilities is \(\sum_c\omega_c\delta_c\), by relative entropy (any mass outside \(S\) strictly increases the objective). The trial law with these weights attains the limiting bound. This proves weak convergence, the deficit limit \(VH(\omega)\), and the stated capacity expansion.

To exclude multiple atoms in a cluster, let \(T_y=m_y^{1/\alpha-1}W_y^\alpha\). Weak convergence supplies a fixed positive mass in arbitrarily small prescribed neighborhoods of each \(c_y\). On a compact \(K\subset[a,b)\), for every set of indices whose maximizing points avoid \(K\),
\begin{equation}\label{eq:highorder-suppression}
 \left\|\sum_y T_y\right\|_{C^2(K)}\le Ce^{-c\alpha}.
\end{equation}
For finitely many rows choose an anchor neighborhood where \(W_y\) strictly exceeds its maximum on \(K\), and differentiate the powered likelihood; the polynomial factors in \(\alpha\) are absorbed in the exponential. This works at zero with one-sided derivatives for \(\alpha>2\). For the infinite tail choose \(0<l<d<b\) with \(K\subset[0,l]\) and a positive mass \(\rho\) in \([d,b]\). Then \(m_y\ge\rho(e^{-b}d^y/y!)^\alpha\). Differentiating up to order two gives an upper bound
\[
 C\rho^{-1}(1+\alpha)^2(1+y)^2
 \frac{l^y}{y!}[e^b(l/d)^y]^{\alpha-1}
\]
for sufficiently large \(y\); the bracket is uniformly less than one on that tail. The finite-index argument also applies on sets meeting \(b\).

Since \(F_\alpha\ge1\), \eqref{eq:highorder-suppression} excludes every contact outside arbitrarily small fixed neighborhoods of \(S\). Near \(a\), rows with \(y\le a\) have nonpositive derivative; the others are exponentially suppressed. The \(y=0\) derivative is at most \(-\alpha M_0e^{-\alpha(s-a)}\), because \(m_0\le M_0^\alpha\). Shrink the neighborhood after fixing the suppression rate to obtain \(G'<0\). Near \(b\), only the finitely many \(y<b\) can have negative derivative and are suppressed. A fixed \(y>b\) gives a strictly positive derivative dominating them on a sufficiently small neighborhood, since \(T_y\ge M_y r_y^\alpha\). Near an interior integer \(j\), the other rows are exponentially suppressed with two derivatives, while
\[
 T_j'\!=\alpha(j/s-1)T_j,\qquad
 T_j\ge M_j e^{-\alpha(s-j-j\log(s/j))}.
\]
Shrink the neighborhood so that the exponent in this lower bound is less than half the suppression rate. Every interior contact is stationary and hence satisfies \(|s-j|\le Ce^{-c\alpha}\). On this exponentially small interval
\[
 T_j''=\bigl[\alpha^2(j/s-1)^2-\alpha j/s^2\bigr]T_j\le-c\alpha,
\]
so there is at most one contact. Weak convergence gives an occupied point in every cluster. This proves the count, exponential localization, weight limit and strict contact assertions.
\end{proof}

We use the following elementary local birth argument. Suppose a binary optimum (at fixed finite positive order) has exactly one additional, strictly quadratic dormant maximum, with strict inward endpoint isolation. Use the smooth concave objective \(J=(F_\alpha-1)/(\alpha-1)\) for probability measures, extended by \(I_1\) at Shannon. Add mass \(q\) at the dormant location \(d\), and eliminate the old binary probability by its stationary equation. The resulting reduced objective \(\Psi(t,q,d)\), for a scalar parameter \(t\), has at \(q=0\) a dormant excess \(\Psi_q=r(t,d)\). Here parameters and locations can be analytically extended locally even to small signed \(q\): the positive upper anchor dominates the powered moments uniformly at large counts, so their factored powers and logarithms have locally normally convergent factorial series. The weight Hessian for three distinct points is strictly negative definite by the strict power (or entropy) Hessian and the Vandermonde on the first three powered rows. Its Schur complement \(h=\Psi_{qq}<0\). If \(r=r_d=0\), \(r_{dd}<0\), \(r_t>0\) at the threshold, the equations \(\Psi_q=0,\ \Psi_d/q=0\) extend analytically to \(q=0\), with triangular Jacobian in \((q,d)\) of diagonal \(h,r_{dd}\). The new mass has derivative \(-r_t/h>0\). The nearby optima converge weakly to the binary base by compactness and uniqueness; their rows converge locally with two derivatives at positive contacts, using a uniform positive upper anchor. The strict gap, endpoint isolation, and strict concavity in the dormant neighborhood exclude other occupied sites. For uniform endpoint isolation even across order one and zero intensity, write \(h_y=\int e^{-\alpha s}s^{\alpha y}\dd P\), \(\theta_y=(h_{y+1}/h_y)^{1/\alpha}\). For \(\alpha\ne1\) the derivative of the signed probability row \(G/(\alpha-1)\) is
\[
 \frac{\alpha e^{-\alpha s}}{\alpha-1}
 \sum_y \frac{h_y^{1/\alpha-1}s^{\alpha y}}{y!}
 \big[(s/\theta_y)^{\alpha-1}-1\big].
\]
It is strictly negative for \(0<s<\theta_0\), since \(\theta_y\) is nondecreasing by log-convexity. At \(\alpha=1\) the derivative \(\log s-\E_s\log\theta_Y\) has the same sign. The positive upper anchor makes \(\theta_0\) uniformly bounded away from zero near the base, including varying orders in a compact positive interval. At a positive lower or upper endpoint the same formulas give strict slopes because \(a<\theta_y<b\) at a nondegenerate endpoint-supported law. This proves the required isolation, without comparing competing small-\(s\) powers near order one. Thus this analytic branch is the actual optimum, with the binary law on the other side by the row test. The optimized \(J\) exceeds its binary continuation by \(-r_t^2(t-t_0)^2/(2h)+o((t-t_0)^2)\) on the activated side. Capacity is a smooth strictly increasing transform of \(J\), so the second derivative has a strictly positive jump. The same argument works for a dormant contact of an old table with strictly negative stationary Hessian in its independent masses and positions, by eliminating all those variables instead.

\begin{proof}[Proof of Theorem~\ref{thm:firsttransition}]
First take \(a=0\). The binary probability at \(A\) is
\[
 p_\alpha=\left[1-e^{-\alpha A}
 +\left(\frac{1-e^{-A}}{1-e^{-\alpha A}}\right)^{\alpha/(1-\alpha)}
 \right]^{-1},
\]
with the continuous Shannon limit. This follows by optimizing
\(F_\alpha=(1-(1-e^{-\alpha A})p)^{1/\alpha}+(1-e^{-A})p^{1/\alpha}\).
For \(0<\tau<1\) define
\[
 H_\alpha(A,\tau)=\log\frac{e^{\alpha A\tau}-1}{e^{A\tau^\alpha}-1}
             -\log\frac{e^{\alpha A}-1}{e^A-1},\qquad
 K_\alpha=H_\alpha/(\alpha-1).
\]
At Shannon \(K_1=k(A\tau)(1-\log\tau)-k(A)\), where \(k(z)=z/(1-e^{-z})\). The binary row divided by its endpoint height is
\[
 e^{-\alpha A\tau}\left[1+
 \frac{e^{\alpha A}-1}{e^A-1}(e^{A\tau^\alpha}-1)\right].
\]
Thus binary optimality is exactly \(K_\alpha\ge0\) for every \(\tau\), including the Shannon limit; at a contact the signed excess is a strictly positive multiple of \(-K_\alpha\) to first order.

The function \(k\) is strictly increasing and strictly convex: its second derivative has the sign of \((z-2)+(z+2)e^{-z}>0\), as follows by differentiation. Hence, with \(k_A(z)=k(Az)/A\),
\[
 \partial_A H_\alpha=k_A(\alpha\tau)-k_A(\tau^\alpha)
                         -k_A(\alpha)+k_A(1).
\]
For \(\alpha>1\) the interval \([\tau^\alpha,\alpha\tau]\) is strictly shorter than \([1,\alpha]\) with smaller right endpoint, by the convex tangent inequality. For \(\alpha<1\) the same comparison holds for \([\alpha\tau,\tau^\alpha]\) and \([\alpha,1]\) by concavity. Integrating \(k_A'\) proves \(K_A<0\) in both cases. At Shannon it follows from \(\tau(1-\log\tau)<1\) and increasing \(k'\). For fixed interior \(\tau\), \(K_\alpha\to-\log\tau>0\) at small \(A\), and \(K_\alpha/A\to(\alpha\tau-\tau^\alpha-\alpha+1)/(\alpha-1)<0\) at large \(A\), with the continuous Shannon limit. Uniform small-peak positivity follows by writing \(\log(e^z-1)=\log z+f(z)\), \(0<f'<1\): the adverse term in \(K_\alpha\) is bounded by \(C_\alpha A(1-\tau)\) (at Shannon use \(k'\le1,\ k\ge1\)). On compact positive peak intervals \(K_\alpha\to+\infty\) as \(\tau\downarrow0\), and \(K_\tau(A,1)<0\), by the displayed formulas. The unique end of the binary region is consequently a finite threshold with an interior zero.

To verify uniqueness and nondegeneracy of that zero, set \(J(z)=(1-e^{-z})/z\), \(B(z)=1-z/(e^z-1)\), \(E(z)=zB'(z)/B(z)\). Then \(E\) strictly decreases from one to zero: its power series quotient is
\[
 E(z)=\frac{\sum_{m\ge3}m(m-2)z^m/m!}
              {\sum_{m\ge3}(2^m-m-2)z^m/m!}.
\]
The coefficient ratios strictly decrease, since the successive cross-multiplied difference has numerator \((m^2-4m+1)2^m+m^2+5m-2>0\) for \(m\ge3\); pairing distinct powers in the differentiated quotient proves strict decrease. In particular \(B(z)/z\) decreases. For \(\alpha\ne1\), put \(u=\alpha A\tau,\ w=A\tau^\alpha\) and \(T=J(w)/J(u)\). The sign of \(H_\tau\) is that of \(T-\alpha\), and \(\partial_{\log\tau}\log T=B(u)-\alpha B(w)\). For \(\alpha>1\), \(B(u)/B(w)\) strictly decreases from infinity to below \(\alpha\), since its logarithmic derivative is \(E(u)-\alpha E(w)<0\). Thus \(T\) increases and then decreases; both endpoint values lie below \(\alpha\). For \(\alpha<1\) the reverse comparisons hold. In both cases \(K_\alpha\) decreases, possibly increases on one interval, then decreases. At Shannon the derivative sign is that of \(B(A\tau)(1-\log\tau)-1\); the product has strictly decreasing logarithmic derivative in \(\log\tau\), namely \(E(A\tau)-1/(1-\log\tau)\), and both endpoint values are below one. Hence in all cases an interior minimum at the first threshold is unique and strictly quadratic. The analytic system \(K=K_\tau=0\) has \(K_A<0,\ K_{\tau\tau}>0\), and the local birth argument applies.

For the order derivative put \(g(z)=(z/(2\sinh(z/2)))^2\), which decreases strictly. Direct differentiation gives
\[
 H_{\alpha\alpha}=
 \frac{g(\alpha A)-g(\alpha A\tau)}{\alpha^2}
 -(\log\tau)^2A\tau^\alpha k'(A\tau^\alpha)<0.
\]
Since \(H_1=0\), the divided difference \(K\) has strictly negative order derivative, including at one, by integrating \(H_{\alpha\alpha}\) with weight \(t\) along \(1+t(\alpha-1)\), \(0\le t\le1\). Thus the threshold is analytic and strictly decreasing in order, and the order birth is transverse. Its limit at infinity is one: the pointwise limit of \(K\) is \(-\log\tau-A(1-\tau)\), positive for \(A\le1\) and negative at some \(\tau\) for \(A>1\). Its limit at zero is infinity, since \(H_\alpha\le(1-\alpha)\log\tau+A(1-\tau^\alpha)\le[1-\alpha(1+A)]\log\tau<0\) for sufficiently small order at each fixed peak.

Now let \(\alpha=1,\ a>0\). Use the free binary masses and write \(h_y=c_a a^y+c_b b^y\), \(c_i=e^{-i}\mu_i\). Its row is \(R(s)=s\log s-s-\E_s\log h_Y\), where \(\E_s\) denotes Poisson expectation. Put \(q=b/a>1,\ r=q-1,\ p_y=c_b b^y/h_y,\ \theta_y=h_{y+1}/h_y\), and \(\ell_y=\log(\theta_{y+1}/\theta_y)\). Then
\[
 R'=\log s-\E_s\log\theta_Y,\qquad
 s R''=\E_s[1-Y\ell_{Y-1}],
 \qquad
 \ell_{y-1}=\log(1+r^2p_y(1-p_y)/q)\quad(y\ge1).
\]
The function \(y\mapsto y\log(1+(r^2/q)p_y(1-p_y))\) is strictly log concave on \(y>0\), extending the posterior odds exponentially to real \(y\). Indeed \(\log(p_y(1-p_y))\) is concave, and \(x\mapsto\log\log(1+e^x)\) is increasing and concave (its derivative \(e^x/[(1+e^x)\log(1+e^x)]\) decreases); add \(\log y\). Therefore the coefficients of \(e^s sR''\) have at most two strict sign changes: the negative ones form a single interval. A real power series with finitely many coefficient sign changes and locally convergent derivatives has at most that many positive zeros counted with multiplicity. For completeness, apply \(s\,\partial_s-m\), choosing \(m\) between the first sign block and the next, to flip the first block and reduce variation by one; Rolle applied to the derivative of \(s^{-m}\) times the original function proves the assertion inductively. Thus \(R''\) has at most two zeros and \(R'\) at most three. The endpoint derivatives are strict, since \(a<\theta_y<b\). At a genuine dormant contact \(d\) of an optimal binary law there must be a minimum in each gap \((a,d),(d,b)\), as well as the maximum at \(d\). The zero budget proves that the dormant contact is unique and quadratic.

Let \(P(s)=\E_s p_Y,\ T(s)=\E_s[Yp_Y],\ g(s)=\E_s\log\theta_Y\), and continue the exact binary masses in \(b\) at fixed \(a\). The two value equations have invertible mass Jacobian by the independent rows. Differentiation at fixed evaluation intensity yields
\(-\partial_b R=u_a+(u_b-u_a)P+T/b\), where \(u_i=\partial_b\log c_i\); its endpoint values are \(0,R'(b)\). Set
\[
 \lambda=\frac{P(d)-P(a)}{P(b)-P(a)},\qquad
 m=\frac{T(d)-T(a)}{P(d)-P(a)} .
\]
Eliminating both mass derivatives, and using \(R(d)=R(b)=R'(d)=0\) to integrate \(R'=\log s-g(s)\), gives the dormant height derivative
\begin{equation}\label{eq:binary-peak-sign}
 b\,\partial_b R(d)=\lambda\int_d^b[tg'(t)+T'(t)-mP'(t)-1]\dd t.
\end{equation}
Here the partial derivative includes mass reoptimization, but the location motion contributes zero. In detail \(bR'(b)=(b-d)-\int_d^b tg'(t)\dd t\), which gives the identity.

The binary posterior shift is \(p_{y+1}=qp_y/(1+rp_y)\), \(\Delta p_y=rp_y(1-p_y)/(1+rp_y)>0\). Under the tilted Poisson law with probabilities \(W_y(s)\Delta p_y/P'(s)\), the quotient \(T'/P'\) is the expectation of \(y+q/[r(1-p_y)]\), a strictly increasing sequence. Hence the quotient increases by the positive covariance derivative in \(\log s\), and \(T'(d)-mP'(d)>0\). Moreover \(Z=(sg'+T'-1)/P'\) is the expectation under the same tilt of
\[
 y[1+B_0(p_y)]-\frac1{rp_y},\qquad
 B_0(p)=\frac{1+rp}{r}\int_0^{r^2/q}\frac{\dd t}{1+tp(1-p)} .
\]
This follows by inserting the formula for \(\ell_{y-1}\) and the posterior shift; the zero count has zero multiplier of \(\ell_{-1}\). The derivative in \(p\) of the integrand with numerator \(1+rp\) has numerator \(r+t(rp^2+2p-1)\ge r-t>0\). Thus \(B_0\) increases, the displayed score strictly increases, and \(Z'>0\). All tilt derivatives converge by factorial tails (the weighted score for \(T'/P'\) is \(p_{y+1}+y\Delta p_y\)). At the contact \(dg'(d)=1-dR''(d)>1\), so \(Z(d)>m\). The integral in \eqref{eq:binary-peak-sign} is strictly positive. This proves transverse upward crossing.

For fixed \(a>0\) the binary set contains an initial peak interval: \(\Delta^2\log h_y\le\log^2(b/a)/4\) by the variance of log intensity under real-count tilting, integrated twice over a unit square. Thus \(R''>0\) if \(b\log^2(b/a)<4\). The binary set is closed by continuity, and is bounded since three widely separated intensities \(a,b/2,b\) have mutual information tending to \(\log3\) (their Poisson standard deviations are \(O(\sqrt b)\), and disjoint decoding intervals give error tending to zero). At any regular binary table the strict gaps and endpoint slopes persist. At any boundary the local birth argument and \eqref{eq:binary-peak-sign} give binary on the left and exactly three atoms on the right. Therefore there is exactly one boundary and no reentry. The ordinary mass equations, strict dormant curvature, and strict crossing imply analyticity of the unique threshold for \(a>0\). This completes the proof.
\end{proof}

\begin{proof}[Proof of Theorem~\ref{thm:reverse}]
First perturb the zero-current binary threshold \(b_0=A_2(\alpha,0)\), with dormant intensity \(d_0\). Let \(\gamma>0\) be the derivative of the free-mass dormant row height in \(b\) there, including reoptimized endpoint masses. Its positivity follows from the preceding proof (free and probability row signs differ by positive smooth factors at contact).

At Shannon use the independent variables \(a,\xi=a\log a\). The binary free row \(R(s)=s\log s-s-\E_s\log h_Y\), \(h_y=c_a a^y+c_b b^y\), has analytic mass equations \(R(a)=R(b)=0\) in this lift, since only the first explicit lower term is singular. The mass Jacobian is invertible by the positive Gram; the same factorial convergence as in the local birth argument justifies analyticity. At \(a=\xi=0\) the two value equations imply
\(\partial_\xi\log h_0=1\) and
\(\partial_\xi\log c_b=-e^{-b}/(1-e^{-b})\).
The stationary dormant height therefore has derivative in \(\xi\) equal to
\(-k_0=-(e^{-d_0}-e^{-b_0})/(1-e^{-b_0})<0\).
The implicit equations for the contact and its height give a local first threshold
\[
 A_2(1,a)=b_0-(k_0/\gamma)a\log(1/a)+O(a).
\]
For fixed \(\alpha>1\) instead lift with \(z=a^\alpha\). In the free row numerator \(S(s)=\sum_y W_y(s)^\alpha q_y^{1-\alpha}\), factor the moments as \(c_a z^y+c_b b^{\alpha y}\), \(c_i=e^{-\alpha i}\mu_i\). This makes the endpoint equations analytic in independent \(a,z\), using \(z\) also in the lower evaluation. At \(z=0\) write \(S(s)=e^{-\alpha s}[H+K(e^{b^{1-\alpha}s^\alpha}-1)]\). The endpoint equations \(S(a)=S(b)=1\) give \(H_a=\alpha,\ K_a=-\alpha/(e^b-1)\) at the base with \(z\) held fixed. Using the dormant equality, the signed row height derivative in \(a\) is
\[
 \partial_a R(d_0)=
 \frac{\alpha}{\alpha-1}
 \frac{e^{-\alpha d_0}-e^{-\alpha b_0}}{1-e^{-\alpha b_0}}>0.
\]
Since \(z=o(a)\), the physical peak threshold decreases by
\((1+\partial_a R(d_0)/\gamma)a+o(a)\).
In both lifts strict curvature, the mass Jacobian, and the transverse height derivative give a local exact binary/three-point transition for small positive \(a\). The strict upper isolation persists, and near zero the signed row derivative remains inward negative uniformly as the lower endpoint moves to zero, by the tilted-moment derivative in the local birth argument. Thus one can choose \(0<a_1<a_2\) sufficiently small and a common peak strictly between the two local thresholds, giving respectively two and three occupied points.

At fixed \(A,\alpha\), sufficiently large \(a\) gives exactly two points. To see this uniformly over priors, use the square-root coordinate \(x=2(\sqrt s-\sqrt a)\), whose admissible interval shrinks to zero, and \(Z_a=(Y-a)/\sqrt a\) under \(\operatorname{Pois}(a)\). The log relative likelihood is
\[
 l_a(Z_a,x)=2(a+\sqrt a Z_a)\log(1+x/(2\sqrt a))
                       -\sqrt a x-x^2/4 .
\]
On compact \(Z_a\)-ranges, \(l_a,l_{a,x},l_{a,xx}\) converge uniformly to \(0,Z_a,-1\), respectively; all three are bounded by \(C(1+|Z_a|)\). The exponential moments of \(|Z_a|\) at each fixed rate are uniformly bounded by the Poisson moment generating function, and \(Z_a\) converges in law to a standard normal. For any prior let \(M(z)=\int e^{\alpha l_a(z,x)}\dd P(x)\). Then \(M\to1\) uniformly on compact sets with two-sided exponential envelopes. Differentiation twice of the signed row \((\E[e^{\alpha l_a}M^{1/\alpha-1}]-F_\alpha)/(\alpha-1)\) gives a limit \(\alpha\), uniformly over the shrinking interval and all priors, since the unsigned second derivative tends to \(\alpha^2-\alpha\). At one take an order derivative first, justified by the same exponential domination on a compact order neighborhood, to get the limit one. The row is strictly convex for sufficiently large \(a\); only endpoints can be occupied. Choose such an \(a_3>a_2\). This proves dark-current nonmonotonicity.

We next construct reverse peak crossings. Fix \(j\ge1\), \(k=j+1\), and define
\[
 L_j=\sum_{y\le j}W_y(j),\quad P_j=W_j(j),\quad
 P_k=W_k(k),\quad H_k=\sum_{y>k}W_y(k),
\]
\[
 u_*^2=2j\log(L_j/P_j),\qquad
 v_*^2=2k\log((P_k+H_k)/P_k).
\]
Choose positive square roots and fix a nontrivial compact interval \(V=[v_-,v_+]\subset(v_*,\infty)\). Put
\[
 a=j-u/\sqrt\alpha,\quad b=k+v/\sqrt\alpha,\quad
 r=e^{-v^2/(2k)},\quad B=H_k/(1-r),\quad D=P_k-rB>0.
\]
Here \(u\) ranges near \(u_*\) and \(D'(v)>0\). Restrict initially to \(\{a\}\cup[k-\eta,b]\) with small fixed \(\eta>0\). For large \(\alpha\) the exact restricted optimum has three nodes \(a,d,b\), with free masses \(M_a,M_d,M_b\), and
\[
 (M_a,M_d,M_b,\alpha(d-k))\longrightarrow (L_j,D,B,0)
\]
in \(C^1\) in \(u,v\) on the rectangle. We now carry out the stationary and global certification. Put \(d=k+w/\alpha\) and \(T_y=W_y^\alpha q_y^{1-\alpha}\), \(S=\sum_y T_y\). Factor each moment by its dominant row: for \(y\le j\) it is \(a\); for \(y=k\) the \(d,b\) ratios tend to \(1,r\); for \(y>k\) it is \(b\). In the first group the upper leakage is \(O(e^{-c\alpha})\); in the last the \(d/b\) powered likelihood ratio is at most \(e^{-c(1+y)\sqrt\alpha}\). The \(a/b\) ratios there are even smaller. These follow directly from \(W_y(s)/W_y(t)=e^{t-s}(s/t)^y\); differentiation costs polynomial factors in \(y,\alpha\), absorbed by these exponential gaps and factorial summability. The four equations \(S(a)=S(d)=S(b)=1,\ S'(d)=0\) thus converge in \(C^1\) in the mass, rescaled location and rectangle variables to
\[
 \frac{L_j}{M_a}=1,\quad
 \frac{P_k}{M_d+rM_b}=1,\quad
 \frac{rP_k}{M_d+rM_b}+\frac{H_k}{M_b}=1,\quad
 -\frac{w}{k}\frac{P_k}{M_d+rM_b}=0 .
\]
Their limiting Jacobian is uniformly invertible, using \(M_d+rM_b,M_b\) as upper mass variables. The implicit function theorem (or its uniform contraction proof on the compact rectangle) gives the exact positive stationary table and differentiated convergence. In particular \(d-k=O(e^{-c\sqrt\alpha})\) from its location equation.

On the upper neighborhood the lower group is exponentially suppressed with two derivatives. For \(V_+=\sum_{y>k}T_y\), one has \(V_+'\ge c\alpha V_+\), \(V_+''\ge c\alpha V_+'\), and \(T_k''\ge-C\alpha T_k\). These follow from the logarithmic derivatives \(\alpha(y/s-1)\) and \(-\alpha y/s^2\) of \(T_y\). At any interior maximum with \(S\ge1\), the second derivative condition gives \(V_+'=O(T_k)+O(e^{-c\alpha})\), \(V_+=O(T_k/\alpha)+O(e^{-c\alpha})\), hence \(T_k\ge c>0\). The first derivative condition forces \(|s-k|\le C/\alpha\); there \(T_k''\le-c\alpha\) and the other rows are exponentially suppressed with two derivatives. Thus the only such maximum is \(d\), and \(S'(b)>0\) since the \(y>k\) group contributes order \(\alpha\) while \(T_k'\) costs only \(O(\sqrt\alpha)\). Away from the two integer neighborhoods all rows are exponentially suppressed by the assigned anchors, including the geometric factorial tail. This proves the restricted KKT inequality. The same calculation in the lower neighborhood uses \(V_-=\sum_{y<j}T_y\), with \(-V_-'\ge c\alpha V_-\), \(V_-''\ge c\alpha(-V_-')\), and \(T_j''\ge-C\alpha T_j\). Every possible maximum of height at least one has \(|s-j|\le C/\alpha\). In this interval the other rows are exponentially suppressed with two derivatives, \(T_j''\le-c\alpha\), and \(S'\) changes sign across \(j\pm1/\alpha\). There is a unique strict stationary maximum \(s_L=j+O(e^{-c\sqrt\alpha})\), while \(S'(a)<0\) by the lower group. Consequently the sole extra full-domain KKT test is \(Q(u,v)=S(s_L)-1\le0\); at equality there is exactly one strictly quadratic dormant contact.

It is essential to retain exponentially small interaction terms. Define
\[
 \varepsilon_\alpha(a)=(W_j(k)/W_j(a))^\alpha,\quad
 \kappa_j=1-j\log(1+1/j)>0,\quad
 L(a)=\sum_{y\le j}W_y(a),
\]
and the exact isolated lower row
\[
 B_y(s)=W_y(a)(W_y(s)/W_y(a))^\alpha,\qquad
 S_0(s)=L(a)^{-1}\sum_{y\le j}B_y(s).
\]
For \(y\le j\), the leakage relative to the lower moment is
\[
 H_y=\frac{M_d}{M_a}(W_y(d)/W_y(a))^\alpha+
              \frac{M_b}{M_a}(W_y(b)/W_y(a))^\alpha .
\]
Uniformly, including one derivative in \(v\) at fixed \(u\),
\(H_j=(D/L_j+o(1))\varepsilon_\alpha\), while \(H_y=o(\varepsilon_\alpha)\) for \(y<j\). Indeed \(\alpha(d-k)\to0\) in \(C^1\); the \(b\) contribution is smaller by \(e^{-c\sqrt\alpha}\), and the smaller count rows have the extra geometric factor \((a/k)^{\alpha(j-y)}\). The direct upper-row contributions at \(s=a\) and \(|s-j|\le C/\alpha\) are also \(o(\varepsilon_\alpha)\) in this norm: their suppression exponent is at least \(\widetilde\kappa_j=k\log(k/j)-1>\kappa_j\), up to \(O(\sqrt\alpha)\) in the log. The strict difference follows from \(\log t>2(t-1)/(t+1)\) for \(t>1\). Use \(d\) as the anchor for count \(k\) and \(b\) for the upper tail, with extra geometric decay in \(y-k\); polynomial derivative factors preserve the strict margin.

Writing \(\gamma=1/\alpha-1\), eliminate \(M_a^\gamma\) by the exact equation \(S(a)=1\). Expansion of the lower factors \((1+H_y)^\gamma\) now gives, uniformly for \(|s-j|\le C/\alpha\),
\[
 S(s)-S_0(s)=\frac{\gamma H_j}{L(a)}
 \left[B_j(s)-\frac{W_j(a)}{L(a)}\sum_{y\le j}B_y(s)\right]
 +o(\varepsilon_\alpha).
\]
The remainder includes one \(v\)-derivative by the estimates just proved. As \(u\to u_*\) the bracket divided by \(L(a)\) tends to \(1-P_j/L_j>0\): all \(B_y,\ y<j\), are suppressed by \(e^{-c\sqrt\alpha}\), and \(B_j(s)/L(a)\to(P_j/L_j)e^{u_*^2/(2j)}=1\). The reference is independent of \(v\); stationarity at \(s_L\) therefore gives
\[
 Q_v=-\frac{1-P_j/L_j}{L_j}D'(v)\varepsilon_\alpha(1+o(1)).
\]
On the original fixed \(u\) window the leading factored \(j\)-row also gives
\(Q\to(P_j/L_j)e^{u^2/(2j)}-1\) and \(Q_u\to (u/j)(P_j/L_j)e^{u^2/(2j)}\), uniformly in \(v\) (differentiate at the stationary evaluation). Thus the exact root \(u_c(v)\to u_*\) exists uniquely, with \(u_c'= -Q_v/Q_u>0\). At the fixed \(a=j-u_c(v_0)/\sqrt\alpha\) for any interior \(v_0\), the stationary three-point table has one dormant lower contact and strictly negative physical derivative \(\partial_b Q=\sqrt\alpha Q_v<0\). Its mass-position Hessian is strictly negative definite: the powered Gram term is strictly negative on independent weight slots, and the strictly negative occupied interior curvature controls position directions. Apply the local birth argument with the reversed parameter \(-b\). Equivalently weak continuity and the strict local row gaps allow only the three old atoms and the dormant neighborhood, which must be occupied when the restricted certificate fails. This proves the genuine four-to-three crossing.

The currents \(a_c(v)=j-u_c(v)/\sqrt\alpha\) form a strictly decreasing analytic curve, and their open image gives the stated window. Indeed
\(\varepsilon_\alpha(a_c)=e^{-\kappa_j\alpha}(L_j/P_j)(1+o(1))\) by Taylor expansion at \(j\), uniformly in \(v\). Integrating \(-a_c'(v)=u_c'(v)/\sqrt\alpha\) gives width asymptotic to
\[
 \frac{j(1-P_j/L_j)}{u_*P_j}
 [D(v_+)-D(v_-)]\,\frac{e^{-\kappa_j\alpha}}{\sqrt\alpha}.
\]
The strictly positive coefficient completes the proof.
\end{proof}

\begin{proof}[Proof of Theorem~\ref{thm:largecurrent}]
Use \(s=a+\sqrt a\,x\), \(0\le x\le B=A/\sqrt a\), and the observation \(Z_a=(Y-a)/\sqrt a\) under \(\operatorname{Pois}(a)\). The likelihood ratio is
\[
 l_a(x,z)=\exp[-\sqrt a\,x+(a+\sqrt a\,z)\log(1+x/\sqrt a)].
\]
On compact input intervals it converges with every fixed input derivative on compact observation sets to \(l(x,z)=e^{xz-x^2/2}\); its logarithm and every fixed input derivative of the logarithm are bounded by \(C(1+|z|)\). The centered Poisson moment generating function gives weak convergence to a standard normal and uniform exponential moments at each fixed rate. For a free measure \(\mu\) let \(q_a(z)=\int l_a(x,z)\dd\mu(x)\). The free Shannon row is
\[
 R_a(x)=d_a(x)-\E[l_a(x,Z_a)\log q_a(Z_a)],\quad
 d_a(x)=(a+\sqrt a x)\log(1+x/\sqrt a)-\sqrt a x .
\]
Since total masses stay in compact positive ranges, the logarithm of \(q_a\) and fixed derivatives of the likelihood and mixture satisfy exponential envelopes independent of the table. Thus along weakly convergent measures the rows converge in every fixed spatial \(C^k\) norm to their Gaussian counterparts: split the observation integral at a fixed compact set, use uniform kernel convergence there, and then exponential uniform integrability on the tails. For positive separated finite tables the same reasoning applies to joint derivatives in all independent free masses, interior positions, and \(B\), since the mixture is bounded below by \(c e^{-C(1+|z|)}\).

The normalized objective is \(\int d_a\dd P-\E[q_a\log q_a]\). Its identical convergence along weakly convergent probabilities, and recovery of each Gaussian competitor by scaling its input to the varying interval, show that the capacities and optimal laws converge whenever \(B\) tends to a positive finite limit. Uniqueness of the Gaussian optimum fixes the weak limit; the free laws converge as well. At every regular Gaussian table, strict gaps, strict endpoint slopes and quadratic interior contacts therefore give the exact same count for nearby Poisson parameters, with no possible additional small-mass atoms.

Consider a Gaussian transition \(B_c=2g_n\). We invoke the strict crossing and contact classification of \cite{gaussianshannon}. The old full stationary table (without restricting symmetry) has an invertible Jacobian: the negative free Hessian is the Gram of its independent Gaussian value and first-position-derivative columns plus nonnegative position curvature terms. These complete slots are independent by the exponential-polynomial representation of the Gaussian likelihood. Consequently the differentiably converging Poisson systems have a unique nearby positive old stationary table on a fixed \(B\)-interval about \(B_c\), with convergence of its fixed-order derivatives, by the uniform implicit-function argument. The Gaussian old continuation is symmetric by reflection and local uniqueness.

For a Gaussian dormant quadratic contact, continue its stationary maximum in the old row and denote the height by \(D_a(B)\). For a Gaussian quartic at the old moving node \(m_a(B)\), instead maximize
\[
 H_a(z,B)=\int_0^1(1-t)R_{a,xx}(m_a(B)+tz,B)\dd t
\]
on a small fixed neighborhood of zero; the row there is exactly \(z^2H_a(z,B)\). The Gaussian divided row has a strict quadratic maximum at zero because \(R_{G,xxxx}<0\). Its maximizing offset therefore continues uniquely, and its maximum \(D_a\) converges in \(C^1\) to the Gaussian selector, whose derivative at the critical peak is strictly positive (half the old central curvature derivative in the quartic case). The coordinate conversion from the symmetric half-amplitude and row normalizations is positive. Thus in either case \(D_a\) has exactly one zero, tending to \(B_c\), and a strictly positive derivative near it. Strict gaps and ordinary contact slopes or curvatures show that the old Poisson table is exactly optimal iff \(D_a\le0\); in the divided-row case a positive maximum produces a positive row point even if its maximizing offset is zero, by continuity. At equality a nonzero maximizing offset gives a dormant quadratic maximum, whereas zero gives a quartic. No reflection assumption is made for Poisson.

For \(D_a>0\) the actual count is \(n+1\). Indeed weak and \(C^4\) row convergence on a sufficiently small fixed critical interval restrict all actual atoms to the old neighborhoods and, in the dormant case, the extra neighborhood. Ordinary neighborhoods contain at most one contact and the flat neighborhood at most two by the strict negative fourth derivative and Rolle with multiplicities. Old neighborhoods retain positive mass. If the count were \(n\), stationarity and closeness of all masses and locations would force the unique old table, which fails the row test. This proves the exact one-step increase including for a perturbed Gaussian quartic.

Near \(B=0\) no compact-limit argument is needed: the strict convexity condition \(b\log^2(b/a)<4\) established in the first-transition proof holds for \(a\ge1,B\le1\), since \(b\le2a\), \(\log(b/a)\le1/\sqrt a\). On the remaining compact interval ending away from a Gaussian threshold, finitely many critical neighborhoods and a finite regular cover give the entire claimed staircase. Finally choose a larger standardized peak \(B_1>B_0\) avoiding thresholds so that the Gaussian capacity there exceeds \(\log M\), where \(M\) bounds the compact staircase count through \(B_0\). Such \(B_1\) exists by separated Gaussian alphabets. For all sufficiently large \(a\), the Poisson capacity at \(A=B_1\sqrt a\) exceeds \(\log M\) by the proved convergence. Monotonicity of capacity and \(C_1\le\log N_1\) then exclude every reverse pair with \(A_2\ge B_1\sqrt a\); the compact staircase excludes all smaller pairs.
\end{proof}

\subsection{Positive Mittag--Leffler reference and free-mass bounds}\label{sec:ML}

To benchmark the powered output at every fixed \(\alpha>0\), we define the Mittag--Leffler reference sequence
\begin{equation}\label{eq:ML}
 r_{\alpha,y}=\left[\frac{\alpha^{1+\alpha y}(y!)^\alpha}
                      {\Gamma(1+\alpha y)}\right]^{1/(1-\alpha)}
 \quad (\alpha\ne 1),
 \qquad r_{1,y}=\frac{\exp[y\psi(1+y)-y-1]}{y!}.
\end{equation}
Here \(\psi=\Gamma'/\Gamma\) is the digamma function. Stirling's formula gives \(r_{\alpha,y}\asymp(1+y)^{-1/2}\), while direct summation yields
\[
 \sum_{y\ge0} W_y(s)^\alpha r_{\alpha,y}^{1-\alpha}
  =\alpha e^{-\alpha s}E_\alpha\bigl((\alpha s)^\alpha\bigr),
 \qquad E_\alpha(z)=\sum_{n\ge0}\frac{z^n}{\Gamma(1+\alpha n)}.
\]
Subtracting \(1\) and dividing by \(\alpha-1\) defines the reference defect \(d_\alpha^\ML(u)\). Since the Laplace transform of \(E_\alpha(x^\alpha)-1\) is \([p(p^\alpha-1)]^{-1}\) on \(\Re p>1\), shifting the Bromwich contour past the simple pole at \(p=1\) to a vertical line strictly between the remaining right-half-plane poles and \(1\) yields an absolutely convergent inversion integral, whence \(E_\alpha(x^\alpha)=e^x/\alpha+O(e^{cx})\) for some \(c<1\) (cf.\ \cite{gorenflo}). At \(\alpha=1\), direct Poisson summation gives \(d_1^\ML(u)=e^{-s}-s\int_s^\infty e^{-t}\dd t/t\). In all cases,
\begin{equation}\label{eq:MLdecay}
 |d_\alpha^\ML(u)|\le C e^{-cu^2}.
\end{equation}

\begin{lemma}[Positive reference realization]\label{lem:positive}
There exists a positive measure \(\nu_\alpha\) on \(u\ge0\) realizing \(T_\alpha\nu_\alpha=r_\alpha^\alpha\), with uniformly bounded unit-interval masses. Moreover, its deep translates converge locally weakly to \(k_\alpha\dd u\).
\end{lemma}

\begin{proof}
Define
\[
 f_\alpha(z)=\frac{\alpha}{1-\alpha}
 \bigl[\log\alpha+z\log\alpha+\log\Gamma(1+z/\alpha)-\log\Gamma(1+z)\bigr],
\]
with \(f_\alpha(z)=z\psi(1+z)-z-1\) at \(\alpha=1\). The desired tilted moments are \(\exp f_\alpha(\alpha y)\). The trigamma integral gives
\[
 f_\alpha''(z)=\int_0^\infty t^2e^{-zt}\Pi_\alpha(t)\dd t,\qquad
 \Pi_\alpha(t)=\frac{\alpha}{1-\alpha}
 \frac{(e^{\alpha t}-1)^{-1}-(e^t-1)^{-1}}{t}\ge0.
\]
At \(\alpha=1\), \(\Pi_1(t)=e^t/(e^t-1)^2\). For every fixed \(\alpha>0\) it is asymptotic to \(t^{-2}\) at zero and decays exponentially at infinity. Integrating twice gives
\[
 f_\alpha(z)-f_\alpha(0)=f_\alpha'(0)z+
 \int_0^\infty(e^{-zt}-1+zt)\Pi_\alpha(t)\dd t,\qquad z\ge0.
\]
If \(\mathcal N\) is a Poisson random measure of intensity \(\Pi_\alpha(t)\dd t\), the variables
\[
 X_\delta=f_\alpha'(0)-\int_\delta^\infty t(\mathcal N(\dd t)-\Pi_\alpha(t)\dd t)
\]
converge in \(L^2\). The Poisson exponential formula at \(z\) and \(2z\) gives their truncated exponential moments and uniform integrability, respectively, so the limit \(X\) satisfies \(\mathbb E e^{zX}=\exp(f_\alpha(z)-f_\alpha(0))\). The positive measure
\[
 \nu_\alpha^s(\dd s)=e^{f_\alpha(0)+\alpha s}\Pr(e^X\in\dd s)
\]
therefore realizes the reference moments even at nonnegative real counts; its pushforward under \(s\mapsto2\sqrt s\) is \(\nu_\alpha\).

Write \(\phi\) for the standard Gaussian density. For a nonnegative integer \(y\) put
\(D(y\Vert s)=y\log(y/s)-y+s\), with the usual continuous
interpretation at zero. The inequality
\(D(y\Vert s)\ge(\sqrt y-\sqrt s)^2\) follows, for \(y>0\),
from \(r-1-\log r\ge0\) with \(r=\sqrt{s/y}\).
The exact ratio \(W_y(s)/W_y(y)=e^{-D(y\Vert s)}\), including
\(y=0\), and Stirling give the global Gaussian envelope
\begin{equation}\label{eq:appendix-envelope}
 W_y(u^2/4)/r_{\alpha,y}\le C e^{-(u-t_y)^2/4}.
\end{equation}
The same bound holds for positive real counts, with the
factorial replaced by the Gamma function. On each unit
input interval of sufficiently large center, choose the
nearest integer count to the intensity at its midpoint.
Then \(W_y/r_{\alpha,y}\) is uniformly bounded below throughout
that interval by the bounded-displacement Taylor expansion
of \(D\). The reference moment identity bounds its mass.
On the remaining bounded input interval local finiteness
follows from the construction.

To identify the deep translates, let \(T_n\to\infty\).
Their common unit-interval bound gives a vaguely convergent
subsequence on the real line. For any fixed \(z\) choose
\(y_n\) nearest \((T_n+z)^2/4\). Then \(t_{y_n}-T_n\to z\);
uniformly on compact \(x\)-intervals,
\[
 \frac{W_{y_n}((T_n+x)^2/4)}{2/t_{y_n}}
       \longrightarrow \phi(z-x).
\]
The tails in the moment integral tend uniformly to zero
by \eqref{eq:appendix-envelope}. Since
\(r_{\alpha,y}/(2/t_y)\to k_\alpha\), every vague limit
\(\lambda\) satisfies \(\phi^\alpha*\lambda=k_\alpha^\alpha\).
Now \(\int\phi^\alpha=k_\alpha^{\alpha-1}\) and Gaussian
convolution is injective on translation-bounded signed
measures: their Fourier transforms are tempered distributions,
and multiplication by a nonvanishing Gaussian is injective
by testing locally with compactly supported smooth functions.
Hence \(\lambda=k_\alpha\dd x\). This proves the asserted
full-sequence local weak limit and, in particular, a uniform
positive reference mass on any fixed-length exterior window
whose center tends to infinity.
\end{proof}

For any reference sequence \(r\) with the polynomial growth above, introduce the right-tapered weight \(V_y=r_y e^{-c(t_y-L)_+^2}\) for a small fixed \(c>0\). Direct algebra yields the exact energy identity
\begin{equation}\label{eq:energy}
 J_\alpha(\mu)-\sum_y V_y
 =\int(d_\alpha^r+b_L^r)\dd\mu
              -\sum_y V_y\mathcal L_\alpha(p_y/V_y^\alpha),
\end{equation}
where
\[
 b_L^r(u)=\frac{1}{\alpha-1}\sum_{y\ge0}
 W_y(u^2/4)^\alpha r_y^{1-\alpha}
 \bigl[e^{(\alpha-1)c(t_y-L)_+^2}-1\bigr],
\]
and \(\mathcal L_\alpha\) is nonnegative and comparable to \((z-1)^2\) on bounded nonnegative intervals.

\subsubsection{Uniform mass and energy bounds}

For the exact optimizer, consider any closed unit interval
carrying mass \(M>0\); let \(s\) be the least occupied
intensity there and let \(\pi_I\) be the normalized
restriction. If \(t\) belongs to that restriction, then
\(s\le t\) and \(\sqrt t-\sqrt s\le1/2\). For every fixed
positive R\'enyi order \(\theta\), the quotient
\[
 \frac{r^{2\theta}-\theta r^2+\theta-1}
             {(\theta-1)(1-r)^2},\qquad r=\sqrt{s/t},
\]
is bounded for \(0\le r<1\), with its continuous limit at
one; at Shannon use the continuous limit in \(\theta\).
This proves a uniform upper bound for
\(D_\theta(W_s\Vert W_t)\).
Write \(q_y=(T_\alpha\mu_L(y))^{1/\alpha}\) and
\(r=(1-\alpha)/\alpha\). At the occupied \(s\),
\[
 1=\sum_y W_y(s)^\alpha q_y^{1-\alpha},\qquad
 q_y\ge M^{1/\alpha}
               (\mathbb E_{\pi_I}W_y(t)^\alpha)^{1/\alpha}.
\]
If \(\alpha>1\), convexity of the power \(r<0\) gives
\[
 1\le M^r\mathbb E_{\pi_I}
                 \sum_y W_y(s)^\alpha W_y(t)^{1-\alpha}
   \le C_\alpha M^r .
\]
If \(1/2\le\alpha<1\), concavity of the power \(0<r\le1\)
gives the reverse inequality and a positive lower affinity
bound, \(1\ge c_\alpha M^r\).
For \(0<\alpha<1/2\), Jensen under \(W_s\) instead gives
\[
 \begin{split}
 1&\ge M^r\sum_{y:W_y(s)>0} W_y(s)
        \left[\mathbb E_{\pi_I}
                  (W_y(t)/W_y(s))^\alpha\right]^r\\
 &\ge M^r\left[\mathbb E_{\pi_I}
          \sum_{y:W_y(s)>0}W_y(s)^{1-\alpha}W_y(t)^\alpha
          \right]^r\ge c_\alpha M^r.
 \end{split}
\]
At \(s=0\) the sums over positive entries consist of count
zero only. At Shannon the occupied row gives
\(0=\sum_y W_y(s)\log(W_y(s)/q_y)\).
Since \(q_y\ge M\mathbb E_{\pi_I}W_y(t)\), Jensen yields
\(0\le-\log M+\mathbb E_{\pi_I}D_1(W_s\Vert W_t)\).
These inequalities bound \(M\) uniformly in \(L\).
They also apply to infinite wall optimizers, either by
the same row equation on compact variations or by their
construction as wall limits.

For bounded unit-interval input masses the Gaussian envelope
gives uniform bounded powered ratios, including the taper
for finite inputs if \(c>0\) is sufficiently small.
Indeed the exterior Gaussian bound includes
\((t_y-L)_+^2\) as well as \((u-t_y)^2\) with a reduced
positive coefficient. The reference output mass on every
unit observation interval is bounded since
\(r_{\alpha,y}\asymp(1+y)^{-1/2}\).
The inequality \(|e^z-1|\le |z|e^{z_+}\) in the taper
source in \eqref{eq:energy} now yields
\[
 |b_L^r(u)|\le C e^{-c'(L-u)^2},\qquad u\le L.
\]
All source integrals for the ML reference are uniformly
bounded. The restricted ML reference trial has uniformly
bounded entropy: on the untapered region its defect is
bounded by the sum of Gaussian tails from the removed
lower and upper input intervals; on the tapered region
use bounded ratios and the integrable taper. The exact
energy identity therefore bounds the total entropy of
the optimizers.

\subsection{Boundary equilibria and energy exhaustion}\label{sec:walls}

To extract the boundary contributions and the leading algebraic capacity corrections, we initially replace the Mittag--Leffler sequence of Section~\ref{sec:ML} by the constant-density reference
\[
 v_y=\frac{\bigl[k\Gamma(\alpha y+1/2)/\alpha^{\alpha y+1/2}\bigr]^{1/\alpha}}
             {y!},
 \qquad k=k_\alpha,
\]
which is realized identically by Lebesgue measure \(k\dd u\) on \(u\ge0\). Set \(j(t)=2/t\), \(c_0=-1/(6\alpha^2)-1/3\), and \(D_\alpha=(2\alpha-1)/(6\alpha^2)\). With \(t=2\sqrt y\) and \(h=t-u\), Stirling's expansion yields
\[
 \frac{v_y}{j(t)}=k\bigl(1+c_0/t^2+O(t^{-4})\bigr)
\]
and
\[
 \frac{W_y(u^2/4)}{j(t)}
 =\phi(h)\left[1-\frac{h^3}{6t}
 +\frac{h^6/72-h^4/8-1/3}{t^2}\right]
       +O\bigl(t^{-3}\operatorname{poly}(|h|)e^{-c h^2}\bigr).
\]
This expansion holds on a fixed fractional central window, while the complementary region is controlled by the global Poisson rate inequality. Expanding the logarithm before taking powers and applying real-count Euler summation on a smooth central cutoff incurs errors of arbitrarily high fixed inverse order in \(t\). Because odd Gaussian moments vanish, the coefficient of \(u^{-2}\) in the powered reference row prior to division by \(\alpha-1\) equals
\[
 \frac{15}{72\alpha}+\frac{3}{24\alpha}
                  -\frac{\alpha}{3}-(\alpha-1)c_0
 =-(\alpha-1)D_\alpha.
\]
Parity of the higher-order terms then yields \(d_\alpha^v(u)=-D_\alpha/u^2+O(u^{-4})\), interpreted via the continuous logarithmic limit at \(\alpha=1\).

We now introduce the two half-line variational problems. On the left half-line \([2\sqrt a,\infty)\), for any locally bounded positive measure \(\xi\) with finite entropy defect and bounded unit-interval masses, define
\[
 E_P(\xi)=\int d_\alpha^v\dd\xi
       -\sum_{y\ge0} v_y\mathcal L_\alpha\bigl(T_\alpha\xi(y)/v_y^\alpha\bigr),
 \qquad S_P=\sup_\xi E_P(\xi).
\]
On the right half-line, pass to the signed outward input coordinate \(x=u-L\le0\) and output coordinate \(z=t-L\), with kernel \(K=\phi^\alpha\), \(\beta=1/\alpha\), \(P=K*\eta\), and
\[
 \qf(p)=\frac{\alpha p^\beta-k^{1-\alpha}p}{\alpha-1}
 \quad (\alpha\ne 1),
 \qquad \qf(p)=p\bigl(1-\log(p/k)\bigr)\quad (\alpha=1).
\]
Fixing a smooth positive taper \(T\) equal to \(1\) on \(z\le0\) and decaying as a Gaussian for large positive \(z\), define
\[
 E_G(\eta)=\int_\R\bigl[\qf(K*\eta)-kT\bigr]\dd z,
 \qquad S_G=\sup_\eta E_G(\eta)
\]
over the analogous locally bounded finite-energy class on \((-\infty,0]\).

\begin{lemma}[Existence and exhaustion of wall equilibria]\label{lem:wall-existence}
Both suprema \(S_P,S_G\) are attained. The Gaussian right-wall maximizer \(\eta\) is unique, and the right-translated finite optimizers converge to it locally weakly. The total entropy outside the two fixed-depth boundary windows tends uniformly to zero as their depth tends to infinity.
\end{lemma}
Put \(\Delta_\alpha=\sum_{y\ge0}[v_y-k\Gamma(y+1/2)/y!]\).

\subsubsection{Boundary energy exhaustion}

For the constant-density reference \(v_y\) of
Section~\ref{sec:walls}, the kernel envelope
\eqref{eq:appendix-envelope} remains valid up to a fixed
factor, since \(v_y/r_{\alpha,y}\) is bounded above and below.
The row defect \(d_\alpha^v=-D_\alpha/u^2+O(u^{-4})\)
is absolutely integrable against each locally bounded input.
In the finite energy identity take
\(V_y=v_y e^{-c(t_y-L)_+^2}\).
In the Gaussian upper coordinate \(z\), take \(T=e^{-cz_+^2}\);
replacing this taper by any other admissible taper adds only
a fixed constant to the right-wall energy. Its source is
\[
 b_G(x)=\int_\R \phi(z-x)^\alpha k^{1-\alpha}
      \frac{e^{(\alpha-1)c z_+^2}-1}{\alpha-1}\dd z .
\]
Here \(x\le0\), and the expression at Shannon is its limit.
It has Gaussian decay in \(|x|\).
The exact right-wall energy identity is
\[
 E_G(\eta)=\int b_G\dd\eta-
       \int_\R kT(z)\mathcal L_\alpha(P(z)/(kT(z))^\alpha)\dd z .
\]
This follows by cancellation in the definition of
\(\mathcal L_\alpha\) and Fubini; the linear difference
between the tapered and untapered reference terms is
integrable by the source bound. The left energy has the
same source-minus-entropy form without a taper.

The gamma reference excess \(\Delta_\alpha\)
converges absolutely by Stirling. The exact prefix identity
\[
 \sum_{y=0}^{n}\Gamma(y+1/2)/y!
          =2\Gamma(n+3/2)/n!
\]
follows by induction using \(\Gamma(z+1)=z\Gamma(z)\).
It gives the reference prefix \(k t+O(t^{-1})\) at
\(t=2\sqrt n\), and the floor error at general \(t\)
is also \(O(t^{-1})\). Consequently the tapered sum is
\[
 \sum_y V_y=kL+\Delta_\alpha+
                     k\int_0^\infty e^{-cz^2}\dd z+o(1).
\]
Indeed the summable reference difference converges to
\(\Delta_\alpha\) by dominated convergence; on the exterior
the Gaussian taper and \(v_y\asymp2/t_y\) justify the
Riemann-sum limit.

Let \(L_n\to\infty\). The uniform local mass bound gives,
after extraction, vague limits \(\xi\) of the finite
optimizers and \(\eta\) of their upper-wall translates.
For a fixed left count the powered output converges by
the kernel envelope. On a fixed right observation window
the normalized kernel converges to \(\phi(z-x)^\alpha\),
uniformly on compact sets of \(x,z\); uniform local mass
and Gaussian tails justify integrating against the
varying measures. The normalized outputs therefore
converge uniformly on the moving mesh. The same estimates
give convergence of the localized source integrals.
For the upper source use its Gaussian localization, and
for the left source use the summable \(O(u^{-2})\) tail.
The entropy on disjoint finite left and right windows
converges to its corresponding limiting integrals.
Nonnegativity and exhaustion thus bound the limsup
of \(J_\alpha(\mu_L)-\sum V_y\) above by
\(E_P(\xi)+E_G(\eta)\).

We justify that recovery has the matching value. The
baseline inputs \(k\dd u\) on \([2\sqrt a,\infty)\) and
\(k\dd x\) on \((-\infty,0]\) have finite energy;
the removal of their exterior intervals gives only a
Gaussian output defect. For any admissible wall measure
blend it into its baseline by a cutoff equal to one
through depth \(R\), zero past \(2R\), of Lipschitz
constant \(C/R\).
The normalized powered output is the convex blend of
the two original ratios plus the integral commutator
with multiplier \(\chi_R(u)-\chi_R(t)\).
It is \(O(R^{-1})\) in an enlarged transition strip
of length \(O(R)\), by the local first absolute kernel
moment, and Gaussian-small in distance from the strip
outside it. The small exterior taper preserves this
Gaussian bound. Hence the squared weighted norm of
the commutator is \(O(R^{-1})\).
The two original ratio defects are square integrable
in the inward observation measure, by entropy comparability.
The new ratio has tight squared-defect tails; on fixed
windows it converges to the original ratio. The outward
entropy is bounded by the integrable taper.
Continuity of the entropy function and these tail bounds
prove convergence of the cutoff energy to the original
energy. The source converges by its integrable envelope.

Glue any two such fixed compact deviations into
\(k\dd u\) on the physical finite interval.
Their supports are disjoint for large \(L\); their
entire entropy converges to the sum of the two wall
entropies. For this last assertion, away from fixed
windows at both walls the powered-output ratio differs
from one by at most
\(C_R(e^{-c'(t_y-2R)_+^2}+e^{-c'(L-2R-t_y)_+^2})\)
on \(t_y\le L\), using the Gaussian envelope and the
exact reference identity. Integrating the square gives
an arbitrarily small bound outside sufficiently large
windows, uniformly in \(L\). On the exterior use the
integrable taper. This proves the required recovery
by first sending \(L\to\infty\) and then \(R\to\infty\).
The limiting finite optimal energy is therefore
\(S_P+S_G\). It is bounded, by the uniform local mass
and source bounds for the actual optimizer. Both wall
suprema are finite and every extracted pair of limits
attains the individual suprema, proving existence.
Strict concavity of the right-wall energy in its
powered output and Gaussian injectivity give uniqueness
of \(\eta\).

The same argument proves uniform exhaustion of the
middle entropy: along any sequence \(L\ge2R\to\infty\)
the total entropy converges along extracted subsequences
to the sum of the two wall entropies, since the source
and energy limits have just been identified. Fixed
disjoint windows exhaust this sum. No positive entropy
can remain at depths tending to infinity.
For each infinite optimizing wall, finite entropy gives
exhaustion directly. These exhaustion estimates give the uniform deep-bulk flattening below.

Lemma~\ref{lem:wall-existence} gives the additional uniform fact
that entropy outside two boundary windows tends to zero
as their depths tend to infinity. This applies to the ML
reference as well: the change from the constant-density
reference has summable root-output difference, with
relative difference \(O(t_y^{-2})\).
The elementary inequality
\[
 |p/r^\alpha-1|^2
 \le C|p/v^\alpha-1|^2+C|r/v-1|^2
\]
on the common bounded ratio range transfers exhaustion.
It implies uniform deep flattening, not just small
integrated entropy: a sequence of unflattened counts at
depth tending to infinity admits a local vague translated
input limit; the Gaussian kernel limit above holds
uniformly on compact output windows and the entropy on
each such window tends to zero. Its Gaussian convolution
must be constant, contradicting the unflattened center.
The same reasoning applies to the infinite left wall
by its finite total entropy.

\section{Critical localization and consequences}\label{sec:localization}

\subsection{Critical bulk localization}

\subsubsection{Critical analytic cutoff}

The next lemma provides the technical interpolation step underlying critical localization; crucially, its derivative cost grows as \(\sqrt m\) rather than \(m\).

\begin{lemma}[Growing-block signed moments]\label{lem:moments}
Set \(\sigma=\mu-\nu_\alpha|_{\rm domain}\), \(f_y=T_\alpha\sigma(y)/r_y^\alpha\), and \(x_y(u)=t_y\log(u/t_y)\). On the core at depth at least a fixed positive fraction of \(R\), let \(H=R^{1/3}\) and \(m=\lfloor\kappa H^2\rfloor\). For sufficiently small fixed \(\kappa>0\), the signed moments satisfy
\[
 \left\|\int x_y(u)^j \frac{W_y^\alpha}{r_y^\alpha}\dd\sigma\right\|_{\omega,2}
 \le C(C\sqrt m)^j\left(\|f\|_{\omega,2,\rm enlarged}
                     +\sqrt{1+H}\,e^{-cm}\right),
 \qquad 1\le j\le m.
\]
Here the norm sums with weight \(r_y\omega(t_y)\), where \(\omega\) has logarithmic slope \(O(1/H)\) and total weighted reference mass \(O(1+H)\), and positive-count moments at \(u=0\) are understood by their zero limit.
\end{lemma}

\subsubsection{Real-count analytic interpolation}

Here we prove Lemma~\ref{lem:moments}, including the absence
of a growing polynomial factor in the derivative bound.
For a signed measure \(\sigma\) with a uniform unit-interval
variation bound, let
\(F(n)=T_\alpha\sigma(n)/r_\alpha(n)^\alpha\) for positive
real counts \(n\), with the Gamma continuation of
\eqref{eq:ML}. At a positive integer count \(y\), set
\(x_y(u)=\sqrt y\log(u^2/(4y))\) and
\[
 H_y(z)=\int
    \frac{W_y(u^2/4)^\alpha}{r_{\alpha,y}^\alpha}
    e^{\alpha z x_y(u)}\dd\sigma(u).
\]
For real shifts with \(y'=y+z\sqrt y>0\) one has the exact
identity
\begin{equation}\label{eq:appendix-realcount}
 H_y(z)=C_y(z)F(y'),\quad
 C_y(z)=
 \left[\frac{\Gamma(1+y')r_\alpha(y')}
 {\Gamma(1+y)y^{z\sqrt y}r_{\alpha,y}}\right]^\alpha.
\end{equation}
For \(|z|\le K\sqrt m=o(\sqrt y)\), \(C_y\) is holomorphic
and nonzero and
\[
 |C_y(z)|+|C_y(z)^{-1}|\le C e^{C(1+|z|^2)},\qquad
 |H_y(z)|\le C e^{C(1+|\Re z|^2)} .
\]
For the first bound integrate the logarithmic Gamma derivative
along the segment from \(y\) to \(y+z\sqrt y\).
The convergent trigamma series implies
\(\psi'(1+w)=1/w+O(y^{-2})\) for \(|w-y|\le y/2\):
compare the series with the integral of \((w+t)^{-2}\),
bounding the difference by the integral of the modulus
of its derivative. Integrating this estimate from the
real axis gives \(\psi(1+w)=\log w+O(y^{-1})\).
The logarithmic derivative of the reference is
\(\alpha[\log\alpha+\psi(1+w)-\psi(1+\alpha w)]/(1-\alpha)\),
or \(w\psi'(1+w)-1\) at Shannon, hence \(O(y^{-1})\).
Together these give the asserted bounds. For the second
bound take absolute values in the integral and use
\eqref{eq:appendix-realcount} with \(|\sigma|\) at the real
shift \(\Re z\), invoking \eqref{eq:appendix-envelope}.
Slightly enlarged real shifts dominate complex derivatives,
so holomorphy holds on neighborhoods of the indicated disks.
There is no contribution at \(u=0\) for any of the positive
shifted counts.

Cauchy's inequality at radius \(\sqrt j\) and the exponential
moment estimate at shifts \(\pm\sqrt m\) give respectively
\begin{equation}\label{eq:appendix-absolute}
 |C_y^{(j)}(0)|\le(C\sqrt j)^j,\qquad
 \int |x_y|^m\,\frac{W_y^\alpha}{r_{\alpha,y}^\alpha}
                 \dd|\sigma|\le(C\sqrt m)^m .
\end{equation}
For the second inequality use
\(x^m\le m!d^{-m}e^{dx}\), \(x\ge0\), \(d=\alpha\sqrt m\).
The factors \(e^{Cm}\) are absorbed into the constant base.

Put \(Z=\sqrt m\), choose an integer base count \(Y\), and
let \(P\) be the Taylor polynomial of degree \(n-1\),
\(n=\lceil K_1 m\rceil\), of \(H_Y/C_Y\) at zero.
The disk of radius \(8Z\) has the exponential bound just
proved. Cauchy summation gives uniform approximation
error \(Ce^{-cm}\) on the disk of radius \(2Z\), with
\(K_1\) sufficiently large. Cauchy differentiation on
radius \(Z\) around points in \([-Z/2,Z/2]\) gives errors
bounded by \(Ce^{-cm}(C\sqrt m)^j\) for \(j\le m\).

Let \(\Delta=1/\sqrt Y\) be the sampling mesh and
\[
 B_Y^2=\frac{\Delta}{Z}
       \sum_{|k-Y|\le Z\sqrt Y}|F(k)|^2.
\]
Assume \(n^2\Delta/Z\) is smaller than a fixed constant.
The elementary cell quadrature inequality and the polynomial
bound \(\|P'\|_2\le C n^2 Z^{-1}\|P\|_2\) give
\[
 Z^{-1/2}\|P\|_{L^2[-Z,Z]}
       \le C(B_Y+e^{-cm}).
\]
Indeed partition the interval into nearest sample cells
of length at most \(2\Delta\); integration of
\((|P|^2)'\) bounds the quadrature error by
\(C\Delta\|P\|_2\|P'\|_2\), which is absorbed.
The polynomial derivative bound used here follows by
expanding in orthonormal Legendre polynomials:
the degree \(k\) normalized polynomial has derivative
norm \(O(k^{3/2})\); summation by Cauchy--Schwarz gives
\(O(n^2)\). The bound for each polynomial follows from
\(P_k'=\sum_{j<k,\ k-j\ {\rm odd}}(2j+1)P_j\)
for the Legendre polynomials with \(P_k(1)=1\), by
orthogonality and integration by parts.

For higher derivatives the sharp interior estimate is
different. On \([-1,1]\) the operator
\[
 (-1)^j D^j[(1-x^2)^jD^j]
\]
is symmetric in the polynomial inner product, by integration
by parts, and preserves degree. It is diagonal in the orthogonal Legendre basis
with eigenvalues \((k+j)!/(k-j)!\) for \(k\ge j\), and zero
otherwise, by its leading coefficient. Thus for a
polynomial \(Q\) of degree less than \(n\),
\[
 \int_{-1}^1(1-x^2)^j|Q^{(j)}|^2\dd x
       \le (2n)^{2j}\int_{-1}^1|Q|^2\dd x .
\]
On \([-3/4,3/4]\) the weight is at least \((7/16)^j\).
Rescaling gives
\[
 \|P^{(j)}\|_{L^2[-3Z/4,3Z/4]}
     \le (C\sqrt m)^j\|P\|_{L^2[-Z,Z]},
                 \qquad j\le m+1 .
\]
The case beyond the degree is zero. For every differentiable
\(G\) on the enlarged central interval, integration over
the disjoint mesh cells around its central samples gives
\[
 \Delta\sum_{|z_k|\le Z/2}|G(z_k)|^2
 \le \int_{-3Z/4}^{3Z/4}|G|^2+
          2\Delta\int_{-3Z/4}^{3Z/4}|GG'| .
\]
Using consecutive derivative bounds, \(\Delta\sqrt m\le1\),
and the Taylor approximation yields
\[
 \left(\frac{\Delta}{Z}
  \sum_{|k-Y|\le Z\sqrt Y/2}
   |(H_Y/C_Y)^{(j)}((k-Y)/\sqrt Y)|^2\right)^{1/2}
 \le C(C\sqrt m)^j(B_Y+e^{-cm}).
\]
At a different center \(y\) in this block,
\[
 (H_y/C_y)(z)
  =(H_Y/C_Y)((y-Y)/\sqrt Y+z\sqrt{y/Y})
\]
by equality on real counts and analyticity. Leibniz's
rule and \eqref{eq:appendix-absolute} convert the block
estimate into the signed moment bound at the actual
centers, with the same constant base.

Cover the core observation region by such blocks with
centers spaced by a fixed fraction of \(Z\) in \(t_y\),
rounding to the closest count. On enlarged blocks
\(y\asymp Y\), \(r_{\alpha,y}\asymp\Delta\), and the
overlap is bounded. The sampling condition follows
from \(m^{3/2}/R\le C\kappa^{3/2}\) by choosing \(\kappa\)
after \(K_1\). The logarithmic slope bound on \(\omega\)
makes it comparable to its central value on each block.
Multiply each squared estimate by \(Z\) times that value
and sum. The sum of these weights is \(O(1+H)\) by the
assumed weighted reference mass bound and bounded overlap.
This proves Lemma~\ref{lem:moments}, first for finite
coverings and then by monotone convergence.

\subsubsection{Positive replacement and critical entropy comparison}

Set \(r_0=R/2\) and introduce the smooth replacement fraction
\[
 d(t)=\bigl(1+e^{(r_0-t)/H}\bigr)^{-1}\bigl(1+e^{(t-(L-r_0))/H}\bigr)^{-1},
\]
omitting the second factor on the infinite left half-line. Write
\[
 b_y=\frac{T_\alpha\mu(y)}{V_y^\alpha},\qquad
 b_y^0=\frac{T_\alpha(\nu_\alpha|_{\rm domain})(y)}{V_y^\alpha}.
\]
The positive trial measure \((1-d)\mu+d\nu_\alpha|_{\rm domain}\) has exact normalized output
\[
 \widetilde b_y=(1-d(t_y))b_y+d(t_y)b_y^0-e_y,
 \qquad
 e_y=\int [d(u)-d(t_y)]\frac{W_y^\alpha}{V_y^\alpha}\dd\sigma.
\]

Use the replacement fraction and normalized outputs just defined, with \(\omega=d(1-d)^2\), with
\(d_y=d(t_y)\), \(H=R^{1/3}\), \(m=\lfloor\kappa H^2\rfloor\),
and put \(\eta_y=d_y(1-d_y)\).
On the core \(R/4\le t_y\le L-R/4\) the taper equals one.
For the left infinite wall omit the upper bound.
On a disk \(|x|\le c_0H\), the displacement
\(t_y e^{x/t_y}-t_y\) has modulus at most \(2|x|\).
The identity for a sigmoid \(s\),
\[
 s(t+\xi H)-s(t)
 =\frac{s(t)(1-s(t))(e^\xi-1)}
          {1+s(t)(e^\xi-1)}
\]
(with the sign of \(\xi\) reversed for the decreasing sigmoid)
gives, by the product difference identity and a small fixed
\(c_0\), the Taylor coefficient bound
\(C\eta_y(C/H)^j\) for \(d(t_y e^{x/t_y})-d_y\).
On the real axis the same identity gives
\[
 |d(u)-d_y|\le C\eta_y e^{C|u-t_y|/H}.
\]
The logarithmic slopes of \(d,1-d\) are bounded by \(2/H\);
\(\omega=d(1-d)^2\le d\) has total reference mass
\(O(1+H)\), by exponential localization about the two
sigmoid centers.

Write \(D=\sum_yV_yd_y\mathcal L_\alpha(b_y)\).
The restricted-reference defect on the enlarged core has
Gaussian tails from the removed intervals. Thus
\[
 \|b-b^0\|_{\omega,2}
     \le C\sqrt D+C\sqrt{1+H}e^{-cR^2}.
\]
The integrated Gaussian tail can also be used here.
Truncate the analytic Taylor polynomial at degree \(m-1\).
Within half its analytic disk, the absolute integrated
remainder is at most
\(C\eta_y(C\sqrt m/H)^m\) by
\eqref{eq:appendix-absolute}. Outside this disk the
actual input distance is at least \(c_1 H\); the real
sigmoid difference bound and Gaussian kernel envelope
give \(C\eta_y e^{-cH^2}\).
For the discarded polynomial terms use
\[
 \int_{|x_y|>c_0H/2}|x_y|^j
       \frac{W_y^\alpha}{r_{\alpha,y}^\alpha}\dd|\sigma|
 \le(c_0H/2)^{j-m}(C\sqrt m)^m,\qquad j<m .
\]
The Taylor coefficient bound and summation give the
same exponentially small error with factor \(\eta_y\).
No complex bound for a sigmoid outside the disk is used.

In the norm with reciprocal weight \(1/d_y\), the signed
Taylor terms are bounded by Lemma~\ref{lem:moments}
because \(\eta_y^2/d_y=\omega(t_y)\).
Their geometric sum has ratio \(C\sqrt m/H\).
Thus for any prescribed \(\delta>0\), by choosing \(\kappa\)
sufficiently small, we obtain
\begin{equation}\label{eq:appendix-comm}
 \left(\sum_{\rm core}r_{\alpha,y}|e_y|^2/d_y\right)^{1/2}
       \le\delta\sqrt D+Ce^{-cR^{2/3}} .
\end{equation}
The weighted remainder has the same bound since
\(\sum r_{\alpha,y}\eta_y^2/d_y=O(H+1)\).
This prevents any factor proportional to the full length \(L\).

Outside the core, \(d_y\le e^{-R/(4H)}\) and the weighted
old entropy there is exponentially small by the total
entropy bound. The weighted reference entropy on the
core has Gaussian tails from the two removed input
intervals, rather than a constant error over length \(L\).
Consequently
\(\sum_y V_y d_y\mathcal L_\alpha(b_y^0)\le Ce^{-cR^{2/3}}\).
For the absolute entropy change outside the core, split
the input at depth \(3R/8\) from the corresponding wall.
On the shallow part \(d(u)\le e^{-R/(8H)}\);
on the other part the input-output separation is at
least \(R/8\). The normalized kernel envelope, including
the small taper, gives
\(|\widetilde b_y-b_y|\le Ce^{-cR/H}\).
The fixed positive H\"older modulus of \(\mathcal L_\alpha\)
on the bounded ratio range, and the \(O(R+1)\) observation
mass there (plus the integrable exterior taper), bound
the off-core entropy change by \(Ce^{-cR^{2/3}}\).

On the core the two original ratios are uniformly close
to one by the deep flattening proved above, and \(e_y=O(H^{-1})\)
pointwise by the Lipschitz bound and the kernel first
absolute moment. Hence the blended ratio
\(B_y=(1-d_y)b_y+d_y b_y^0\) and the perturbed ratio
lie in a common positive neighborhood of one.
Convexity removes \(d_y\mathcal L_\alpha(b_y)\);
Taylor's formula bounds the commutator cost by
\[
 C|e_y|(|b_y-1|+|b_y^0-1|)+C|e_y|^2.
\]
After summing, Cauchy--Schwarz with \eqref{eq:appendix-comm}
bounds it by
\[
 C(\delta\sqrt D+Ce^{-cR^{2/3}})
       (\sqrt D+Ce^{-c'R^2})
 +C(\delta\sqrt D+Ce^{-cR^{2/3}})^2
 \le D/4+Ce^{-cR^{2/3}},
\]
for small fixed \(\delta\). The same local envelope
controls the source change in \eqref{eq:energy}:
near either wall the replacement fraction is
\(e^{-cR/H}\), and away from the walls the source is
Gaussian-small. By optimality of \(\mu\) and positivity
of the trial, its objective increase is nonpositive.
The preceding estimates bound this increase below by
\(3D/4-Ce^{-cR^{2/3}}\). Therefore
\(D\le Ce^{-cR^{2/3}}\), and \(d_y\ge1/4\) on the
target observation region proves the entropy bound
in Theorem~\ref{thm:loc}.

The absolute objective change is also of this order.
On the core
\(|\mathcal L_\alpha(B_y)-\mathcal L_\alpha(b_y)|
 \le C d_y(|b_y-1|^2+|b_y^0-1|^2)\);
use the preceding commutator and source estimates.
For a compact replacement, modify only sigmoid tails
at distance at least \(R/16\) from their centers,
to become exactly zero at depths at most \(R/4\)
and exactly one beyond \(3R/4\).
Use convex smooth blends. The input difference has
envelope \(Ce^{-cR/H}\sum_{t_0} e^{-c'|u-t_0|/H}\)
times the local variation bound. Its convolution has
the same envelope with \(u\) replaced by \(t_y\);
every fixed positive power of this bound has weighted
sum \(O((1+H)e^{-c''R/H})\).
The entropy H\"older modulus and source estimate therefore
give the same absolute objective cost. Rescaling \(R\)
by a fixed factor gives a replacement kept through
depth \(R\) and equal to the reference beyond \(2R\).
This proves the compact recovery used in the wall reduction.

\subsubsection{Regularity of the exact positive reference}

Let \(\nu_y\) denote the pushforward of
\(W_y(u^2/4)^\alpha\dd\nu_\alpha(u)/r_{\alpha,y}^\alpha\)
under \(x_y(u)=\sqrt y\log(u^2/(4y))\), for \(y>0\).
It is a probability law, whose characteristic function
(with the positive Fourier sign) is
\[
 \widehat{\nu_y}(\omega)=
 e^{-i\omega\sqrt y\log y}
 \exp(f_\alpha(\alpha y+i\omega\sqrt y)-f_\alpha(\alpha y)),
\]
by analytic continuation of the compensated moment integral in the proof of Lemma~\ref{lem:positive}. The L\'evy integral yields the
global bound
\[
 |\widehat{\nu_y}(\omega)|
 \le\exp[-c\min(\omega^2,\sqrt y|\omega|)] .
\]
Indeed restrict the integral of \(1-\cos(\omega\sqrt y\,t)\)
to \(0<t<\min(1/y,1/(|\omega|\sqrt y))\), where
\(t^2\Pi_\alpha(t)\ge c\), \(e^{-\alpha yt}\ge e^{-\alpha}\),
and \(1-\cos(\omega\sqrt y\,t)\ge c\omega^2yt^2\).
For every fixed sufficiently large \(y\), this bound
is integrable with every fixed polynomial multiple.
Fourier inversion and the strictly positive smooth
tilt prove the asserted smoothness on the open axis.

Differentiating the explicit Gamma formula (or its
digamma limit) gives
\[
 \begin{split}
 f_\alpha'(\alpha y)&=\log y+O(y^{-2}),\\
 f_\alpha''(\alpha y)&=(\alpha y)^{-1}+O(y^{-3}),\\
 f_\alpha'''(\alpha y)&=-(\alpha y)^{-2}+O(y^{-4}).
 \end{split}
\]
For example the \(1/(2w)\) term of
\(\psi(1+w)=\log w+1/(2w)+O(w^{-2})\) cancels
in the first derivative; its subsequent derivatives
cancel as well. Differentiated remainders follow
from the integral polygamma formula. The fourth
derivative is \(O(y^{-3})\) on the vertical segment
through \(\alpha y\), by the L\'evy integral
\(\int t^4e^{-\alpha yt}\Pi_\alpha(t)\dd t\).
Consequently on \(|\omega|\le y^{1/12}\),
\[
 \log\widehat{\nu_y}(\omega)
 =-\omega^2/(2\alpha)+i\omega^3/(6\alpha^2\sqrt y)
 +O\bigl(y^{-1}(|\omega|+\omega^2+|\omega|^3+\omega^4)\bigr).
\]
Taylor expansion of the last exponential, retaining
the Gaussian factor, and the global characteristic
bound outside this band show, in every fixed
\(C^j\) norm in the logarithmic coordinate, that
\[
 \frac{\dd\nu_y}{\dd x}
 =G_\alpha(x)+\frac{G_\alpha'''(x)}{6\alpha^2\sqrt y}
       +O_j(y^{-1}),\qquad
 G_\alpha(x)=\sqrt{\alpha/(2\pi)}e^{-\alpha x^2/2}.
\]
In fact the Fourier error has \(L^1\) norm
\(O_j(y^{-1})\) after multiplication by \(1+|\omega|^j\);
the cubic-square error is bounded by a Gaussian times
\(O(y^{-1})\) times a polynomial.
On bounded \(x\) intervals, undoing the tilt multiplies
this expression by
\[
 \left(\frac{r_{\alpha,y}}{W_y(y)}\right)^\alpha
 e^{\alpha x^2/2}
       \left(1+\frac{\alpha x^3}{6\sqrt y}+O_j(y^{-1})\right).
\]
The cubic terms cancel, leaving
\(k_\alpha(1+x/(2\sqrt y))+O_j(y^{-1})\).
The Jacobian of \(u=2\sqrt y\,e^{x/(2\sqrt y)}\)
is \(1+x/(2\sqrt y)+O_j(y^{-1})\), canceling
the remaining first-order term. Choosing the integer
count nearest the intensity of any deep physical
point, these fixed-neighborhood estimates are uniform.
Thus the density in the original \(u\)-coordinate is \(k_\alpha+O(u^{-2})\), with the same remainder for every fixed derivative.
Equivalently, in the unit-variance coordinate \(v=\sqrt\alpha\,u\), writing \(\rho_\alpha=k_\alpha/\sqrt\alpha\), the reference density \(\rho(v)\) satisfies
\begin{equation}\label{eq:reference-density}
 \rho(v)=\rho_\alpha+O(v^{-2}),\qquad
 \partial_v^j(\rho(v)-\rho_\alpha)=O_j(v^{-2})
 \quad(j\ge1).
\end{equation}
This proof requires neither an asymptotic density of
the actual atomic input nor a smooth-density hypothesis
on the original moment realization.

\subsubsection{Local mass discrepancy, gap bounds and the support lower bound}\label{app:gap}

Let \(d(u)=\min(u-2\sqrt a,L-u)\) on the physical interval.
We prove, uniformly in \(L\), that each interval \(I\)
of length at most one and depth at least \(d_0\gg1\)
satisfies
\begin{equation}\label{eq:localmass}
 |\mu_L(I)-k_\alpha |I||\le C d_0^{-1/3}.
\end{equation}
The estimate includes all endpoint conventions.
In particular, for consecutive occupied square-root sites
\(u_i,u_{i+1}\), with midpoint depth \(d_i\),
\begin{equation}\label{eq:gapbudget}
 u_{i+1}-u_i\le C(1+d_i)^{-1/3},\qquad
 \sum_i(u_{i+1}-u_i)^2\le C(1+L^{2/3}).
\end{equation}

We use the following real-count continuation estimate both here and at the sharp bulk energy rate. For a signed measure with a uniform unit-interval variation bound, let \(L_y(z)=H_y(z/\alpha)\), and put \(q_j=\alpha j/\sqrt y\), \(\Delta=\alpha/\sqrt y\). Suppose a scale \(h_0\to\infty\) satisfies \(\Delta\le C h_0^{-3}\), and for some \(\beta>0\)
\[
 \Delta\sum_{|q_j|\le3h_0}
   |L_y(q_j)/C_y(q_j/\alpha)|^2\le C e^{-2\beta h_0^2}.
\]
Then for every strict loss \(\epsilon>0\),
\begin{equation}\label{eq:sharp-realcount-cont}
 |L_y(q+i\xi)|\le C_\epsilon
 \exp[-(\beta-\epsilon)h_0^2+Cq^2+Ch_0|\xi|],
 \quad |q|,|\xi|\le h_0.
\end{equation}
The growth constants can be taken uniformly for bounded \(\beta\) and a common variation bound. Indeed, the quotient \(L_y(z)/C_y(z/\alpha)\) is analytic and bounded by \(e^{C h_0^2}\) on unit disks about \(|q|\le2h_0\), by \eqref{eq:appendix-realcount} and its complex bounds. Around any such real \(q\), partition an interval of length \(h_0^{-1/2}\) into \(n=\lceil K h_0^2/\log h_0\rceil\) cells. The middle half of each cell contains grid points of total mesh weight at least \(ch_0^{-1/2}/n\), since \(\Delta=O(h_0^{-3})\). In each middle half select a point where the quotient has modulus at most \(C(nh_0^{1/2})^{1/2} e^{-\beta h_0^2}\). The selected nodes have mutual distances bounded below by their index difference times \(ch_0^{-1/2}/n\). The sum of absolute Lagrange coefficients at \(q\) is thus at most \(e^{Cn}\), by the factorial denominator bound. Cauchy's interpolation remainder on the unit circle about \(q\) is at most \(e^{C h_0^2}(C h_0^{-1/2})^n\). Choose fixed \(K\) large to make its rate arbitrarily large. Since \(n=o(h_0^2)\), the real quotient has rate \(\beta-\epsilon\) uniformly. Restoring \(C_y\) costs \(e^{C(1+q^2)}\). Independently \(|L_y(q+i\xi)|\le Ce^{Cq^2}\) for all real \(\xi\), \(|q|\le2h_0\), by the absolute tilted moment integral. Apply the maximum principle to \(e^{-Cz^2}L_y(z)\) on the upper and lower half disks of radius \(h_0\) centered at each real \(q\in[-h_0,h_0]\). On the diameter use the real-axis bound, on the arc the bound \(Ce^{C h_0^2}\). At \(q+i\xi\) the harmonic measure of the arc is \(4\arctan(|\xi|/h_0)/\pi\), by the map to a quadrant. This proves \eqref{eq:sharp-realcount-cont}, adjusting the initial strict loss if needed.

For a count whose center has depth \(d\), take \(h_0=d^{1/3}\) and the full difference \(\mu_L-\nu_\alpha\). Here \(\Delta=O(d^{-1})\); the count samples within \(|q_j|\le3h_0\) have depth at least \(d/2\), and \(r_{\alpha,y+j}\asymp\Delta\). By critical localization their weighted squared normalized moment error is bounded by \(Ce^{-c d^{2/3}}\). Thus \eqref{eq:sharp-realcount-cont} gives, for \(Z=\kappa d^{1/3}\) with sufficiently small fixed \(\kappa>0\),
\begin{equation}\label{eq:depthanalytic}
 \sup_{|z|\le Z}|H_y(z)|\le Ce^{-c d^{2/3}},
\end{equation}
with no factor depending on \(y/d^2\).

Let \(\mu_y\) be the analogously tilted actual measure in the logarithmic coordinate, and put \(B=\alpha Z\). By \eqref{eq:depthanalytic},
\[
 \sup_{|\omega|\le B}
 |\widehat\mu_y(\omega)-\widehat\nu_y(\omega)|
 \le Ce^{-cd^{2/3}}.
\]
The reference characteristic bound proved above has uniformly bounded \(L^1\) norm, so both transforms have bounded \(L^1([-B,B])\) norm.
The nonnegative sinc-square test
\[
 \left(\frac{\sin(Bx/2)}{Bx/2}\right)^2
 =B^{-1}\int_{-B}^{B}(1-|\omega|/B)e^{i\omega x}\dd\omega
\]
is bounded below on \(|x|\le1/(2B)\). Applying it at arbitrary centers and covering intervals gives
\[
 \mu_y(J)+\nu_y(J)\le C(|J|+B^{-1})
\]
for every interval \(J\), including singletons.
Use the probability density \(K_B(x)\) proportional to
\[
 B\left(\frac{\sin(Bx/4)}{Bx/4}\right)^4.
\]
Its Fourier support is \([-B,B]\), its Fourier modulus at most one,
and its first absolute moment \(O(B^{-1})\).
Translating an interval by \(h\) changes its mass under either law by
at most \(C(|h|+B^{-1})\), by the interval bound.
Hence smoothing with \(K_B\) changes each interval mass by \(O(B^{-1})\).
Fourier inversion bounds the smoothed difference density by \(CB e^{-cd^{2/3}}\).
For bounded-length intervals we conclude
\[
 |\mu_y(J)-\nu_y(J)|\le C/B .
\]
For a physical interval of length at most one, choose the count nearest the intensity of its midpoint. Its image under \(x_y\) is a bounded interval. The inverse tilt
\[
 A_y(x)=[r_{\alpha,y}/W_y(y e^{x/\sqrt y})]^\alpha
\]
and its first derivative are uniformly bounded there by the Poisson rate formula.
Integration by parts therefore transfers the discrepancy to the original
measures: \(|\mu_L(I)-\nu_\alpha(I)|\le C/B\).
Since the reference density is \(k_\alpha+O(u^{-2})\) by
\eqref{eq:reference-density}, and \(B\gtrsim d_0^{1/3}\) for an interval
of depth at least \(d_0\), this proves \eqref{eq:localmass}.
Singletons obey the same upper mass bound.
A gap centered at depth \(d_i\gg1\) cannot contain
an interval of length \(K d_i^{-1/3}\) for sufficiently
large fixed \(K\), by \eqref{eq:localmass}.
At bounded depth the endpoints imply \(g_i\le2d_i\).
This proves the gap bound. Since depth is 1-Lipschitz
and \(g_i\le2d_i\), we have
\[
 (u_{i+1}-u_i)^2\le C\int_{u_i}^{u_{i+1}}(1+d(u))^{-1/3}\dd u .
\]
Summation gives \eqref{eq:gapbudget}, with the same
integral bound for every partial gap-square sum.

On the central third, the singleton bound is \(CL^{-1/3}\), while partition into unit intervals and \eqref{eq:localmass} give total mass at least \(cL\). Thus \(N_\alpha\ge cL^{4/3}\), completing Theorem~\ref{thm:loc} for every fixed \(\alpha>0\).

\subsection{Absolute wall mass excess}\label{sec:wallmass}

\begin{lemma}[Two-wall limit and mass excess]\label{lem:walls}
Under Lemma~\ref{lem:wall-existence}, every left-wall maximizer \(\xi\), extended by zero below \(2\sqrt a\), satisfies
\[
 \lim_{U\to\infty}\bigl[\xi([0,U])-kU\bigr]=S_P+\Delta_\alpha,
 \qquad
 \Delta_\alpha=\sum_{y\ge0}\bigl[v_y-k\Gamma(y+1/2)/y!\bigr].
\]
Writing \(Q=P^\beta\), define
\[
 M_G=\int_\R\bigl[Q(z)-k\ind_{\{z\le0\}}\bigr]\dd z
       =S_G+k\int_0^\infty T(z)\dd z,
 \qquad B_\alpha(a)=\frac{S_P+\Delta_\alpha+M_G}{k}.
\]
The sums and output excess integrals converge absolutely, and \(e^{C_\alpha}=k(L+B_\alpha(a))+o(1)\).
\end{lemma}

The critical estimate of Theorem~\ref{thm:loc} implies the
cubic tail for the constant-density reference without a
separate algebraic iteration. In fact
\(r_{\alpha,y}/v_y=1+O(t_y^{-2})\).
The difference of reference-normalized ratios is
\(O(t_y^{-2})\) on their common bounded range.
Consequently the left and finite interior entropy for
\(v_y\) is \(O(R^{-3})\): the squared reference difference
has observation sum bounded by
\(C\int_R^\infty (1+t)^{-4}\dd t\).
The left optimizers coincide for either reference,
since the source-minus-entropy identities give
\[
 E_P^r(\xi)-E_P^v(\xi)=\sum_y(v_y-r_{\alpha,y}).
\]
For this identity subtract the two formulas and cancel
the terms linear in the powered output; the differences
are absolutely summable since the references are
comparable, the relative difference is \(O(t_y^{-2})\),
and the ratios are bounded.
The finite-energy classes agree by square comparability.

The right Gaussian wall has the same critical
stretched-exponential bound as the Poisson wall.
Here the full reference is \(k\dd x\) on the line,
with constant powered output \(k^\alpha\);
the removed physical exterior gives a Gaussian defect.
In the inward observation coordinate, for a locally
bounded signed input \(\sigma\) its analytic transform
is the continuous powered Gaussian convolution
\[
 G_t(z)=k^{-\alpha}\int K(t-u)e^{\alpha z(u-t)}
                                      \dd\sigma(u).
\]
It equals \(e^{\alpha z^2/2}g(t+z)\) for real \(z\),
where \(g=k^{-\alpha}K*\sigma\).
The same identity and Gaussian envelopes give the
growing disk bound \(Ce^{C|z|^2}\) and
\(\int|u-t|^m K(t-u)\dd|\sigma|\le(C\sqrt m)^m\).
The block proof of Section~\ref{sec:localization}
now applies to ordinary real \(L^2\) intervals, omitting
the two sampling inequalities; the Legendre derivative
bound gives exactly the same signed-moment estimate.
Use the single inward sigmoid and expand in \(u-t\),
rather than the logarithmic variable. The weighted
commutator estimate \eqref{eq:appendix-comm} and the
entropy comparison follow with integrals replacing
count sums, and with the sole Gaussian-localized
taper source. All required bounded-ratio and positive
core properties were proved by energy exhaustion above.
Thus the Gaussian wall also has \(O(R^{-3})\) entropy
tail, indeed the stronger exponential one.

For the left wall write \(r_y'=T_\alpha\xi(y)/v_y^\alpha\).
The cubic entropy tail and Cauchy--Schwarz on dyadic
annuli yield
\[
 \sum_{t_y\ge R}v_y|r_y'-1|\le C/R .
\]
The same holds for \(|(r_y')^{1/\alpha}-1|\), since the
ratios tend uniformly to one and the finitely many
shallow ratios are positive. To justify the latter
positivity, the input has positive mass at positive
intensities by its deep bulk limit.
Compact positive additions and compact restrictions of
the input can be differentiated in the wall energy:
the ratio is bounded above and below, and compact input
variations have factorially decaying output tails.
The exact left stationarity condition is
\[
 R(u)=d_\alpha^v(u)+\sum_y B_y(u)
          \frac{(r_y')^{1/\alpha-1}-1}{\alpha-1}\le0,
 \quad R=0\quad \xi\text{-a.e.},
 \qquad B_y(u)=W_y(u^2/4)^\alpha v_y^{1-\alpha}.
\]
At Shannon the quotient is \(-\log r_y'\).
Integrating the equality against \(\xi\) is justified
by absolute convergence: the absolute double sum
equals \(\sum v_y r_y'|((r_y')^{1/\alpha-1}-1)/
(\alpha-1)|<\infty\) and the linear source is integrable.
Thus
\[
 (\alpha-1)\int d_\alpha^v\dd\xi
       =\sum_yv_y(r_y'-(r_y')^{1/\alpha})
\]
at non-Shannon orders, and at Shannon
\(\int d_1^v\dd\xi=\sum_yv_y r_y'\log r_y'\).
The entropy identity gives
\(S_P=\sum_yv_y((r_y')^{1/\alpha}-1)\).

We also need a sharp input mass readout, not only an
output mass difference. Let \(\nu_0=k\dd u\) on \(u\ge0\).
The adjoint kernel moments satisfy
\[
 \sum_y B_y(u)=1+(\alpha-1)d_\alpha^v(u),\quad
 \sum_y(t_y-u)B_y(u)=O(u^{-1}),\quad
 \sum_y(t_y-u)^2 B_y(u)\le C .
\]
The last bound follows by the kernel envelope. For the
first signed moment use the Gaussian kernel expansion
of Section~\ref{sec:walls}: its leading centered Gaussian
has zero first moment, and the first remainder is
\(O(u^{-1})\) in absolute polynomial-Gaussian integral.
The real-count quadrature error is of higher order by
the same Euler estimate.
Apply a smooth test \(\chi_R=1\) through \(R\), zero beyond
\(2R\), with derivatives \(O(R^{-j})\).
The adjoint error in replacing \(\chi_R(t_y)\) by
\(\chi_R(u)\) is \(O(R^{-2})\) pointwise on the transition
strip, by these two moments, and Gaussian-small outside
its enlargement. Integrate against \(\nu_0\), whose
powered output is exactly \(v_y^\alpha\), to obtain
\[
 \sum_y v_y\chi_R(t_y)
  -\int \chi_R(u)[1+(\alpha-1)d_\alpha^v(u)]\dd\nu_0(u)
       =O(R^{-1}).
\]
Summation by parts with the exact gamma prefix identity
makes the corresponding error for the gamma reference
without the source \(O(R^{-1})\).
Dominated convergence of the summable reference
difference now gives
\(\Delta_\alpha=(\alpha-1)k\int_0^\infty d_\alpha^v(u)\dd u\).

Set \(\sigma=\xi-\nu_0\) and
\[
 e_U(u)=\sum_yB_y(u)
      [\ind_{\{t_y\le U\}}-\ind_{\{u\le U\}}].
\]
The kernel envelope bounds it by \(Ce^{-c|u-U|^2}\).
In the coordinate \(z=u-U\) it converges uniformly on
compact sets away from zero to
\(\Phi_{\rm N}(-\sqrt\alpha z)-\ind_{\{z\le0\}}\),
where \(\Phi_{\rm N}\) is the standard Gaussian distribution
function. This follows from the local kernel limit
and Gaussian tail domination of the observation mesh sum.
The translates of both positive inputs converge vaguely
to the atom-free measure \(k\dd z\). Their variation
on a neighborhood \(|z|\le\delta\) has limsup at most
\(4k\delta\). Thus one can first avoid the jump, then
send \(\delta\downarrow0\); Gaussian tails handle the
remote region. It follows that \(\int e_U\dd\sigma\to0\).
The exact cutoff identity is
\[
 \sum_{t_y\le U}v_y(r_y'-1)=\sigma([0,U])
   +(\alpha-1)\int_{[0,U]}d_\alpha^v\dd\sigma
   +\int e_U\dd\sigma .
\]
Send \(U\to\infty\) and substitute the stationary and
reference identities. This gives precisely
\[
 \lim_{U\to\infty}\sigma([0,U])=S_P+\Delta_\alpha,
\]
including the Shannon case with vanishing \(\alpha-1\) terms.

On the Gaussian side the cubic entropy tail gives
\(\int_{-\infty}^0 |P-k^\alpha|\dd z<\infty\) and
the analogous root-output bound. On the exterior,
\(P\) and its root have Gaussian upper bounds.
A positive compact portion of \(\eta\) gives a
Gaussian lower anchor; in the outward coordinate
\(P(z)\ge c e^{-\alpha(z+R_0)^2/2}\).
Hence \(\int |f_1(P)P|\dd z<\infty\), including the
logarithmic Shannon expression. Differentiation of
the right-wall energy on compact input variations
is justified by the same anchor and Gaussian kernel
bounds. It gives \(K*f_1(P)=0\) on the occupied support
and nonpositive on the physical half-line.
Fubini on the absolute integral yields
\(\int f_1(P)P\dd z=0\).
The identity \(\qf(P)-Q=f_1(P)P\) then gives
\(S_G=M_G-k\int_0^\infty T\).
This establishes every assertion of Lemma~\ref{lem:walls}.

\subsection{Gaussian wall endpoint pressure}\label{sec:wall-pressure}

Use inward unit-variance coordinates \(r=-\sqrt\alpha\,x\), \(t=-\sqrt\alpha\,z\) in the right-wall problem of Section~\ref{sec:walls}. The normalized measure \(\tau\) is the pushforward of \((\sqrt\alpha/k)\eta\) under \(x\mapsto r\), so \(f(t)=P(-t/\sqrt\alpha)/k^\alpha\).
Write \(\phi_\sigma\) for the centered Gaussian density with standard deviation \(\sigma\) and \(H_\sigma\) for convolution with it. Thus \(\phi=\phi_1\) and \(H=H_1\). Set \(\beta=1/\alpha\) and
\[
 \Phi(t)=\frac{t^{\beta-1}-1}{\beta-1},\qquad
 {\cal E}(t)=\frac{t^\beta-\beta t+\beta-1}{\beta(\beta-1)}.
\]
The continuous interpretations at \(\beta=1\) are understood.
In particular \({\cal E}'=\Phi\), \({\cal E}(1)=0\), and
\({\cal E}(0)=1/\beta\). The energy minimizer on the half-line is
\(\tau\), with \(f=H\tau\), and its contact potential is
\(U=H\Phi(f)\). The first variation of the energy gives
\(U\ge0\) on the half-line and \(U=0\) on its support.
Variations on compact input intervals suffice for these
conditions: a positive mass in a fixed compact interval
gives a Gaussian lower bound on \(f\), and the exterior
growth of \(\Phi(f)\) has quadratic coefficient strictly
less than \(1/2\).

\subsubsection{A direct wall pressure identity}

The wall exhaustion and critical tail estimates of Sections~\ref{sec:walls} and~\ref{sec:wallmass} give a translation-bounded measure, \(f\to1\) inward, and the critical squared-defect tail. The bounded derivative
of \(f\) converts this tail bound into a pointwise
stretched-exponential bound on \(f-1\); for example a
deviation of magnitude \(b\) implies a squared integral
at least \(c b^3\) on a neighboring interval by the
Lipschitz bound. All fixed real derivatives have the
same type of bound by finite-difference interpolation
using bounded higher derivatives of the Gaussian convolution.
On the negative axis, the support restriction and the
local mass bound give \(f(t)\le C e^{-t^2/2}\), whereas
a fixed positive compact mass gives
\(f(t)\ge c e^{-(t-R_0)^2/2}\) for some \(R_0<\infty\).
The relative derivatives \(f^{(j)}/f\) there grow at
most polynomially in \(1+|t|\): this follows either by
splitting the tilted measure at a fixed \(R>R_0+1\)
or by bounding its moments with the Gaussian tail
and the factor \(e^{t u}\) for \(u\ge0\).
These bounds justify integration by parts and absolute
Fubini below. They also give an entire extension of
\(U\) by its Gaussian integral; on compact complex
sets the negative exterior growth is absorbed by
the strictly larger Gaussian quadratic decay.

In particular,
\begin{equation}\label{eq:wall-pressure}
 \int_{[0,\infty)} U'(u)\,\dd\tau(u)
   =-\int_{\mathbb R}\Phi(f(t))f'(t)\dd t
   ={\cal E}(0)-{\cal E}(1)=\frac1\beta .
\end{equation}
Every positive occupied point is a minimum of \(U\),
so its derivative vanishes there (whether or not the
support has yet been shown discrete). Thus
\(\tau\{0\}U'(0)=1/\beta>0\).
This proves simultaneously that the wall atom has
positive mass, the contact at zero is simple, and
\(U\) is nonconstant. In particular all its zeros
are locally isolated and the support is discrete.
The support is unbounded, since a boundedly supported
measure cannot have \(H\tau(t)\to1\) as \(t\to\infty\).
Write its nodes as \(0=r_0<r_1<\cdots\) with masses
\(\tau_i>0\). The wall mass and first positive gap give
\[
 f(t)=\tau_0\phi(t)(1+O(e^{-c|t|}))\qquad(t\to-\infty);
\]
the relative error and each of its fixed derivatives have
this bound, by unit-interval summation of
\(e^{tr_i-r_i^2/2}\). The pressure identity supplies the endpoint conclusion needed for the Poisson output-weight estimates.

\section{Matching upper bound on the support count}\label{sec:quadrature}

\subsection{Secant Gram kernel and positive quadrature}

To obtain matching upper bounds on the support cardinality without imposing any a priori spacing hypothesis, we express the optimality row through a truncated secant Gram kernel and derive an exact positive quadrature inequality. Set \(\Phi_\alpha(z)=-(z^{1/\alpha-1}-1)/(\alpha-1)\) for \(\alpha\ne1\), \(\Phi_1=\log\), \(F_y=p_y/r_y^\alpha\), and \(f_y(s)=W_y(s)^\alpha\), and define the positive secant weights
\[
 \omega_y^*=r_y^{1-2\alpha}
               \frac{\Phi_\alpha(F_y)}{F_y-1}>0,
\]
extended continuously to \(F_y=1\). Pushing measures forward to the intensity coordinate \(s\), the truncated Gram kernel \(K_Y(s,t)=\sum_{y\le Y}\omega_y^*f_y(s)f_y(t)\) yields the exact row decomposition
\[
 R_L(2\sqrt s)=d_\alpha^\ML(2\sqrt s)
       -\int K_Y(s,t)\dd(\mu-\nu_\alpha)(t)
       +\sum_{y>Y}c_y f_y(s),
 \qquad c_y=-r_y^{1-\alpha}\Phi_\alpha(F_y)\quad(y\ge0).
\]
whose tail coefficients \(c_y\) are strictly positive once the cutoff \(Y\) is sufficiently large. In the normalized monomial coordinate \(z=(\alpha s)^\alpha\), the projection pair at a zero lower endpoint is taken to be the value and first \(z\)-derivative of \(e^{\alpha s}f_y(s)\), not the physical row derivative at zero intensity.

For the middle-order quadrature, fix two interior anchor sites \(i,j\). Let the row list \(\mathcal R\) consist of both value and derivative jets at every interior occupied node together with the upper endpoint value alone, and let the column list \(\mathcal C\) consist of complete value--derivative pairs at all occupied sites except the two anchors (including both endpoints). Hence \(|\mathcal R|=|\mathcal C|+1\) and \(|\mathcal C|\) is even. Define
\[
 D(t)=\det\bigl[K_Y(\mathcal R,\mathcal C)\mid K_Y(\mathcal R,t)\bigr].
\]
Introducing the feature vectors \(e_t=(\sqrt{\omega_y^*}f_y(t))_{y\le Y}\) and the exterior projection residual \(P_{\mathcal C}(t)=\dist(e_t,\operatorname{span}e_{\mathcal C})\), Schur complementation factors \(D(t)\) as
\[
 D(t)=\Delta_K\,\mathscr R_K(\mathcal R,\mathcal C(t))P_{\mathcal C}(t),
 \qquad
 \Delta_K=\sqrt{\det K_Y(\mathcal R,\mathcal R)\det K_Y(\mathcal C,\mathcal C)}.
\]
Here the normalized cross-Gram determinant \(\mathscr R_K\) satisfies \(\mathscr R_K\le1\), and its lower bound is controlled by a bounded rank shift together with a squared-displacement budget.

We shall repeatedly use the following cancellation. Suppose a positive quadrature has the form \(\sum_j M_jD(s_j)\ge\int_E D(t)\dd\nu(t)\), with nonnegative determinants and masses. Suppose the ratio estimates, possibly after auxiliary-column or common-prefix deletion, give
\[
 \frac{D(t)}{D(s_j)}\ge e^{-K}\frac{P(t)}{P(s_j)}
 \quad(t\in E,\ D(s_j)>0),
\]
where \(P\) is the residual for the surviving kernel and \(K\) is uniform in \(t,j\). If the test integral is positive, choose an anchor \(j_*\) maximizing \(D(s_j)\). Dividing the quadrature by this positive determinant yields
\begin{equation}\label{eq:anchor-cancellation}
 P(s_{j_*})\ge e^{-K}
             \frac{\int_E P(t)\dd\nu(t)}{\sum_j M_j}.
\end{equation}
In particular, polynomial witness and mass bounds cost only \(O(\log b)\) in the logarithmic estimate. No absolute lower bound on the augmented determinant is necessary.

\begin{lemma}[Quantitative count witness]\label{lem:upper}
For each fixed \(1/3<\alpha\le3\), on any dyadic shell whose lower square-root coordinate is \(r\ge C\ell^{3/5}\), one can choose a uniformly bounded number of anchors in an occupied window so that at least one projection witness has center value bounded below at logarithmic cost \(O(\ell^2/r^{4/3})\), vanishes at all retained sites, and satisfies an analytic growth bound on disks of radius \(T_r=\ell r^{-2/3}\) at logarithmic cost \(O(T_r^2+\log b)\). Moreover, the shallow region contains at most \(O(\ell^{6/5})\) nodes.
\end{lemma}

\subsection{Microscopic geometry and discrete Gram comparison}\label{app:gram}

\subsubsection{Uniform output weights and a linear rank budget}

For the estimates below we use that the upper Gaussian
wall has a positive isolated endpoint atom and a simple
contact, by \eqref{eq:wall-pressure}.
The actual endpoint mass is then bounded below: the
right-wall translated row and its first derivative
converge uniformly on a fixed neighborhood of zero.
For this convergence, differentiate the powered Poisson
kernel on a fixed right window; outside it the
likelihood and its derivatives have Gaussian tails.
On the outward observation tail, a fixed positive
portion of the limiting wall input supplies a
Gaussian lower anchor. Its negative root-power
growth, when \(\alpha>1\), is canceled by the
tested likelihood, leaving an integrable Gaussian
with a strictly positive exponent. The same bound
holds for the real-count mesh uniformly near the
upper wall by the exact rate function. Equivalently,
for large counts one may compare with a positive
input interval a fixed distance inward from the
wall, where the local weak convergence supplies
a positive mass. The additional likelihood ratio
at a test site near the wall has only a linear
exponential tilt on the fixed wall scale; the
remaining factorial tail is summable.
Hence the simple limiting row excludes any other
contact in a fixed upper neighborhood, and its
mass converges to the positive limiting wall atom.
Only this consequence of Gaussian wall nondegeneracy
is needed for the following output-weight estimates.

Write \(F_y=T_\alpha\mu_L(y)/r_{\alpha,y}^\alpha\)
and \(q_y=(T_\alpha\mu_L(y))^{1/\alpha}\).
The kernel bound, the deep flatness, and the endpoint
mass lower bound give
\begin{equation}\label{eq:outputbounds}
 q_y\le Cr_{\alpha,y},\quad
 q_y\ge cr_{\alpha,y}\ (y\le b),\quad
 q_y\ge cW_y(b)\ (y>b).
\end{equation}
For the finitely many shallow counts a fixed positive
input interval, whose mass is bounded below by
\eqref{eq:localmass}, supplies the lower bound.

Define the tilted moment ratios
\(\theta_y=(h_{y+1}/h_y)^{1/\alpha}\), where
\(h_y=\int e^{-\alpha s}s^{\alpha y}\dd\mu_L(s)\).
They are nondecreasing by log convexity of moments.
If \(a=0\), \(\theta_0\ge c>0\) uniformly: the
numerator is bounded below on a fixed deep input
interval and the denominator is bounded above by
\eqref{eq:outputbounds}. At any \(a>0\) all ratios
are at least \(a\).
The exact derivative of
\(G_b(s)=\sum_y W_y(s)^\alpha q_y^{1-\alpha}\) is
\[
 G_b'(s)=\alpha\sum_y W_y(s)^\alpha q_y^{1-\alpha}
            [(s/\theta_y)^{\alpha-1}-1].
\]
To verify it differentiate termwise at positive \(s\)
and shift the \(y\)-weighted term using
\(q_y=h_y^{1/\alpha}/y!\).
At Shannon the derivative of the free row is
\(\log s-\mathbb E_s\log\theta_Y\).
These formulas show that no positive interior
contact lies below \(\theta_0\) at zero dark current.
They also give a fixed nonzero row witness:
for \(a>0\) take \(s=a/2\) and integrate the
strict differential inequality from the occupied
endpoint \(a\); for \(a=0\) take a fixed
\(s<\theta_0/4\) uniformly and integrate from
zero, or on \([s/2,s]\) using monotonicity on
\([0,s/2]\). The row has magnitude bounded
below by a fixed positive constant there.
At the exterior upper window \(L+2\le2\sqrt s\le L+3\),
use \(\theta_y\le b\) and integrate from \(b\).
For \(\alpha>1\), \(G_b'\ge
\alpha[(s/b)^{\alpha-1}-1]G_b\) on \(s\ge b\);
for \(\alpha<1\) the reverse bound holds.
The signed row is bounded below by a positive
constant on this exterior window, also at Shannon
by integrating \(\log(s/b)\).

For \(\alpha\ne1\) put \(z=(\alpha s)^\alpha\),
\(\beta=1/\alpha\), and
\[
 H_b(z)=P_b(z)-e^{z^\beta},\qquad
 P_b(z)=\sum_{y\ge0}\frac{q_y^{1-\alpha}z^y}
                             {\alpha^{\alpha y}(y!)^\alpha}.
\]
Then \(H_b=(\alpha-1)e^{\alpha s}R_L(2\sqrt s)\).
The bounds \eqref{eq:outputbounds} give
\(\sup_{|z|\le K S^\alpha}|P_b(z)|\le Ce^{CS}\)
for \(1\le S\le b\) and each fixed \(K\).
For \(\alpha<1\), or \(\alpha>1\) with \(y\le b\),
use the majorant \(\sum(1+y)^d(C S)^{\alpha y}/(y!)^\alpha\);
below a sufficiently large multiple of \(S\) use
the exponential series bound, and above it the
factorial lower bound gives a geometric tail.
For \(\alpha>1,\ y>b\), the majorant is
\(Ce^{(\alpha-1)b}\sum_{y>b}(C S^\alpha b^{1-\alpha})^y/y!\).
When \(S/b\) is sufficiently small the latter is
\(O(e^{-b})\); otherwise the exponential series
bounds its logarithm by \(C b\le C'S\).

If \(\beta\notin\mathbb N\), lift to the entire function
\(\mathcal G(w)=P_b(e^w)-\exp(e^{\beta w})\).
At \(w_0=\alpha\log(\alpha S)\) the adjacent-sheet
difference has magnitude
\[
 |e^{\alpha S}-\exp(\alpha S e^{2\pi i\beta})|
                  \ge c_\alpha e^{\alpha S}.
\]
One of the two centers \(w_0,w_0+2\pi i\)
therefore gives a nonzero witness of this size.
The physical shell \(S\le s\le2S\) lies in a fixed
disk about either center, and the doubled disk
has maximum \(Ce^{CS}\) by the preceding bound.
Jensen's formula counts \(O(S)\) zeros in the shell.
At Shannon use the entire lift
\[
 \mathcal G(w)=e^w(w-1)
       -e^{-e^w}\sum_{y\ge0}\frac{e^{yw}\log(y!q_y)}{y!}.
\]
The adjacent-sheet difference is \(2\pi i e^w\);
the uniform coefficient bound
\(|\log(y!q_y)|\le C(1+y\log(2+y))\) from
\eqref{eq:outputbounds} gives the same Jensen estimate.
For \(\beta\in\mathbb N,\ \beta\ge2\), use instead
the entire function \(P_b(z)-e^{z^\beta}\) in \(z\).
Its growth on disks is \(Ce^{C|z|^\beta}\)
(with a harmless constant near zero), and the fixed
left witness above applies. A disk of radius comparable
to \(1+S^\alpha\) about this witness counts \(O(1+S)\)
zeros. For the other orders sum the dyadic shells;
below intensity one all nonzero contacts lie in
a fixed compact positive interval, by the derivative
test, and the same fixed-disk monodromy argument
counts \(O(1)\) zeros. Add the possible occupied
zero endpoint. We have proved the uniform rank bound
\begin{equation}\label{eq:linearcount}
 \#\{i:s_i\le S\}\le C(1+S)
 \qquad(0\le S\le b).
\end{equation}
It concerns the actual occupied support, with the
same bound for positive physical contacts counted
with multiplicity.

\subsubsection{Rank-shift comparison of count weights}\label{app:rankshift}

For the secant weights of Section~\ref{sec:quadrature} define the explicit
reference weights
\[
 \bar\omega_y=r_{2\alpha,y}^{1-2\alpha}\tau_y,\quad
 \tau_y=\begin{cases}
 1,&\alpha<1\ \text{or}\ y<\lceil b\rceil,\\
 w_\alpha(F_y^0),&\alpha\ge1,\ y\ge\lceil b\rceil,
 \end{cases}
\quad
 F_y^0=(W_y(b)/r_{\alpha,y})^\alpha,
\]
where \(w_\alpha(F)=\Phi_\alpha(F)/(F-1)>0\)
is continued at one. Its integral formula is
\[
 w_\alpha(F)=\alpha^{-1}\int_0^1
                  (1+t(F-1))^{1/\alpha-2}\dd t.
\]
At \(\alpha=1\) this is \(\log F/(F-1)\).
We claim
\begin{equation}\label{eq:weightvariation}
 \sum_{y\ge0}|\Delta_y\log(\omega_y^*/\bar\omega_y)|\le C .
\end{equation}
Indeed \eqref{eq:depthanalytic}, the real-count identity
and Cauchy's formula on fixed disks give
\(|F(t)-1|+|\partial_tF(t)|\le Ce^{-c d(t)^{2/3}}\)
at sufficiently deep observations.
The derivative of \(\log F(t)\) is therefore integrable
there uniformly. In a fixed-width upper interval,
\eqref{eq:outputbounds} and the analytic disk bounds
give a common positive lower bound and bounded
derivative; the fixed lower interval has only
finitely many counts and common positive bounds.
This proves bounded log variation on the inward
count range. The log variation of the reference
ratio \(r_{\alpha,y}/r_{2\alpha,y}\) is finite
since their real-count logarithmic derivatives are
both \(-1/(2y)+O(y^{-2})\).

On the upper tail write \(F_y=F_y^0 H_y^0\), where
\[
 H_y^0=\int(W_y(s)/W_y(b))^\alpha\dd\mu_L(s).
\]
It is nonincreasing in \(y\), bounded below by the
endpoint mass and above by the local mass and
Gaussian rate bound. Thus \(\log H_y^0\) has bounded
variation. The sequence \(x_y=\log F_y^0\) is
nonincreasing, by the Stirling successive ratio
\((y+1)r_{\alpha,y+1}/r_{\alpha,y}=y+1/2+O(y^{-1})\).
Put \(G(x)=\log w_\alpha(e^x)\).
Its derivative is bounded and monotone: away from zero
\[
 G''(x)=\frac1{4\sinh^2(x/2)}
             -\frac{(1/\alpha-1)^2}
                  {4\sinh^2((1/\alpha-1)x/2)} ,
\]
with the second term replaced by \(1/x^2\) at Shannon.
The sign is constant because \(v/\sinh v\) is decreasing
for \(v>0\); the expression extends at zero.
Below order one \(G(x)\) has a finite limit as \(x\to-\infty\),
so monotonicity gives bounded tail variation directly.
At order one and above, write \(\eta_y=\log H_y^0\),
\(|\eta_y|\le M\). The difference of
\(G(x_y+\eta_y)-G(x_y)\) at consecutive counts is bounded by
\[
 \|G'\|_\infty|\Delta_y\eta_y|
   +\int_{-M}^M|G'(x_{y+1}+z)-G'(x_y+z)|\dd z.
\]
The sum of the second term is at most \(2M\operatorname{Var}(G')\).
The junction at \(b\) costs only a constant.
This proves \eqref{eq:weightvariation}; the ratio itself
is bounded above and below by anchoring it at zero.

This variation can be used in a rank-independent manner as follows.
For two complete ordered lists \(X,Y\) of equal length
let \(D_\omega(X,Y)\) denote their cross Gram determinant
and let \(\mathscr R_\omega(X,Y)\) be its normalization
by the square root of the two diagonal determinants.
The rank shift between two lists is at most \(h\) if
each prefix count differs by at most \(h\).
Suppose the log weight ratio \(g_y=\log(\omega_y/\bar\omega_y)\)
has variation \(\mathcal V=\sum|\Delta_y g_y|\).
Then for lists of rank shift at most \(h\),
\begin{equation}\label{eq:rankvariation}
 e^{-h\mathcal V}\mathscr R_{\bar\omega}(X,Y)
 \le\mathscr R_\omega(X,Y)
 \le e^{h\mathcal V}\mathscr R_{\bar\omega}(X,Y).
\end{equation}

We prove the claim for finite count cutoff and strictly
ordered positive inputs first. Removing positive
separable factors in \(f_y(s)=W_y(s)^\alpha\) gives
the exponential evaluation \(e^{\alpha(\log s)y}\).
By
\(e^{xy}=\sqrt{2\pi}e^{(x^2+y^2)/2}\phi(x-y)\),
Cauchy--Binet identifies the determinant summands
with the discrete midpoint law of a noncolliding
Brownian bridge (cf.\ \cite{karlinmcgregor,karlin}) from one ordered log-coordinate
list to the other over time two. Its midpoint lies
in the finite integer count set, with a common
product weight on its coordinates. The other
path coordinates have the usual continuous
killed Gaussian kernels. This is a finite sum of
ordinary bridge integrals, not conditioning an
undefined event of probability zero.
The killed determinant formula follows by the
reflection cancellation of paths at their first
collision.

For two pairs of endpoint lists whose corresponding
entries are ordered up to \(h\) ranks, condition
the lower array on its highest \(h\) paths and the
upper array on its lowest \(h\) paths.
On a finite dyadic time grid containing the midpoint,
the remaining matched paths have ordered endpoints.
Coordinatewise minimum and maximum preserve strict
ordering and the respective upper and lower obstacles.
Each Gaussian time-step kernel is TP2, so this
sorting increases the product of the two temporal
weights. The common midpoint weights cancel.
Thus the two conditional densities satisfy
\(q_-(x)q_+(z)\le q_-(x\wedge z)q_+(x\vee z)\).
The lattice four-functions inequality implies
stochastic order. It applies here by discretizing
continuous path variables on bounded boxes and
passing to Riemann limits and then enlarging the
boxes; the boundaries of the ordering chamber have
zero continuous measure. Averaging over unmatched
paths preserves the comparison. Refine the dyadic
grid: a difference of two Brownian paths crosses
immediately on an interior collision almost surely,
so the limiting ordered event is the no-collision
event. With fixed discrete midpoint set all passage
to the limit is by dominated convergence.
The expected number of midpoint counts at most
any integer \(j\) in either array differs by at most
\(h\), after applying the comparison in both
directions. The same proof at \(h=0\) gives
coordinatewise stochastic order whenever both
endpoint lists are coordinatewise ordered.

Interpolate the product midpoint weight by
\(e^{\theta g_y}\), \(0\le\theta\le1\).
The logarithmic derivative of the determinant
partition is \(\mathbb E_\theta\sum_i g_{Y_i}\).
Summation by parts writes this as
\(m g_0+\sum_j\Delta_jg_j
 (m-\mathbb E_\theta\#\{i:Y_i\le j\})\).
For pairs with each endpoint list of rank shift at
most \(h\), the difference is at most \(h\mathcal V\)
in absolute value. Integrate in \(\theta\).
Comparing the cross determinant to each diagonal
and averaging yields \eqref{eq:rankvariation}.
Count truncation can be removed by positive
Cauchy--Binet convergence for fixed rank.
Confluent jets are obtained by ordered positive
perturbations, with the within-site Vandermonde
factors canceling in the normalized ratio.
For complete zero slots take limits in the
normalized powered monomial coordinate, not
physical intensity derivatives. All limiting
diagonal and ordered cross determinants are
strictly positive by the consecutive-count
confluent Vandermonde minor.
This proves the comparison in the form used here.

\subsubsection{Super-Shannon comparison weights}\label{sec:proxy}

For the super-Shannon range, the
sharp-enough comparison uses curvature
instead of a pure Gaussian equivalence
at the upper wall. In the natural
exponential coordinate \(X=\alpha\log s\),
after removing separable row factors,
define the reference coefficients
\[
 A_y^\sharp=\frac{(2\alpha)^{1+2\alpha y}}
                    {\Gamma(1+2\alpha y)}
    \exp[(\alpha-1)\ind_{\{y>b\}}D(y\Vert b)] .
\]
The log ratio of the actual coefficients
to these has uniformly bounded
variation. To check the upper tail,
use \(x(y)=\log F_y^0
=-\alpha D(y\Vert b)+c_\alpha+O(1/y)\);
the differentiated Stirling formula
gives \((x+\alpha D)'=O(y^{-2})\).
Writing \(G(x)=\log w_\alpha(e^x)\)
as in Section~\ref{app:rankshift}
and \(r=1/\alpha-1<0\),
the function \(G(x)-rx\) has a
finite limit at \(x=-\infty\) and
monotone derivative sign \(G'(x)-r\le0\).
The sequence \(x(y)\) is nonincreasing
on the upper count tail. Hence its
contribution to the log variation
is uniformly bounded. The difference
between \(rx(y)\) and
\((\alpha-1)D(y\Vert b)\) has integrable
derivative \(O(y^{-2})\).
The inward part and the junction
are already bounded by
\eqref{eq:weightvariation}.
This proves the comparison.

\subsubsection{Relative linear count cutoff and quadratic displacement}\label{app:displacement}

We use a single relative cutoff argument for full, localized and sharp Gram comparisons. By positive Cauchy--Binet the relative determinant loss on truncation at \(Y\) is the probability that the largest midpoint count exceeds \(Y\). The rank-zero comparison moves both endpoint lists to their common maximum intensity \(S\), then takes the confluent limit. The resulting count ensemble has weight
\[
 \prod_{i<j}(y_j-y_i)^2\prod_i a_{y_i},\qquad
 a_y=\frac{(2\alpha)^{1+2\alpha y}S^{2\alpha y}}
                 {\Gamma(1+2\alpha y)}\tau_y .
\]
One may also use the pure coefficients, the proxy of Section~\ref{sec:proxy}, or the true coefficients (the bounded weight ratios do not change the estimates below).

Let the rank be \(m\). For each tuple with largest count \(K>Y\), replace \(K\) by a vacant \(j<K\) in a prescribed set of at least \(m\) integers. The ratio of weights is at most
\[
 \frac{a_K}{a_j}
 \left[\frac{K^{m-1}}{\lfloor(m-1)/2\rfloor!\,
                  \lceil(m-1)/2\rceil!}\right]^2 .
\]
Indeed every new integer distance is positive and at most two distances have the same magnitude. Each image tuple has at most \(m\) preimages for fixed \(K\). Thus an upper bound \(e^{-E(K)}\) on this ratio yields relative cutoff loss at most \(m\sum_{K>Y}e^{-E(K)}\).

For \(1\le S\le C_s b\) and \(m\le C_0 S\), take \(j\in[0,m-1]\).
Stirling gives \(a_j\ge e^{-CS}\) and \(a_K\le e^{-cK\log(K/S)}\) for \(K>C_2S\), with \(C_2\) large. In the outward modifier, \((\alpha-1)_+D(K\Vert b)\) is bounded by \((\alpha-1)_+D(K\Vert S)+O(S+K)\) (use \(D(K\Vert b)\le D(K\Vert S)\) if \(S\le b\)); the logarithmic secant prefactor contributes only \(O(\log(2+D(K\Vert b)))\). The Gamma rate therefore retains a strictly negative leading coefficient. On replacement indices the modifier has a positive lower bound. The logarithm of the squared factorial quotient is \(O(S[1+\log(K/S)])\), by Stirling and \(m\log_+(S/m)\le S/e\). Increasing \(C_1\) gives \(E(K)\ge c'K\log(K/S)\) for \(K>Y=\lceil C_1 S\rceil\). We obtain
\begin{equation}\label{eq:linear-cutoff}
 1-D_{\le Y}/D_{\rm full}\le Ce^{-c'S}.
\end{equation}
All constants are independent of node separation; positive ordered perturbations in the monomial coordinate give the confluent and zero-slot versions. This estimate applies also to the three determinants of a normalized ratio.

Next write the finite pure exponential Gram kernel as
\(\sum_{y=0}^Y A_y e^{(X+Z)y}\) and put
\(J(X,Z)=\log D(X,Z)\).
If \(V(y)=-\log A_y\) has discrete second
difference at least \(\kappa>0\), then for
\(Z\le Z'\le Z+\delta\mathbf1\),
\begin{equation}\label{eq:roundedscore}
 0\le \partial_{X_i}J(X,Z')-\partial_{X_i}J(X,Z)
                 \le \lceil\delta/\kappa\rceil .
\end{equation}
The score is the mean under the midpoint law of
\(S_i(X,\mathbf y)=\partial_{X_i}\log\det[e^{X_i y_j}]\).
The latter is increasing in each terminal coordinate:
on a killed Brownian bridge grid the initial score
difference is the difference of the conditional first
step means divided by the step length, nonnegative by
the same lattice comparison. Integrate along a
small ordered change in the initial coordinate,
pass to the killed-bridge limit and differentiate
the resulting smooth determinant inequalities.
Positive endpoint factors in the Gaussian identity
cancel in score differences.
The shift identity
\(S_i(X,\mathbf y+k\mathbf1)=S_i(X,\mathbf y)+k\)
is exact by row factorization.

For the uniform terminal shift by \(\delta\), the
midpoint law acquires factors \(A_y e^{\delta y}\)
on \([0,Y]\). Translating the old law by
\(k=\lceil\delta/\kappa\rceil\) gives factors
\(A_{y-k}\) on \([k,Y+k]\), with the same determinants
up to a constant independent of the count tuple.
On the common support the log ratio
\(V(y)-V(y-k)-\delta y\) is nondecreasing.
The min/max sorting proof applies with these
ordered supports and the monotone midpoint
weight ratio. Hence the translated law dominates
the tilted one, and by the score shift identity
the upper difference is at most \(k\).
The lower bound and sandwich for intermediate
\(Z'\) follow from score monotonicity.
This proves \eqref{eq:roundedscore} without treating
the rounded difference as a differential Hessian.

For ordered \(X\le Z\) put \(\Delta_i=Z_i-X_i\).
For any \(\delta>0\), use the layers \(X_j=\min(Z,X+j\delta\mathbf1)\), \(X_0=X\), and write \(n_j=\#\{\Delta_i>(j-1)\delta\}\).
The mixed increment of \(J\) over layers \(j,l\) is nonnegative and, by \eqref{eq:roundedscore} in either argument, is at most
\(\delta\lceil\delta/\kappa\rceil\min(n_j,n_l)\).
Since the \(n_j\) decrease, the sum of these minima equals
\(\sum_i\lceil\Delta_i/\delta\rceil^2\).
The full mixed rectangle is \(-2\log\mathscr R(X,Z)\); thus
\begin{equation}\label{eq:layer-displacement}
 -\log\mathscr R(X,Z)\le
 \frac{\lceil\delta/\kappa\rceil}{2\delta}
 \sum_i(\delta\lceil\Delta_i/\delta\rceil)^2 .
\end{equation}
This single bound yields both the coarse and sharp costs. If \(\kappa\ge c/b\), choosing \(\delta=1/b\) gives \(C(b\|\Delta\|^2+m/b)\).
For arbitrary lists use their coordinatewise minimum
and maximum; score monotonicity bounds the mixed
rectangle by twice the ordered one with those
endpoints, by integration along the two monotone
segments from the minimum. Thus
\[
 -\log\mathscr R(X,Z)\le C(b\|X-Z\|^2+m/b).
\]

For \(\alpha<1\) the pure coefficients have negative log curvature
\((2\alpha)^2\psi'(1+2\alpha y)\ge c/b\) on the linear cutoff. For \(\alpha>1\) use the proxy \(A_y^\sharp\): its first log derivative is continuous at \(b\), and its negative log second derivative is
\begin{equation}\label{eq:proxy-curvature}
 (2\alpha)^2\psi'(1+2\alpha y)
              -(\alpha-1)\ind_{\{y>b\}}/y .
\end{equation}
The bound \(\psi'(z)\ge1/z\) gives curvature at least \(c/b\) on a fixed linear cutoff, hence the same bound for discrete second differences. At Shannon use the reference modifier \(G(x(y))\), \(x(y)=\log(W_y(b)/r_{1,y})\), on \(y>b\), subtracting its value and tangent at \(b\) to join the zero modifier below \(b\). This changes the log variation by \(O(1)\) on the cutoff since \(x'(b)=O(b^{-2})\); \(G'\in[-1,0]\), \(G''\le0\) and \(x''(y)=-1/y+O(y^{-2})\) give negative log curvature at least \(c/b\).
Use \eqref{eq:rankvariation} and the relative cutoff
to transfer the estimate back to true weights.
Returning to the intensity coordinates,
\(X_i=\alpha\log s_i,\ Z_i=\alpha\log t_i\),
we have proved for fixed rank shift \(h\)
\begin{equation}\label{eq:logdisplacement}
 -\log\mathscr R(s,t)\le
 C\left(1+h+b\sum_i|\log s_i-\log t_i|^2\right).
\end{equation}
An aligned common zero cluster is allowed: approximate
its slots by identical positive ordered lists, so
their matched log displacements are identically
zero, then pass to the normalized confluent limit.

\subsubsection{Common-prefix comparison and gap accounting}\label{app:prefix}

A useful consequence of the score monotonicity
is that for ordered lists \(R,U,T\) with \(U\le T\),
writing \(V=\min(R,U)\) componentwise gives
\[
 \frac{\mathscr R(R,T)}{\mathscr R(R,U)}
 \ge\frac{\mathscr R(V,T)}{\mathscr R(V,U)}
 \ge\mathscr R(V,T).
\]
Integrate the monotone second-endpoint score along
\(U+\theta(T-U)\) and cancel the common diagonal
normalization; the last inequality is Gram
Cauchy--Schwarz. Confluence and aligned zero slots
pass by the same normalized limits.

For repeated use, let \(V\le T\) be equal-length sorted lists drawn from physical nodes and finitely many test or artificial sites. Suppose \(0\le F_V-F_T\le H\) for their cumulative slot counts, with the difference zero outside a specified tail. Apart from at most \(K\) exceptional sites, both lists contain the same complete double slots of the underlying nodes. Here \(H,K\) are fixed. Each physical gap is crossed by at most \(H\) matched intervals, because the number crossing an interior cut equals \(F_V-F_T\). A matched interval cannot contain more than \(H-1\) strictly intermediate common sites: if \(V_i<c<T_i\) at a common double site \(c\), then \(F_V(c)\ge i+2\) and \(F_T(c)\le i-1\); successive such sites only increase the required discrepancy before \(T_i\). Therefore every interval spans at most \(H+K+1\) physical gaps, counting also the finite exterior offsets. Cauchy--Schwarz after any increasing coordinate change bounds the squared matched displacement by \(H(H+K+1)\) times the corresponding sum of squared gaps in the tail. Equal prefix deletion preserves the counts and cannot increase the sum. In particular, for the upper tail starting at square-root depth coordinate \(d\gg1\), the log-intensity displacement is bounded by
\begin{equation}\label{eq:log-gap-crossings}
 \sum_i|\log V_i-\log T_i|^2
 \le C_{H,K}\left[\sum_{u_j\ge d} \frac{(u_{j+1}-u_j)^2}{u_j^2}+L^{-2}\right]
 \le C_{H,K}d^{-4/3}.
\end{equation}
The last inequality integrates the partial gap-square bound \eqref{eq:gapbudget} against \(u^{-2}\): the integral below \(L/2\) is bounded by \(C\int_d^\infty u^{-7/3}\dd u\), and above \(L/2\) by \(CL^{-4/3}\).
Aligned common zeros contribute zero displacement and are interpreted by identical perturbation.

When \(H=2\), no matched interval can strictly cross even one common double site: its earlier entry together with the two common slots would give prefix discrepancy at least three immediately after that site. Consequently, except for at most \(2K\) matched intervals crossing exceptional sites, each displacement lies within a single physical gap. In the physical square-root coordinate the exceptional squared cost is \(O_{K}(1)\) by the uniform gap bound and bounded exterior offsets. Thus on either tail, in the unit-variance coordinate,
\begin{equation}\label{eq:sharp-crossings}
 \|v(V)-v(T)\|^2\le 2\sum_{\text{gaps in the tail}}g_j^2+O_K(1).
\end{equation}
The same statements hold with the order of the lists and the direction of the tail reversed.

\subsection{Source signs and exterior projection certificates}\label{app:witness}

Use the intensity coordinate \(s\), the normalized monomial
coordinate \(z=(\alpha s)^\alpha\), and the functions
\[
 p_y(z)=\frac{z^y}{\alpha^{\alpha y}(y!)^\alpha},
 \qquad
 F(z)=e^{\alpha s}R_L(2\sqrt s)=g_\alpha(z)+\sum_{y\ge0}c_yp_y(z).
\]
Here \(c_y\) is as in Section~\ref{sec:quadrature}; at Shannon \(z=s\).
All count series and every fixed positive-intensity derivative
converge normally on compact subsets by the endpoint bound
\eqref{eq:outputbounds} and the factorial denominators.
Removing \(e^{-\alpha s}\) from a complete jet block and
changing to the increasing \(z\)-coordinate leaves the feature
span unchanged, up to an invertible triangular transformation.
Write \(\mathcal L_t\) for the exterior interpolation residual
functional in these normalized features. If the ordinary
retained feature span is indexed by \(C\), then
\begin{equation}\label{eq:projectioncs}
 \left|\mathcal L_t\sum_{y\le Y}\gamma_y p_y\right|
 \le e^{\alpha t}P_{C,Y}(t)
             \left(\sum_{y\le Y}|\gamma_y|^2/\omega_y^*\right)^{1/2}.
\end{equation}
This is Cauchy--Schwarz against the orthogonal residual of
the query feature vector.

\subsubsection{Sign systems and a rank allowance}\label{app:signsystem}

The normalized source is
\[
 g_\alpha(z)=\frac{\alpha E_\alpha(z)-e^{z^{1/\alpha}}}{\alpha-1}.
\]
For \(1/2\le\alpha\le2,\ \alpha\ne1\), Simon's complete
monotonicity theorem \cite{simonml} (extending Pollard's classical result \cite{pollard}) gives \(g_\alpha\) as the
Laplace transform of a positive measure on \([0,\infty)\).
Its mass is \(g_\alpha(0)=1\); it is nonconstant by the
small-\(z\) expansion. At Shannon the corresponding expression
is
\[
 g_1(z)=1-ze^z\int_z^\infty e^{-v}\frac{\dd v}{v}
       =\int_0^\infty e^{-zv}(1+v)^{-2}\dd v ,
\]
by integration by parts. Thus all the alternating derivatives
of \(g_\alpha\) on \(z>0\) are strictly positive in this strip.
The same is true of \((1-g_\alpha(z))/z\), by writing
\((1-e^{-zv})/z=\int_0^v e^{-zu}\dd u\).
We use complete monotonicity only on this order interval.

The evaluation determinants of the ordered system consisting
of negative exponentials \(e^{-v_j z}\), with \(v_j\) in
strictly decreasing positive order, followed by increasing
nonnegative integer monomials, are strictly positive on
ordered positive evaluation nodes, including consecutive
confluent slots. Indeed all its leading Wronskians are positive.
For a Wronskian with \(k\) exponentials and \(m\) monomials,
replace the derivative rows of orders \(k,\ldots,k+m-1\)
by the derivatives of orders \(0,\ldots,m-1\) of
\(\prod_{j=1}^k(\partial_z+v_j)\) applied to the functions.
These row operations are monic and triangular. The exponential
block below its first \(k\) rows is zero. The monomial block
is a polynomial Wronskian with nonnegative Cauchy--Binet
coefficients, because each \(\partial_z+v_j\) has a totally
nonnegative bidiagonal coefficient matrix on powers.
The original degrees give a strictly positive term.
The exponential and monomial Wronskians themselves have
positive Vandermonde factors. Positive initial Wronskians
imply the required extended Chebyshev property by dividing
by the first function, differentiating, and applying Rolle's
theorem with multiplicity inductively. The determinant sign
then follows by coalescing the nodes. The same proof allows
a strictly completely monotone function as a single first
column: expanding the Wronskian along it, the cofactor signs
cancel its alternating derivative signs, and the monomial
minors are nonnegative Pascal minors (with a positive
Vandermonde minor when the last derivative is deleted).
It also works locally if alternating derivatives of just
the finite required orders are available.

A useful consequence is a multiplicity version of the
Descartes bound. If a normally convergent combination of
these columns has \(d\) sign changes in its ordered coefficient
list, it has at most \(d\) positive zeros with multiplicity.
Otherwise take \(d+1\) zero slots and use as determinant
pivots the first column of each new sign run. Sorting the
last query column through these pivots gives exactly its
coefficient sign, up to one common sign. The pivots themselves
give zero, but at least one other term in the first run is
strictly positive after the common sign is fixed. Normal
convergence allows the expansion along the last column.
This proves the contradiction without passing multiplicities
through a truncation limit. The argument also applies if a
finite signed Laplace density precedes the monomials and has
\(k\) sign changes: use negative exponential pivots at its
change rates, and at most \(V+1\) monomial pivots, where \(V\)
is the monomial coefficient variation. The density contributes
a strictly positive integral over a sign interval away from
the pivots. The bound is then \(k+V+1\).
All rows in this use are strictly positive, so every finite
derivative of the integrand is absolutely integrable.

\begin{proof}[Proof of Theorem~\ref{thm:contactclassification}]
The positive reference construction supplies a measure \(\rho\) in log-powered intensity realizing \(H_y=((y!)r_{\alpha,y})^\alpha\). It has unbounded support above: in the compensated-jump construction of Lemma~\ref{lem:positive}, the deterministic drift from jumps larger than \(\delta\) tends to infinity as \(\delta\downarrow0\); the event of no such jumps has positive probability, independently of the compensated smaller jumps whose variance tends to zero. Rescaling the log variable by \(\alpha\) gives the claimed property for \(\rho\).

If the actual free optimizer has \(m\) positive-intensity nodes, its positive-part moment function is \(h(y)=\sum_{i=1}^m c_i e^{t_i y}\), \(c_i>0,\ t_i=\alpha\log s_i\). The difference \(h(y)-\int e^{yt}\dd\rho(t)\) has at most \(2m\) distinct zeros on \(y\ge0\). Otherwise choose \(2m+1\) distinct zeros \(y_j\), and a nonzero linear combination \(L(t)=\sum_j l_j e^{y_jt}\) with double zeros at every \(t_i\). The exponential Chebyshev property (divide by the smallest exponential and apply Rolle inductively) gives at most \(2m\) zeros with multiplicity. Thus, changing sign if needed, \(L>0\) off those nodes. But the selected moment equalities imply \(0=\sum_i c_iL(t_i)-\int L\dd\rho<0\), a contradiction. In particular the integer moment differences have at most \(2m\) strict sign changes. The ratio \(h(y)/H(y)\) tends to zero by unboundedness of the reference support above. If a zero atom is present the same conclusions hold on integer counts \(y\ge1\), using only the positive nodes.

Write \(z=(\alpha s)^\alpha\) off Shannon and \(z=s\) at Shannon. The exact row, after multiplication by the positive factor \(e^{\alpha s}\), is \(g_\alpha(z)+\sum_y a_yz^y\), where off Shannon
\[
 a_y=\frac{\alpha}{\Gamma(1+\alpha y)}
              \frac{(q_y/r_{\alpha,y})^{1-\alpha}-1}{\alpha-1},
\]
and at Shannon \(a_y=\log(r_{1,y}/q_y)/y!\).
In both cases \(\operatorname{sgn} a_y=\operatorname{sgn}(H_y-h_y)\), including the zero-count moment of the full free optimizer. In particular the coefficients are eventually positive. If all \(N=m\) atoms are positive, the monomial variation is at most \(2N\). The initial CM source is positive, so the full variation is even and at most \(2N\). The multiplicity Descartes bound proved above applies without loss at Shannon. If a zero atom is present, the equation \(R(0)=0\) gives \(a_0=-1\); divide the row by \(z\) to obtain
\[
 -\frac{1-g_\alpha(z)}{z}+\sum_{y\ge1}a_yz^{y-1}.
\]
Its first column is strictly CM with negative coefficient. The remaining variation is at most \(2(N-1)\); hence the total is at most \(2N-1\). This bounds the positive-intensity zero multiplicities in either case.

For positive endpoints the occupied nodes use at least \(2N-2\) zeros, and with a zero endpoint they use at least \(2N-3\) positive zeros. Exactly two spare units remain in either budget. Every additional interior maximum or flattening of an occupied quadratic contact consumes at least two; a nonquadratic dormant maximum consumes at least four. This proves the classification. Endpoint slopes and uniform isolation at zero, including when the order varies across Shannon, follow from the tilted-moment derivative in the local birth argument.

Weak continuity and local derivative convergence of optimal rows now exclude all additional occupied sites except in the exceptional neighborhood. Old nodes retain positive mass there by weak convergence. Strict quadratic curvature permits at most one occupied site in each ordinary or dormant neighborhood; strict negative fourth derivative in a quartic neighborhood permits at most two interior maxima by Rolle applied to the first derivative. Endpoint isolation persists by the same moment bounds. This gives the asserted local count alternatives.
\end{proof}

For the present coefficients the sign is that of \(1-F_y\),
where \(F_y=q_y^\alpha/r_{\alpha,y}^\alpha\).
Let \(T_y\) be the tilted reference intensity ratio,
\[
 T_y=\left(\frac{((y+1)!r_{\alpha,y+1})^\alpha}
                      {(y!r_{\alpha,y})^\alpha}\right)^{1/\alpha}.
\]
It is strictly increasing by log-convexity of the positive
reference moments (strict because the reference is not a
point mass). Stirling gives \(T_y=y+1/2+O((1+y)^{-1})\)
for every fixed \(\alpha>0\). The exact relation
\(F_{y+1}/F_y=(\theta_y/T_y)^\alpha\), with
\(a\le\theta_y\le b\), makes \(F_y\) nondecreasing on
the initial block \(T_y\le a\) and nonincreasing on the
final block \(T_y\ge b\). Only \(b+O(1)\) intervening
edges are possible, so the sign variation of \(1-F_y\)
is at most \(b+O(1)\), including the two monotone tails.
The row's positive zeros have multiplicity at least
\(2N-3\), by the occupied interior pairs and upper value.
For a CM source, the preceding determinant argument
therefore gives \(2N\le b+O(1)\). For a signed source
with a fixed finite number of sign changes the mixed
argument gives the identical bound. In particular the
short cutoff \(\lceil b+b^{2/3}\rceil\) includes all
ordinary retained slots at large \(b\) in these cases.
This bound is not obtained from the matching count theorem.

\subsubsection{Middle-order positive quadrature}

For \(1/2\le\alpha\le2\), the source is completely monotone by the preceding sign-system argument. Use the two-anchor lists and determinant \(D(t)\) defined in Section~\ref{sec:quadrature}.
By the Cauchy--Binet formula and positivity of ordered monomial minors, one has \(D\ge0\), since sorting the appended column crosses complete pairs only. Furthermore, moving the source column to the front incurs even parity while each far-count column carries the largest monomial index; consequently, the stationarity conditions imply the exact positive quadrature
\begin{equation}\label{eq:quad}
 M_iD(s_i)+M_jD(s_j)\ge\int D(t)\dd\nu_\alpha(t).
\end{equation}

\subsubsection{Root removal and the middle-order exterior witness}

In the residual numerator expand by Cauchy--Binet over
the retained ordinary counts. After normalization the
row determinants have \(m=|C|\) monomials and one last
column. Suppose that last column is \((z-c)H(z)\), where
\(c\) is a retained row with a value slot. Factor the
lowest monomial \(z^{k_1}\) out of every complete row
block. Subtract from each other monomial its value at
\(c\) times the constant column. Expand along the value
row at \(c\), then divide every remaining column function
by \(z-c\) on the remaining complete blocks. At \(c\)
the derivative slots become the consecutive lower-order
slots by the product rule, with positive integer factors.
If \(c\) is row \(j\), the expansion sign
\((-1)^{j+1}\) cancels the sign \((-1)^{j-1}\) of all
removed row factors below \(c\). The resulting ordinary
polynomial columns have coefficients from
\[
 \frac{z^k-c^k}{z-c}=\sum_{\ell=0}^{k-1}c^{k-1-\ell}z^\ell.
\]
Their coefficient matrix, after positive scalings,
is \(\ind_{\{\ell<k\}}\) and is totally nonnegative
by consecutive-column subtraction. Expand again by
Cauchy--Binet. The source becomes \(z^{-k_1}H(z)\).
Iterating this calculation for prescribed roots, including
a repeated root at a complete pair, shows that after
removing \(r\) roots a locally CM source times the
remaining positive inverse power has residual sign
\((-1)^{m-r}\). Only the derivatives required by
the finite Wronskian are used. At a zero pair take
the positive confluent limit of the removed root:
\(zg_\alpha'(z)\to0\) as \(z\downarrow0\) for a finite
Laplace measure by dominated convergence, so the multiplied
source has the correct first normalized jet.

For \(1/2\le\alpha\le2\) choose an interior retained node
\(c\) among the last three interior nodes (at most two
are omitted anchors), and \(B=b+3L\). Define
\[
 P(z)=(z-z_a)(z-z_c)(z-z_b)(z_B-z).
\]
The gap bound implies \(b-c=O(\sqrt b)\); on the exterior
window \(2\le 2\sqrt t-L\le3\), all three upper-root
distances have magnitude at least \(c_\alpha b^{\alpha-1/2}\),
and the lower one at least \(c_\alpha b^\alpha\).
Thus \(P(z_t)\ge b^{-C}\) (in fact it is bounded below
by a positive constant here).
The product \(PF\) vanishes at all retained value and
derivative slots, including the artificial endpoint
derivatives because \(P\) and the row vanish at the
endpoint. At zero use the normalized monomial jets.
By the three-root calculation, \(Pg_\alpha\) has
nonpositive residual: the remaining function is a
positive inverse power times \((z_B-z)g_\alpha(z)\),
locally CM below \(z_B\), and \(m-3\) is odd.
This includes \(\alpha=2\) without requiring
\(g_\alpha'(0)\) to be finite.

Multiplication of the row by any polynomial
\(P=\sum_{\ell=0}^D P_\ell z^\ell\) gives the exact shifted
count coefficients
\begin{equation}\label{eq:polyshift}
 \gamma_y=\sum_{\ell\le\min(D,y)}
      P_\ell\alpha^{\alpha\ell}((y)_\ell)^\alpha c_{y-\ell}.
\end{equation}
Here \((y)_\ell\) denotes the falling factorial.
For \(\alpha<1\), all \(c_y\) and the secant weights and
their inverses have polynomial bounds, by bounded \(F_y\).
For \(y\ge C_1b\) and the finitely many shifted indices,
the upper-tail bound gives \(F_{y-\ell}\le e^{-cy}\)
after choosing \(C_1\) large. Thus \(c_{y-\ell}\)
is positive, comparable to \(r_{\alpha,y-\ell}^{1-\alpha}\),
with bounded fixed-shift ratios. At Shannon use
\(c_y=\log(r_{1,y}/q_y)>0\), comparable on this tail to
\(y\log(y/b)\) with fixed-shift ratios bounded; on
the linear cutoff \(|c_y|\le b^C\).
The negative leading coefficient of \(P\) dominates
in \eqref{eq:polyshift} beyond \(Y=\lceil C_1b\rceil\):
the ratio of each smaller shift to the leading magnitude
is at most \(C(b/y)^{\alpha(D-\ell)}\).
Therefore \(\gamma_y<0\) beyond the cutoff, and
\(\sum_{y\le Y}\gamma_y^2/\omega_y^*\le b^C\).

For \(\alpha>1\) we prove a common polynomial-shift estimate for all subsequent witnesses of degree \(D\le4\) with negative leading coefficient and roots at either bounded intensities or \(b+O(\sqrt b)\). Use
\[
 c_y=\frac{W_y(b)^{1-\alpha}}{\alpha-1}D_b(y),\quad
 D_b(x)=(H_x^0)^{(1-\alpha)/\alpha}
                   -(W_x(b)/r_\alpha(x))^{\alpha-1}.
\]
For \(x-b\ge K\sqrt b-D-1\) with sufficiently large fixed \(K\), the endpoint mass and local mass bound give \(c\le D_b(x)\le C\) and
\[
 |D_b^{(j)}(x)|\le C_j(x-b)^{-j},\qquad 1\le j\le D .
\]
For the first term, differentiate the moment integral defining \(H_x^0\); each derivative introduces \(\alpha\log(s/b)\). Factor out \(\exp[-\alpha(x-b)\log(b/s)]\), and use \(v^je^{-cv}\le C_j\) and the bound on \(H_b^0\). The bounded inverse powers obey the same derivative estimates. For the subtracted term, on \(b<x<2b\) the Poisson rate supplies \(Ce^{-c(x-b)^2/b}\), the first log derivative is \(O((1+x-b)/b)\), and higher log derivatives are \(O(b^{1-j})\) by differentiated Stirling. On \(x\ge2b\) the rate is at least \(cx\), with log derivative \(O(1+\log(x/b))\) and higher ones \(O(x^{1-j})\). Multiplying the derivatives by \((x-b)^j\) leaves bounded polynomial factors times the respective decaying exponential, and the subtracted term is uniformly small for large \(K\).

Set \(z_*=\alpha^\alpha b^{\alpha-1}\) and \(\widehat P(X)=P(z_*X)/z_*^D\). The identity
\[
 ((y)_\ell)^\alpha W_{y-\ell}(b)^{1-\alpha}/W_y(b)^{1-\alpha}
 =b^{(\alpha-1)\ell}(y)_\ell
\]
reduces the sign of \eqref{eq:polyshift} to that of the falling-factorial transform of \(\widehat P\) with factors \(D_b(y-\ell)\). Write \(\Delta=y-b>K\sqrt b\). The rescaled roots are bounded or \(b+O(\sqrt b)\); hence \(\widehat P(y)<0\) and \(|\widehat P^{(j)}(y-\ell)|\le C|\widehat P(y)|\Delta^{-j}\) for fixed \(0\le j,\ell\le D\). On polynomials of degree at most four the transform \(\mathfrak F:X^\ell\mapsto(X)_\ell\) is
\[
 \mathfrak F P=P-\tfrac12 XP''+\tfrac13 XP'''
                  +(X^2/8-X/4)P''''.
\]
It changes \(\widehat P(y)\) by relative \(O(y/\Delta^2+(y/\Delta^2)^2)\). Expanding \(D_b(y-\ell)=(1-\nabla)^\ell D_b(y)\), the coefficient of \((-1)^j\nabla^jD_b(y)\) is \((y)_j\mathfrak F(\widehat P^{(j)})(y-j)/j!\), by the falling-factorial product identity. For \(j\ge1\) its product with the difference costs at most \(C|\widehat P(y)|(y/\Delta^2)^j\), since the displayed transform also bounds the derivatives. As \(y/\Delta^2\le K^{-2}+(K\sqrt b)^{-1}\), choosing \(K\) large gives strict negativity of all shifted tail coefficients beyond \(Y_*=\lceil b+K\sqrt b\rceil\). On \(y\le Y_*\), the endpoint likelihood and \eqref{eq:outputbounds} bound the reference-normalized output below by a positive constant depending on \(K\); all fixed shifts, coefficients and reciprocal weights are polynomially bounded. Thus
\begin{equation}\label{eq:short-polyshift}
 \gamma_y<0\quad(y>Y_*),\qquad
 \sum_{y\le Y_*}\gamma_y^2/\omega_y^*\le b^C .
\end{equation}
This proof also applies after a fixed low-count shift, provided the shifted terms are present on the tail; the finite sum then begins at the shifted index. The cutoff contains the retained rank on the CM strip by the sign-variation allowance. Later applications check the same rank requirement.

Every far-count monomial has positive exterior residual by
the ordered Cauchy--Binet minor (its index exceeds all retained
counts). The exterior height proved in Section~\ref{app:gram}
gives \(\mathcal L_t(PF)=P(z_t)F(z_t)\ge b^{-C}e^{\alpha t}\).
The source and negative count tail only reduce the residual.
Apply \eqref{eq:projectioncs} to the remaining finite part.
For all orders on the CM strip, the finite norm is polynomial, so
\begin{equation}\label{eq:upperwitness}
 P_{C,Y}(t)\ge b^{-C}.
\end{equation}
For \(\alpha>1\), enlarge the short cutoff \(Y_*\) to the linear cutoff, using that adding feature coordinates increases the projection residual.

\subsubsection{The two-anchor residual bound}

For the two-anchor lists of Section~\ref{sec:quadrature}, take
\(U=\mathcal C(s_i)\) or \(\mathcal C(s_j)\),
\(T=\mathcal C(t)\) at an upper exterior test site,
and \(R=\mathcal R\).
Then \(V=\min(R,U)\) agrees with \(T\) below the
smaller anchor. Indeed below that anchor the column
lists have two extra lower endpoint slots but
otherwise the same occupied pairs as the row list.
The row-minus-exterior-column prefix count is \(-2\) before the first anchor, rises by two at each omitted pair, and is at most two until the upper endpoint and query cancel it. The anchor-query-minus-exterior-query count is zero or one. Since the minimum takes the maximum of the cumulative counts, \(0\le F_V-F_T\le2\), with equality to zero below the first anchor. Only the two anchors and endpoint/query slots are exceptional. Equations \eqref{eq:log-gap-crossings} and \eqref{eq:logdisplacement} therefore apply.
Thus for both anchors,
\[
 \mathscr R(R,\mathcal C(t))\ge
 e^{-C L^2 d^{-4/3}}\mathscr R(R,\mathcal C(s_i)).
\]
The same estimate holds with \(j\) in place of \(i\).
Restrict the positive quadrature to \(L+2\le2\sqrt t\le L+3\), of uniformly positive reference mass. Equation~\eqref{eq:anchor-cancellation} gives the good-anchor residual at log cost \(CL^2d^{-4/3}\) if the exterior witness costs at most \(Cb^{1/3}\) (since \(d\le L\)). For the subsequent Jensen covering, the windows have radius \(Ld^{-2/3}\le d/8\) for \(d\ge DL^{3/5}\) and sufficiently large fixed \(D\).

\subsubsection{Finite signed source representations}

For \(2<\alpha<3\) put \(\beta=1/\alpha\). The inverse
Laplace representation of \(E_\alpha(z)\) has integrand
\(e^p p^{\alpha-1}/(p^\alpha-z)\), with the principal
power. This follows by termwise Laplace transformation
in the time variable of \(E_\alpha(zt^\alpha)\) for
a sufficiently large positive real transform parameter.
Closing the inversion contour about the negative real
cut picks up the simple poles of \(p^\alpha=z\).
For \(z>0\), the cut contribution has denominator
\(r^{2\alpha}-2zr^\alpha\cos(\pi\alpha)+z^2\);
its coefficient in \(\alpha E_\alpha(z)\) is
\(-\alpha z\sin(\pi\alpha)/\pi\).
The small circle vanishes since \(\alpha>0\),
and the distant contour estimates follow from \(e^p\)
and the \(O(1/p)\) bound on the integrand (subtract
\(1/p\) to justify absolute vertical inversion).
Rescaling the cut variable gives
\[
 g_\alpha(z)=\frac{e^{-a_+z^\beta}+e^{-a_-z^\beta}}{\alpha-1}
                    -\int_0^\infty e^{-r z^\beta}w(r)\dd r ,
 \quad a_\pm=-e^{\pm 2\pi i\beta},
\]
\[
 w(r)=\frac{\alpha\sin(\pi\alpha)}{\pi(\alpha-1)}
       \frac{r^{\alpha-1}}{1-2r^\alpha\cos(\pi\alpha)+r^{2\alpha}}>0.
\]
This weight has finite second moment.
Since \(|\arg a_\pm|+\beta\pi/2<\pi/2\),
the inverse Fourier densities
\(f_a(v)=(2\pi)^{-1}\int e^{itv-a(it)^\beta}\dd t\)
are smooth and vanish for \(v\le0\): shift to
\(\Re p=c>0\) in the inversion integral and bound it
by \(Ce^{cv-c'c^\beta}\), then let \(c\to\infty\).
For \(v>0\) deform to fixed rays
\(\arg p=\pm\vartheta\), with
\(\pi/2<\vartheta\) and
\(|\arg a|+\beta\vartheta<\pi/2\).
The contour is directed from the lower ray to the upper.
The substitution \(p=q/v\) and the Hankel formula
\(1/\Gamma(\zeta)=(2\pi i)^{-1}\int e^q q^{-\zeta}\dd q\)
give
\[
 f_a(v)=\frac{\beta a}{\Gamma(1-\beta)}v^{-1-\beta}
                         +O(v^{-1-2\beta}).
\]
Indeed the constant term integrates to zero and the
linear fractional term is \(-a/\Gamma(-\beta)\);
the absolute remainder is dominated by
\(C|a|^2|q|^{2\beta}v^{-2\beta}e^{\Re q}\).
The density is integrable and real analytic on \(v>0\)
by the same ray representation. Fourier inversion on
the shifted line verifies its Laplace transform.

For positive real \(r\), \(f_r\) is the positive
stable-subordinator density: the transform follows from
the positive jump measure
\(\beta v^{-1-\beta}\dd v/\Gamma(1-\beta)\)
by truncating the Poisson sum, since its small jumps
have finite first moment. Fourier inversion and
scaling give \(f_r(v)=v^{-1}f_{r/v^\beta}(1)\).
The preceding tail estimate holds with remainder
\(O(r^2v^{-1-2\beta})\), uniformly in \(r>0\),
by the integral Taylor remainder on the fixed rays.
The positive mixture \(H_B=\int w(r)f_r\dd r\)
is analytic on the positive half-axis, as seen from
\[
 H_B(v)=c_\alpha\int_0^\infty
 \frac{t^{\alpha-1}f_t(1)}
      {1-2vt^\alpha\cos(\pi\alpha)+v^2t^{2\alpha}}\dd t .
\]
Here \(c_\alpha=\alpha\sin(\pi\alpha)/(\pi(\alpha-1))\).
All required moments follow from
\(\int t^{q-1}f_t(1)\dd t=\Gamma(q)/\Gamma(\beta q)\),
by taking the Laplace transform in \(v\) and using
scaling and Tonelli. The denominator is uniformly
comparable to \((1+vt^\alpha)^2\), also in a small
complex sector around the positive real ray.
In particular \(H_B(0)=c_\alpha\Gamma(\alpha)>0\).
Consequently
\[
 H(v)=(f_{a_+}(v)+f_{a_-}(v))/(\alpha-1)-H_B(v)
\]
is a real finite signed density for \(g_\alpha\), analytic
on \(v>0\), strictly negative at zero. Its leading tail
coefficient is \(\beta/((\alpha-1)\Gamma(1-\beta))>0\):
compare the coefficient of \(z^\beta\) in the transform
at zero with the exact series for \(g_\alpha\), and use
the first \(r\)-moment of \(w\) in the tail formula.
Thus \(H\) has finitely many sign changes, an odd number
\(k\); all its zeros are in a compact interior interval
and analyticity excludes an accumulation there.

For \(1/3<\alpha<1/2\), \(\beta=1/\alpha\in(2,3)\),
the signed density is instead
\begin{equation}\label{eq:smallordersource}
 H(v)=\frac1{2\pi i(1-\alpha)}
                 \int_{\Gamma_\vartheta}e^{vp+p^\beta}\dd p ,
 \quad \pi/2<\vartheta<3\pi/(2\beta),\quad v>0.
\end{equation}
We verify this inversion. In the Mittag--Leffler
inverse integral deform the \(p\)-contour to fixed
angles \(\pm\phi\), \(\pi/2<\phi<\pi\). The only
possible pole is \(p=z^\beta\), present for
\(|\arg z|<\alpha\phi\). On angular regions separated
from the two image rays, the denominator is bounded
below by \(c(|p|^\alpha+|z|)\). Two choices of
\(\phi\) cover the right half-plane with uniform
separation. If the pole is excluded there, the
extra exponential \(e^{z^\beta}\) decays
stretched-exponentially, since
\(\phi\le|\beta\arg z|\le\beta\pi/2<3\pi/2\).
Expand the denominator through its first term:
\[
 g_\alpha(z)=A_\alpha/z+O(|z|^{-2}),\quad
 A_\alpha=\frac{\alpha}{(1-\alpha)\Gamma(1-\alpha)}
 \qquad(\Re z\ge0).
\]
The coefficient is the reciprocal-Gamma Hankel integral;
the remainder is bounded on the rays by
\(C|z|^{-2}e^{\Re p}|p|^{2\alpha-1}\).
On the left half-plane a single \(\phi\) suffices
because \(\alpha\phi<\pi/2\), and
\(E_\alpha(z)=O(|z|^{-1})\) there.
The inverse of \(g_\alpha(z)-A_\alpha/(1+z)\)
on the imaginary axis is absolutely convergent and
supported on \(v\ge0\), by shifting its contour to
the right for \(v<0\); the subtracted rational term
has inverse \(A_\alpha e^{-v}\) on \(v\ge0\).
For \(v>0\) the inverse of the entire \(E_\alpha(z)\)
on the axis is zero by closing to the left: the arc
integral is \(O(\int_0^\pi e^{-vR\sin\theta}\dd\theta)=o(1)\).
Hence the inverse at positive \(v\) is that of
\(e^{z^\beta}/(1-\alpha)\), whose Fourier transform
on the imaginary axis is integrable with every
polynomial multiple. Deforming to the displayed rays
gives \eqref{eq:smallordersource}.
That representation is entire in \(v\).
The Gamma integral at \(v=0\) gives
\(H(0)=A_\alpha>0\). For every fixed \(j\) and bounded
complex shift \(\zeta\), the substitution \(p=q/v\)
and Hankel expansion give
\begin{equation}\label{eq:smallordertail}
 H^{(j)}(v+\zeta)=
 \frac{(v+\zeta)^{-1-\beta-j}}
      {(1-\alpha)\Gamma(-\beta-j)}
 +O(v^{-1-2\beta-j}).
\end{equation}
The constant term vanishes at its Gamma pole; the
linear fractional term gives the displayed coefficient.
The remainder is absolutely integrable on the rays
with a uniform exponential envelope. In particular
\(H\) is integrable and eventually negative, since
\(\Gamma(-\beta)<0\). Fourier uniqueness on each
shifted vertical line now proves the Laplace identity
\(g_\alpha(z)=\int_0^\infty e^{-zv}H(v)\dd v\)
for \(z>0\) and by continuity at zero. Analyticity
and the strict end signs again give a fixed finite
odd number \(k\) of sign changes.

\subsubsection{Positive quadrature with auxiliary columns}

In either signed interval let \(v_1>\cdots>v_k>0\)
be the sign-change rates of \(H\) and let
\(q=(k+5)/2\). Choose any \(q\) interior anchors.
The complete retained ordinary pair list \(C\) omits
these anchors but contains both endpoint pairs.
Let \(R\) contain all interior contact pairs and the
upper value. Its size is \(|C|+k+2\). Add to the
ordinary Gram columns the \(k\) negative-exponential
columns \(e^{-\alpha s-v_jz_s}\) and the source column
\(e^{-\alpha s}g_\alpha(z_s)\) with positive sign
below half order, negative sign above two.
The determinant \(D(t)\) of this square system with
the appended ordinary query is nonnegative: expand
the source as its signed Laplace integral. Sorting
its additional rate \(v\) among the fixed ones
costs \((-1)^{\#\{j:v_j<v\}}\), which exactly
cancels the density sign with the chosen orientation.
Each sorted mixed exponential--monomial row minor
is strictly positive by Section~\ref{app:signsystem}.
The ordinary query crosses only complete pairs;
the other evaluation minors are nonnegative by
Cauchy--Binet, and a consecutive count tuple gives
strict positivity even at a complete zero pair.
Thus \(D(t)>0\) away from retained sites, and
\(D=0\) on them. The same expansion shows the
positive sign for any appended far-count column.
Applying the determinant functional to the exact
row equation annihilates the source and all retained
input atoms, and the far-count coefficients are
positive. Hence
\[
 \sum_{i\ \mathrm{anchor}}M_iD(s_i)
                      \ge\int_0^\infty D(t)\dd\nu_\alpha(t).
\]
All uses of the signed integral have positive
contact rows and therefore absolute exponential
suppression of the fixed derivative factors.

The auxiliary columns can be removed in the ratio,
without comparing their condition numbers. For fixed
negative exponent columns with increasing parameters
\(\lambda_1,\ldots,\lambda_{k+1}<0\), denote their
mixed determinant with query \(t\) by \(D_\lambda(t)\).
For \(s<t\) not retained, its ratio
\(D_\lambda(t)/D_\lambda(s)\) is nondecreasing
in each exponent parameter within its ordered gap.
In fact quotient by the common column span, and
use the two-column identity
\[
 p(\lambda,s)p(\lambda',t)-p(\lambda,t)p(\lambda',s)
                   =p(\lambda,\lambda')p(s,t),
\]
where \(p\) is the determinant after the common columns.
The right side is nonnegative by the mixed ordered
minor signs (query crossings differ by an even number).
The two denominator determinants have the same
sorting sign, giving the ratio monotonicity.
Shift the negative parameters successively by \(-M\)
starting with the smallest; the ratio only decreases.
As \(M\to\infty\), expansion along the auxiliary
columns is dominated by the smallest \(k+1\) rows,
since their sum of \(z\)-coordinates is strictly smaller
than that of every other row subset. The first
\(k+1\) slots are whole interior pairs since \(k\)
is odd and \(N\to\infty\). At confluence the complete
block product rule gives the same leading factor,
while incomplete competing blocks contribute at
most a polynomial in \(M\) times the larger exponential
loss. Thus the leading common factor cancels in
the ratio, yielding the pure Gram ratio with the
first \(k+1\) rows deleted. Integrate this inequality
against the positive sorted-source mixture with
weight \(|H(v)|D_{\lambda(v)}(s)\). It proves
\begin{equation}\label{eq:auxremove}
 \frac{D(t)}{D(s)}
 \ge\frac{\det K(R',[C,t])}{\det K(R',[C,s])},
\end{equation}
where \(R'\) is the pure row suffix. This is an exact
comparison at each fixed finite list.

For later deletion of low columns, the following
pure Gram ratio is also useful. In ordered distinct
lists \(R\) and \(C\) with \(|R|=|C|+1=n\),
suppose the first column lies below both \(s,t\).
Write \(D(x)=\det K(R,[C,x])\),
\(V(x)=\det K(R_{2:n},[C_{2:n-1},x])\).
Put \(H_0=\det K(R_{2:n-1},C_{2:n-1})\),
\(A_0=\det K(R_{1:n-1},C)\),
\(B_0=\det K(R_{2:n},C)\),
and \(U(x)=\det K(R_{1:n-1},[C_{2:n-1},x])\).
The Desnanot--Jacobi identities give
\[
 H_0D(x)=A_0V(x)-B_0U(x),\qquad
 U(s)V(t)-U(t)V(s)
     =H_0\det K(R,[C_{2:n-1},s,t])\ge0 .
\]
With the even query sorting convention all the
query determinants are positive. Thus
\(D(t)/D(s)\ge V(t)/V(s)\).
Iterate through any prefix below the queries and
pass to complete confluent limits, requiring the
deleted prefixes and surviving suffixes to be whole
blocks. No uniform spacing is needed, as this is
an exact determinant comparison before the limit.

\subsubsection{Exterior witnesses in the signed intervals}

For \(2<\alpha<3\), \(H\le-c<0\) near zero and
\(|H|\le M\) everywhere. If \(V\) has Gamma law of
shape \(j+1\), rate \(z\), then
\[
 \frac{z^{j+1}}{j!}(-1)^j g_\alpha^{(j)}(z)
   =\mathbb E H(V)\le-c+(M+c)\frac{j+1}{\delta z},
\]
where \(H\le-c\) on \(0<v<\delta\).
Thus these derivatives have the negative CM sign
whenever \(z\ge K(j+1)\). The rank bound from
Section~\ref{app:signsystem} gives \(2N\le b+O(1)\).
Delete the complete column pairs below intensity
\(b^{11/20}\), and the same number of first row
slots in \eqref{eq:auxremove}, by the pure Gram
deletion inequality. Both deleted prefixes consist
of complete pairs. The remaining column list \(C_{\rm hi}\)
contains the upper pair but no lower artificial pair.
Since \((\alpha b^{11/20})^\alpha/b\to\infty\),
the negative CM sign holds on the remaining interval
through every derivative order required by its minors.
Take \(P(z)=(z-z_b)^2(z_B-z)\).
It vanishes at the retained artificial derivative
at \(b\) and \(PF\) vanishes on all other retained
jets by stationarity. Removing the two upper roots
leaves the negative CM sign multiplied by
\((-1)^{|C_{\rm hi}|-2}=+1\), so the source residual
is nonpositive. The cubic has all rescaled roots at \(b+O(\sqrt b)\), so \eqref{eq:short-polyshift}, the positive exterior height and \eqref{eq:projectioncs} give \eqref{eq:upperwitness} on the suffix. Its rank is at most \(b+O(1)\) by the sign allowance. The deleted intensity threshold \(b^{11/20}=o(b^{3/5})\) is below the Jensen windows.

For \(1/3<\alpha<1/2\) a fixed polynomial translation
in the density variable gives the witness without
any additional contact derivatives.
Let \(L_0(z)=(z-z_a)^2\), and let \(j_0\) be its
zero-root multiplicity. By \eqref{eq:smallordertail}
all nonzero terms of \(L_0(\partial_v)H(v+V)\)
are negative for a sufficiently large fixed \(V\),
and the term of degree \(j_0\) is bounded away
from zero relative to \(W(v)=(1+v)^{-1-\beta-j_0}\).
For every fixed radius \(R>V\) and each required
derivative \(j\ge j_0\),
\(\sup_{v\ge0,\,|\zeta|\le R}|H^{(j)}(v+\zeta)|/W(v)<\infty\)
by \eqref{eq:smallordertail} and entire continuity.
Cauchy's Taylor estimate in \(\zeta\) therefore gives
a fixed polynomial \(Q_n(z)=\sum_{h=0}^n(Vz)^h/h!\)
with
\(L_0(\partial_v)Q_n(\partial_v)H\le-cW\)
on all \(v\ge0\), upon choosing \(n\) large.
Every further fixed derivative is \(O(W)\).
Define
\[
 P(z)=L_0(z)(z-z_b)^2(z_B-z)Q_n(z).
\]
After division by \(z_b^2 z_B\), its differential
operator on \(H\) has leading term
\(L_0(\partial_v)Q_n(\partial_v)H\) and error
\(O(b^{-\alpha}W)\). It is therefore strictly negative.
Integrate by parts \(\deg P\) times to obtain
\[
 P(z)g_\alpha(z)=p_{\rm bd}(z)-\int_0^\infty
                  e^{-zv}|P(\partial_v)H(v)|\dd v .
\]
The boundary polynomial has degree at most \(\deg P-1\)
and polynomially bounded coefficients in \(b\).
The density in the remaining CM term has finite
first moment by \eqref{eq:smallordertail}, so its
first normalized zero jet is legitimate.
The double roots at both endpoints ensure that
\(PF\) vanishes on every retained slot. The multiplier
is positive on the exterior window with magnitude
at least \(b^{-C}\), and the leading polynomial
coefficient is negative. The finite count shifts
\eqref{eq:polyshift}, with the finitely many coefficients
of \(p_{\rm bd}\) added, have polynomial norm on
the linear cutoff, and all tail coefficients are
negative by the leading-shift estimate already proved
for sub-Shannon orders. The residual of the negative
CM term is nonpositive by the even monomial-list
parity. Thus \eqref{eq:projectioncs} yields
\(P_{C,Y}(t)\ge b^{-C}\).

\subsubsection{Combination with the microscopic Gram estimate}

In the signed cases apply \eqref{eq:auxremove}, and
for the upper signed interval the further equal
prefix deletion. The remaining pure Gram ratio
is treated by Section~\ref{app:prefix}.
For clarity the cumulative row-minus-column
difference after the first \(k+1\) rows are deleted
starts at \(-2-(k+1)\), increases by two at each
of the \(q=(k+5)/2\) omitted anchor pairs, and is
at most two after the last. Below the first anchor
it is nonpositive. Thus the componentwise minimum
of the row list and the anchor-query column list
agrees with the exterior-query list below the first
anchor. The prefix discrepancy is bounded and the exceptional sites are only the fixed \(q\) anchors and the finitely many split or endpoint slots. Thus \eqref{eq:log-gap-crossings} and \eqref{eq:logdisplacement} give normalized Gram loss \(CL^2d^{-4/3}\).
The uniform upper mass bound and fixed exterior witness in \eqref{eq:anchor-cancellation} give an anchor residual at least \(e^{-CL^2d^{-4/3}}\).

Finally on disks in \(\Re u>0\), use the complex
feature with the branch \(s^\alpha=(u/2)^{2\alpha}\).
For \(\alpha<1\) the bounded weight ratio
\eqref{eq:weightvariation} and the positive-real
Mittag--Leffler majorant yield
\[
 \|v_u\|^2\le C e^{-\alpha\Re(u^2)/2}
             E_{2\alpha}((\alpha|u|^2/2)^{2\alpha})
             \le C e^{\alpha(\Im u)^2}.
\]
For \(\alpha\ge1\) use the same bound on \(y\le b\).
For \(y>b\) the reference weight adds at most a
polynomial times the upper-tail secant factor.
Putting \(S=|u|^2/4\), the exponent in each term
on the linear cutoff is bounded by
\(\alpha(\Im u)^2-2\alpha D(y\Vert S)
 +(\alpha-1)D(y\Vert b)\), up to \(O(\log b)\).
For \(S\le b\le y\) the difference is nonpositive.
For \(S>b\), its maximum over \(y\ge b\) is at most
\(C(S-b)^2/b\) when \(S/b\to1\):
differentiate the expression in \(y\), or use
\(-(\alpha+1)D(y\Vert b)+2\alpha y\log(S/b)
 -2\alpha(S-b)\) and maximize the exponential
tilt explicitly. On a disk of radius \(2T_d\)
centered at a physical anchor \(u\ge d\),
\(S-b\le CLT_d\) if positive, and \(T_d=o(L)\).
Summing \(O(b)\) terms therefore gives
\(\log\|v_u\|\le C(T_d^2+\log b)\).
This proves Lemma~\ref{lem:upper} for \(1/3<\alpha<3\).

\subsection{Matching counting at the critical order three}

At \(\alpha=3\) the original normalized source
does not have the finite signed-density representation
used for \(2<\alpha<3\). We use a different
positive quadrature on high contact rows.

\subsubsection{Integration of the source and true low coefficients}

Write \(z_s=(3s)^3\), and distinguish the normalized
row \(F_b(z)=e^{3s}R_L(2\sqrt s)\) from the
output ratio \(F_y\) of Section~\ref{sec:quadrature}. By the
root-of-unity expansion of \(E_3\),
\[
 F_b(z)=g(z)+\sum_{y\ge0}c_y p_y(z),\quad
 p_y(z)=\frac{z^y}{3^{3y}(y!)^3},\quad
 g(z)=\tfrac12(e^{\omega z^{1/3}}+
                  e^{\bar\omega z^{1/3}}),
 \qquad\omega=e^{2\pi i/3}.
\]
Use the principal branch on the right half-plane.
Both exponential real parts in the exponent
are nonpositive there, since
\(|\arg z^{1/3}|\le\pi/6\). Thus \(|g|\le1\).
On the positive ray \(g(z)=e^{-z^{1/3}/2}
\cos(\sqrt3 z^{1/3}/2)\); it tends to zero
and is positive at arbitrarily large points.

For an integer \(M\ge2\) set
\[
 k_M(v)=\frac1{2\pi}\int_{\R}
       \frac{e^{(c+it)v}g(c+it)}{(c+it)^M}\dd t,
                       \qquad c>0.
\]
The integral converges absolutely and is real
by conjugation. Contour shifting shows independence
of \(c\), with vanishing horizontal edges.
The bound on the integral is \(C_Me^{cv}c^{1-M}\).
Sending \(c\to\infty\) gives \(k_M(v)=0\) for
\(v\le0\); choosing \(c=1/v\) gives
\(|k_M(v)|\le C_Mv^{M-1}\) for \(v>0\).
Fourier inversion on a fixed vertical line
then proves
\[
 z^{-M}g(z)=\int_0^\infty e^{-zv}k_M(v)\dd v
                         \qquad(\Re z>0).
\]
Indeed the inverse after exponential weighting
is integrable by the polynomial bound, and
the original function on the line is integrable,
so ordinary Fourier uniqueness applies.

There exist fixed \(J_0\ge1,c_{\rm lb}>0\) such that
\(\max_{1\le j\le J_0}|c_j|\ge c_{\rm lb}\)
for all sufficiently large \(b\).
Otherwise extract a sequence with every fixed
positive-count coefficient tending to zero and
\(c_0\) converging to a finite constant, using
\eqref{eq:outputbounds}. The entire count
series is uniformly bounded on each fixed
disk by the factorial growth estimate in
Section~\ref{app:gram}. Thus it converges
locally uniformly to this constant, by
Cauchy coefficient bounds on a larger disk.
In every fixed sufficiently deep unit
square-root interval, \eqref{eq:localmass}
gives positive free mass for all large \(b\),
hence a zero of the normalized row there.
Passing to the limit gives a zero of \(g+c_0\)
in each such interval. Since \(g\to0\) at
infinity, the limiting \(c_0\) must be zero.
But the limiting row is nonpositive on
the whole physical interior by the KKT
inequality, contrary to the positive values
of \(g\) arbitrarily far out.

Choose such \(j\) for each \(b\) and put
\(M=j+1\). The possible \(M\)'s are in a
fixed finite set. Divide the entire row
by \(z^M\), including the true count series:
\[
 z^{-M}F_b(z)=G_b(z)+\sum_{y\ge M}c_y z^{-M}p_y(z),
 \qquad G_b(z)=\int_0^\infty e^{-zv}H_b(v)\dd v,
\]
\[
 H_b(v)=k_M(v)+\sum_{y<M}
          \frac{c_y}{3^{3y}(y!)^3}
                     \frac{v^{M-y-1}}{(M-y-1)!}.
\]
With \(\sigma=\operatorname{sgn}(c_{M-1})\),
there are constants \(c,d,C>0\) and a fixed
positive integer \(D_0\), independent of
\(b,M,\sigma\), such that
\begin{equation}\label{eq:three-density}
 \sigma H_b(v)\ge c\quad(0<v<d),
          \qquad |H_b(v)|\le C(1+v^{D_0}).
\end{equation}
This is because the constant term at zero
has absolute value bounded below, while
the other terms are uniformly \(O(v)\)
there. All Laplace integrals and fixed
derivatives converge on the positive ray.
No absolute integrability of \(H_b\) on
the full half-line is required.

\subsubsection{A uniform sign lemma for sparse monomial determinants}

For ordered positive rows \(z_0,\ldots,z_m\)
and increasing nonnegative integer exponents
\(n_1,\ldots,n_m\), define
\[
 W_{\boldsymbol n}(u)=
     \det[e^{-uz_i},z_i^{n_1},\ldots,z_i^{n_m}]>0,
                      \qquad u>0.
\]
Use complete confluent limits for repeated rows.
Let \(W_0\) have consecutive exponents \(0,\ldots,m-1\).
Then \(W_{\boldsymbol n}/W_0\) is nonincreasing in \(u\).
To prove this, increase a single exponent from \(n\)
to \(n'>n\) within its ordered gap, keeping the other
columns fixed. For \(u_1<u_2\) the varying parameters
have order \(-u_2<-u_1<n<n'\). The two-column
Plucker identity, with the remaining columns fixed,
gives
\[
 W_{\rm old}(u_2)W_{\rm new}(u_1)
       -W_{\rm old}(u_1)W_{\rm new}(u_2)\ge0
\]
by the mixed exponential/monomial minor signs
of Section~\ref{app:signsystem}. Sorting signs
of the common columns cancel. Increase the
largest degree first and proceed downward,
multiplying the resulting positive ratios.
Complete row jets pass through the same
within-list Vandermonde limits.

The normalized \(W_0\) law on \(u>0\) is a sum
\(U\) of independent exponentials of rates \(z_i\).
Indeed
\[
 W_0(u)/\Delta(z)
 =(-1)^m[z_0,\ldots,z_m]e^{-uz}
 =(e^{-z_0\cdot}*\cdots*e^{-z_m\cdot})(u).
\]
Taking its Laplace transform in \(u\) gives
\(\prod_i(p+z_i)^{-1}\), which proves the
identity including repeated rates.
Put \(\tau=\sum_i z_i^{-1}\). For a nonnegative
integer \(K\), the determinant obtained by using
the first column \(z^{-K}G_b(z)\) is the integral
of \(H_b(v)\) against a positive unnormalized
density in \(v\). For \(K=0\) this is \(W_{\boldsymbol n}\);
for \(K\ge1\) it is
\[
 A_K(v)=\int_{u\ge v}W_{\boldsymbol n}(u)
                          \frac{(u-v)^{K-1}}{(K-1)!}\dd u.
\]
Normalize it. This amounts to tilting the
\(W_{\boldsymbol n}\) law by \(u^K\), and
drawing \(v\) conditional on \(u\) with density
\(K(u-v)^{K-1}/u^K\).
The likelihood-ratio dominance by \(U\)
persists under the same tilt. Its conditional
\(r\)-th moment is \(u^r r!K!/(K+r)!\).
Since \(\E U^j=j!h_j(z_0^{-1},\ldots,z_m^{-1})\),
where \(h_j\) here denotes the complete
homogeneous symmetric polynomial, we obtain
\[
 \E v^r\le r!\frac{h_{K+r}}{h_K}
                \le r!\tau^r,\qquad r\ge1 .
\]
For \(K=0\) use the direct likelihood-ratio
bound. The last inequality follows from
\(h_{K+r}\le h_K h_1^r\) by nonnegative
coefficients.

The same argument works with first column
\(z^{-K}(Z-z)G_b(z)\), \(Z>\max_i z_i=z_{\max}\).
Replace \(W_{\boldsymbol n}\) by
\[
 W_{\boldsymbol n}^Z=Z W_{\boldsymbol n}
                         +W_{\boldsymbol n}'.
\]
It is positive and at least
\((Z-z_{\max}) W_{\boldsymbol n}\), since
\((z_{\max}-z)e^{-uz}\) is locally completely
monotone on the evaluation interval and
its mixed minor is nonnegative.
For every integer \(j\ge0\),
integration by parts gives
\(\int u^j W_{\boldsymbol n}^Z\le
 Z\int u^j W_{\boldsymbol n}\):
the derivative term is nonpositive,
including the endpoint term at \(j=0\).
The exponential decay for positive rows
justifies the calculation even for
confluent rows. Applying these bounds
to the numerator and denominator of
the moment calculation gives
\begin{equation}\label{eq:three-reciprocal}
 \E v^r\le \Lambda r!\tau^r,\qquad
               \Lambda=\frac{Z}{Z-z_{\max}}.
\end{equation}
Without an exterior factor take \(\Lambda=1\).
Thus by \eqref{eq:three-density}, the signed
expectation of \(H_b\) is strictly of sign
\(\sigma\) when \(\tau\le1\) and
\(\Lambda\tau\) is sufficiently small:
indeed it is at least
\(c-(c+C)\Pr(v\ge d)-C\E v^{D_0}\)
after multiplication by \(\sigma\).
Markov's inequality and
\eqref{eq:three-reciprocal} make this positive.
This proves the desired first-column
determinant sign, uniformly in \(K\),
the number of rows and all sparse degrees.
The polynomial density growth poses no
integrability issue because every row
is strictly positive.

\subsubsection{Rank allowance and shifted positive quadrature}

Choose a fixed \(S_0>a+1\) so large that the
reciprocal sum over all occupied complete
slots above \(S_0\) is small enough for
the preceding sign lemma without an exterior
factor. This is possible by the all-order
linear count \eqref{eq:linearcount}:
\(\sum_{s_i\ge S_0}(3s_i)^{-3}\le CS_0^{-2}\)
by dyadic summation, including slot
multiplicities. Increase \(S_0\) to include
at least one positive occupied site for all
large \(b\), using \eqref{eq:localmass}.
The number of excluded sites is bounded.

The sign variation of \(c_y\), \(y\ge M\),
is at most \(b+C\) by the exact moment
ratio argument in Section~\ref{app:signsystem}.
Indeed its sign is that of \(1-F_y\), and
the reference mean \(T_y=y+1/2+O(1/y)\)
and the true mean \(\theta_y\in[a,b]\)
make the ratio monotone on the two outer
count blocks. There are only \(b+O(1)\)
intermediate edges. Use the first monomial
of each new coefficient sign run as a
determinant pivot, also the first nonzero
monomial if its sign differs from \(\sigma\).
There are at most \(b+C\) pivots.
If the shifted row had more high contact
slots than pivots, select a complete
sublist of one greater length (a final
pair can be reduced to its value).
The determinant with the pivot monomials
and last column \(z^{-M}F_b\) is zero,
by the true contact equations.
In its expansion, the source has strict
sign \((-1)^{\#\mathrm{pivots}}\sigma\)
by the sign lemma. All nonpivot monomials
have the same weak sign because each
crossed pivot is exactly a sign-run
boundary. Absolute convergence follows
from the count series and its finite
jets at positive rows. This is a
contradiction. Adding the bounded low
count, and noting that the upper endpoint
is a value while every internal occupied
site has two slots, proves
\begin{equation}\label{eq:three-rank}
 2N_3\le b+C .
\end{equation}
In particular this allowance precedes
use of the short count cutoff.

For \(y\ge M\) put
\[
 \widetilde f_y(s)=W_y(s)^3/z_s^M,\qquad
 \widetilde\mu=z_s^M\mu,\quad
 \widetilde\nu=z_s^M\nu_3,
 \qquad
 \widetilde K_Y=\sum_{y=M}^Y
                    \omega_y^*\widetilde f_y\otimes\widetilde f_y.
\]
The features extend continuously at zero
in the monomial coordinate; the reweighted
actual zero atom has zero mass. Their
moments against the reweighted measures
are exactly the original powered moments
for all \(y\ge M\). The shifted row is
\[
 R_L(2\sqrt s)/z_s^M=e^{-3s}G_b(z_s)
 -\int\widetilde K_Y(s,t)\dd(\widetilde\mu-\widetilde\nu)(t)
 +\sum_{y>Y}c_y\widetilde f_y(s).
\]
Use \(Y=\lceil C_1b\rceil\) large enough.
All rows used next are positive, so
the shifted row has the same true
value and interior derivative equalities.

Let \(N_+\) be the positive occupied
count, \(l\) its number below \(S_0\),
and \(e=0\) for \(\sigma=+1\), \(e=1\)
for \(\sigma=-1\).
Choose \(q=l+1+e\) interior anchors
above \(b^{1/2}\). The number \(q\ge2\)
is uniformly bounded. The row list \(R\)
has all high interior pairs and the
upper value; when \(e=1\) replace the
first high interior pair by its value.
The column list \(C\) has all positive
occupied pairs except the anchors,
including the upper pair, and if
\(e=1\) an artificial shifted zero value.
Their sizes are
\[
 |R|=2(N_+-l-1)+1-e,\qquad
 |C|=2(N_+-q)+e=|R|-1.
\]
Thus \((-1)^{|C|}=\sigma\).
The zero value, if present, is an
ordinary feature constraint, not a
contact row. Sorting any positive
query crosses only complete pairs.
Consequently
\(D(t)=\det[\widetilde K_Y(R,C)\mid
\widetilde K_Y(R,t)]\) is nonnegative
on \(t\ge0\), strictly positive for
positive nonretained queries, by
Cauchy--Binet and the consecutive
count minor.

Apply this determinant functional
to the shifted row. The source
is favorable: expand the ordinary
columns over their count tuples,
move the source to the first
column with sign \(\sigma\), and
use its first-column determinant
sign \(\sigma\) proved above.
The ordinary evaluation minors
are nonnegative, including the
optional zero value. Far-count
terms have the appended-largest-degree
sign and \(c_y>0\) on \(y>Y\).
Retained positive atoms give
zero determinant and the reweighted
zero mass is zero. Hence
\begin{equation}\label{eq:three-quad}
 \sum_{i\ {\rm anchor}}z_{s_i}^M M_i D(s_i)
                      \ge\int D(t)\dd\widetilde\nu(t).
\end{equation}
The shifted anchor masses are at
most \(Cb^{3M}\) by the local
mass bound; the exterior test
interval has positive reference
mass uniformly, also after
the reweighting.

\subsubsection{A polynomial projection witness after high-row deletion}

Keep the complete column pairs \(C_h\)
at intensities at least \(b^{1/2}\);
delete the same number of initial
rows from \(R\) to form \(R_h\).
Before the anchor region the row
prefix count is no larger than
the column count, so all surviving
rows are also above the threshold.
The two lengths differ by one.
The favorable ratio deletion of
Section~\ref{app:witness} yields
\[
 \frac{D(t)}{D(s_i)}\ge
 \frac{\det[\widetilde K_Y(R_h,C_h)\mid\widetilde K_Y(R_h,t)]}
      {\det[\widetilde K_Y(R_h,C_h)\mid\widetilde K_Y(R_h,s_i)]}
\]
for an upper exterior test \(t\).
The deleted column prefix is made
of whole pairs and the optional
zero singleton. If the row cut
splits a pair, prove the ratio
inequality before confluence,
then interpret the remaining
singleton as a value. The
within-list factors cancel in
the ratio and the remaining
complete-list determinants
are strictly positive. No
derivative-only constraint
is substituted for a value.

On \(E_+=\{t:2\le2\sqrt t-L\le3\}\)
take
\[
 P_+(z)=(z-z_b)^{d_1}(z_B-z),\quad B=b+3L,\quad
 d_1=1\ \text{if }\sigma=+1,\quad
 d_1=2\ \text{if }\sigma=-1 .
\]
It is positive on the test and
has negative leading coefficient.
The exterior row lower bound
of Section~\ref{app:gram}
implies
\(P_+(z_t)z_t^{-M}F_b(z_t)\ge
 b^{-C}e^{3t}\).
All retained product jets
vanish, including the artificial
upper derivative because of
the extra root at \(b\).
In the normalized feature
residual, expand the retained
monomial columns and apply
the root-removal lemma of
Section~\ref{app:witness}
\(d_1\) times at \(b\).
Each remaining source function
is \(z^{-J}(z_B-z)G_b(z)\),
\(J\ge0\), with nonnegative
elimination coefficients.
Every remaining evaluation
row including the test has
intensity at least \(b^{1/2}\).
The linear shallow count gives
\(\tau=O(b^{-1})\) for their
reciprocal powered intensities,
and
\(\Lambda=z_B/(z_B-z_{\max})=O(\sqrt b)\)
because the exterior root is
a fixed positive square-root
distance beyond the test.
Thus \(\Lambda\tau\to0\).
The source-first determinant
has sign \(\sigma\) by
\eqref{eq:three-reciprocal}.
Moving it to the last column
costs \((-1)^{|C_h|-d_1}=(-1)^{d_1}\);
this gives nonpositive
source residual in all terms.

For the degree-two or degree-three
polynomial \(P_+=\sum_jP_j z^j\),
the exact shifted coefficient
of \(z^{-M}p_y\) is
\[
 \gamma_y=\sum_{\substack{0\le j\le d_1+1\\y-j\ge M}}
      P_j3^{3j}((y)_j)^3 c_{y-j}.
\]
The shifted estimate \eqref{eq:short-polyshift} applies: the degree is at most three, all rescaled roots are \(b+O(\sqrt b)\), and every fixed shift is present on the tail. The allowance \eqref{eq:three-rank} ensures enough coordinates on the short cutoff \(Y_*=\lceil b+K\sqrt b\rceil\) for sufficiently large fixed \(K\).

Use the projection residual
on this short shifted cutoff.
All far monomial residuals
are nonnegative by their
highest-degree sign, hence
their coefficients only reduce
the multiplied row. Together
with the source sign, the
Cauchy--Schwarz proof of
\eqref{eq:projectioncs}
gives
\[
 b^{-C}e^{3t}\le
 {\cal L}_t(P_+z^{-M}F_b)
 \le b^C e^{3t}P_{C_h}(t).
\]
Here \(P_{C_h}\) is the physical
shifted feature residual;
\(z^{-M}\) is part of its
feature, so only the removed
exponential is restored
in the displayed normalization.
Consequently \(P_{C_h}(t)\ge b^{-C}\)
on \(E_+\), also on the
original linear cutoff
by projection monotonicity.

\subsubsection{Adaptive Jensen count}

For the reduced pure ratio
put \(T=\operatorname{sort}(C_h,t)\),
\(U=\operatorname{sort}(C_h,s_i)\),
\(V=\min(R_h,U)\).
Before the first anchor, the
original row-minus-\(T\)
prefix count is nonpositive
and after the first high
site it equals \(-2l-2e\).
It rises by two at each
omitted pair, reaching two
after \(q=l+1+e\) anchors.
The upper value reduces it
by one, and the exterior
query cancels the remainder.
The prefix difference for
\(U,T\) is zero or one.
Equal prefix deletion
preserves these differences
on the surviving region.
Since the componentwise
minimum takes the maximum
prefix count, \(0\le F_V-F_T\le2\)
and it vanishes below the
first anchor. The remaining sites are common doubles except for a fixed number of slots; any split row is below the anchor region. Hence \eqref{eq:log-gap-crossings} gives \(\sum_i|\log V_i-\log T_i|^2\le C u_{\min}^{-4/3}\) with uniform constants.

After removing separable
factors the shifted kernel
has coefficient index
\(k=y-M\), weights \(a_{k+M}\).
The super-Shannon proxy and
bounded log-variation argument
of Section~\ref{sec:proxy}
hold at \(\alpha=3\): the
endpoint likelihood factor
and Gamma estimates there
do not require \(\alpha<3\).
On the linear count cutoff
its negative log curvature
is at least \(c/b\), from
\(2\alpha/(y+1/(2\alpha))\)
below \(b\) and
\((\alpha+1)/y-O(y^{-2})\)
above it, with continuous
first derivative at the
junction. The finite index
shift preserves both curvature
and the variation bound.
The rounded score estimate,
\eqref{eq:rankvariation},
and \eqref{eq:three-rank}
give
\[
 -\log\mathscr R_{\widetilde K_Y}(V,T)
                         \le C L^2 u_{\min}^{-4/3}.
\]
The common-prefix score-ratio inequality and Schur factorization give the ratio hypothesis of \eqref{eq:anchor-cancellation} for \eqref{eq:three-quad} on \(E_+\). The shifted masses and polynomial witness contribute only \(O(\log b)\), yielding an anchor residual at least \(\exp[-CL^2u_{\min}^{-4/3}]\).

For \(r\ge CL^{3/5}\), the windows of length \(T_r=Lr^{-2/3}\) lie above the high-suffix threshold. Choose \(q\) anchors whenever the window contains that many nodes. The shifted feature growth bound is that of Section~\ref{app:witness} multiplied by \(z^{-M}\), analytic and polynomially bounded on the doubled positive square-root disks. Its logarithm is \(O(T_r^2+\log b)\). The shallow count follows from \eqref{eq:linearcount}. Thus Lemma~\ref{lem:upper} also holds at order three.

\subsubsection{Conclusion of the matching upper count}

By Jensen's formula, each shell interval of length \(T_r\) contains at most \(O(T_r^2+\log b)\) nodes. Covering the shell by \(O(1+r/T_r)\) such intervals yields \(O(\ell r^{1/3})\) nodes; summing over dyadic shells and adding the shallow count gives \(O(\ell^{4/3})\) in total, proving both the matching order in Theorem~\ref{thm:orders} and the local count tightness used for density selection.

\section{Exact support density and sharp counting constant}\label{sec:density}\label{app:spectral}

For any sequence of peaks tending to infinity, write \(D=h^2\), \(t'_y=\sqrt\alpha\,t_y\), and define the local squared output defect
\[
 E(J)=\sum_{t'_y/\ell\in J}r_{\alpha,y}|F_y-1|^2.
\]
The limits below are along the chosen sequence. Define
\[
 \begin{split}
 B(d)&=\sup_{J\ni d}\liminf[-D^{-1}\log E(J)],\\
 G(d)&=\inf_{J\ni d}\limsup
              h\max_{(v_i+v_{i+1})/(2\ell)\in J}g_i ,
 \end{split}
\]
where \(J\) ranges over interval neighborhoods compactly contained in \((0,1)\), and the maximum of an empty list is zero. By construction, \(B\) is lower semicontinuous and \(G\) is upper semicontinuous. The first two subsections prove the following result; the determinant tail budgets in Section~\ref{app:tailselection} then identify the density.

\begin{lemma}[Spectral rigidity]\label{lem:spectral}
Fix \(1/2\le\alpha<3\). Along any subsequence on which \((\mathsf n_\ell,\mathsf q_\ell)\) converges jointly, the limit measures have densities \((p,q)\). With \(B,G\) computed along that subsequence, \(BG^2=4\pi^2\), \(p=1/G\), and \(q=G\) hold almost everywhere. Moreover, every lower \(C^2\) test function \(\psi\) touching \(B\) satisfies \(\sqrt B\,\psi'\in\pi(2\mathbb Z+1)\), whence \(S=2B^{3/2}/3\) is concave with odd-\(\pi\) slopes almost everywhere.
\end{lemma}

\subsection{Spectral transfer and sharp gap-energy relation}

To transfer discrete count deviations into continuous Gaussian packets across all orders \(\alpha>0\), set \(m=2\alpha\) and work on the angular cover \(-\pi/m<\theta<\pi/m\), \(z=re^{i\theta}\), equipped with area measure \(\dd\Lambda=r\dd r\dd\theta/\pi\), with the angle retained as a real coordinate even when the cover has width exceeding \(2\pi\). Define the fractional Bargmann--Fock transform
\[
 {\cal F}_m c(z)=e^{-r^2/2}\sum_{y\ge0}\frac{c_y z^{my}}{\sqrt{\Gamma(1+my)}}.
\]
Angular orthogonality and the Gamma integral yield the exact norm and radial localization identities
\[
 \int|{\cal F}_m c|^2\dd\Lambda=m^{-1}\|c\|^2,
 \qquad
 \int_{r\in I}|{\cal F}_m c|^2\dd\Lambda=
 m^{-1}\sum_{y\ge0}|c_y|^2\Pr\bigl\{\sqrt{\Gamma(my+1,1)}\in I\bigr\}.
\]
Here \(\Gamma(my+1,1)\) denotes a Gamma-distributed random variable with shape \(my+1\) and unit scale. With the coefficient norm, equivalently the area norm for \(m\dd\Lambda\), the reproducing kernel is \(e^{-(r^2+s^2)/2}E_m\bigl((rs)^me^{im(\theta-\phi)}\bigr)\).

\subsubsection{Normalized coordinates and observation packets}

In this section use the unit-variance coordinate \(v=2\sqrt{\alpha s}\) and \(m=2\alpha\). Write
\[
 K_y(v)=W_y(v^2/(4\alpha))^\alpha.
\]
The input and reference measures are pushed forward to
this coordinate without mass rescaling. Thus the limiting
reference density is \(\rho_\alpha=k_\alpha/\sqrt\alpha\).
Use the finite signed measure
\(\sigma=(\mu-\nu_\alpha)|_{[0,2\ell]}\) on the line, zero
on the negative half-line, and \(f=H\sigma\), where \(H\)
is Gaussian convolution of standard deviation one.
The removed reference has Gaussian-small moments on
each compact macroscopic count band, by the rate bound
\eqref{eq:appendix-envelope}. In particular its contributions
are \(O(e^{-c\ell^2})\), even with fixed polynomial
factors. The unit-interval variation of \(\sigma\) is
uniformly bounded and its total variation is \(O(\ell)\).
We use \(D_V\) for the unnormalized Gaussian-window
transform
\[
 D_V\zeta(x,\xi)=\int e^{-(v-x)^2/(2V^2)-i\xi(v-x)}
                                           \dd\zeta(v).
\]

\subsubsection{Sector frame and ordinary Gaussian synthesis}

For any \(m>0\) and sufficiently small fixed
\(\theta_0>0\) there is \(c<1\) with
\[
 E_m(R^m e^{im\theta})=\frac1m e^{Re^{i\theta}}+O(e^{cR})
       \quad(|\theta|\le\theta_0).
\]
If the angular distance from \((2\pi/m)\mathbb Z\)
is at least any fixed \(\delta>0\), the whole series
is \(O(e^{c_\delta R})\) with \(c_\delta<1\).
The global bound is \(Ce^R\). To verify all these
statements use the inversion formula, for \(R\ge1\),
\[
 E_m(R^m e^{im\theta})=1+\frac1{2\pi i}
  \int_{\Re p=C_0R}
  \frac{e^p R^m e^{im\theta}}
       {p(p^m-R^m e^{im\theta})}\dd p,\quad C_0>1 .
\]
It follows from the geometric expansion and the
Gamma Laplace integral; after subtraction of \(1/p\)
the vertical integral is absolutely convergent.
The simple poles in the right half-plane are
\(R e^{i(\theta+2\pi j/m)}\) with angles in
\((-\pi/2,\pi/2)\), each with residue \(e^p/m\).
For small \(|\theta|\) move the vertical line to
\(\Re p=cR\) with fixed \(c\) between the real-part
ratios of the principal and all other poles.
For the separated angular region choose a line
strictly above every pole's real-part ratio but
below one. After \(p=Rz\) the remaining integral
is bounded by a constant times \(e^{cR}\):
on bounded imaginary ranges the denominator has
a fixed separation, and on the complement its
absolute bound is \(C(1+|\Im z|)^{-1-m}\).
The horizontal closing integrals vanish by the
same integrable decay. Bounded \(R\) is handled by
the convergent series, and positivity at real
argument bounds the series for all angles.

The angular and radial identities of Section~\ref{sec:density}
follow directly by orthogonality of \(e^{imy\theta}\)
and the integral of \(e^{-r^2}r^{2my+1}\).
For general square-summable coefficients use
Cauchy--Schwarz and the uniform evaluation-vector
bound \(e^{-r^2}E_m(r^{2m})\le C\), then Tonelli
on the radial squared-norm identity.
Let \(\mathcal K_m\) denote the fractional reproducing
kernel defined there. On a sufficiently narrow fixed
wedge \(\mathcal W\) about the positive real ray, the
sector estimates give
\[
 \begin{split}
 |m\mathcal K_m(z,w)-\mathcal K_1(z,w)|
   &\le C e^{-c(|z|^2+|w|^2)},\quad z\in\mathcal W,\\
 |\mathcal K_m(z,w)|
   &\le C e^{-c(|z|^2+|w|^2)},\quad z\notin\mathcal W ,
 \end{split}
\]
whenever \(w\) is in the half-width wedge.
Here \(\mathcal K_1=e^{-(|z|^2+|w|^2)/2+z\bar w}\).
Both bounds follow from the strict exponential
deficit and \(|z||w|\le(|z|^2+|w|^2)/2\).
The fundamental sector is treated as an angular
cover even when its angular length exceeds \(2\pi\).
The narrow physical wedge itself embeds in the plane.
In particular the bounds are \(L^2\) bounds in the
integration variable with \(O(e^{-c|w|^2})\) norm.

Let \(\mathcal B\) be the ordinary coherent transform
of a real-line \(L^2\) function in the normalized
Hermite basis, using the same Gaussian plane
measure as the \(m=1\) frame. It is an isometry.
The bounded synthesis
\(\mathcal S_m c=m\mathcal B^*(\ind_{\mathcal W}\mathcal F_m c)\)
satisfies \(\|\mathcal S_m c\|_2\le\sqrt m\|c\|\).
Compare its ordinary reproducing integral with the
fractional reproducing formula
\(\mathcal F_m c(w)=m\int\mathcal F_m c(z)
\overline{\mathcal K_m(z,w)}\dd\Lambda\).
Cauchy--Schwarz and the two kernel bounds give
\begin{equation}\label{eq:synthesis}
 |\mathcal B\mathcal S_m c(w)-m\mathcal F_m c(w)|
             \le C\|c\|e^{-c|w|^2}.
\end{equation}
Conjugation symmetry makes the synthesis real for
real coefficients.

Put \(c_H=(2\sqrt\pi)^{-1/2}\).
The coherent coefficients of \(H\delta_v\) are
\(c_H e^{-v^2/4}(v/\sqrt2)^n/\sqrt{n!}\),
by the Hermite generating function and square
completion. Define
\[
 a_y=\int\frac{e^{-v^2/4}(v/\sqrt2)^{my}}
                         {\sqrt{\Gamma(1+my)}}\dd\sigma(v)
       =d_y\int K_y\dd\sigma,\qquad
 d_y=\sqrt{r_{m,y}^{1-m}/m}.
\]
The second equality is exact by \eqref{eq:ML}.
The point coefficient vector has uniformly bounded
norm by the real-axis sector estimate, so
\(\|a\|\le C\ell\).
Integrating the preceding fractional kernel
comparison along the positive input ray proves
\[
 |\mathcal Bf(w)-c_Hm\mathcal F_m a(w)|
                  \le C\ell e^{-c|w|^2}
\]
in the half-width wedge. Outside any fixed
positive angular neighborhood of the input ray
the fractional evaluation itself has the same
Gaussian-small bound. These are absolute
exponentially precise identities, not an embedding
of noninteger Hermite states into integer states.

\subsubsection{Exact multiplier and local comparisons}

For real counts \(y\ge0\), define the positive ratio
\[
 M_\alpha(y)=\left(r_{\alpha,y}/r_{m,y}\right)^{1-m}.
\]
With \(A(t)=t/(e^t-1)\), the explicit Gamma formula
and the trigamma integral give
\[
 \partial_y^2\log r_{r,y}=\int_0^\infty e^{-yt}b_r(t)\dd t,
 \quad b_r(t)=\frac r{1-r}(A(t)-A(t/r)),
 \quad b_1(t)=-tA'(t).
\]
Here \(r>0\) is an order, not a physical coordinate.
Since \(b_r(t)=t/2+O(t^2)\) at zero and decays
exponentially at infinity, the function
\(a(t)=(1-m)(b_\alpha(t)-b_m(t))/t^2\) is integrable.
The difference between \(\log M_\alpha\) and its
Laplace integral with density \(a\) is affine;
the finite positive limit \(M_\infty\) at infinity
determines it as \(\log M_\infty\).
Exponentiating in the finite signed convolution
algebra gives the exact identities
\begin{equation}\label{eq:signedmultiplier}
 \begin{split}
 M_\alpha(y)&=M_\infty\int e^{-ty}\dd\eta(t),\\
 M_\alpha(y)^{-1}&=M_\infty^{-1}\int e^{-ty}\dd\widetilde\eta(t),\\
 \eta&=\delta_0+\sum_{j\ge1}(a(t)\dd t)^{*j}/j!,\\
 \widetilde\eta&=\delta_0+\sum_{j\ge1}(-a(t)\dd t)^{*j}/j!.
 \end{split}
\end{equation}
The sums converge in total variation, bounded by
\(e^{\|a\|_1}\); their nonidentity parts have no
atom at zero. Let \(\mathcal N=(-\partial_v^2+v^2-1)/2\)
be the ordinary oscillator number and
\(M=M_\alpha(\mathcal N/m)\).
This operator is positive, bounded and bounded
below by \(M_{\min}=\inf M_\alpha>0\).
The coherent coefficients of the point inputs give
the exact formula \(Mf=H\tau\), with
\[
 \tau=M_\infty\int (v\mapsto e^{-t/m}v)_\#
   [e^{-(1-e^{-2t/m})v^2/4}\sigma(\dd v)]\dd\eta(t).
\]
Indeed the scaled point coefficients are multiplied
by \(e^{-tn/m}\). The fractional coefficients of
\(\tau\) are exactly \(c_y^{\rm lin}=M_\alpha(y)a_y\).
The measure \(\tau\) has the same uniform local
variation bound: for \(t\le1\) inverse unit
intervals have bounded length, and for \(t>1\)
the Gaussian attenuation bounds the whole
weighted input variation. Its total variation
is \(O(\ell)\).
This also holds for the reciprocal operator acting
on \(H\) of such measures.

Define
\[
 c_y^{\rm row}=\ind_{y\le\lfloor b\rfloor}
 d_y r_{\alpha,y}^\alpha M_\alpha(y)\alpha\Phi_\alpha(F_y),
 \quad f_{\rm row}=c_H\mathcal S_m c^{\rm row},
 \quad C_H=(\alpha c_H^2)^{-1}.
\]
Below \(b\) the ratios \(F_y\) lie in a common
positive compact interval by \eqref{eq:outputbounds},
so all the sequences and ordinary functions have
polynomial norm in \(\ell\).
On a fixed compact macroscopic count band \(J\),
\[
 \|\ind_J(c^{\rm row}-c^{\rm lin})\|
       \le C\ell^C E(J)+Ce^{-c\ell^2}.
\]
Here the exact Taylor remainder
\(\alpha\Phi_\alpha(1+x)-x=O(x^2)\) and
\(\sum_J r_{\alpha,y}|F_y-1|^4\le C\ell E(J)^2\)
give the estimate; the discarded remote reference
has Gaussian-small moments.

For \(|\xi|\le Kh\) and \(x/\ell\in J'\Subset J\),
the width-one coherent point \(w=(x+i\xi)/\sqrt2\)
has radius squared \(R=(x^2+\xi^2)/2\).
The evaluation vector has exponentially small squared
norm on the complement of the count band. Indeed
\[
 \sum_y e^{\theta my}e^{-R}R^{my}/\Gamma(1+my)
    \le C\exp(R(e^\theta-1)).
\]
Use exponential Markov on each tail, since the
missed counts \(my\) differ from \(R\) by
\(\Theta(\ell^2)\); take fixed sufficiently
small \(\theta\) of the appropriate sign.
The comparison holds also up to a sufficiently
small fixed frequency \(\delta\ell\) on smaller
macroscopic bands. The band coefficients of \(a\)
have squared sum comparable to \(E(J)\) up to
Gaussian-small additive error, since
\(d_y^2r_{\alpha,y}^{2\alpha}\asymp r_{\alpha,y}\).
Cauchy--Schwarz and \eqref{eq:synthesis} therefore
give, at width one, the local comparisons
\begin{equation}\label{eq:forwardpacket}
 \begin{split}
 |D_V f(x,\xi)|+|D_V Mf(x,\xi)|
   &\le C\sqrt{E(J)}+Ce^{-c\ell^2},\\
 |D_V(f_{\rm row}-Mf)(x,\xi)|
   &\le C\ell^C E(J)+Ce^{-c\ell^2}.
 \end{split}
\end{equation}
For a different fixed width \(V\), insert the
ordinary coherent resolution of the identity.
The overlap of a width-\(V\) packet with a width-one
packet at \((x',\xi')\) is bounded by
\(C_Ve^{-c_V((x-x')^2+(\xi-\xi')^2)}\)
by Gaussian integration. In the fixed macroscopic
position and frequency margins just proved,
the width-one estimates apply and the overlap
has bounded integral. Outside these margins
its Gaussian-small tail times the polynomial
global \(L^2\) norm is negligible. This proves
\eqref{eq:forwardpacket} for every fixed \(V\).

There is a corresponding reverse comparison.
In the radial frame identity, take the annulus
\(\sqrt2 |w|/\ell\in J'\) for \(J\Subset J'\).
For each count in \(J\) its Gamma radial probability
in the annulus is at least \(1/2\) for large \(\ell\):
the mean is \(my+1\), standard deviation \(O(\ell)\)
and the squared-radius margin is \(\Theta(\ell^2)\).
The same holds for moving bands with fixed
mesoscopic width and margin \(h\), because the
squared-radius margin is then \(\Theta(\ell h)\).
Thus the count energy is bounded by a constant
times the fractional packet integral over the
annulus, with Gaussian-small remote error.
Outside the narrow wedge its integrand is
Gaussian-small; inside it compare to the ordinary
packet of \(f\) or \(Mf\) as above.
The exact Gaussian product identity
\begin{equation}\label{eq:inverse-window}
 D_T(H_s\zeta)(x,\xi)=
 \frac{T}{\sqrt{T^2+s^2}}e^{-s^2T^2\xi^2/[2(T^2+s^2)]}
 D_{\sqrt{T^2+s^2}}\zeta
       (x,T^2\xi/(T^2+s^2))
\end{equation}
follows by Fubini and completing the Gaussian
squares. Here \(H_s\) has standard deviation \(s\).
It gives the all-frequency bound
\[
 |D_V f|+|D_V Mf|\le C_Ve^{-a_V\xi^2/2},
                  \qquad a_V=V^2/(V^2+1).
\]
Hence \(|\xi|>Kh\) in the annulus can be discarded
at any prescribed exponential rate by taking
\(K\) large and fixed. The remaining physical
positions are in a slightly larger band because
\(\xi^2=O(h^2)=o(\ell h)\). A local pointwise
bound on \(f\) or \(Mf\) then bounds its width-one
packet by the same rate plus the Gaussian
tail beyond the physical margin. Annular area
is polynomial. In particular a pointwise
amplitude rate \(d\) implies a count-energy
rate \(2d\) at arbitrarily small fixed losses
on a smaller macroscopic band. On moving
mesoscopic bands the same assertion holds
when the fixed margin in units of \(h\) is
large enough for the prescribed rate.

For real evaluation \(x\) in a compact positive
bulk interval the coherent evaluation identity
\(HF(x)=c_H\mathcal B F(x/\sqrt2)\),
\eqref{eq:synthesis} and the coefficient identity
\(m d_y^2 M_\alpha(y)=r_{\alpha,y}^{1-m}\)
give exactly
\begin{equation}\label{eq:physical-row}
 C_H Hf_{\rm row}(x)=-R_L(x/\sqrt\alpha)+O(e^{-c\ell^2}).
\end{equation}
In this equation \(R_L\) retains the unscaled
\(u\) argument of Section~\ref{sec:quadrature}. The missing source
is Gaussian-small by the sector estimate for
\(E_\alpha\) and the explicit source formula;
at Shannon use its Laplace representation.
The upper count tail is Gaussian-small:
for \(\alpha>1\) its two terms are bounded by
constants times \(W_y(S)^\alpha r_{\alpha,y}^{1-\alpha}\)
and \(W_y(S)^\alpha W_y(b)^{1-\alpha}\),
where \(S\le(1-\delta)b\).
The latter has successive ratio
\(S^\alpha b^{1-\alpha}/(y+1)\le(1-\delta)^\alpha\)
for \(y>b\), with Gaussian-small first term;
the former is controlled by the rate bound.
For \(\alpha<1\) the boundedness of
\(\Phi_\alpha(F_y)\) on \(0\le F_y\le C\)
leaves only the first term; for Shannon the
coefficient logarithms have polynomial growth.
The same argument applies to the linear row
\(C_H HMf\) with \((F_y-1)/\alpha\) in place
of \(\Phi_\alpha(F_y)\). Holomorphic continuation
of the normalized evaluation series to fixed-radius
disks and Cauchy's formula give the same
Gaussian-small derivative errors. More explicitly,
replace the common real coherent factor
\(e^{-|w|^2/2}\) by \(e^{-w^2/2}\) in the
evaluation series. Their ratio on a fixed disk
is bounded, the sector margin persists, and
the reproducing-integral proof of
\eqref{eq:synthesis} gives the same bound.
This suffices for all fixed derivative orders.

If \(E(J)\le e^{-BD}\) and the real part of \(x\)
belongs to a smaller fixed physical band, then
for \(|\Im x|\le Th\) with \(T\) fixed,
\begin{equation}\label{eq:complex-row}
 |R_L(x/\sqrt\alpha)|\le
 C\ell^C e^{-BD/2+(\Im x)^2/2}+Ce^{-c\ell^2}.
\end{equation}
In fact \(|K_y(x)|=e^{(\Im x)^2/2}W_y(S)^\alpha\)
with \(S=|x|^2/(4\alpha)\). On the band use
Cauchy--Schwarz with \(E(J)\);
the second factor has at most polynomial size
by Stirling, the polynomial number of counts,
and \(W_y\le1\). This holds even for \(2\alpha<1\).
The off-band terms are Gaussian-small by separated
count means and the preceding tail estimates.
This proves \eqref{eq:complex-row} without an
algebraic kernel substitution.

We also record the exact Mehler formula for later
locality arguments, for \(s>0\):
\begin{equation}\label{eq:mehler}
 (e^{-s\mathcal N}F)(x)=
 \frac{e^{s/2}}{\sqrt{\cosh s}}e^{-x^2\tanh s/2}
 \int\phi_{\sqrt{\tanh s}}(u-x/\cosh s)F(u)\dd u ,
\end{equation}
where \(\phi_r\) denotes the Gaussian density of
standard deviation \(r\). It follows by the
Hermite generating kernel, or by differentiating
the displayed Gaussian kernel in \(s\) and
checking the oscillator equation and initial
delta kernel. The prefactor is uniformly bounded.
For bulk \(x\asymp\ell\) and any prescribed
\(M_0>0\), split \(s\) at
\(s_*=C_{M_0}D/\ell^2\). For \(s\ge s_*\)
the attenuation costs \(e^{-M_0D}\).
For \(s<s_*\) the integration center moves by
\(O(\ell s_*^2)=o(h)\) and the variance is
at most \(s_*\); leaving any fixed positive
margin in units of \(h\) costs \(e^{-c\ell^2}\).
Thus a local pointwise exponential rate of a
globally bounded function is preserved on
a smaller window by \(M\) and \(M^{-1}\),
using their finite signed time representations.
This includes bounded truncations of \(f\);
the identity atom is treated directly.

\subsubsection{Sharp gap-energy relation}\label{app:gapequality}

For the envelopes \(B,G\) defined at the start of this section, the localization theorem gives \(B>0\);
the depth gap estimate gives locally finite \(G\).
The local count bound of Lemma~\ref{lem:upper}
gives \(G>0\) locally uniformly by summing
complete gap lengths. The same estimates
give joint weak compactness of the empirical
count and gap-square measures, with locally
bounded densities and no endpoint atoms.
For the lower wall sum the shell count
\(O(\ell r^{1/3})\) up to \(r=\varepsilon\ell\)
and the \(O(\ell^{6/5})\) initial count.
The upper wall has \(O(h^2)\) nodes per
length-\(h\) window including the last window,
so its normalized count in a band of width
\(\varepsilon\ell\) is \(O(\varepsilon+h/\ell)\).
For gap squares use \eqref{eq:gapbudget}
and its partial integral version.

We first show \(BG^2\le4\pi^2\).
If a sequence of actual gaps centered at
\(x_\ell/\ell\in J'\Subset J\) has
\(hg\to G_0>0\), and \(E(J)\le e^{-BD}\)
with \(B>4\pi^2/G_0^2\), choose
\(2\pi/G_0<\omega_0<\sqrt B\).
Choose fixed \(T\) large so
\((1+T^{-2})\omega_0^2<B\).
By \eqref{eq:forwardpacket} and
\eqref{eq:inverse-window}, the signed input
packet at \(x_\ell\) of width
\(\sqrt{T^2+1}\) is exponentially small
on \(|\xi|\le\omega_0 h\).
The omitted reference past \(2\ell\) has
Gaussian-small input packet there.
For the convention \(\widehat h_0(\xi)=
\int e^{-i\xi v}h_0(v)\dd v\), choose
\(\widehat h_0=\cos(\pi\xi)\ind_{[-1/2,1/2]}\).
Plancherel gives
\(\int v^2|h_0|^2=\pi^2\int |h_0|^2\).
Choose \(\pi<R<\omega_0G_0/2\).
The function \(P(v)=(R^2-v^2)|h_0(v)|^2\)
is integrable, has positive integral, is
nonpositive for \(|v|\ge R\), and has
Fourier support in \([-1,1]\) by the
convolution and derivative rules.
Twice integrating the Fourier formula by
parts gives \(h_0(v)=O((1+|v|)^{-2})\).
Test the signed input with
\[
 e^{-(v-x_\ell)^2/(2(T^2+1))}
                   P(\omega_0h(v-x_\ell)).
\]
Its actual-input integral is nonpositive
because the gap contains the entire positive
part of the probe. Its reference integral,
by \eqref{eq:reference-density}, is
\((\rho_\alpha\int P+o(1))/(\omega_0h)>0\);
dominated convergence on the positive bulk and
Gaussian tails justify the rescaling.
Fourier inversion bounds their difference by
an exponentially small number, contradiction.
Select gaps approaching the upper envelope
by nested neighborhoods and successive indices;
the original lower-rate bounds persist on
the extraction. This proves the claimed inequality
at every point, including finiteness of \(B\).
The nonnegative test
\((\sin(v/2)/(v/2))^2\) in place of \(P\)
has value one at zero, integral \(2\pi\)
and the same Fourier support. The argument
then bounds every actual atom of mass \(M_i\)
at moving centers with macroscopic limit \(d\):
\begin{equation}\label{eq:sharp-atoms}
 \limsup h M_i\le 2\pi\rho_\alpha/\sqrt{B(d)} .
\end{equation}
Use a strict smaller local energy rate and then
let its margin tend to zero.

We record two common analytic estimates for use here and in the Gaussian wall argument. Suppose a function \(F\), analytic in the strip of height \(Th\) about a real center \(w\), has modulus at most \(\exp[(-b+T^2/2+o(1))D]\), \(D=h^2\), on each fixed-width mesoscopic substrip, and its double real zeros have lower limiting density \(\rho\) in the normalization \(h^{-2}\sum\delta_{(v_i-w)/h}\). Then
\begin{equation}\label{eq:common-strip}
 D^{-1}\log|F(w)|\le-b+T^2/2-2\pi T\rho+o(1)
\end{equation}
in the limiting sense (a zero at the center is harmless). Indeed map the strip by \(\zeta=\tanh(\pi(z-w)/(4Th))\), restrict to \(|\zeta|\le r<1\), divide by the finite Blaschke factors and apply the maximum principle. The double zeros subtract
\[
 2D^{-1}\sum_i
 \left(\log\frac r{|\tanh(\pi(v_i-w)/(4Th))|}\right)_+ .
\]
Bounded compactly supported minorants and then \(r\uparrow1\) give the stated cost, using
\[
 \int_{\R}\log\coth(\pi|v|/4)\dd v=\pi,
\]
which follows by integrating the odd-power logarithmic series. The optimized height \(T=2\pi\rho\) gives rate \(b+2\pi^2\rho^2\). These estimates are uniform whenever the growth and lower count bounds are uniform; finitely many omitted zeros do not affect the lower density.

For the second estimate, suppose the Gaussian packet \(D_V g\) has all-frequency bound \(C_Ve^{-a_V\xi^2/2}\) and, on each fixed band \(|\xi|\le Kh\), bound \(C_V(e^{-(r-\epsilon)D+c_V\xi^2/2}+e^{-(e-\epsilon)D})\), where \(a_V,c_V>0\) and \(r,e>0\). Fourier inversion at the packet center gives a pointwise decay rate at least
\begin{equation}\label{eq:common-inverse-rate}
 \min(e,a_V r/(a_V+c_V))
\end{equation}
with arbitrary strict losses. In fact the Gaussian bounds balance at \(\xi^2/D=2r/(a_V+c_V)\); outside a sufficiently large fixed band the all-frequency bound has any prescribed rate. The polynomial integration cost is absorbed in the loss.

For the reverse inequality, suppose a fixed bulk neighborhood has energy rate at least \(B_0>0\) and scaled maximum gap at most \(G_0\). Filling each mesoscopic interval by these gaps gives lower zero density \(1/G_0\). By \eqref{eq:complex-row} and \eqref{eq:common-strip}, the physical row has rate \(r_*=B_0/2+2\pi^2/G_0^2\) at arbitrary strict loss on a smaller fixed neighborhood.

Using \eqref{eq:physical-row}, apply a fixed
Gaussian packet to \(Hf_{\rm row}\), then undo
the final \(H\) by \eqref{eq:inverse-window}.
With \(V>1\) and \(c_V=V^2/(V^2-1)\), comparison
before that smoothing in \eqref{eq:forwardpacket}
gives on every fixed critical band
\[
 |D_V Mf|\le C(e^{-(r_*-\epsilon)D+c_V\xi^2/2}
                     +e^{-(B_0-\epsilon)D}).
\]
Here Gaussian tails beyond the fixed physical
neighborhood times the polynomial global norm
cost \(e^{-c\ell^2}\). Independently
\(|D_V Mf|\le C_Ve^{-a_V\xi^2/2}\).
Applying \eqref{eq:common-inverse-rate} with \(e=B_0\) gives the pointwise rate \(\min(B_0,a_Vr_* /(a_V+c_V))\) for \(Mf\).
The reverse radial comparison improves the
energy rate to
\(\min(2B_0,2a_Vr_* /(a_V+c_V))\).
Take \(V\) arbitrarily large but fixed.
At a point \(d\), choose any strict smaller
\(B_0<B(d)\) and larger \(G_0>G(d)\) on a
sufficiently small neighborhood, then take their
margins to zero. The definition of the envelope
gives
\[
 B(d)\ge\min(2B(d),B(d)/2+2\pi^2/G(d)^2).
\]
Since \(B(d)>0\), this implies the reverse inequality.
We have proved
\begin{equation}\label{eq:BG}
 B(d)G(d)^2=4\pi^2\qquad(0<d<1).
\end{equation}
The proof does not assume regular microscopic
spacing or convergence of the envelopes under
extraction.

For every joint empirical limit with densities
\(p,q\), summing complete gap lengths in fixed
intervals and the local maximum-gap inequality
give \(p\ge1/G\), \(q\le G\) after differentiation
at common Lebesgue points. Cauchy--Schwarz
on the same gaps gives \(pq\ge1\).
Finally \eqref{eq:forwardpacket} and the
all-frequency Gaussian bound give local
pointwise rates \(B(d)/2-\epsilon\) for \(f,Mf\)
by Fourier inversion at the packet center;
the individual count rates follow from
\(r_{\alpha,y}\asymp \ell^{-1}\) on the band.
These baseline estimates will be used at
arbitrarily small fixed strict losses.

\subsection{Unweighted counting rigidity and quantized spectral slopes}\label{app:rigidity}

Continue with the notation of Section~\ref{app:spectral}.
All local rates refer to the same original subsequence
until a further subsequence is expressly selected.
The positive row is \(U_{\rm row}=C_H Hf_{\rm row}\)
on the compact positive bulk, up to the error
\eqref{eq:physical-row}, and its linear version is
\(U_{\rm lin}=C_H HMf\). In particular the sign
of the physical row is the opposite of that of
\(R_L\), with both the value and first derivative
zero at occupied internal sites.

\subsubsection{Strict improvement in windows of excess counts}

Fix an interior point \(d\), and abbreviate
\(B=B(d)\), \(G=G(d)=2\pi/\sqrt B\).
Let \(x_\ell/\ell\to d\) and suppose the moving
count measures
\[
 h^{-2}\sum_i\delta_{(v_i-x_\ell)/h}
\]
have a vague limit \(\Pi\) with positive excess
over \(G^{-1}\dd v\). Each such limit dominates
\(G^{-1}\dd v\): the eventual upper gap bound on
every fixed neighborhood of \(d\) gives the lower
length count, and one then shrinks the neighborhood.
Write \(\Lambda=\Pi-G^{-1}\dd v\), and choose a
fixed compact interval \([-M_0,M_0]\) with
\(\Lambda([-M_0,M_0])>0\).

We prove that for every fixed radius \(W>0\)
there is a strict gain \(\delta>0\) such that
\begin{equation}\label{eq:barrier-rate}
 |f(x)|\le e^{-(B/2+\delta)D}
 \quad (|x-x_\ell|\le Wh)
\end{equation}
eventually along this sequence.
Apply the strip estimate \eqref{eq:common-strip} with \(T=\sqrt B\) and a fixed strict baseline \(B'/2<B/2\). For \(|z|\le R\) the row's log modulus divided by \(D\) is at most
\[
 -B'/2+T^2/2-2\int H_0((v-z)/T)\dd\Pi_\ell(v)+o(1),
\]
where \(H_0\) is a compactly supported Lipschitz minorant of the finite-strip Blaschke cost. It can be chosen with \(\int H_0\ge\pi-\varepsilon_0\) and \(H_0\ge c_R>0\) on \(|v|\le(M_0+R)/T\): take the disk radius to one, cap the singularity and truncate the outer tail. The lower bound \(c_R\) is independent of sufficiently small \(\varepsilon_0\). Uniform vague convergence over \(|z|\le R\) follows by a finite net of translates and local mass bounds. Thus the integral has lower limit at least
\((T/G)(\pi-\varepsilon_0)+c_R\Lambda([-M_0,M_0])\).
Choose \(\varepsilon_0\) small and then \(B'\) close to \(B\); since \(T^2=2\pi T/G=B\), this yields row rate \(B+\eta_R\), \(\eta_R>0\), on the radius-\(Rh\) window.

Choose \(R>3W\) and \(R^2>100(1+B)\) first.
Take a sufficiently large fixed \(V>1\) and
put \(T_1^2=V^2-1\),
\[
 d_1=\min(\eta_R/2,R^2/(16T_1^2)).
\]
The choice of \(R\) allows \(V\) so large that
\(d_1>B/(V^2-1)\).
For centers in the radius \(Rh/2\) window,
apply the width-\(T_1\) Gaussian packet to
\(Hf_{\rm row}\). Inside the enhanced row
window use the rate \(B+\eta_R\), and on
the surrounding fixed macroscopic neighborhood
use the baseline \(B-\varepsilon\) from
\eqref{eq:BG} and its Blaschke proof.
Leaving the enhanced window costs at least
\(R^2D/(8T_1^2)\), and leaving the fixed
macroscopic neighborhood costs \(e^{-c\ell^2}\).
The latter bound uses the polynomial global
row norm. With \(\varepsilon\) sufficiently
small after \(V\) is fixed, the packet has
rate \(B+d_1\) uniformly for real frequency.
Undo the final Gaussian by
\eqref{eq:inverse-window} and use
\eqref{eq:forwardpacket} before the final
smoothing to compare the row with \(Mf\).
On every fixed critical frequency band,
\[
 |D_V Mf|\le C(e^{-(B+d_1)D+c_V\xi^2/2}
                         +e^{-(B-\varepsilon)D}).
\]
The independent all-frequency Gaussian bound
is \(C_Ve^{-a_V\xi^2/2}\).
Balancing the bounds and integrating as in
Section~\ref{app:gapequality} yields the
pointwise rate
\[
 \min\left(B-\varepsilon,
          \frac{a_V(B+d_1)}{a_V+c_V}\right)>B/2
\]
at sufficiently small \(\varepsilon\), since
\(a_V/(a_V+c_V)=(1-V^{-2})/2\).
The reciprocal multiplier locality of
\eqref{eq:mehler} transfers this enhanced rate
to \(f\) on the smaller radius \(Rh/3\).
This proves \eqref{eq:barrier-rate}.
It does not require a large gap at \(x_\ell\).

\subsubsection{Two barriers: direct count-space contradiction}

Suppose two excess-count centers \(c_\ell^-<c_\ell^+\) surround a gap centered at \(z_\ell\), with \(hg_\ell\to G\), all three divided by \(\ell\) tending to \(d\), and both margins \(|z_\ell-c_\ell^\pm|/h\to\infty\). Put \(I=[c_\ell^-,c_\ell^+]\), \(\Delta_y=F_y-1\), and \(E_I=\sum_{t'_y\in I}r_{\alpha,y}|\Delta_y|^2\). The same gap probe as in Section~\ref{app:gapequality} gives
\begin{equation}\label{eq:intervalfloor}
 \liminf D^{-1}\log E_I\ge-B .
\end{equation}
Indeed, on a fixed critical frequency band at \(z_\ell\), the width-one estimate in \eqref{eq:forwardpacket} applies with \(\sqrt{E_I}\) in place of \(\sqrt{E(J)}\) and error of arbitrarily large exponential rate. For any fixed margin \(Ah\) to the endpoints, the coherent evaluation-vector tail is \(O(e^{-cA^2D})\), by the exponential Markov bound there with tilt of size \(Ah/\ell\). The diverging margins allow arbitrary fixed \(A\), also for the Gaussian overlap giving any fixed packet width. A strict improvement on \(B\) in \(E_I\) would therefore contradict the gap probe with \(2\pi/G<\omega_0<\sqrt{B+\epsilon}\).

Use the signed tilted law \(\zeta_y\), the pushforward of \(K_y\dd\sigma/r_{\alpha,y}^\alpha\) by \(x_y=\sqrt y\log(s/y)\), and \(L_y(z)=\int e^{zx}\dd\zeta_y(x)\). The possible zero atom contributes zero at the positive counts considered here. On any sufficiently small fixed count band \(J\) about \(d\), apply \eqref{eq:sharp-realcount-cont} with \(h_0=h\) and any \(\beta<B/2\). Its mesh condition holds since \(y\asymp\ell^2\), and its energy hypothesis follows from the definition of \(B(d)\) on a larger fixed band, including the Gaussian-small removed reference. Taking the two strict losses as small as desired, we obtain
\[
 |L_y(q+i\xi)|\le C_\epsilon
 \exp[-(B/2-\epsilon)D+Cq^2+Ch|\xi|],
 \qquad |q|,|\xi|\le h.
\]
All growth constants can be chosen on an initial compact bulk band independently of its subsequent shrinking.

For the cutoff work in the common log coordinate \(\lambda(v)=d\ell\log(v/(d\ell))\), \(v>0\), and use \(w(v)=(\phi_T*\ind_{\lambda(I)})(\lambda(v))\), \(w(0)=0\). Here \(T\) is large and fixed. On the tilted coordinate \(x_y\), this is the Gaussian-smoothed indicator of an interval \([A_y,B_y]\) with width \(t_y=T/a_y\), where \(a_y=d\ell/(2\sqrt y)\) stays between fixed positive constants; the endpoints are \((\lambda(c_\ell^\pm)-\lambda(t'_y))/a_y\). Fourier inversion, \eqref{eq:sharp-realcount-cont} at \(q=0\), and the all-frequency bound yield
\begin{equation}\label{eq:cutoff-signed-count}
 \left|\int w\,\dd\zeta_y\right|
 \le C\ell^C\exp[-(B/2-\epsilon-C_1/T^2)D].
\end{equation}
In this formula and below \(w\) is composed with the inverse tilted coordinate. Indeed the Fourier transform of the smoothed interval is bounded by its length times \(e^{-t_y^2\xi^2/2}\); completing the square with \(Ch|\xi|\) costs \(C_1D/T^2\), and \(|\xi|>h\) has arbitrarily large rate as \(T\) increases.

There is a stronger error estimate away from the two boundaries. If \(\operatorname{dist}(t'_y,\partial I)\ge Rh\), the difference between \(w\) and \(\ind_I(t'_y)\) is a signed sum of two smoothed one-sided tails with endpoints at distance at least \(cRh\) in \(x_y\). For a rightward tail \(g_A(x)=\int_{-\infty}^{x-A}\phi_{t_y}(u)\dd u\), \(A\ge cRh\), integrate by parts to obtain the exact transform
\[
 \int e^{-(q+i\xi)x}g_A(x)\dd x
   =\frac{\exp[-(q+i\xi)A+t_y^2(q+i\xi)^2/2]}{q+i\xi},
 \qquad q>0 .
\]
Pair this Fourier transform with \(L_y(q+i\xi)\); Fubini holds by the absolute real tilt bound. For a leftward tail reflect \(x\). Take \(q=c_2Rh/T^2\) with sufficiently small fixed \(c_2>0\) and \(T\) sufficiently large for \(q<h\). Completing squares as above gives the bound
\begin{equation}\label{eq:cutoff-count-tail}
 \left|\int [w-\ind_I(t'_y)]\,\dd\zeta_y\right|
 \le C\ell^C
 \exp[-(B/2-\epsilon+(c_3R^2-C_1)/T^2)D].
\end{equation}
The factor \(e^{-qA+(C+t_y^2/2)q^2}\) gives the negative \(c_3R^2/T^2\) contribution. For \(|\xi|>h\) use the absolute tilt bound; the Gaussian multiplier makes that part smaller than the displayed bound for large fixed \(T\). Constants \(C_1,c_3>0\) are independent of \(R,T,\epsilon\), for the indicated order of choices.

Choose \(R\) first with \(c_3R^2>C_1+1\). By \eqref{eq:barrier-rate} on sufficiently enlarged fixed windows and the reverse radial comparison, the individual counts within \(Rh\) of either endpoint satisfy \(|\Delta_y|\le e^{-(B/2+\delta)D}\) for some \(\delta>0\): the enlarged window margin can be taken large enough that the width-one Gaussian packet tails have rate greater than \(B/2+\delta\), and the all-frequency bound controls the remaining annular integral. Choose \(T\) next with \(C_1/T^2<\delta/4\) and sufficiently large for the preceding Fourier tails, then take the strict baseline loss \(\epsilon\) smaller than both \(\delta/4\) and \((c_3R^2-C_1)/(4T^2)\). On \(J\) we have \(|\Phi_\alpha(F_y)|\le C|\Delta_y|\le Ce^{-(B/2-\epsilon)D}\). Near the endpoints use the improved count bound and \eqref{eq:cutoff-signed-count}; away use \eqref{eq:cutoff-count-tail}. It follows in both cases that, with some \(\eta>0\),
\[
 \sum_{t'_y/\ell\in J}r_{\alpha,y}|\Phi_\alpha(F_y)|
 \left|\int w\,\dd\zeta_y-\ind_I(t'_y)\Delta_y\right|
 =O(\ell^C e^{-(B+\eta)D}) .
\]
The Gaussian-small missing reference in \(\int\dd\zeta_y=\Delta_y+O(e^{-c\ell^2})\) does not affect this estimate.

Finally, the exact secant row identity and separated count tails give
\[
 \int wU_{\rm row}\dd\sigma
 =\sum_{t'_y/\ell\in J} r_{\alpha,y}\Phi_\alpha(F_y)
                        \int w\,\dd\zeta_y+O(e^{-c\ell^2}),
\]
where \(U_{\rm row}=C_H Hf_{\rm row}\) is the globally polynomially bounded synthesis from \eqref{eq:physical-row}. Indeed, in a smaller physical band the omitted counts and source have Gaussian-small error by the exact row decomposition; outside it \(w\) is Gaussian-small in \(\ell\), and both the synthesis and the retained finite row have polynomial global bounds. On the physical band, the true row is nonnegative and vanishes on occupied sites; subtraction of the positive reference thus makes this pairing nonpositive up to \(O(e^{-c\ell^2})\). On the other hand \(\Phi_\alpha(F_y)\Delta_y\ge c|\Delta_y|^2\) on the compact positive ratio range. The right side is at least \(cE_I-o(E_I)\) by \eqref{eq:intervalfloor} and the preceding error estimate. This contradiction excludes the two-barrier configuration directly in count space, without a separate heat-space cutoff comparison or nonlinear linearization.

To obtain macroscopic rigidity, suppose \(p(d)>1/G(d)\) on a set of positive measure and choose a Lebesgue point \(d\) there. The moving strip averages
\[
 P_\ell(x)=\frac{\#\{i:|v_i-\ell x|\le h\}}{2h^2}
\]
are uniformly bounded on compact bulk bands by the window-count estimate, and converge weakly to \(p\) by interval averaging of the normalized count measures. On each of \([d-2s,d-s]\), \([d+s,d+2s]\), their averages for sufficiently small fixed \(s>0\) eventually exceed \(1/G(d)\) by a fixed positive margin. Select centers with that excess. By the defining upper gap envelope there are arbitrarily large indices with a gap in \([d-s/2,d+s/2]\) of scaled length at least \(G(d)-o(1)\). Diagonalize with \(s\downarrow0\), choosing the indices so that \(s\ell/h\to\infty\). The selected gap length tends to \(G(d)\); the two mesoscopic count limits dominate \(G(d)^{-1}\dd v\) and have positive excess on the compact interval \([-1,1]\), by the upper limit inequality for compact sets. This is the forbidden two-barrier configuration. Hence \(p=1/G\) almost everywhere, and \(pq\ge1,\ q\le G\) give \(q=G\).

\subsubsection{Weighted count transfer and the nonlinear comparison}

We prove the slope assertion directly on the
exponentially small weighted energy.
First the second-smoothed rate is, on a
sufficiently small fixed neighborhood of
each interior point \(d\),
\begin{equation}\label{eq:second-smoothed}
 |Hf(x)|\le e^{-(B(d)-\varepsilon)D}.
\end{equation}
Indeed the equality \eqref{eq:BG}, the
Blaschke row bound and \eqref{eq:forwardpacket}
evaluated at width one and frequency zero
give this rate for \(HMf\).
Use the reciprocal multiplier and the exact
conjugation
\[
 H e^{-s\mathcal N}F(x)=
 e^{-(1-e^{-2s})x^2/4}(HF)(e^{-s}x).
\]
This follows by inserting \eqref{eq:mehler}
and completing squares (the resulting
Gaussian variance is one). For \(s\) in a
small fixed interval the scaled argument
stays in a larger neighborhood at the same
rate; for larger \(s\) its attenuation is
\(e^{-c\ell^2}\). The global bound of
\(HMf\) and the finite signed inverse
measure prove \eqref{eq:second-smoothed}.

Fix a \(C^2\) lower test \(\psi\) for \(B\)
at \(d_0\), and put \(b_0=B(d_0)>0\).
Choose the analytic profile
\[
 V(d)=-\psi'(d_0)(d-d_0)
            +C_0(\sqrt{1+(d-d_0)^2}-1).
\]
For a sufficiently large fixed \(C_0\),
\(V+B\) has unique minimum \(b_0\) at \(d_0\)
on \((0,1)\): locally compare with the
second-order lower test, and away from it
use \(B\ge0\).
Choose compact intervals \(J_0\Subset J_1
\Subset(0,1)\) around \(d_0\) so that
\(V>b_0+3\) on the entire real complement
of \(J_0\), increasing \(C_0\) if necessary.
The profile has bounded first two derivatives
on a fixed complex strip and linear growth
at infinity. Use
\[
 b_\ell(x)=e^{-D V(x/\ell)},\qquad
 \gamma_W(x)=\frac{e^{-x^2/W^2}}{\sqrt\pi W},
 \quad w=\gamma_W*b_\ell,\quad E_w=\int wf^2,
\]
for fixed \(W>\sqrt2\).
Its logarithmic Lipschitz constant is \(O(1/h)\);
thus \(w/b_\ell=1+o(1)\) uniformly, and
\(|w^{(j)}|\le C_jh^{-j}w\) for \(j=1,2\).
The linear profile tails imply polynomial
times \(e^{-(b_0+3)D}\) exterior integrals
and a polynomial times \(e^{-D\inf V}\)
whole-line bound.

Extract from the original subsequence an actual
gap sequence with center \(z_\ell/\ell\to d_0\)
and \(hg_\ell\to G(d_0)\).
For each fixed \(W\),
\begin{equation}\label{eq:weightfloor}
 \liminf D^{-1}\log E_w\ge-b_0
\end{equation}
on this selected sequence. Otherwise weighted
Cauchy--Schwarz gives
\[
 |D_T f(z_\ell,\xi)|\le C_{T,W}\sqrt{E_w}
                                    b_\ell(z_\ell)^{-1/2}
\]
at any fixed width \(T\), using the log
Lipschitz bound in the reciprocal-weight
Gaussian integral. The last factor has
logarithmic rate zero because \(V(d_0)=0\).
A strict rate improvement would contradict
the sharp gap probe via \eqref{eq:inverse-window}.
This proves the floor on the selected sequence;
all baseline upper bounds from the original
\(B\) persist under extraction.

The fractional radial identity yields the
relative weighted count comparison
\begin{equation}\label{eq:weightedcounts}
 \sum_{t'_y/\ell\in J_1}
       b_\ell(t'_y)r_{\alpha,y}|\Delta_y|^2
                              \le CE_w+o(E_w).
\end{equation}
Indeed the Gamma variable
\(\sqrt{2\,\Gamma(my+1,1)}\) lies within a
fixed distance of \(t'_y=\sqrt{2my}\)
with uniformly positive probability, by its
mean, variance and the difference of square
roots. Its expected weight is therefore
bounded below by \(c b_\ell(t'_y)\).
Apply the weighted radial identity and compare
to the ordinary coherent packet of \(f\)
by Section~\ref{app:spectral}.
Outside the positive compact radial band
the weight is exponentially suppressed.
Within it the angular region separated from
the positive ray has Gaussian-small fractional
evaluation, and the narrow wedge differs
from the ordinary transform by Gaussian-small
error. On the fixed frequency band
\(|\xi|\le Kh\), the radial weight is at
most a fixed multiple of \(b_\ell(x)\)
in the positive wedge, since
\(|\sqrt{x^2+\xi^2}-x|\le Kh\).
Plancherel in packet frequency bounds the
integral by a constant times
\(\int wf^2\) using the log Lipschitz bound.
Outside the fixed frequency band use the
uniform Gaussian packet tail, and choose
\(K\) large enough compared with
\(b_0-\inf V\); the weighted area is
polynomial times \(e^{-D\inf V}\).
All discarded errors are \(o(E_w)\)
by \eqref{eq:weightfloor}. The coefficient
normalization and removed-reference error
then give \eqref{eq:weightedcounts}.

For every fixed real \(\lambda\) let
\[
 \mathcal L(U)=\int wU\dd\sigma+
                          \lambda\int w'U'\dd\sigma .
\]
The contact value and first derivative vanish
at all actual internal atoms. On the bulk
the subtracted reference has the smooth
density \(\rho\) of \eqref{eq:reference-density}.
Integration by parts against this density,
with a smooth macroscopic cutoff equal to
one on \(J_0\) and supported in \(J_1\),
gives the factor
\(-w\rho+\lambda(w'\rho)'\) times
the nonnegative physical row \(-R_L\).
This factor is nonpositive for sufficiently
large \(\ell\), since \(\rho\) is bounded
below and \(|\rho'|=O(\ell^{-2})\) there,
and the weight derivatives have relative
sizes \(O(h^{-1}),O(h^{-2})\).
The cutoff derivatives, outside terms,
and exact row and derivative errors
are \(o(E_w)\), by the exterior cost
and \eqref{eq:weightfloor}.
Thus \(\limsup\mathcal L(U_{\rm row})/E_w\le0\).

For the difference with the linear row use
the exact quadratic coefficient error on
\(J_1\). For every count in this band,
\[
 \begin{split}
 |\int wK_y\dd\sigma|
 &\le C w(t'_y)r_{\alpha,y}^\alpha
                   (|\Delta_y|+h^{-1})
                         +w(t'_y)O(e^{-c\ell^2}),\\
 \int |w'\partial_v K_y|\dd|\sigma|
 &\le C h^{-1}w(t'_y)r_{\alpha,y}^\alpha .
 \end{split}
\]
The first estimate follows by replacing
\(w(v)\) by \(w(t'_y)\), using the exact
signed count moment and
\[
 |w(v)/w(t'_y)-1|
       \le Ch^{-1}|v-t'_y|e^{C|v-t'_y|/h}
\]
in the Gaussian kernel bound.
For the second,
\(\partial_v K_y=(2\alpha y/v-v/2)K_y\);
on \(v\asymp t'_y\) this factor is
\(O(|v-t'_y|)\).
Outside \([t'_y/2,2t'_y]\) the separated
Poisson mean gives a Gaussian-small bound.
At \(0<v\le1\), removing one power from
\(v^{my}e^{-v^2/4}\) is harmless since
\(my>1\) for the band counts; the remaining
monomial is bounded by its value at one,
which has Gaussian-small size after
normalization. Thus no derivative at a
singular zero slot is used.
Multiply the two estimates by
\(r_{\alpha,y}^{1-\alpha}O(|\Delta_y|^2)\).
Since \(\sup_{J_1}|\Delta_y|\to0\) and
\(w\asymp b_\ell\), \eqref{eq:weightedcounts}
makes their sum \(o(E_w)\).
The off-band rows and derivatives are
Gaussian-small on the smaller physical
neighborhood by the exact row proof;
outside that neighborhood the suppressed
weights absorb the polynomial norms.
We conclude
\begin{equation}\label{eq:weightedcontact}
 \limsup\frac{\mathcal L(HMf)}{E_w}\le0 .
\end{equation}
This step uses relative weighted energy
rather than a polynomially accurate
linearization of the true row.

\subsubsection{Exact removal of the signed multiplier}

We justify replacement of \(M\) in
\eqref{eq:weightedcontact} by its positive
constant at infinity. For \(s=t/m\) in
the signed time representation
\eqref{eq:signedmultiplier}, put
\(q_s=e^{-s}\), \(A_s=(1-q_s)/2\),
\(\beta_s=(1+q_s)/2\). The exact coherent
kernel is
\[
 \langle H\delta_u,e^{-s\mathcal N}H\delta_v\rangle
 =(2\sqrt\pi)^{-1}
          e^{-A_s z^2-\beta_s l^2/4},
 \quad z=(u+v)/2,\quad l=u-v.
\]
Its derivative in \(u\) is the kernel times
\(-A_s z-\beta_s l/2\).
For any fixed \(s_0>0\), times \(s\ge s_0\)
give Gaussian-small kernels and derivatives
on the positive weighted bulk, since
the alternative exponent is
\(-(v-q_su)^2/4-(1-q_s^2)u^2/4\).
On the complement use the weight's strict
exterior cost and the polynomial total
variation of \(\sigma\).
Thus this part of the time integral is
uniformly \(o(E_w)\).

For \(0\le s\le s_0\) take \(s_0\) small
enough that \(a_s=q_s-W^{-2}>0\) with
a fixed positive margin. Define
\(c_s=1+A_s W^2\), \(W_s=W/\sqrt{c_s}\).
Completing the squares in the convolution
weight gives the exact identity
\[
 e^{-A_s z^2}w(z+l/2)=
 \int\gamma_{W_s}(z-X)\sqrt{c_s}e^{-A_sc_s X^2}
                       b_\ell(c_sX+l/2)\dd X.
\]
The same holds with \(w'\) and \(b_\ell'\).
For the extra factor \(z\) in the derivative
use
\(z\gamma_{W_s}(z-X)=
 X\gamma_{W_s}(z-X)+(W_s^2/2)\partial_X
 \gamma_{W_s}(z-X)\)
and integrate by parts in \(X\).
It replaces \(z b_\ell'\) within the
transformed integral by
\(c_sX b_\ell'-(W^2/2)b_\ell''\),
leaving the common scalar attenuation.
Therefore the following exact signed symbol
formula holds:
\begin{align}
 \mathcal L(He^{-s\mathcal N}f)
 &=\iint S_{\lambda,s}(X,\xi)|D_{W_s}\sigma(X,\xi)|^2
               \frac{\dd X\,\dd\xi}{2\pi\sqrt\pi W_s},
       \label{eq:weighted-symbol}\\
 S_{\lambda,s}
 &=\sqrt{c_s}e^{-A_sc_sX^2}
 \Re\int\frac{e^{-a_s l^2/4-i\xi l}}{\sqrt{4\pi}}
 \bigl[b_\ell(c_sX+l/2)\notag\\[-1mm]
 &\qquad-\lambda(\beta_s l/2+A_sc_sX)
                   b_\ell'(c_sX+l/2)
          +\lambda A_s W^2 b_\ell''(c_sX+l/2)/2\bigr]\dd l.
       \notag
\end{align}
For verification, the product of the two
packet windows contributes
\(e^{-(z-X)^2/W_s^2-l^2/(4W_s^2)}\).
Fourier inversion in \(l\) produces the
remaining kernel since
\(\beta_s-W_s^{-2}=q_s-W^{-2}=a_s\).
Taking the real part symmetrizes the double
kernel against the real signed measure.
The identity holds first for compact
measures, which includes \(\sigma\);
the following bounds also give absolute
integrability of all the transformed terms.

For \(|\xi|\le Kh\) with fixed \(K\), shift
the integration contour to
\(l=g-2i\xi/a_s\) with \(g\) real.
In the macroscopic argument this is inside
the fixed analytic strip. Taylor expansion
in the imaginary direction has purely
imaginary first-order term and real
quadratic error \(O(Dh^2/\ell^2)=O(h^{-2})\).
Real shifts cost \(e^{C|g|/h}\) by the
log Lipschitz bound. The first two weight
derivatives cost respectively \(C/h,C/h^2\).
After the Gaussian \(g\)-integration,
\[
 |S_{\lambda,s}(X,\xi)|
 \le C_K b_\ell(X)e^{-cA_s X^2}e^{-\xi^2/a_s}.
\]
In this bound replace \(b_\ell(c_sX)\)
by \(b_\ell(X)e^{CA_s W^2|X|/h}\), and
absorb this linear exponential and the
factor \(1+A_s|X|/h\) into half the
quadratic attenuation, with a uniform
constant even as \(A_s\downarrow0\).
For \(|\xi|>Kh\), stop the contour shift
at \(-2i\,\operatorname{sgn}(\xi)Kh/a_s\).
The bound then holds with the frequency
factor replaced by
\[
 \exp[-K^2D/a_s-2Kh(|\xi|-Kh)/a_s].
\]
The local mass bound gives
\(|D_{W_s}\sigma|\le C_W\).
Hence the high-frequency integral is
\(o(E_w)\) uniformly in \(s\) for
sufficiently large fixed \(K\), and
so is the low-frequency integral
outside \(X/\ell\in J_0\).
In the retained region the attenuation
is at most \(e^{-c'A_s\ell^2}\).

To compare the remaining integral to the
true energy, the Gaussian product identity
gives exactly
\begin{align}
 \int(\gamma_{W_s}*b_\ell)(x)f(x)^2\dd x
 &=\iint
 \frac{(\gamma_1*b_\ell)(X)}{\sqrt{\widetilde a_s}}
 e^{-\xi^2/\widetilde a_s}
 |D_{W_s}\sigma(X,\xi)|^2
 \frac{\dd X\,\dd\xi}{2\pi\sqrt\pi W_s},
 \quad \widetilde a_s=1-W_s^{-2}.
 \label{eq:positive-symbol}
\end{align}
Indeed the midpoint integration in the
product of two heat kernels contributes
\(\gamma_1\) and \(e^{-l^2/4}/\sqrt{4\pi}\).
The packet product contributes the
\(W_s\) window and \(e^{-l^2/(4W_s^2)}\);
Fourier inversion of the remaining
Gaussian gives the displayed symbol.
Here \(\gamma_1\) is the Gaussian of
variance \(1/2\). Since
\(\widetilde a_s=a_s+A_s\ge a_s>0\),
and the convolutions of \(b_\ell\) at
these bounded widths are uniformly
comparable to \(b_\ell\), the right
side controls the integral of
\(b_\ell(X)e^{-\xi^2/a_s}|D_{W_s}\sigma|^2\)
by \(CE_w\). This establishes the bound
\[
 |\mathcal L(He^{-s\mathcal N}f)|
              \le C e^{-c'A_s\ell^2}E_w+o(E_w)
\]
uniformly for \(0<s\le s_0\).
The nonidentity part of the finite signed
time measure in \eqref{eq:signedmultiplier}
has no atom at zero. Dominated convergence
in the preceding estimate, together with
the large-time estimate, proves
\[
 \mathcal L(HMf)=M_\infty\mathcal L(Hf)+o(E_w).
\]
Since \(M_\infty>0\), \eqref{eq:weightedcontact}
implies
\begin{equation}\label{eq:gaussian-contact}
 \limsup \mathcal L(H^2\sigma)/E_w\le0
                     \quad(\lambda\in\R).
\end{equation}

\subsubsection{Selection of the slope}

At \(s=0\), put \(a_W=1-W^{-2}\). The positive symbol in
\eqref{eq:positive-symbol} is
\[
 S_E=(\gamma_1*b_\ell)(X)\frac{e^{-\xi^2/a_W}}{\sqrt{a_W}}.
\]
The signed symbol \eqref{eq:weighted-symbol}
is now
\[
 \Re\int\frac{e^{-a_W l^2/4-i\xi l}}{\sqrt{4\pi}}
       [b_\ell(X+l/2)-\lambda(l/2)b_\ell'(X+l/2)]
                                                   \dd l .
\]
Use the same shifted Gaussian contour.
Uniformly for \(|\xi|\le Kh\),
the weight ratio on bounded Gaussian \(g\)
tends to \(e^{i\theta}\),
\(\theta=V'(X/\ell)\xi/(a_W h)\).
Indeed its exponent is
\(i\theta+O(|g|/h+|l|^2h^{-4})\).
The derivative ratio is
\(-V'(X/\ell)/h+O(|l|h^{-4})\),
producing \(1-i\lambda\theta\) in the bracket.
The Gaussian tails are dominated by
\(C_K(1+|g|/h)e^{C|g|/h}\).
As \((\gamma_1*b_\ell)/b_\ell\to1\)
uniformly, this proves
\begin{equation}\label{eq:symbol-limit}
 \frac{S_{\lambda,0}}{S_E}
   =\cos\theta+\lambda\theta\sin\theta+o(1)
                       \quad (|\xi|\le Kh).
\end{equation}

The probability measure
\(S_E|D_W\sigma|^2\dd X\,\dd\xi/
 (2\pi\sqrt\pi W E_w)\) concentrates at
\(X/\ell=d_0,\ \xi^2/D=b_0\) in the
following sequential sense. For each
prescribed neighborhood of these two
values choose a sufficiently large
fixed \(W\), then let \(\ell\to\infty\)
along the selected gap subsequence.
To prove this, \eqref{eq:second-smoothed}
and \eqref{eq:inverse-window} for
variance two imply, on a smaller fixed
neighborhood of \(d\in J_1\),
\[
 |D_W\sigma(X,\xi)|\le C_W\min\left(
   1,\exp[-(B(d)-\varepsilon)D+\xi^2/(1-2/W^2)]\right).
\]
The window tail beyond the larger
macroscopic neighborhood is Gaussian-small,
using the global bound of \(H^2\sigma\).
For \(z=\xi^2/D\) in a fixed bounded range
the positive energy exponent cost is
therefore at least
\[
 V(X/\ell)+z/a_W+
  2(B(d)-\varepsilon-z/(1-2/W^2))_+.
\]
As \(W\to\infty\) this tends uniformly on
fixed bounded ranges to
\(V(X/\ell)+B(d)+|z-B(d)|\), at
arbitrarily small strict losses.
Outside a prescribed spatial neighborhood
of \(d_0\) the lower semicontinuous
function \(V+B\) is separated from \(b_0\)
on the compact bulk, by the unique
minimum property. A finite cover by
the local rate neighborhoods, with the
variation of \(V\) and the strict rate
loss small relative to that separation,
gives an exponent strictly greater
than \(b_0\) on the excluded region
for large fixed \(W\).
Near \(d_0\) use its own baseline rate
\(b_0\) and the continuity of \(V\)
to exclude every prescribed frequency
margin from \(b_0\).
Outside \(J_1\) the weight is suppressed
at rate greater than \(b_0+3\).
For \(|\xi|>Kh\) use the positive
Gaussian symbol or the stopped-contour
bound, taking \(K\) sufficiently large.
The excluded integrals are therefore
polynomial times \(e^{-(b_0+c)D}\),
hence \(o(E_w)\) by \eqref{eq:weightfloor}.
The signed integral has the same
property there: use the bounded ratio
\eqref{eq:symbol-limit} on the fixed
band and the explicit stopped-contour
bound off it. This proves the stated
sequential concentration, without
assuming a pointwise energy limit at
every moving center.

If \(\cos\theta_0+\lambda\theta_0
\sin\theta_0>0\) for some fixed
\(\lambda\), where
\(\theta_0=-\sqrt{b_0}\psi'(d_0)\),
first choose sufficiently small position
and frequency neighborhoods, then
sufficiently large fixed \(W\).
The even symbol ratio has a uniform
positive margin on both signs of
frequency in these neighborhoods.
By concentration and \eqref{eq:symbol-limit}
this contradicts \eqref{eq:gaussian-contact}.
Thus
\(\cos\theta_0+\lambda\theta_0\sin\theta_0
\le0\) for every real \(\lambda\), giving
\(\theta_0\sin\theta_0=0,\ \cos\theta_0\le0\).
In particular
\begin{equation}\label{eq:oddslopes}
 \sqrt{B(d_0)}\,\psi'(d_0)
                         \in\pi(2\mathbb Z+1).
\end{equation}
The original envelope at the test point,
not an envelope recomputed on the
selected gaps, occurs in this assertion.

Finally \(S=2B^{3/2}/3\) is finite positive
and lower semicontinuous, and a smooth
lower test \(l\) for \(S\) induces the
test \((3l/2)^{2/3}\) for \(B\).
Consequently every such test has slope
in the odd multiples of \(\pi\).
If the graph lay strictly below a chord,
perturb the chord's slope slightly to
avoid this closed discrete set, leaving
the endpoint differences strictly above
the interior difference. Lower semicontinuity
gives an interior minimum after subtraction,
hence a forbidden affine lower test.
Thus \(S\) is concave and continuous.
At a differentiability point \(d\), minimize
\(S(x)-S(d)-S'(d)(x-d)+j(x-d)^2\)
on a small compact neighborhood.
Its minimizers \(x_j\to d\) satisfy
\(j|x_j-d|\to0\) by differentiability and
comparison with \(x=d\). Their quadratic
lower tests have slopes
\(S'(d)-2j(x_j-d)\to S'(d)\).
Closedness gives odd slopes almost everywhere.
Concavity makes the slopes nonincreasing,
and on compact interior intervals only
finitely many discrete slopes are possible,
so \(S\) is locally piecewise affine.
In particular \(G=2\pi/\sqrt B\) is now
continuous on the interior. By finite
coverage the sharp upper gap and atom
bounds are uniform on compact intervals
up to \(o(1)\) in scaled units.
The joint limits satisfy
\(pG=1,\ q=G\).
Expanding the squared deviations of gaps
and using the ordinary length Riemann
sum gives
\[
 \frac1{\ell h}\sum_{v_i/\ell\in J}
                 (hg_i-G(v_i/\ell))^2\to0
\]
on every compact interior interval \(J\),
using complete gaps and ignoring the
vanishing boundary contributions.
For masses, \eqref{eq:sharp-atoms} yields
\(hM_i\le\rho_\alpha G(v_i/\ell)+o(1)\)
uniformly on \(J\).
The depth-uniform mass estimate
\eqref{eq:localmass} gives
\(\ell^{-1}\sum_{v_i/\ell\in J}M_i
\to\rho_\alpha|J|\), by partition into
unit intervals.
Thus the mean normalized deficit from
\(\rho_\alpha G\) tends to zero, using
the count limit \(pG=1\).
Its negative part is uniformly \(o(1)\)
per atom and both summands are bounded,
so the squared deficits tend to zero
in the same normalization. No uniform
lower bound on individual scaled masses
is asserted. Together with the gap-rate identity and quantized slopes proved above, this completes the proof of Lemma~\ref{lem:spectral}.

\subsection{Sharp determinant tail budgets and density selection}\label{app:tailselection}

\subsubsection{Gaussian chamber determinant bounds}

We first give the Gaussian determinant estimate
used below, including its uniformity in the rank
and the possibility of zero intensity. For the
ordinary variance-two Gaussian kernel and its
reflection on the half-line, the normalized cross
determinants of increasing lists \(X,Z\) satisfy
\begin{equation}\label{eq:gaussian-det}
 \mathscr R_{\rm G}(X,Z)\ge
 e^{-\|X-Z\|^2/4},\qquad
 \mathscr R_{\rm refl}(X,Z)\ge
 \tfrac12e^{-\|X-Z\|^2/4}.
\end{equation}
The coordinates here are physical unit-variance
coordinates, and positive common kernel constants
are immaterial.

For a list of length \(n\), use the convex chambers
\[
 \mathcal D_A=\{u_1<\cdots<u_n\},\qquad
 \mathcal D_D=\{|u_1|<u_2<\cdots<u_n\}.
\]
For \(n=1\) use the whole line in the second
definition. The killed Brownian heat kernel
\(k_t^{\mathcal D}(x,z)\) on either chamber is
strictly positive and smooth for interior
endpoints. We verify the estimates
\[
 \nabla_z^2\log k_t^{\mathcal D}\preceq-t^{-1}I,
 \qquad
 \|\nabla_x\nabla_z\log k_t^{\mathcal D}\|
                                                   \le t^{-1}.
\]
Approximate the killed kernel by the Gaussian
bridge restricted to the chamber at the
\(2^N-1\) intermediate dyadic times.
The survival factor is jointly log-concave
in the endpoints by Pr\'ekopa's theorem:
the bridge mean is affine in the endpoints,
its covariance is constant, and its
restriction set is convex.
Multiplication by the free Gaussian gives
the first inequality at each level \(N\).
For the second, at level zero the free
kernel has mixed Hessian \(t^{-1}I\).
At the next level compose two grid kernels
of durations \(t_1,t_2\). Their midpoint
density has negative log-Hessian at least
\((t_1^{-1}+t_2^{-1})I\).
Differentiating the log integral in unit
endpoint directions gives the covariance of
the two respective directional scores.
By induction their midpoint gradients have
norms at most \(t_1^{-1},t_2^{-1}\).
The Brascamp--Lieb variance inequality
\cite{BL} on the convex chamber and
Cauchy--Schwarz bound the covariance by
\[
 \frac{t_1^{-1}t_2^{-1}}{t_1^{-1}+t_2^{-1}}
                            =(t_1+t_2)^{-1}.
\]
The differentiations on compact endpoint
sets are justified by the finite Gaussian
grid integrals. The grid kernels decrease
to the killed kernel, because a Brownian
bridge hitting one of the chamber's flat
boundary hyperplanes crosses it immediately
almost surely. The Hessian inequalities
pass to the limit in their integrated
segment and rectangle versions for the
log kernels. Smoothness and positivity of
the limit then recover the differential
statements. These properties also follow
directly from the finite reflection
formula: antisymmetrize the free kernel
over coordinate permutations for
\(\mathcal D_A\), or over permutations
and even sign flips for \(\mathcal D_D\).
The sum solves the heat equation with
zero boundary and the prescribed
initial mass; strict positivity follows
from positive bridge survival probability.

At time two the mixed Hessian bound, integrated over the interpolation square from \(X\) to \(Z\), gives
\[
 -\log\frac{Z_{\mathcal D}(X,Z)}
 {\sqrt{Z_{\mathcal D}(X,X)Z_{\mathcal D}(Z,Z)}}\le\|X-Z\|^2/4,
 \quad Z_{\mathcal D}=k_2^{\mathcal D}.
\]
For \(\mathcal D_A\) the reflection formula identifies this with the ordinary normalized Gaussian Gram determinant.

For \(\mathcal D_D\), let \(k^\pm(X,u)\)
be the determinants of the time-one
one-particle kernels
\(\phi(u_j-X_i)\pm\phi(u_j+X_i)\)
on \(0<u_1<\cdots<u_n\).
Summing the signs in the finite
reflection formula gives, for positive
ordered \(X,u\) and \(u^-=(-u_1,u_2,\ldots)\),
\[
 k_1^{\mathcal D_D}(X,u)=\tfrac12(k^++k^-),
 \quad
 k_1^{\mathcal D_D}(X,u^-)=\tfrac12(k^+-k^-).
\]
The same identities hold when the first
endpoint is zero by continuity.
The positivity of both killed kernels
implies \(|k^-|\le k^+\).
Adding the integrals over the two halves
of the chamber shows
\[
 2Z_{\mathcal D_D}(X,Z)=
 D_{\rm refl}(X,Z)+\int k^-(X,u)k^-(Z,u)\dd u,
\]
where \(D_{\rm refl}=\int k^+(X,u)k^+(Z,u)\dd u\)
is the determinant of the reflected
variance-two kernel by Cauchy--Binet.
Thus \(2Z_{\mathcal D_D}(X,Z)\le2D_{\rm refl}(X,Z)\)
and \(2Z_{\mathcal D_D}(X,X)\ge D_{\rm refl}(X,X)\),
with the analogous diagonal inequality at \(Z\).
These inequalities give the second bound
in \eqref{eq:gaussian-det}.
All comparisons pass to confluent jets
by divided differences, since the within-list
Vandermonde factors cancel in normalized
determinants. At zero for the reflected
kernel, take the limit in the square of
the physical coordinate, with complete
monomial-coordinate jets. The consecutive
even-power minor is strictly positive
in these limits. No lower bound on the
separation of the original entries was
required.

\subsubsection{Relative fractional Gram comparison without separation}

In coherent coordinates \(a=v/\sqrt2\) the pure fractional reference kernel (up to a positive constant) is
\[
 K_m(a,b)=m e^{-(a^2+b^2)/2} E_m((ab)^m),
 \qquad K_1(a,b)=e^{-(a-b)^2/2},\quad m=2\alpha.
\]
We establish a relative form bound allowing both a macroscopic band and a growing range of depths. Let the union of the two lists have \(n\) slots in \([r,R]\), \(r\ge1\). Initially take distinct positive slots. The span \(\mathcal E\) of ordinary coherent vectors \(e_a=(e^{-a^2/2}a^j/\sqrt{j!})_{j\ge0}\) is invariant under the annihilation operator \(D_0\psi_j=\sqrt j\psi_{j-1}\), with \(D_0e_a=ae_a\). Its restriction \(T\) satisfies
\[
 TT^*-T^*T\preceq I_{\mathcal E},
\]
by the canonical commutator and compression of \(D_0^*\). In Schur form with increasing eigenvalues, \(T=D+U\), \(D=\operatorname{diag}(a_i)\), \(U\) strictly upper triangular. Taking the trace on the first \(j\) coordinates gives \(\sum_{i\le j<k}|U_{ik}|^2\le j\).
Recursively bisecting the leading \(p\)-square block expresses its strict upper triangle as at most \(\lceil\log_2(2p)\rceil\) levels of disjoint rectangular crossing blocks, each level of operator norm at most \(\sqrt p\). In particular \(\|U\|\le\sqrt n\lceil\log_2(2n)\rceil\). If \(n(x)=\#\{a_i\le x\}\le Q(1+x)^{2\gamma}\), \(\gamma<1\), partition the columns into shells \([r_j,2r_j)\), \(r_j=2^j r\). Each shell lies in the leading \(n(2r_j)\)-square block. Consequently
\[
 \|UD^{-1}\|\le
 \min\left\{\frac{\sqrt n\lceil\log_2(2n)\rceil}{r},
 C_\gamma\sqrt Q\log(2+n)r^{\gamma-1}\right\},
\]
where the second bound is used when the count hypothesis holds, by the geometric sum.

Assume \(\|UD^{-1}\|\) is sufficiently small. Fix a small \(\theta>0\) and let \(\Gamma\) be the boundary of the sector defined by \(r/2\le|z|\le2R\) and \(|\arg z|\le\theta\). On \(\Gamma\), the diagonal resolvent obeys \(\|D(z-D)^{-1}\|\le C_\theta\) and \(\|(z-D)^{-1}\|\le C_\theta/|z|\). Factoring \(z-T\) and using the Neumann series yields \(\|(z-T)^{-1}\|\le2C_\theta/|z|\).
Put \(R_m(z,w)=m E_m((zw)^m)e^{-zw}-1\). The sector estimate of Section~\ref{app:spectral} gives \(|R_m(z,w)|\le Ce^{-c|zw|}\) for sufficiently small \(\theta\), with the positive-real branch. For \(F=\sum c_i e_{a_i}\), \(G=\sum d_i e_{a_i}\), double Cauchy integration gives
\[
 \begin{split}
 &\sum_{i,j}c_i\overline{d_j}[K_m(a_i,a_j)-K_1(a_i,a_j)]\\
 &\quad=\frac1{(2\pi i)^2}\oint_\Gamma\oint_\Gamma
 R_m(z,w)\langle(z-T)^{-1}F,(\overline w-T)^{-1}G\rangle
 \dd w\,\dd z .
 \end{split}
\]
The inner product is linear in the first argument; expansion in the coherent eigenvectors proves the identity by scalar residues. Integration of \(|\dd z|/|z|\) bounds this mixed form by \(\epsilon\|F\|\|G\|\), where
\[
 \epsilon=C(1+\log(2R/r))^2e^{-cr^2}.
\]
The same bound passes through ordered perturbations and divided differences to shared or confluent slots, without any lower bound on their separation.

For two lists in their respective Gaussian-orthonormal bases the cross matrix is a contraction with determinant \(\mathscr R_{\rm G}\). Its smallest singular value is at least \(\mathscr R_{\rm G}\ge e^{-J/4}\), where \(J\) is their squared physical displacement by \eqref{eq:gaussian-det}. The mixed error has operator norm at most \(\epsilon\). If \(\epsilon e^{J/4}\le1/2\), multiplying by the inverse cross matrix and using \(|\log|\det(I+E)||\le2n\|E\|\) gives
\[
 |\log\mathscr R_m-\log\mathscr R_{\rm G}|\le Cn\epsilon e^{J/4}.
\]
The diagonal normalizers cost at most \(Cn\epsilon\). Positivity of fractional ordered minors follows from the monomial expansion. Thus no inverse estimate on a raw coordinate Gram matrix is needed.

In particular, for total rank \(n=O(\ell^{4/3})\) on a fixed positive macroscopic band \([\delta\ell,C\ell]\), the first bound on \(\|UD^{-1}\|\) is \(o(1)\). We obtain
\begin{equation}\label{eq:relative-gram}
 (1-e^{-c\ell^2})K_1\preceq K_m\preceq(1+e^{-c\ell^2})K_1 ,
\end{equation}
and for \(J=O(h^2)\),
\begin{equation}\label{eq:relative-normalized}
 \log\mathscr R_m=\log\mathscr R_{\rm G}+O(e^{-c'\ell^2}).
\end{equation}

\subsubsection{Right and left polynomial projection witnesses}

For \(1/2\le\alpha<3\), the required right exterior projection witnesses have already been established with polynomial cost \eqref{eq:upperwitness}; for \(2<\alpha<3\) use the suffix \(C_{\rm hi}\) after the prescribed prefix deletion.

At Shannon we also need a left test
interval of positive reference mass.
If \(a>0\), use \([a/4,a/2]\);
the moment-ratio derivative of the
row gives \(R_L(2\sqrt t)\ge c_a>0\)
there, by integrating
\(R_L'(s)\le\log(s/a)<0\) from \(a\),
where the derivative is in intensity
coordinates.
If \(a=0\), the uniform positive lower
bound \(\theta_y\ge\theta_0\ge c>0\)
from Section~\ref{app:gram} implies
no positive stationary contact below
\(c\), and
\(R_L(2\sqrt t)\le t(\log(t/c)-1)<0\)
on \(0<t<c\), by integrating the
same derivative inequality from zero.
Use \([c/4,c/2]\) inside this first
empty gap. The signs and row magnitudes
are strict uniformly in \(b\).

The positive reference has full support
at positive intensities. To verify this
from its compensated L\'evy construction,
the density \(\Pi_\alpha(t)\) is
strictly positive on the positive
axis and is asymptotic to \(t^{-2}\)
at zero. The compensated sum with
jump sizes at least \(\delta\) has a
deterministic positive drift tending
to infinity as \(\delta\downarrow0\),
plus a finite negative compound
Poisson sum. For sufficiently small
\(\delta\), the event of precisely one
jump of an appropriate size in any
fixed open subinterval of \((\delta,\infty)\)
has positive probability and places
the resulting log intensity in any
given target interval. The independent
remaining compensated jumps have
variance \(\int_0^\delta t^2\Pi_\alpha(t)\dd t
\to0\); with positive probability they
lie in an arbitrarily small neighborhood
of zero. Choose the single-jump
target strictly inside the requested
interval. Thus the log law has full
support on the real line, and the
positive intensity weighting preserves
it. In particular the left test
has fixed positive reference mass.

For \(a>0\) let \(c_0=a/8\);
for \(a=0\) let \(c_0=c/8\), with
\(c\) chosen as above. Use at Shannon
\[
 P(s)=-(s-a)(s-b)(s-c_0)(s-B_+),
                              \quad B_+=b+3L.
\]
It is positive on the left test
when \(a>0\), negative there when
\(a=0\), and the multiplied physical
row is uniformly positive on the test.
It vanishes in all retained jets,
including both artificial endpoint
derivatives and the normalized
zero pair when \(a=0\).
The Shannon density \(H_0(v)=(1+v)^{-2}\)
has alternating derivatives of
strict sign. Since the polynomial has
negative leading coefficient and
nonnegative roots,
\(P(\partial_v)H_0<0\) on the whole
half-line. Integration by parts
writes \(Pg_1\) as a polynomial
minus a positive CM term. If \(a=0\)
the constant coefficient of \(P\)
is zero and the density of this
last term has a finite first moment,
so the zero jet is well-defined.
The count-shift proof of
Section~\ref{app:witness} at Shannon
gives negative far-count coefficients
and polynomial retained norm on
a sufficiently large linear cutoff.
For a query inside the first gap or
below the lower endpoint, sorting the
query row crosses complete pairs only.
The CM and appended-highest-count
residual signs are consequently still
nonnegative by the same ordered
Cauchy--Binet minors. Applying the
finite projection residual to the
multiplied row gives the desired
left polynomial witness.
This uses only the positive intensity
axis, including at zero dark current.

\subsubsection{One-sided displacement costs}

For Shannon, the pure reference is
exactly the reflecting Gaussian kernel:
\[
 \sum_y r_{2,y}^{-1}W_y(s)W_y(t)
  =2e^{-s-t}\cosh(2\sqrt{st})
  =e^{-(u-u')^2/4}+e^{-(u+u')^2/4}.
\]
On any fixed linear cutoff \(Y=\lceil C_1b\rceil\),
the logarithmic ratio of the actual
secant weights to the pure reference
has variation \(O(\log b)\).
Indeed the inward variation is bounded
by Section~\ref{app:rankshift},
and on the outward count tail
\(F_y=F_y^0H_y^0\) is nonincreasing.
The function \(\log F/(F-1)\) is
nonincreasing as a function of \(F\);
its log variation on the tail is
bounded by its endpoint range,
\(O(\log b)\), from
\(cW_y(b)\le q_y\le Cr_{1,y}\)
and the factorial bounds.
The reference ratio \(r_2/r_1\)
has finite log variation.
The relative linear count cutoff
proof of Section~\ref{app:displacement}
applies to the pure reference as
well as the actual weights: the
confluent count ensemble has the
same gamma tail bound, with the
upper modifier simply set to one.
Hence \eqref{eq:rankvariation} and
\eqref{eq:gaussian-det} give at rank
shift at most two
\[
 -\log\mathscr R_*(V,T)
       \le\|u(V)-u(T)\|^2/4+C\log b.
\]
This includes unaligned zero clusters
in the normalized intensity coordinate.

For \(\alpha<1\), the variation relative
to the pure reference is uniformly
bounded on the entire axis.
By \eqref{eq:relative-normalized} and
\eqref{eq:rankvariation}, on fixed
positive macroscopic bands and at
rank shift at most two and squared
physical displacement \(O(h^2)\),
\[
 -\log\mathscr R_*(V,T)
        \le\|v(V)-v(T)\|^2/4+O(1).
\]
For right queries we may delete
equal complete low prefixes of
the row and column lists so that all
surviving slots lie in such a band.
The pure ratio deletion proof of
Section~\ref{app:witness} is an
inequality on the same kernel and
applies because the deleted columns
lie below the anchor queries.
It does not require deleting any
terms in the positive quadrature.
The exterior witness persists since
deleting feature constraints increases
the projection residual.
This also handles \(\alpha=1/2\).

For the super-Shannon range, use the proxy coefficients of Section~\ref{sec:proxy}.

Take the narrower comparison cutoff
\(Y_b=\lceil b+b^{11/12}\rceil\).
We verify that its relative error is
at most \(e^{-cb^{5/6}}\) at rank
\(n=O(b^{2/3})\), for all lists of
intensities at most \(b+C\sqrt b\).
Apply the same replacement argument of Section~\ref{app:displacement} at the common maximum \(S=b+C'\sqrt b\), with \(C'\) sufficiently large. For the proxy (and hence the true weights), Stirling gives
\[
 \log a_K\le 2\alpha S-cD(K\Vert S)+C\quad(K\ge S),
 \qquad
 \log a_j\ge 2\alpha S-Cb^{2/3}\quad(|j-S|\le b^{5/6}).
\]
Here the Gamma log weight is \(2\alpha S-2\alpha D(K\Vert S)-\tfrac12\log(1+K)+O(1)\); the proxy modifier is bounded by \((\alpha-1)D(K\Vert S)+O(1+(K-S)/\sqrt b)\). The linear remainder is absorbed by a small fraction of the rate and a constant. The lower bound follows from the quadratic rate and the nonnegative modifier. Choose a vacant replacement in \(|j-S|\le b^{5/6}\), possible because \(m=O(b^{2/3})\).
Even discarding the factorial denominator, \(E(K)\ge cD(K\Vert S)-Cb^{2/3}-2m\log K\).
For \(Y_b<K\le2S\) the rate is at least \(c'b^{5/6}\), dominating \(b^{2/3}\log b\); beyond \(2S\) it grows at least as \(c'K\log(K/b)\).
The relative loss is therefore \(O(e^{-c''b^{5/6}})\), including all confluent limits.

On \([0,Y_b]\), \eqref{eq:proxy-curvature} and \(\psi'(z)\ge1/z\) give the sharper curvature \(\kappa_b=(\alpha+1-o(1))/b\); below \(b\) the bound is \(2\alpha/(b+1/(2\alpha))\). Integration across the continuously differentiable junction gives the same discrete curvature.
Apply \eqref{eq:layer-displacement} with \(\kappa=\kappa_b\).
Take \(\delta=b^{-5/6}\).
If all differing slots are at
\(v\ge(1-\varepsilon)\ell\) and
the physical squared displacement
is \(O(h^2)\), then
\(\sum_i\Delta_i^2=O(h^2/b)\),
since \(\dd X/\dd v=2\alpha/v\).
The squared rounding error is
\(O(n\delta^2)=O(b^{-1})\)
and the cross error by
Cauchy--Schwarz is \(O(b^{-5/6})\).
After multiplication by \(b\)
they are \(o(h^2)\);
\(\kappa_b/\delta\to0\).
Transferring from the proxy
by bounded log variation and
the relative cutoff gives
\begin{equation}\label{eq:sharp-super-displacement}
 -\log\mathscr R_*(V,T)\le
 \frac{\alpha}{2(\alpha+1)(1-\varepsilon)^2}
           \|v(V)-v(T)\|^2+o(h^2).
\end{equation}
Here \(V\le T\) denotes ordered
intensity lists, not the test
profile used earlier. The unchanged
low prefix has zero displacement,
including identical aligned zero
slots by common positive perturbation.
The estimate is uniform for fixed
\(\varepsilon>0\); it is not asserted
on a shrinking macroscopic band.

\subsubsection{From positive quadrature to the sharp tail inequalities}

For each fixed interior \(d\), choose
the required fixed number \(q_0\)
of omitted interior anchors at
macroscopic positions tending to \(d\),
with pairwise distances diverging
in units of \(h\). Such anchors
exist by the gap estimate; for
example choose occupied nodes
nearest the centers
\(\ell d+j\ell^{2/3}\), for
\(1\le j\le q_0\).
For the CM case \(q_0=2\).
For the signed super-two case
\(q_0=(k+5)/2\) from
Section~\ref{app:witness}.
For the right query use its original
positive quadrature; in the signed
case delete the auxiliary columns
in the ratio and then the required
complete low prefix. For the
sub-Shannon Gaussian comparison
delete a complete prefix below a
fixed positive macroscopic threshold
strictly below \(d\).
Let \(C,R\) denote the surviving
ordinary column and row lists.
For a test \(t\) to the right and
anchor \(s_j\), put
\(T=\operatorname{sort}(C,t)\),
\(U=\operatorname{sort}(C,s_j)\),
\(V=\min(R,U)\).
The one-sided ratio inequality of
Section~\ref{app:prefix} gives
\(\mathscr R(R,T)/\mathscr R(R,U)
\ge\mathscr R(V,T)\).

The cumulative row-minus-\(T\) count
before the first anchor is
\(-2-r_0\), where \(r_0=0\) for
the ordinary quadrature and
\(r_0=2q_0-4\) after the auxiliary
deletion. After passing \(j\)
omitted anchor pairs it rises
by \(2j\), so is nonpositive
until the last anchor and is
at most two afterward.
At the upper endpoint it decreases
by one, then the exterior query
cancels the difference.
The \(U\)-minus-\(T\) prefix
count is zero or one.
As the componentwise minimum
takes the maximum prefix counts,
\(0\le F_V-F_T\le2\), and the
difference vanishes below the
first anchor. Equal complete
prefix deletion preserves these
differences in the surviving
lists. Only the omitted anchors, endpoints and query sites are exceptional. Thus \eqref{eq:sharp-crossings} gives \(2\sum_{r\ge i}g_r^2+O(1)\) as the squared displacement bound, where \(i\) is the first anchor.

For the left Shannon query, instead
use a row list with both slots
at all occupied interior nodes
and only the lower endpoint value.
Its exact contact equations give
the same positive quadrature
by the ordered determinant proof
of Section~\ref{sec:quadrature}: at zero there is
only a value row, where the
source is continuous.
With \(T\le U\), the corresponding
one-sided comparison holds with
\(V=\max(R,U)\), since increasing
the first endpoint list decreases
the integral of the monotone
second-endpoint score along a
nonpositive displacement.
Now \(0\le F_T-F_V\le2\), zero
after the last anchor.
Before both the lower endpoint
and query are passed the difference
is also at most two (including
the query inside the first gap
at zero dark current).
The same gap-crossing argument
gives \eqref{eq:sharp-crossings}
with the sum over \(r<j\) for
the last anchor \(j\).
The split first gap and fixed
exterior offset contribute only
\(O(1)\).

Schur factorization of the pure
Gram ratios, the original positive
quadrature and the polynomial
exterior residual bound now give
a good anchor residual:
\[
 \min_{j\ {\rm anchor}}[-\log P_C(s_j)]
 \le
 \begin{cases}
 \frac12\sum_{r\ge i}g_r^2+O(\log b),
                      &1/2\le\alpha\le1,\\
 \frac{\alpha}{(\alpha+1)(1-\varepsilon)^2}
           \sum_{r\ge i}g_r^2+o(h^2),
                 &1<\alpha<3,\ d>1-\varepsilon .
 \end{cases}
\]
For the left Shannon case replace
the first sum by the left tail.
Indeed the pure ratio is a lower bound for the original determinant ratio; the normalized determinant estimate and Schur factorization give the hypotheses of \eqref{eq:anchor-cancellation}. On the fixed exterior test window the reference mass is uniformly positive, the residual has a polynomial lower bound, and the total anchor mass is bounded.

For the selected good anchor let
the unit-vector residual functional
define the analytic feature scalar
\(G_\ell(z)\), whose value at the
anchor is \(P_C(s_j)\).
It has double zeros at every
retained internal occupied site.
On a fixed strict interior physical
band, at imaginary heights \(|\Im z|\le Th\),
its modulus is at most
\(C\ell^C e^{(\Im z)^2/2}\).
For the pure reference this is
the sector bound on its complex
feature squared norm; the actual
weight ratio is bounded for
\(\alpha<1\), polynomial on
the cutoff at Shannon.
For \(\alpha>1\) the upper count
modifier contribution is Gaussian-small
on such a band by the Poisson
tail proof of Section~\ref{app:spectral}:
with modulus mean \(S\le(1-\delta)b\)
the squared feature term beyond
\(b\) has exponential rate
\(-2\alpha D(y\Vert S)+(\alpha-1)D(y\Vert b)\),
which is at most
\(-(\alpha+1)D(y\Vert b)-c_\delta b\).
All other factors are polynomial.
Thus the same growth coefficient
\(1/2\) holds there.

The only omitted node in a fixed mesoscopic window is the anchor itself; the other anchors have diverging mesoscopic distances and any deleted prefix is outside the window. Thus \eqref{eq:common-strip} with \(b=0\) and \(\rho=1/(G(d)+\epsilon)\), followed by \(\epsilon\downarrow0\), gives the opposite log-cost bound \(2\pi^2/G(d)^2=B(d)/2\) in units of \(D\).

Divide the good residual inequality
by \(D=h^2=\ell^{2/3}\).
The joint gap-square limit has
no atoms, so the tail sums converge
even at these moving anchor
locations. We obtain
\begin{align}
 B(d)&\le\int_d^1q(z)\dd z
                           &&(1/2\le\alpha\le1),
                                    \label{eq:right-tail}\\
 B(d)&\le\int_0^d q(z)\dd z
                           &&(\alpha=1),
                                    \label{eq:left-tail}\\
 B(d)&\le\frac{2\alpha}{(\alpha+1)(1-\varepsilon)^2}
                   \int_d^1q(z)\dd z
                           &&(1<\alpha<3,\ d>1-\varepsilon).
                                    \label{eq:super-tail}
\end{align}
All estimates are for the original
joint limit and fixed macroscopic
positions, not a joint shrinking
band and high-peak limit.

\subsubsection{Slope selection from one-sided tail budgets}

By Lemma~\ref{lem:spectral}, \(q=G=2\pi/\sqrt B\), \(p=\sqrt B/(2\pi)\), and \(S=2B^{3/2}/3\) is positive concave with odd-\(\pi\) slopes. Its one-sided boundary values are finite and nonnegative by concavity and an interior secant. A positive derivative is at least \(\pi\) on the preceding interval; a negative derivative is at most \(-\pi\) on the following interval. Integration from the corresponding endpoint gives
\[
 S(d)\ge\pi\min(d,1-d).
\]
The right-tail estimates \eqref{eq:right-tail} and \eqref{eq:super-tail} imply \(B(1-)=0\) by integrability of \(q\). If \(S'\le-3\pi\) anywhere, concavity gives \(q=2\pi/\sqrt B\le-(2/3)B'\) thereafter, hence \(\int_d^1q\le(2/3)B(d)\). This contradicts \eqref{eq:right-tail} for \(\alpha\le1\), or \eqref{eq:super-tail} for \(1<\alpha<3\) at a sufficiently late \(d>1-\varepsilon\), choosing \(\varepsilon>0\) with \(2\alpha/[(\alpha+1)(1-\varepsilon)^2]<3/2\). Thus every negative slope is \(-\pi\). Integration to the right endpoint gives \(S(d)\le\pi(1-d)\), with equality on the right half by the lower envelope.

The corresponding left-endpoint argument needs only the local budget
\begin{equation}\label{eq:local-left-selection}
 B(d)\le\int_0^d q(t)\dd t\qquad (0<d<d_0)
\end{equation}
for some \(d_0>0\). Indeed it gives \(B(0+)=0\), while any slope at least \(3\pi\) forces \(q\le(2/3)B'\) on an initial interval, contradicting \eqref{eq:local-left-selection}. The slopes are therefore \(\pi,-\pi\) in that order, with the switch at \(1/2\) because both boundary values are zero. This proves
\[
 S_*(d)=\pi\min(d,1-d),\qquad
 p_*(d)=\frac{(3S_*(d)/2)^{1/3}}{2\pi},\qquad G_*=1/p_* .
\]
The budget \eqref{eq:left-tail} gives this conclusion at Shannon.

\subsection{The full left-tail budget in the middle order range}

We prove the missing left-tail inequality for every fixed
\(1/2\le\alpha\le2\). Write \(P=\log(2+b)\) in this
section. All constants may depend on the fixed order
and dark current. The proof below treats the original
positive quadrature and its shortened determinant
ratio separately.

\subsubsection{A first-gap test and localization of the determinant}

For all \(\alpha>0\), the moment ratio in
Section~\ref{app:gram} satisfies
\[
 \theta_0^\alpha-a^\alpha
 =\frac{\int e^{-\alpha s}(s^\alpha-a^\alpha)\dd\mu_L(s)}
             {\int e^{-\alpha s}\dd\mu_L(s)}\ge c>0 .
\]
Indeed a fixed unit square-root interval sufficiently
far above the lower endpoint has positive mass bounded
below by \eqref{eq:localmass}, and the denominator is
bounded above by \eqref{eq:outputbounds}.
All \(\theta_y\) are therefore at least some
fixed \(\theta_*>a\).
The exact differential identity for the row in
Section~\ref{app:gram} implies that \(R<0\)
and its intensity derivative is strictly negative
on \(a<s<\theta_*\); integrate the differential
inequality for \(\log G\) from \(a\), where \(G(a)=1\).
At zero this uses continuity and the integrability
of \(s^{\alpha-1}\). Hence the fixed interval
\(E_-=[a+(\theta_*-a)/4,a+(\theta_*-a)/2]\)
lies in the first empty gap and has \(R\le-c<0\).
It has positive reference mass by the full support
argument of Section~\ref{app:tailselection}.
The Shannon proof already given there remains valid.

For the remaining orders in the stated CM strip take
\[
 P_-(z)=(z-z_a)^2(z-z_b)(z_B-z),\qquad B=b+3L.
\]
This multiplier is negative on the test and
\(P_-R\ge c\) there. It annihilates the retained
endpoint jets; all other retained jets vanish by
stationarity. The three-root removal argument of
Section~\ref{app:witness} applies with two roots
at \(a\) and one at \(b\). After the first removal
at \(a\) its derivative slot becomes a value, so
the second removal is legitimate. The remaining
source \(z^{-J}(z_B-z)g_\alpha(z)\) is locally
completely monotone below \(z_B\), and moving it
to the first column costs the sign
\((-1)^{|C|-3}=-1\). For \(a=0\) use the double
root at a positive approximation and then its
normalized monomial-coordinate limit: the product
and its first jet both vanish at zero by continuity
of \(g_\alpha\). This requires no derivative of
the bare source at zero.

For \(\alpha<1\) the negative-leading-shift
argument \eqref{eq:polyshift} gives negative
coefficients beyond a sufficiently large linear
cutoff and polynomial norm below it. For \(1<\alpha\le2\), the polynomial has two bounded-intensity roots and two roots at \(b+O(\sqrt b)\), so \eqref{eq:short-polyshift} gives the negative tail sign and polynomial norm on the short cutoff.
The rank is
\(O(b^{2/3})\) by the matching count already
proved. The ordered appended-highest-count
minors remain positive for the left query,
which crosses only complete pairs. Applying
\eqref{eq:projectioncs} and enlarging the
cutoff by projection monotonicity yields
\begin{equation}\label{eq:middle-witness}
 P_C(t)\ge b^{-C}\quad(t\in E_-).
\end{equation}
The same proof covers \(\alpha=1/2\):
its source is \(e^{z^2}\operatorname{erfc}(z)\),
which is positive completely monotone, by
its Gaussian Laplace representation. It is
not necessary to assert that the source vanishes.

Use the ordinary two-anchor left row list
from Section~\ref{app:tailselection}, which
omits the upper value. Reverse both row and
column orders in the pure ratio deletion
of Section~\ref{app:witness}. This gives
\[
 \frac{D(t)}{D(s_j)}
 \ge
 \frac{\det K(R_{\rm low},[C_{\rm low},t])}
      {\det K(R_{\rm low},[C_{\rm low},s_j])}
\]
after deleting equal complete high prefixes
in the reversed order, above the two queries.
Thus we can keep only lists of maximum
intensity at most \(S\), with
\(S\le c_0b\) for a sufficiently small fixed
\(c_0>0\). For the shallow count use a cutoff
at the larger anchor, and for the final
left budget keep a fixed macroscopic buffer
above the two anchors. Set
\(T=\operatorname{sort}(C_{\rm low},t)\),
\(U=\operatorname{sort}(C_{\rm low},s_j)\),
\(V=\max(R_{\rm low},U)\).
Then \(T\le V\), their rank shift is at most
two, and by the left gap accounting in
\eqref{eq:sharp-crossings},
\begin{equation}\label{eq:middle-displacement}
 \|v(T)-v(V)\|^2\le2\sum_{i<j_{\max}}g_i^2+O(1)
                                      =O(1+S^{1/3}).
\end{equation}
Except for a fixed number of slots these lists
have the same complete double nodes: at every
ordinary common site their cumulative counts
and the cumulative maximum have the same
jump of size two. This is stronger than
merely having bounded rank shift.

Use the localized version \eqref{eq:linear-cutoff} at \(Y=\lceil C_1 S\rceil\) (the local rank is \(O(S)\) by \eqref{eq:linearcount}), and choose \(c_0\) so that \(Y<b/2\) with fixed slack.
There the true/reference log variation
\eqref{eq:weightvariation} and bounded
rank shift transfer the normalized
determinant to the pure kernel
\[
 K(z,w)=\sum_{y\ge0} a_y z^yw^y,\qquad
 a_y=(2\alpha)^{1+2\alpha y}/\Gamma(1+2\alpha y),
 \quad z=s^\alpha
\]
at additive log cost \(O(1)\).
Only the normalized determinant comparison
is localized: the polynomial witness
\eqref{eq:middle-witness} stays on the
original count cutoff, where it persists
after deletion by projection monotonicity.

\subsubsection{Schur prefix collapse and a shallow count estimate}

Here and below complete confluent lists are
interpreted by dividing Vandermondes in the
monomial coordinate. For a finite positive
coefficient kernel of cutoff \(Y\), put
\[
 {\cal Z}_n(z,w)=\frac{\det K(z,w)}{\Delta(z)\Delta(w)}
  =\sum_{0\le y_1<\cdots<y_n\le Y}
       \prod_i a_{y_i}\,s_{\lambda(y)}(z)s_{\lambda(y)}(w),
 \qquad \lambda_i=y_{n+1-i}-(n-i).
\]
Here \(s_\lambda\) is the Schur polynomial.
The identity is Cauchy--Binet and the
bialternant formula; nonnegative monomial
coefficients follow from the tableau
expansion (or the interlacing branching
rule). The consecutive-count term is
strictly positive even on the boundary.
Each Schur factor has degree at most \(nY\).
Hence the quotient is a positive polynomial
nondecreasing in each nonnegative variable,
and normalized determinants can be formed
using \({\cal Z}\) instead of the original
determinants, also in all confluent limits.

Split off a prefix of length \(p\) and let
\(z^0\) be the list with this prefix replaced
by zero. Cauchy--Binet at the complete zero
jets gives exactly
\[
 {\cal Z}_n(z^0,w^0)
    =\prod_{y=0}^{p-1}a_y\,
               {\cal Z}_{n-p}^{[p]}(z_+,w_+),
 \qquad K^{[p]}=\sum_{y=0}^{Y-p}a_{y+p}z^yw^y.
\]
For distinct positive ordered entries,
the determinant of \(z_i^{y_j}\) divided
by \(\prod_i z_i^{y_i}\) is the probability
of no collision for independent unit-time
Brownian bridges from \(\log z_i\) to \(y_i\).
This event is contained in the independent
no-collision events within the two blocks.
Consequently the full alternant is at most
the product of the two block alternants.
Divide by the Vandermonde, square and sum
the count tuples; dropping the restriction
between the two count blocks gives
\[
 \frac{{\cal Z}_n(z,z)}{{\cal Z}_n(z^0,z^0)}
 \le\frac{{\cal Z}_p(z_-,z_-)}{\prod_{y<p}a_y}
                   \prod_{i\le p<j}(1-z_i/z_j)^{-2}.
\]
For a cut without strict separation, enlarge
the suffix by \(1+\eta\), use coefficient
monotonicity, and then bound the collapsed
quotient's increase by \((1+\eta)^{2nY}\).
This gives a uniform log bound
\begin{equation}\label{eq:middle-collapse}
 E_p=\log\frac{{\cal Z}_p(z_-,z_-)}{\prod_{y<p}a_y}
 +2\sum_{i\le p<j}-\log(1-z_i/((1+\eta)z_j))
 +2nY\log(1+\eta).
\end{equation}
The polynomial limits cover repeated and
zero nodes, with any split sublist interpreted
as complete jets. Monotonicity of the cross
quotient gives the deletion inequality
\[
 -\log\mathscr R_K(z,w)
 \le-\log\mathscr R_{K^{[p]}}(z_+,w_+)
                         +(E_p(z)+E_p(w))/2 .
\]

If prefix intensities are bounded by \(H\ge1\)
and \(p=O(H)\), the first term of
\eqref{eq:middle-collapse} is bounded by
\(C[p(1+H)+p^2\log(2+H+p)]\).
Indeed dominate all prefix variables by
\(H^\alpha\); the confluent Vandermonde gives
the Schur dimension
\(\prod_{i<j}(y_j-y_i)/(j-i)\).
Bound its square by
\(\prod_i(1+y_i)^{2(p-1)}\), and use
\(a_y H^{2\alpha y}\le Ce^{CH-cD(y\Vert H)}\).
The scalar sum with these polynomial factors
has log at most \(C[1+H+p\log(2+H+p)]\):
split at a sufficiently large multiple of
\(H\), bounding the tail by an exponential
sum times \((1+y)^{2p}\).
Raise to the \(p\)-th power, and divide by
\(\prod_{y<p}a_y\ge e^{-Cp^2\log(2+p)}\).
This proves the bound.
The shift from \(a_{y+p}\) back to \(a_y\)
costs \(O((p+1)\log(2+S))\) in a bounded
rank-shift normalized determinant by
\eqref{eq:rankvariation}: Gamma log
convexity makes the shifted log ratio
monotone with variation \(O(p\log(2+S))\)
on the common local cutoff. Cutoff slack
allows its removal without changing the
relative estimate. All of these bounds
use the pure kernel only.

Suppose the shallow count is bounded by \(A_0s^\beta\) for \(1\le s\le S\), and the prefix rank through \(H\) by \(B_0H^\zeta\), where \(2/3\le\beta\le\zeta\le1\) and \(A_0,B_0\ge1\). Take \(\eta=S^{-10}\) in \eqref{eq:middle-collapse}; the two prefix lengths can be equalized by at most two extra slots of intensity \(O(H)\). The prefix term is \(O(B_0PH^{1+\zeta})\), using the linear allowance \(p=O(H)\) in the quadratic rank term. Near suffix slots through \(CH\) cost \(O(A_0B_0PH^{\zeta+\beta})\). Far slots cost at most \(CpH^\alpha\sum_{s_j>CH}s_j^{-\alpha}\). Dyadic summation and the shift correction thus bound each diagonal collapse by
\begin{equation}\label{eq:middle-collapse-general}
 CA_0B_0P[H^{1+\zeta}+
      \ind_{\{\beta>\alpha\}}H^{\zeta+\alpha}S^{\beta-\alpha}].
\end{equation}
This also applies after increasing prefix coordinates by a fixed factor, with the unchanged suffix beyond a fixed multiple of \(H\). 
For positive lists whose differing slots lie above intensity \(H/2\), the coarse rounded score comparison on the full local cutoff costs \(C(1+SH^{-2/3})\). Indeed the negative log Gamma curvature is at least \(c/S\), and bounded gap crossings, \(\log s=2\log u-\log4\) and the partial gap-square estimate give \(\sum_i|\log T_i-\log V_i|^2\le C\int_{\sqrt H}^{\infty}u^{-7/3}\dd u=CH^{-2/3}\).

To treat the low slots without paying their entire collapse cost, first remove a bounded initial prefix so that both lists are uniformly positive. By \eqref{eq:middle-collapse-general} at \(H=O(1)\) and the shift correction its cost is at most \(CA_0B_0P(1+\ind_{\{\beta>\alpha\}}S^{\beta-\alpha})\). Define \(F(X)=\log{\cal Z}_n(e^X,e^X)\), a convex, symmetric, coordinatewise increasing function by the positive Schur expansion. Its gradient is ordered on ordered lists by convexity applied to coordinate swaps. For \(T\le V\), put \(p=\#\{i:V_i\le H\}\), and let \(U\) take its first \(p\) slots from \(T\) and its suffix from \(V\). Monotonicity of the cross quotient and the convex gradient inequality give
\[
 -\log\mathscr R(T,V)
 \le-\log\mathscr R(T,U)+\tfrac12\partial_pF(\alpha\log V)
                       \sum_{i\le p}\alpha\log(V_i/T_i).
\]
The sum telescopes to \(O(P)\) by the rank shift of at most two. To estimate the gradient, increase all prefix coordinates through \(2H\) by a fixed logarithmic amount. At least \(cH^{2/3}\) slots between \(H\) and \(2H\) follow from the gap bound, so convexity bounds the increase below by \(cH^{2/3}\partial_pF\). Both modified and unmodified lists have the same collapsed prefix through \(4H\). Hence \eqref{eq:middle-collapse-general} bounds the increase above and yields
\begin{equation}\label{eq:middle-score-general}
 \partial_pF\le CA_0B_0P[H^{\zeta+1/3}+
  \ind_{\{\beta>\alpha\}}H^{\zeta+\alpha-2/3}S^{\beta-\alpha}].
\end{equation}
The pair \(T,U\) differs only above \(H/2\). Including the bounded initial prefix and the coarse rounded score estimate gives
\[
 -\log\mathscr R(T,V)
 \le CA_0B_0P^2[1+SH^{-2/3}+H^{\zeta+1/3}
  +\ind_{\{\beta>\alpha\}}H^{\zeta+\alpha-2/3}S^{\beta-\alpha}].
\]

We need only \(1/2<\alpha\le2\) here (half order is exactly Gaussian). Fix \(\gamma=5/6\) and put \(M_b=\max(1,\sup_{1\le s\le c_0b}N^{\le s}s^{-\gamma})\), finite by \eqref{eq:linearcount}. Use \(A_0=CM_b,\ \beta=\gamma\), and interpolate the prefix rank:
\[
 p(H)\le C\min(H,M_bH^\gamma)\le CM_b^\theta H^\zeta,\qquad
 \zeta=1-\theta/6,\quad 0<\theta<1.
\]
In the preceding Gram estimate take \(B_0=CM_b^\theta,\ H=\sqrt S\). The three growing powers of \(S\) are \(2/3,\ (\zeta+1/3)/2\), and, if \(\alpha<\gamma\), \((\zeta+\alpha-2/3)/2+\gamma-\alpha\). At \(\theta=1\) the last two are \(7/12\) and \(11/12-\alpha/2<2/3\), respectively. Thus a fixed \(\theta<1\) sufficiently near one bounds all Gram losses by \(CP^2 M_b^{1+\theta}S^{2/3}\), uniformly at every shallow scale.

The original positive left quadrature, polynomial witness \eqref{eq:middle-witness}, and favorable determinant ratio deletion give a good anchor residual with this logarithmic cost, including the \(O(P)\) anchor and witness terms. In a shell of intensity scale \(S\), cover the physical square-root interval by windows of radius
\[
 W=CPM_b^{(1+\theta)/2}S^{1/3}.
\]
If \(W\) exceeds a fixed small multiple of \(\sqrt S\), the linear count already bounds the shell by \(CW\sqrt S\). Otherwise choose the rightmost anchor of each window (and the other anchor within it), so no other nodes of the window are deleted in the upper-prefix shortening. The feature norm on the doubled disk has log bound \(O(W^2+P)\) by the sector and separated upper-tail bounds. Jensen's formula counts \(O(W^2)\) nodes per window, including the bounded number of omitted anchors. The total is \(O(W\sqrt S)\). Summing dyadically from the fixed initial range yields
\[
 N^{\le S}\le CPM_b^{(1+\theta)/2} S^\gamma
 \quad (1\le S\le c_0b).
\]
Taking the defining supremum gives \(M_b\le CP M_b^{(1+\theta)/2}\). Since \(\theta<1\), this closes directly, with
\begin{equation}\label{eq:middle-shallow}
 N^{\le S}\le CP^{2/(1-\theta)}S^\gamma,\qquad
                   1\le S\le c_0 b .
\end{equation}
Write \(\kappa\) for any fixed exponent at least \(2/(1-\theta)\). Now the preceding prefix and Gram estimates can be used with \(A_0=B_0=CP^\kappa\), \(\beta=\zeta=\gamma=5/6\), giving
\begin{equation}\label{eq:middle-score}
 \partial_pF\le CP^{2\kappa+1}[H^{\gamma+1/3}+
  \ind_{\{\gamma>\alpha\}}H^{\gamma+\alpha-2/3}S^{\gamma-\alpha}].
\end{equation}
Taking \(H=\sqrt S\) in the same Gram estimate gives the coarse bound
\begin{equation}\label{eq:middle-coarse}
 -\log\mathscr R(T,V)\le CP^{2\kappa+2}S^{2/3}.
\end{equation}
This holds also for the low sublists obtained by a cut at intensity scale \(S\): they have the same common complete double sites up to the cut, except for boundedly many exceptional slots, so the rank, crossing and shell-count hypotheses used above remain valid. In particular the shell \([\sqrt S,2\sqrt S]\) used in the gradient estimate lies below the cut for large \(S\).

\subsubsection{High-block fractional comparison}

For the high lists of intensities in \([H,S]\), use the general relative fractional comparison of Section~\ref{app:tailselection}. In coherent coordinates \(x=\sqrt{2\alpha s}\), \eqref{eq:middle-shallow} gives \(n(x)\le CP^\kappa(1+x)^{2\gamma}\); the depth-weighted bound on \(\|UD^{-1}\|\) is therefore \(CP^{\kappa/2+1}H^{-(1-\gamma)/2}=o(1)\) for \(H\ge M S^{1/3}\), \(S\asymp b\). The mixed form error is \(C\log^2(2+S)e^{-cH}\) and \(J=O(S^{1/3})\) by \eqref{eq:middle-displacement}. Taking \(M\) sufficiently large makes \(n\epsilon e^{J/4}=o(1)\). Hence the normalized fractional determinant has the sharp Gaussian displacement bound with \(o(1)\) logarithmic error, uniformly in internal spacing and confluence.

\subsubsection{Cancellation of the common low conditioning}

For two equally long ordered
lists split into separated blocks
define
\[
 I(X_-,Y_-;X_+,Y_+)
 =\frac{\det K(X,Y)}
        {\det K(X_-,Y_-)\det K(X_+,Y_+)},
 \qquad I(Q,Z)=I(Q,Q;Z,Z).
\]
The ratio deletion identity of
Section~\ref{app:witness} shows
\(I\) increases in each high
coordinate and decreases in each
low coordinate. For any insertion
slot the sorting sign of a moved
single query is common to both
determinants, and that of the
two queries together is positive.
Consequently the Desnanot--Jacobi
ratio proof is valid for either
parity, not just pairs. Reverse
both lists for a low-coordinate
move. Move coordinates one by
one preserving order, and pass
to confluent limits with the
within-block Vandermondes canceled.

If \(T\le V\) and the low blocks
of both precede their high blocks,
put \(I_0=I(V_-,T_+)\).
The exact normalized determinant
identity and monotonicity give
\begin{align}
 -\log\mathscr R(T,V)
 &\le-\log\mathscr R(T_-,V_-)
          -\log\mathscr R(T_+,V_+)\notag\\
 &\quad+\tfrac12\log\frac{I(T_-,T_+)}{I_0}
       +\tfrac12\log\frac{I(V_-,V_+)}{I_0}.
 \label{eq:middle-interaction}
\end{align}
To compare diagonal interactions
with extra complete slots \(e_j\)
in the low block, Schur
factorization gives exactly
\[
 \frac{I(Q\cup E,Z)}{I(Q,Z)}
   =\prod_j
  \frac{P_{Q\cup E_{<j}\cup Z}(e_j)^2}
       {P_{Q\cup E_{<j}}(e_j)^2}.
\]
Add next consecutive jets at each
site. The ratio is at most one.
The same identity holds with high
and low exchanged.

We bound each single residual
loss across a fixed intensity
margin about \(H\asymp S^{1/3}\).
In the pure RKHS, the norm of
\(\sum f_y z^y\) is given by
\(\sum |f_y|^2/a_y\), hence for
a polynomial of degree at most
\(d\),
\[
 \|z^j f\|\le[C_\alpha(1+d+j)^\alpha]^j\|f\|.
\]
This follows by the Gamma
coefficient ratio and integration
of the digamma bound, including
growing \(j\).
The relative local count cutoff
on the two diagonal determinants
defining a squared residual shows
that its maximizing unit function
can be chosen polynomial of
degree \(C_0H\) for low constraints
and test, or \(C_0S\) for high,
with loss at most a factor two.
Work in the full RKHS after
this selection.

For a low test multiply the
polynomial by ordinary monic
factors for all high slots through
\(D_1H\), repeated according to
multiplicity. There are
\(O(P^{\kappa}H^\gamma)\) such factors
by \eqref{eq:middle-shallow}.
The degree stays \(O(H)\);
each norm cost is at most \(S^C\)
and each test evaluation factor
at least \(S^{-C}\), by the fixed
cross-cut intensity separation.
For the farther high slots in
increasing order instead multiply
by \(1-(z/s_j^\alpha)^J\),
\(J=\lceil C_1\log(2+S)\rceil\).
The degree plus \(J\) before each
step is at most
\(C_2H+C_3 JP^\kappa s_j^\gamma\).
Choose \(D_1\) large, then \(S\)
large: the norm of the subtracted
term is at most \(2^{-J}\) times
the current norm, by the
multiplication bound. At the
low test each factor has modulus
at least \(1-D_1^{-\alpha J}\).
With \(C_1\) sufficiently large,
the cumulative far norm and
evaluation costs are \(1+o(1)\).
For a high test start with the
degree \(C_0S\) extremizer and
multiply by ordinary monic
factors for all low slots,
including zero; the same
\(S^C\) loss per slot applies.
At a next jet the product rule
leaves only the multiplier value
times the original jet, since
all lower jets vanish. Thus
in either direction the
residual ratio is bounded below
by \(e^{-CP^{\kappa+1}H^\gamma}\).
The argument is about one
projection residual, not a
comparison of cross Gram forms.

If corresponding blocks differ
by only a bounded number of
multiset slots, compare the
diagonal interactions through
their common multiset intersection,
which is complete. Only those
boundedly many extra residual
ratios are needed. Hence
\eqref{eq:middle-interaction}
has total coupling cost at most
\(CP^{\kappa+1}H^\gamma=o(S^{1/3})\).

\subsubsection{Sharp left displacement and the full density}

Now choose two anchors at fixed
positive macroscopic positions
below a sufficiently small
fixed \(S/b\), keeping a buffer
to \(S\). Choose
\(H\in[M S^{1/3},2M S^{1/3}]\)
inside an actual gap with fixed
positive intensity margins.
Such a gap exists by the linear
count on that shell.
If \(p\) entries of \(T\) lie
below \(H\), at most two of the
first \(p\) entries of \(V\) lie
above it, by rank shift.
Lower these entries to a common
artificial coordinate within the
gap below \(H\) and above the
ordinary low slots, obtaining
\(T\le V'\le V\). Now the two
block cuts have equal length
and strict cross separation,
and corresponding blocks differ
in only boundedly many slots.
Each moved entry has log
displacement \(O(H^{-2/3})\):
it is within a bounded number
of shallow gaps of square-root
size \(O(H^{-1/6})\).
The Schur quotient monotonicity
and convexity used above bound
the increase of
\(-\log\mathscr R(T,V)\) over
\(-\log\mathscr R(T,V')\)
by \(\tfrac12(F(\alpha\log V)-
F(\alpha\log V'))\).
Apply \eqref{eq:middle-score}
at \(2H\) (using the shell above
\(2H\) for its gradient denominator),
holding possible zero entries
fixed in the polynomial quotient.
The movement cost is at most
\[
 CP^{2\kappa+1}
 [H^{\gamma-1/3}+
  \ind_{\{\gamma>\alpha\}}
       H^{\gamma+\alpha-4/3}S^{\gamma-\alpha}]
                              =o(S^{1/3}).
\]
For the second term its \(S\)
exponent is
\((4\gamma-2\alpha-4/3)/3<1/3\);
the first is strictly smaller
as well. The high block is
unchanged by these moves.

For the low block apply \eqref{eq:middle-coarse} at scale \(H\), with the same bounded artificial-slot exceptions and the local pure cutoff. Its entire logarithmic cost is \(O(P^{2\kappa+2}H^{2/3})=o(S^{1/3})\), since \(H\asymp S^{1/3}\) and \(S\asymp b\). No second prefix-collapse scale is needed.
For the high block apply the
depth-weighted comparison above
with \(M\) large enough. With
the interaction bound and
the cut-alignment cost, we
have proved
\begin{equation}\label{eq:middle-sharp}
 -\log\mathscr R_*(T,V)
       \le \tfrac14\|v(T)-v(V)\|^2+o(S^{1/3})
       \le\tfrac12\sum_{i<j_{\max}}g_i^2+o(S^{1/3}).
\end{equation}
The local cutoff and bounded
weight variation transfer this
estimate back to the original
true ratio. At \(\alpha=1/2\)
the pure fractional kernel is
already the ordinary Gaussian
kernel (\(m=1\)); thus the
same inequality follows directly
from \eqref{eq:gaussian-det},
including normalized zero slots
in \(z=\sqrt s\), and no shallow
bootstrap is needed. At Shannon
the reflecting comparison in
Section~\ref{app:tailselection}
already gives the left budget.

Finally choose two anchors converging macroscopically to the same small \(d>0\), with diverging mesoscopic separation and a fixed buffer above them, as in Section~\ref{app:tailselection}. The favorable ratio deletion, reversed score comparison, \eqref{eq:middle-sharp}, and exterior witness \eqref{eq:middle-witness} give, by \eqref{eq:anchor-cancellation}, a residual with log cost at most \(\tfrac12\sum_{i<j_{\max}}g_i^2+o(h^2)\). All other local double zeros are retained; the same interior feature bound and optimized Blaschke estimate in Section~\ref{app:tailselection} give the opposite log cost \(B(d)h^2/2-o(h^2)\). Hence for all \(0<d<d_0\)
with a fixed sufficiently small
\(d_0\),
\begin{equation}\label{eq:middle-left}
 B(d)\le\int_0^d q(t)\dd t
                    \quad(1/2\le\alpha\le2).
\end{equation}
This supplies the remaining left-tail hypothesis \eqref{eq:local-left-selection}.

\subsubsection{Full density and sharp count}

With \eqref{eq:middle-left}, the left budget holds throughout \(1/2\le\alpha\le2\).

Every high-peak sequence has a joint weak sublimit by Section~\ref{app:spectral}. All such limits have the selected right-half restriction for \(1/2\le\alpha<3\), and the same full profile on \([1/2,2]\). The squared gap and mass convergence follows from Section~\ref{app:rigidity}. Integrating \(\int_0^1p_*(d)\dd d=3c_*/2^{7/3}\) and using \(\ell^{4/3}=2^{4/3}\alpha^{2/3}(A+a)^{2/3}\) gives the sharp count and the continuous-order lower constant.

\section{Gaussian half-line geometry and interpolation}\label{app:gaussianwall}

\subsection{Half-line geometry and sharp depth asymptotics}
Return to the inward unit-variance equilibrium of Section~\ref{sec:wall-pressure}, with \(\beta=1/\alpha\). Set \(B_*=(2\pi c_*)^2\), \(Q=\sqrt{B_*}\), so \(Q^3=3\pi/2\), and write \(v(r)=(1+r_+)^{2/3}\), \(w=f^{\beta-2}\). Here \(v(r)\) denotes stretched depth, not the Poisson square-root coordinate.

\subsubsection{Reflection counts and local nondegeneracy}

On the symmetric Gaussian interval \([-A,A]\), minimize
\(\int[{\cal E}(H\mu)-{\cal E}(0)]\) over positive measures on the interval.
The free-mass formulation gives existence; strict convexity and Gaussian
injectivity give uniqueness and symmetry. Write \(F_A=H\mu_A\),
\(U_A=H\Phi(F_A)\ge0\) on the interval, with equality on the support.
With \(\bar u(t)=\int u\phi(t-u)\dd\mu_A(u)/F_A(t)\), integration by parts gives
\[
 U_A'(x)=\int\phi(t-x)F_A(t)^{\beta-1}(\bar u(t)-t)\dd t,\qquad
 \beta U_A'(x)=\int\phi(t-x)F_A(t)^{\beta-1}(\bar u(t)-x)\dd t.
\]
At the largest occupied point the latter is strictly negative, since a
nondegenerate symmetric input improves on a singleton. Thus both endpoints
are occupied with nonzero inward pressure. Analyticity and nonconstancy imply
finite support. At a contact \(x\) in a unit interval of mass \(m\),
\(F_A(t)\ge m\phi(|t-x|+1)\); inserting this in \(H\Phi(F_A)(x)=0\)
bounds \(m\) uniformly, since the resulting integral increases strictly to a
positive limit (by monotone convergence after subtracting the integrable
value at \(m=1\)).

The exhaustion and critical localization arguments of Sections~\ref{sec:walls} and~\ref{sec:wallmass}
apply with two Gaussian walls: the reference density is one, the two
taper sources are Gaussian-localized, and no count sampling is needed.
Hence \(F_A\) flattens uniformly inward and the wall translates converge to
\(\tau\). The Gaussian window gap test of Section~\ref{app:gap} gives
\(g\le C(1+r)^{-1/3}\) at depth \(r\) from the nearer wall, also on the
infinite half-line. The local mass, interior lower and exterior Gaussian
bounds give local analytic convergence of potentials near either wall.

We use the following variation principle (cf.\ \cite{schoenberg,karlin}) in both geometries. Gaussian
convolution does not increase the number of real zeros, counted with
multiplicity, beyond the sign changes of its source. Indeed removing
the Gaussian factor leaves a bilateral Laplace transform; too many zeros
would give orthogonality to a system \(t^j e^{\lambda t}\) whose repeated
exponents encode the multiplicities. A linear combination with simple zeros
exactly at the separating points agrees in sign with the source, a
contradiction. The interpolation and zero count for this exponential
Chebyshev system follow by removing the least exponent and applying
Rolle's theorem inductively.

For reflection about \(c\), write \(D(r)=U(c+r)-U(c-r)\), where \(U\)
denotes the applicable potential, and let \(\sigma\) be the reflected
input difference (right minus left) on positive radii. Its odd extension
has \(2V(\sigma)+1\) sign changes, with \(V\) the positive-radius count.
The two Gaussian convolutions separated by the positive divided difference
of \(\Phi\) give \(D\), so the positive-real zero multiplicity of \(D\)
is at most \(V(\sigma)\). The source has finite sign changes: the half-line
tail is positive, and the finite symmetric tail is negative for \(0<c<A\).
Gaussian injectivity excludes \(D\equiv0\) (in the finite case this would
give symmetry about two centers). The exterior bounds ensure integrability.

Mark the radii before the nearer boundary where at least one reflected
point is occupied. At a strict mark, the source sign is \(\epsilon\) and
the sign of \(D\) is \(-\epsilon\); at a zero mark both points are interior
contacts and \(D=D'=0\). Between strict marks of signs
\(\epsilon_l,\epsilon_r\), with \(j\) intervening zero marks, the zero
multiplicity is at least \(2j+\ind_{\{\epsilon_l\ne\epsilon_r\}}\),
whereas the source has at most \(j+1\) sign changes of the required
endpoint parity. Thus the excess is nonnegative, and at least two if
\(j\ge2\) or if \(j=1\) and the endpoint signs differ. With \(j=1\) and
equal endpoint signs, avoiding excess two requires a nonzero opposite
middle coefficient. Before the first strict mark the excess is at least
the number of initial zero marks.

At most one unit of excess is available before the nearer boundary.
For the finite interval the boundary radius is \(R=A-c\).
If \(D(R)<0\), append it as a strict positive-source mark; all later
coefficients are negative. If \(D(R)=0\), then \(D'(R)=U_A'(A)<0\):
insert a virtual strict negative-source mark just before \(R\). Inserting
a sign can only increase the source variation; the remainder has at most
two sign changes but contains the boundary zero. For the half-line,
\(R=c\), \(D(R)\ge0\), and the strict case is a negative-source mark
followed by positive coefficients. In the equality case
\(D'(R)=U'(0)>0\) by \eqref{eq:wall-pressure}; use a virtual positive-source
mark and the same two-changes-minus-one-zero count.

In the finite interval write the positive nodes \(0<x_1<\cdots<x_m=A\)
and gaps \(g_i=x_{i+1}-x_i\). Reflect about \(c=g_i/2\), pairing
\(-x_i,x_{i+1}\), for \(2\le i\le m-3\).
For large \(A\) the nearer neighboring marks are interior. The nearest inward
mark is on the left precisely if \(g_{i-1}<g_i\), the nearest outward
one precisely if \(g_i<g_{i+1}\). Ties would give an additional zero mark;
opposite strict signs or two zero marks violate the excess bound. Hence
\[
 \operatorname{sgn}(g_i-g_{i-1})
 =\operatorname{sgn}(g_{i+1}-g_i)\in\{-1,1\}.
\]
The gaps \(g_1,\ldots,g_{m-2}\) are strictly monotone. Central gaps tend to
zero, while a fixed endpoint strip a sufficiently large distance from the
wall has a gap bounded below: analytic convergence to the nonconstant
wall potential bounds its number of zeros uniformly. Thus gaps increase
toward the endpoint. The neighboring reflection marks now both have
negative sign, requiring a positive middle coefficient, i.e.
\(\mu_A\{x_{i+1}\}>\mu_A\{x_i\}\).
Gaps and masses therefore decrease inward apart from finitely many endpoint
exceptions.

For \(n\) finite occupied atoms, the exponential-polynomial bound on
\(F_A'\), followed by variation diminution for \(H(F_A^{\beta-2}F_A')\),
bounds the zeros of \(U_A'\) by \(2n-1\). The \(n-2\) internal minima
and \(n-1\) intervening maxima supply \(2n-3\) sign-changing zeros.
By symmetry, an extra even multiplicity or an additional zero in a
noncentral gap would cost at least four. Every noncentral occupied minimum
and intervening maximum is consequently simple as a zero of \(U_A'\), with
no other zeros in these gaps.

The finite inward nodes on fixed compact strips stay uniformly separated:
merging interior nodes would by inward gap monotonicity force unboundedly
many nodes in a larger compact strip, contradicting the analytic zero bound.
Merging at the wall contradicts \(U'(0)>0\). The intervening maxima stay
separated from the minima as well, since otherwise their heights would
tend to zero, contrary to the positive value of the limiting nonconstant
nonnegative analytic potential somewhere inside the separated gap.

To pass simplicity to the limit, use the heat evolution
\(V_A(s,t)=\partial_t H_{\sqrt s}\Phi(F_A)(t)\) near \(s=1\) in inward
coordinates \([0,2A]\). It converges locally analytically in space and time,
by the same Gaussian domination (the exterior quadratic exponent is
strictly below \(1/(2s)\) for \(s\) near one).
At a spatial zero of order \(m\) of a heat solution at \((1,u)\), the
rescaled Taylor polynomial at \(s=1\pm\delta,\ t=u+\sqrt\delta z\),
divided by \(\delta^{m/2}\), tends to a nonzero multiple of
\[
 P_m^\pm(z)=\sum_{j=0}^{\lfloor m/2\rfloor}
             \frac{m!(\pm1)^j}{2^j j!(m-2j)!}z^{m-2j}.
\]
The heat equation gives these coefficients; analyticity removes the higher
weighted degrees. Gaussian orthogonality gives \(m\) distinct real roots for
the backward Hermite polynomial. The identity
\(P_m^+(z)=i^{-m}P_m^-(iz)\) gives \(m\bmod2\) real roots
for the forward polynomial. Local analytic
zero counting gives a forward loss of at least \(m-(m\bmod2)\) sign changes
at a multiple zero. Simple zeros move continuously. For each fixed \(A\)
and compact time range near one, none arrives from infinity: the source
\(\Phi(F_A)'=F_A^{\beta-2}F_A'\) has fixed signs beyond the walls,
and a fixed exterior interval of that sign dominates the opposite
part in the far tail by the Gaussian likelihood ratio. Thus the total
sign-change count cannot increase. It is at most \(2n-1\) throughout
and at least \(2n-3\) at time one.

If \(U'\) had a multiple positive zero, backward evolution of the limiting
potential would produce at least two more simple zeros nearby than the
finite time-one potential, which has at most one there by the preceding
separation and endpoint signs. Local convergence gives this loss for
large finite \(A\), and symmetry doubles it in disjoint neighborhoods,
contradicting the allowance of two. Hence every positive wall contact
has positive curvature.

Finally the wall gaps tend to zero: otherwise deep translates with a
fixed-size hole could converge vaguely to a measure different from
Lebesgue, contrary to \(H\tau\to1\) and Gaussian injectivity.
If a positive contact \(u\) is unoccupied, isolate it in an atom-free
neighborhood and take three successive deep nodes with both gaps smaller
than the neighborhood radius and \(u\). Reflect about the midpoint of
\(u\) and the middle node. The three successive marks have positive source
signs, with a double zero at the middle and strict marks on either side
(their reflected points lie in the isolated neighborhood off the contact).
This costs two excess units, impossible. All positive contacts are thus
occupied and nondegenerate. Local analytic convergence now identifies
the finite nodes with the limiting nodes on fixed strips, so the inward
gap and mass ordering passes to the wall tail.

\subsubsection{The sharp one-sided wall Gram bound}

Put \(\ell_f=\Phi(f)\), and use the positive
secant \(s(t)=\Phi(f(t))/(f(t)-1)\), continuously
extended by one at \(f=1\). Fix a sufficiently
large \(B_0>0\) and set \(I=[-B_0,\infty)\).
On \(I\), \(s\) is bounded above and below by
positive constants and
\({\cal V}=\int_I|(\log s)'|<\infty\), by
the inward flatness and derivative bounds.
Set \(v_x=\sqrt{s}\phi(\cdot-x)|_I\) and
\(K(x,y)=\langle v_x,v_y\rangle\).
For ordered lists \(b,c\) of equal length and
rank shift at most \(h\), the Gaussian comparison is
\begin{equation}\label{eq:wall-gram}
 {\mathscr R}(b,c)\ge
 \exp(-h{\cal V}-\|b-c\|^2/4).
\end{equation}
Indeed continuous Cauchy--Binet expresses the
Gram determinant as the ordered killed Brownian
bridge midpoint integral, with weight \(\prod s\)
and the convex restriction to \(I\).
The unweighted determinant bound follows from
the mixed log-Hessian proof in
Section~\ref{app:tailselection}, valid also for
this convex midpoint restriction.
The rank-shift comparison of Section~\ref{app:gram}
applies with continuous midpoint integration:
on every dyadic bridge grid, coordinatewise
minimum and maximum preserve the midpoint
restriction and multiply the one-coordinate
weight factors without change. Conditioning on
the highest and lowest \(h\) paths gives the
same count ordering, and integration against
\(|(\log s)'|\) in place of its discrete variation
gives the stated weight loss. Bounded weights
and the Gaussian domination permit the limit
to continuous bridges. Confluent lists follow
by divided differences; the Gaussian exponential
polynomials on \(I\) are linearly independent.

For an anchor \(a=r_j>0\), retain all nodes up
to \(b>2a+2\) except \(a\) in a column list \(C_b\)
with both value and derivative slots, including
the artificial derivative at the wall.
The row list \(R_b\) contains the wall value and
all positive occupied nodes up to \(b\) in
double slots. Thus \(|R_b|=|C_b|+1\).
Let \(P_b(t)\) be the distance of \(v_t\)
from the column span, and
\[
 d_b(t)=\frac{\det[K(R_b,C_b)\mid K(R_b,t)]}
 {\sqrt{\det K(R_b,R_b)\det K(C_b,C_b)}} .
\]
Schur factorization gives
\(d_b(t)={\mathscr R}(R_b,C_b\cup t)P_b(t)\ge0\),
where the new slot is sorted; moving it over
double slots preserves the sign. Orthonormalizing
the two spans and expanding the final column
also gives \(d_b(t)=\langle q_b,v_t\rangle\)
with \(\|q_b\|\le1\).

The exact row decomposes as
\[
 U(x)=\int K(x,u)\dd(\tau-\dd u)(u)
            +\int_{-\infty}^{-B_0}\phi(x-t)\ell_f(t)\dd t.
\]
On the exterior integration region \(\ell_f<0\).
Apply the determinant linear functional defined
by \(R_b,C_b\) to the contact equations.
By Cauchy--Binet the exterior coefficient
has positive sign: moving the exterior
observation slot across \(|C_b|\) slots gives
even parity. Consequently
\(\int d_b\dd(\tau-\dd u)\ge0\).
To remove the infinitely many unretained tail
atoms, take a smooth cutoff \(\chi_b\)
equal to one below \(b/2\), zero above \(b\),
with derivative \(O(1/b)\). Then
\(\|H((1-\chi_b)(\tau-\dd u))\|_2\to0\):
the multiplied output tends to zero in
\(L^2\) by inward flatness, and the cutoff
commutator has size \(O(1/b)\) on an interval
of length \(O(b)\), with Gaussian distance
tails elsewhere, by the unit-interval variation
bound. As \(s\) is bounded and \(\|q_b\|\le1\),
this proves
\[
 \tau_j d_b(a)\ge \int\chi_b(t)d_b(t)\dd t-o_b(1).
\]

Choose a fixed negative test interval
\(E=[-b_0-1,-b_0]\) sufficiently far outside
the wall that \(U<0\) there, and set \(B'=b_0+2\).
The choice of \(B_0>B'\) may be enlarged once
and for all. With \({\cal A}=t-\partial_t\),
Gaussian integration by parts gives the exact witness
\[
 V(x)=-x(x+B')U(x)=Hq(x),\qquad
 q=-({\cal A}^2+B'{\cal A})\ell_f .
\]
Here \(V<0\) uniformly on \(E\), and both
its value and derivative vanish at every
retained node, including the wall.
The exterior asymptotic of \(f\) proves
\(q/\ell_f=-\min(\beta,1)^2 t^2+o(t^2)\)
as \(t\to-\infty\): for \(\beta<1\) the
leading term of \(\ell_f\) is a constant
times \(e^{(1-\beta)t^2/2}\), for \(\beta=1\)
it is \(-t^2/2+O(1)\), and for \(\beta>1\)
it tends to a negative constant.
Thus \(q>0\) on \(t<-B_0\), and
\(\|q/\sqrt{s}\|_{L^2(I)}<\infty\).
For \(t\in E\) the Gaussian residual
\(\phi(\cdot-t)\) minus its \(s\)-weighted
projection on the retained slots is positive
at observation points below \(-B_0\):
Cramer's formula and continuous Cauchy--Binet
give this sign, since both appended exterior
coordinates pass an even number of slots.
Pairing the residual with \(q\) gives \(V(t)\)
by the vanished retained jets. The part
outside \(I\) is nonnegative, so
Cauchy--Schwarz on \(I\) yields
\(P_b(t)\ge c_E>0\) uniformly on \(E\).
This is a signed exterior witness, not
an estimate obtained by dropping the exterior.

For \(t\in E\), the sorted list displacement
between \(R_b\) and \(C_b\cup t\) has square
\(t^2+2\sum_{i<j}(r_{i+1}-r_i)^2\) and rank
shift at most two. Applying \eqref{eq:wall-gram}
and the quadrature lower bound, then sending
\(b\to\infty\) for each fixed anchor, proves
\begin{equation}\label{eq:wall-sharp-gram}
 \tau_j P(a)\ge c\exp\!\left(
            -\frac12\sum_{i<j}(r_{i+1}-r_i)^2\right).
\end{equation}
Here \(P(a)=\lim_b P_b(a)\) is the distance
from the closed span of all the other complete
slots. All constants are uniform in the
anchor. No infinite determinant or exchange
of the cutoff and deep-anchor limits is used.

The gap upper bound yields a prefix squared-gap
sum \(O((1+a)^{2/3})\). By the uniform mass bound,
\eqref{eq:wall-sharp-gram} gives
\(P(a)\ge c e^{-C(1+a)^{2/3}}\).
The normalized projection residual gives an
entire scalar function \(G_a\) vanishing
doubly at every other node, with \(G_a(a)=P(a)\)
and \(|G_a(x+iy)|\le C e^{y^2/2}\).
Jensen's formula on the disk of radius \(2(1+a)^{1/3}\) centered at \(a\), using the lower bound at the center and the displayed growth bound, counts at most \(C(1+a)^{2/3}\) nodes in the forward interval of length \((1+a)^{1/3}\).
Since the gaps decrease inward, that count
is at least the interval length divided by
the first gap, minus one. We obtain
\begin{equation}\label{eq:wall-coarse-gap}
 c(1+r_i)^{-1/3}\le r_{i+1}-r_i
                             \le C(1+r_i)^{-1/3}.
\end{equation}
By the same mass ordering, the masses are
comparable to this scale. For the lower bound
use a fixed forward interval long enough
that its middle output has at most \(1/4\)
contribution from the complement; its total
mass is bounded below by \(f\to1\).
It has at most \(C(1+r_i)^{1/3}\) nodes,
each with mass at most \(\tau_i\).
For the upper bound use a fixed backward
interval with at least \(c(1+r_i)^{1/3}\)
nodes of mass at least \(\tau_i\) and the
unit-interval mass bound. The finitely
many initial exceptions are absorbed into
the constants.

\subsubsection{Sharp depth asymptotics without interchanging wall limits}

We now amplify depth in the fixed half-line measure,
not in the finite symmetric optimizer. Let \(R\to\infty\),
\(k=R^{1/3}\), \(D=k^2\), \(g_i=r_{i+1}-r_i\),
and define \(p_R(d)=(kg_i)^{-1}\) if
\(Rd\in[r_i,r_{i+1})\).
By \eqref{eq:wall-coarse-gap} these functions are
comparable to \((d+1/R)^{1/3}\) and eventually
nondecreasing away from finitely many shallow
intervals. On any sequence extract a Helly
subsequence on all positive compact intervals,
with nondecreasing, left-continuous limit \(p\).
At its continuity points convergence holds even
at moving arguments tending to that point.
At a discontinuity the left-hand bound still gives
\(\liminf_{d_R\to d}p_R(d_R)\ge p(d)\).
The normalized node measure and \(p_R(d)\dd d\)
have the same weak local limit, since each
complete gap carries \(R^{-4/3}\) mass in the
latter and its normalized length tends to zero.
There is no mass concentration at zero, by the
coarse gap estimate. For an occupied anchor
\(a/R\to d>0\),
\[
 D^{-1}\sum_{r_i<a}g_i^2
 =\int_0^{a/R}p_R(s)^{-1}\dd s
 \longrightarrow\int_0^d p(s)^{-1}\dd s .
\]
Here the uniform integrable bound \(Cs^{-1/3}\)
justifies convergence at the endpoint as well.

At a continuity point \(d\), monotonicity and moving-argument convergence give mesoscopic node density \(p(d)\). Apply \eqref{eq:common-strip} to \(G_a\) from \eqref{eq:wall-sharp-gram}, with \(b=0\), \(h=k\) and \(\rho=p(d)\). Optimizing the height and using \(\tau_j\le C\) and the prefix squared-gap limit gives
\begin{equation}\label{eq:wall-density-budget}
 4\pi^2 p(d)^2\le\int_0^d p(s)^{-1}\dd s .
\end{equation}

Put \(Q(d)=2\pi p(d)\), \(B(d)=Q(d)^2\),
\(\nu=\tau-\dd t\) on the whole real line,
and \(\delta=H\nu=f-1\).
We verify the precise inputs to the weighted
Fourier contact argument of
Section~\ref{app:rigidity}, since the wall
measure is infinite and there is no finite
right endpoint.

Say a function has local exponent \(b\) at
\(d\) when, for each \(\epsilon>0\), it is
bounded by \(\exp[-(b-\epsilon)D]\) on some
fixed neighborhood of \(Rd\) of radius
proportional to \(R\), for sufficiently large \(R\)
along the chosen sequence.
The critical wall bound gives a positive
initial exponent for \(\delta\).
Let \(\ell_I=\mathbf1_{[0,\infty)}\Phi(f)\).
It is bounded on the whole line. On any
fixed compact positive normalized depth interval,
\(U-H\ell_I\) and its fixed derivatives are
\(O(e^{-cR^2})\), even on strips with imaginary
height \(O(k)\). Indeed the exterior source
has quadratic growth coefficient
\((1-\beta)_+/2<1/2\), and multiplying by the
Gaussian centered at \(x\ge cR\) leaves both
the factor \(e^{-c'R^2}\) and an integrable
Gaussian tail in the negative integration
variable.

If \(\delta\) has local exponent \(b\), then
\(\ell_I\) has that exponent and
\(\delta-\ell_I\) has exponent \(2b\).
The local lower node density \(p(d)\) holds also at jumps by the left-continuous convention. Gaussian convolution gives the strip growth of \eqref{eq:common-strip} at exponent \(b\); the omitted exterior source is Gaussian-small as above. Hence \(U\) has local exponent \(b+B(d)/2\).

The Gaussian window identity
\eqref{eq:inverse-window} remains valid for
translation-bounded measures by absolute Fubini.
At fixed width \(V>1\) it gives
\[
 \begin{split}
 |D_V\delta(x,\xi)|&
 \le C_V e^{-V^2\xi^2/[2(V^2+1)]},\\
 |D_V\ell_I(x,\xi)|&
 \le C_V e^{-(b+B(d)/2-\epsilon)D+
                        V^2\xi^2/[2(V^2-1)]}.
 \end{split}
\]
The second inequality follows by inverting
the window identity for \(H\ell_I\);
the Gaussian window tail outside a slightly
larger local depth interval is negligible
on the \(D\) scale. The difference of the
two window transforms is bounded by
\(C_Ve^{-(2b-\epsilon)D}\) uniformly in
frequency, using the local quadratic
remainder and the global bounded source
\(\delta-\ell_I\).
Apply \eqref{eq:common-inverse-rate} with \(r=b+B(d)/2\), \(e=2b\), \(a_V=V^2/(V^2+1)\) and \(c_V=V^2/(V^2-1)\). Letting the fixed width \(V\) be arbitrarily large gives the updated local exponent \(\min(2b,b/2+B(d)/4)\), with arbitrary strict losses.
Finitely many iterations reach every
strict exponent below \(B(d)/2\).
Reapplying the double-zero estimate and
the quadratic remainder gives
\begin{equation}\label{eq:wall-local-exponents}
 \delta:\ B(d)/2,\qquad
 U,\ H^2\nu:\ B(d)
\end{equation}
as local lower bounds on decay exponents.
The estimates at every fixed step use
a smaller but fixed normalized neighborhood.

Take a smooth real test function \(\psi\)
touching \(B\) from below at a positive
depth \(d_0\). Use the analytic weight
profile
\[
 v(d)=-\psi'(d_0)(d-d_0)
         +K(\sqrt{1+(d-d_0)^2}-1)
\]
with sufficiently large fixed \(K\).
It has bounded derivatives in a fixed
complex strip, grows at least linearly
at either infinity, and \(v+B\) has a
unique minimum \(m=B(d_0)\) on the
positive half-line. Outside a prescribed
compact positive interval containing
\(d_0\), choose \(K\) so that \(v>m+1\).
Define \(b_R=e^{-Dv(\cdot/R)}\),
\(W=\gamma_V*b_R\),
\(\gamma_V(t)=e^{-t^2/V^2}/(\sqrt\pi V)\),
\(V>\sqrt2\), and \(E=\int W\delta^2\).
At a continuity point \(d\), choose a
gap with midpoint \(x/R\to d\).
Its scaled length tends to \(1/p(d)\).
If the energy exponent were strictly
greater than \(v(d)+B(d)\),
Cauchy--Schwarz with this weight
would bound each fixed Gaussian window
of \(\delta\) at \(x\) by
\(C E^{1/2}b_R(x)^{-1/2}\).
Inverting the window at a frequency
band strictly wider than \(Q(d)k\)
but below the hypothesized square-root
energy exponent gives exponentially
small windows of \(\nu\).
The bandlimited gap test of
Section~\ref{app:gapequality} is
positive on integration against
Lebesgue measure at scale \(k^{-1}\),
but nonpositive against \(\tau\)
since the gap contains its positive
part. This contradicts the window
bound. Approaching \(d_0\) by continuity
points from the left gives
\begin{equation}\label{eq:wall-local-floor}
 \liminf D^{-1}\log E\ge-m .
\end{equation}

For arbitrary fixed real \(\lambda\)
the actual signed contact comparison is
\begin{equation}\label{eq:wall-signed-contact}
 \limsup E^{-1}\left(
 \int W H^2\nu\,\dd\nu+
 \lambda\int W'(H^2\nu)'\dd\nu\right)\le0.
\end{equation}
Indeed first use \(H\ell_I\) instead of
\(H^2\nu\). Its boundedness and that of
its derivative, together with the
weight tail and \eqref{eq:wall-local-floor},
permit restricting the integrals to
the fixed positive depth interval.
There the replacement by \(U\) has
Gaussian-small error. Extend the
resulting integrals to the whole
positive half-line, but not to the
negative axis where \(U\) may grow.
The contact equalities and integration
by parts yield
\[
 \int_0^\infty(-W+\lambda W'')U\,\dd x+
              \lambda\tau_0 W'(0)U'(0)+o(E).
\]
The wall term is negligible by the
strict weight exponent at zero, and
the integral is nonpositive because
\(|W''|\le C k^{-2}W\).
To restore \(H^2\nu\), use
\(H^2\nu-H\ell_I=H(\delta-\ell_I)\).
The latter source is globally bounded
and is \(O(\delta^2)\) on the
positive compact depth interval.
After Fubini the two errors pair it
against \(H(W\nu)\) and
\(-H'(W'\nu)\).
The log-Lipschitz bound \(C/k\) for
the weight and the unit-interval
variation bound for \(\nu\) imply
\[
 H(W\nu)=W(\delta+O(k^{-1})),\qquad
 H'(W'\nu)=W\,O(k^{-1}).
\]
The error integrals are \(o(E)\) by
uniform inward flattening and the
strict weight tail. This proves
\eqref{eq:wall-signed-contact}.

Apply the slope-selection argument of Section~\ref{app:rigidity},
\eqref{eq:positive-symbol}--\eqref{eq:oddslopes}, with \(\ell=R\),
\(h=k\), \(\sigma=\nu\), and multiplier time zero.
Its three hypotheses are precisely the variance-two bound
\eqref{eq:wall-local-exponents}, the energy floor
\eqref{eq:wall-local-floor}, and the signed comparison
\eqref{eq:wall-signed-contact}. The profile \(v\) above has
the same strict minimum and analytic-strip bounds as the
weight in that argument. Compact truncations of \(\nu\) justify
the window identities by absolute Fubini: the unit-interval
variation bound gives \(|D_V\nu|\le C_V\), and the weight and
stopped-contour estimates give integrable spatial and frequency
tails. The same concentration and symbol limit therefore yield
\(\sqrt{B(d_0)}\psi'(d_0)\in\pi(2\mathbb Z+1)\).
No signed reference multiplier is needed in the Gaussian case.

Consequently \(S=(2/3)B^{3/2}\) has
only odd-multiple-of-\(\pi\) slopes
at smooth lower contacts.
It is lower semicontinuous and
nondecreasing. The perturbed-chord
argument of Section~\ref{app:rigidity}
makes \(S\) concave and continuous,
and its differentiable slopes are
in the same discrete set by the
lower parabolic test argument there.
The coarse bounds give \(S(0+)=0\).
By continuity \eqref{eq:wall-density-budget}
now holds everywhere; in terms of \(S\)
it reads
\[
 S(d)^{2/3}\le\frac{4\pi}{3}
                        \int_0^d S(s)^{-1/3}\dd s .
\]
Concavity gives \(S(s)\ge sS(d)/d\)
for \(s<d\), hence \(S(d)\le2\pi d\)
and \(S'(d)\le2\pi\) almost everywhere.
The only allowed nonnegative slope
is therefore \(\pi\), so
\[
 S(d)=\pi d,\qquad p(d)=c_*d^{1/3}.
\]
Every amplified sequence selects this
same continuous profile. In particular
taking \(R=r_i\) proves
\begin{equation}\label{eq:wall-exact-gap}
 g_i\sim(c_*r_i^{1/3})^{-1},\qquad
 i\sim(3c_*/4)r_i^{4/3}.
\end{equation}
For any fixed \(0<a<b\), the mass of
\([aR,bR]\) differs from the integral
of \(f\) there by at most a constant:
sum the Gaussian leakage across its
endpoints over unit intervals using
the local mass bound. Hence that
mass divided by \(R\) tends to \(b-a\).
The normalized node count tends to
\(\int_a^b c_*s^{1/3}\dd s\).
The monotone tail masses are bounded
between the average masses per node
on short normalized intervals to the
left and right. Shrinking these
intervals after the limit gives
\(\tau_i\sim (c_*r_i^{1/3})^{-1}\).

Finally \eqref{eq:wall-local-exponents}
and the uniqueness of the profile
yield the global upper depth exponents
\(-B_*/2\) for \(f-1\), and \(-B_*\)
for \(U,H^2\nu\), with
\(B_*=(2\pi c_*)^2\). Otherwise
a contradicting sequence of depths
would admit a Helly subsequence.
Every fixed derivative has the same
upper exponent: for derivative order
\(j\), use a fixed \(m>j\) Taylor
difference formula of step
\(e^{-(b-\epsilon)r^{2/3}/m}\)
and the uniform bound on the \(m\)-th
derivative, then let \(m\) be large
and \(\epsilon\) small.
For every window width \(T_x\to\infty\)
with \(T_x=o(x^{2/3})\), one also has
\begin{equation}\label{eq:wall-local-sharp-energy}
 \lim_{x\to\infty}x^{-2/3}\log
 \int_{\mathbb R}e^{-(t-x)^2/(2T_x^2)}
                         (f(t)-1)^2\dd t=-B_* .
\end{equation}
The upper bound follows from the
upper exponent on \(|t-x|\le\rho x\)
and the Gaussian window tail outside,
then \(\rho\downarrow0\).
For the lower bound choose a nearby
gap midpoint at distance \(O(x^{-1/3})\)
from \(x\); by \eqref{eq:wall-exact-gap}
its scaled length tends to \(1/c_*\).
Any strict improved energy exponent
would imply improved fixed Gaussian
window bounds at that midpoint by
Cauchy--Schwarz, since \(T_x\to\infty\).
The inverse-window gap probe used
in \eqref{eq:wall-local-floor} again
gives a contradiction. This completes
the depth-scale and upper exponent
estimates for the Gaussian wall.
The pointwise contact bound is proved next.

\begin{lemma}[Sharp wall and cardinal estimates]\label{lem:wallsharp}
The equilibrium spacings and masses obey \(r_{i+1}-r_i\sim\tau_i\sim 1/(c_*r_i^{1/3})\). For every fixed margin \(\eta>0\), the inward defect \(f-1\) and its fixed derivatives have upper decay exponent \(-B_*/2+\eta\) in units of \(r^{2/3}\), while the contact cost \(U\) and its fixed derivatives have exponent \(-B_*+\eta\); moreover,
\[
 U(r)\ge c_\eta e^{-(B_*+\eta)r^{2/3}}\dist(r,\{r_i\})^2.
\]
Gaussian double-jet coefficient readout incurs cost at most \(\exp[(B_*/2+\eta)r_i^{2/3}]\) with Gaussian-localized observation norms and an arbitrarily weak global-norm remainder. For any prescribed value and derivative data with upper exponent \(-B_*+\eta\) for every \(\eta>0\), there exists a single exact dual source belonging to every strict weighted dual space \(L^2(e^{2dv}/w)\), \(0<d<B_*/2\). Finally, higher source derivatives admit fixed local double-jet reconstructions with residual exponent \(-B_*/2+\eta\), coefficient growth exponent at most \(\eta\), and stencil radius \(o(r_i)\) (with only a value slot at the boundary \(r_0=0\)).
\end{lemma}

\subsection{Sharp Gaussian contact and interpolation estimates}\label{app:cardinals}

Use the normalized inward coordinates of Section~\ref{sec:wall-pressure},
and abbreviate \(B=B_*,\,c=c_*,\,Q=\sqrt B\). In particular
\(g_i\sim\tau_i\sim(c r_i^{1/3})^{-1}\). All bounds below are
for a fixed positive order and arbitrary strict exponent margins.

\subsubsection{The lower contact bound on every cell}

For each \(\eta>0\) and sufficiently large \(x\), we first find
\(y\) with \(|y-x|\le5Qx^{1/3}\) and \(U(y)\ge e^{-(B+\eta)x^{2/3}}\).
Set \(\nu=\tau-\dd t,\ \delta=H\nu,\ \ell_+=\ind_{[0,\infty)}\Phi(f)\),
\(e=\ell_+-\delta\). These sources are bounded, \(e=O(\delta^2)\)
inward, and \(H\ell_+=H_{\sqrt2}\nu+He\). The negative observation
source omitted from \(U\) contributes \(O(e^{-c_1t^2})\) inward
by its strictly sub-inverse-Gaussian growth.

At a gap midpoint \(z\), fix \(T\ge3\), \(V^2=T^2+2\), and
\(M_T(z)=\int_0^\infty e^{-(t-z)^2/(2T^2)}U(t)\dd t\).
Positivity bounds the packet of \(H\ell_+\) by
\(M_T(z)+Ce^{-c_1 z^2}\). Applying \eqref{eq:inverse-window} at
frequency \(V^2\xi/T^2\) to the two smoothed terms gives
\[
 |D_V\nu(z,\xi)|\le C_T e^{(1+2/T^2)\xi^2}
      (M_T(z)+Ce^{-c_1 z^2})
 +C_{T,\gamma} e^{-(B-\gamma)z^{2/3}
                       +(T^2+2)\xi^2/(2(T^2+1))}.
\]
The last term uses the variance-one smoothing of \(e\) and the
upper exponent of \(\delta^2\). If \(M_T(z)\le e^{-(B+6B/T^2)z^{2/3}}\),
both terms are exponentially small for
\(|\xi|\le Q(1+1/T^2)z^{1/3}\) and sufficiently small \(\gamma>0\),
since \((1+2/T^2)(1+1/T^2)^2<1+5/T^2\) and
\((T^2+2)(1+1/T^2)^2/(2(T^2+1))<1\).
This contradicts the bandlimited gap test of Section~\ref{app:gapequality},
as \(g\sim(cz^{1/3})^{-1}\).
For \(|t-z|>4Qz^{1/3}\), use
\(U(t)\le C_T e^{-(B-B/(4T^2))z^{2/3}+B|t-z|^{2/3}}\).
One eighth of the packet Gaussian absorbs the last factor; the rest
costs \(e^{-7Bz^{2/3}/T^2}\). This tail is strictly smaller than
the lower bound on \(M_T(z)\), so some point in the remaining window
has \(U\ge C_T^{-1}e^{-(B+6B/T^2)z^{2/3}}\).
Choose \(T\) large and a gap midpoint within \(O(x^{-1/3})\) of \(x\).

For the finite symmetric Gaussian optimizer on \([-L_0,L_0]\),
we need the uniform depth count
\begin{equation}\label{eq:finite-wall-count}
 \#\{r_i\in J\}\le C(1+s)^{2/3}
\end{equation}
on either half for windows \(J\) of length at most \(C_0(1+s)^{1/3}\)
at depth \(s\le L_0\). The folded version of the half-line Gram proof
in Section~\ref{app:gaussianwall} uses
\(\ell_L=\Phi(H\mu_L)\) and its secant weight
\(\ell_L/(H\mu_L-1)\) on \([0,L_0+C_1]\), with uniform positive upper
and lower bounds and bounded log variation by the exterior anchor,
critical inward flatness and derivative interpolation.

For \(t\in[L_0+b_0,L_0+b_0+1]\), fixed sufficiently large \(b_0\)
gives \(U_L(t)<-c_0\) by Gaussian decay and bounded positive part of
\(\Phi\). Set \(B_0=L_0+b_0+2\), \(D_y=y-\partial_y\), and
\[
 V_L(t)=(t^2-L_0^2)(B_0^2-t^2)U_L(t),\qquad
 q_L=(D_y^2-L_0^2)(B_0^2-D_y^2)\ell_L .
\]
Then \(Hq_L=V_L\le-c_2L_0^2\) on the test and all retained jets vanish,
including the artificial endpoint derivative. For \(y=L_0+s\), \(s\ge0\),
the posterior moments of \(L_0-X\) are uniformly bounded at every fixed
order: at zero by the mass bound and lower wall output, and thereafter
by the decreasing tilt \(e^{-s(L_0-X)}\). The posterior cumulants bound
log-output derivatives. Differentiating the leading output power for
\(\beta<1\), constant for \(\beta>1\), or quadratic logarithm for
\(\beta=1\), gives \(h=D_y\ell_L/\ell_L=L_0+\min(1,\beta)s+O(1)\)
and \(h^{(j)}=O(1)\), \(1\le j\le3\), for large \(s\).
Expanding the two operator factors gives
\[
 q_L/\ell_L=-(h^2-L_0^2)(h^2-B_0^2)+O((L_0+s)^2),
\]
so \(q_L>0\) beyond \(L_0+C_1\) for a large fixed \(C_1\).
On the retained interval, expanding
\(D_y^2-L_0^2=(y^2-L_0^2)-2y\partial_y+\partial_y^2-1\) bounds
\[
 |q_L(y)|\le CL_0^2(1+|L_0-y|)^2\sum_{j\le4}|\ell_L^{(j)}(y)|.
\]
Inward flatness gives weighted dual norm \(O(L_0^2)\); the witness
therefore gives a constant exterior residual bound.

The folded rows retain the wall value and all interior positive pairs;
the columns retain the wall pair and omit one interior pair. The center
value, if occupied, belongs to both and cancels in query ratios.
The reflected Gram determinant \eqref{eq:gaussian-det} has the same
ordered residual signs and Schur factorization as the half-line Gram:
the omitted exterior source is negative, and \(q_L\) positive there.
The rank shift is at most two and the squared displacement is bounded
by twice the anchor-to-wall gap-square sum plus a fixed offset, hence
\(O((1+s)^{2/3})\). Bounded log variation and \eqref{eq:gaussian-det}
give anchor residual at least \(c_3 e^{-C(1+s)^{2/3}}\). Strip zero
counting at height \((1+s)^{1/3}\) gives \eqref{eq:finite-wall-count}
(each other node contributes a fixed positive cost; endpoints add at
most two). Summing windows gives cumulative count \(O((1+s)^{4/3})\)
through depth \(s\le L_0\).

For real log-curvature, if \(F(z)=\int e^{zy}m(y)\dd y\) has a real
zero \(a\) and \(m\) has all absolute exponential moments, integration
by parts gives
\[
 F(z)/(z-a)=\int e^{zy}\widetilde m(y)\dd y,\qquad
 \widetilde m(y)=-e^{-ay}\int_{-\infty}^y e^{av}m(v)\dd v .
\]
Using either tail shows that all exponential moments persist.
The primitive starts and ends at zero and is monotone on each sign
region; it cannot cross zero in the first or last region. Thus each
division loses at least one sign change, including repeated divisions
or zero intervals.

With \(n\) finite atoms, \(f_L'\) has at most \(2n-1\) real zeros,
so the density of \(e^{z^2/2}U_L\) (Gaussian times \(\ell_L\)) has at
most \(2n\) sign changes. In centered coordinates remove
\(P_L(z)=(z^2-L_0^2)\prod_{\rm int}(z-r_i)^2\).
By the division identity and uniqueness of the Laplace transform,
\(G_L=-e^{z^2/2}U_L/P_L\) has an even density with at most two
sign changes. It is nonnegative at zero by contact positivity,
and positive far out by the exterior sign. The density is either
nonnegative or negative inside and positive outside (a negative
outer sign would dominate for large real \(z\)). In the latter case,
with transition \(a\) on the positive axis and folded density \(\sigma\),
\[
 G_L(z)=G_L(0)\cosh(az)+
       \int|\cosh(yz)-\cosh(az)|\dd|\sigma|(y),\quad z>0.
\]
All terms are nonnegative and the transform is positive. Each absolute
difference is \(2\sinh((y+a)z/2)\sinh(|y-a|z/2)\); each nonzero factor
has log-curvature at least \(-1/z^2\). Positive Laplace transforms
and cosh have nonnegative log-curvature, and positive sums preserve
a common lower bound by the variance formula. Hence
\((\log G_L)''(z)\ge-2/z^2\) for \(z\ne0\).

At depth \(x\), put \(k_x=x^{1/3},\,D=k_x^2\), and
use the strip map \(\zeta=r_0^{-1}\tanh(\pi(t-x)/(4Qk_x))\)
with fixed \(r_0<1\) close to one. Divide \(U\) in
this disk by the square of the finite Blaschke product
\(\mathcal D\) of its known nodes in \(|\zeta|\le r_1<1\).
Choose \(r_0,r_1\) sufficiently close to one for any prescribed
\(\sigma>0\). The uniform local gap asymptotic and the strip kernel
of \eqref{eq:common-strip} give
\(|\mathcal D|^2\le e^{-(B-\sigma)D}\) on the witness window
\(|t-x|\le5Qk_x\) and on fixed inner real windows, even with the nearest
factor omitted. For the opposite bound the rescaled disk factors
dominate the original strip distances on the real axis. Apart from
the nearest node, distances on either side are at least
\((j-1/2)g_{\min}\), \(g_{\min}\sim1/(ck_x)\); decreasing-function
integral comparison with the strip logarithmic kernel costs only
\(O(\log D)\) beyond its integral. The nearest factor is bounded below
by a constant times the distance divided by \(Qk_x\). Hence
\[
 |\mathcal D(\zeta(t))|^2\ge
 c(\dist(t,\{r_i\})/(Qk_x))^2 e^{-(B+o(1))D}.
\]
The analytic quotient \(G=U/\mathcal D^2\) has \(|G|\le e^{\sigma D}\)
by the maximum principle (source envelope \(e^{-(B/2-o(1))D}\) and
imaginary cost \(e^{BD/2}\)). The witness gives \(|G|\ge e^{-2\sigma D}\)
at a point of a fixed inner disk. Jensen from that point bounds the
additional zeros on a larger fixed inner disk by \(C\sigma D\).
Remove them on a zero-free boundary between fixed inner radii.
Harnack for the nonnegative harmonic log deficit gives
\[
 -\log|G(\zeta)|\le C\sigma D+
       \sum_{j\le C\sigma D}\log^+\frac{C}{|\zeta-a_j|}.
\]
Constants are independent of \(\sigma\), since witness and target lie
in the same fixed inner disk. Each logarithmic singularity has
bounded real integral even for roots near the axis, so the real
log-deficit integral is \(O(\sigma D)\) in the scaled coordinate.

On \(|t-x|\le2Qk_x\), select contacts a fixed multiple of \(k_x\)
beyond the target. Removing their double linear factors in the finite
log-curvature inequality leaves the lower bound
\[
 -1-2/(L_0-t)^2-\sum_{\rm nonselected}m_j/(t-r_j)^2.
\]
Here \(m_j\le2\). At distance \(d\ge c_1 k_x\) in comparable-depth
dyadic shells, \eqref{eq:finite-wall-count} gives \(O(dk_x)\) nodes,
so the inverse-square sum is \(O(1)\). Depths below \(x/2\) and
above \(2x\) on the same half contribute \(O(x^{-2/3})\) by the
cumulative count; the opposite half costs \(O(L_0^{-2/3})\) for
\(L_0\ge4x\). Replacing selected linear factors with strip factors
changes log-curvature by \(O(k_x^{-2})\) per node (the smooth positive
tanh difference quotient), with \(O(k_x^2)\) nodes. Let \(L_0\to\infty\)
at fixed \(x\), using local analytic convergence and nondegenerate
contact correspondence from Section~\ref{app:gaussianwall}.
Thus \(J(t)=\log(U(t)/\mathcal D(\zeta(t))^2)\) is smooth on the
target after zero removal, with \(J''\ge-C_\sigma\).

Here \(J\le\sigma D\), and the log-deficit integral bounds the
scaled length of \(\{J<-\eta_1D\}\) by \(C\sigma/\eta_1\).
First fix a quotient with margin \(\sigma_0\) small compared with
the desired final margin, so its curvature constant is fixed.
After removing the common nearest factor, the two product bounds
show that any quotient with smaller \(\sigma\) differs from the
fixed one in log by at most \((\sigma_0+\sigma+o(1))D\).
Consequently the fixed quotient satisfies
\(J\ge-(\eta_1+\sigma_0+\sigma+o(1))D\) outside a set of
arbitrarily small scaled length as \(\sigma\downarrow0\).
Choose \(h_0>0\) with \(C_{\sigma_0}h_0^2\) below the desired margin.
For each \(|t-x|\le Qk_x\) choose a good point
\(y\in[t+h_0k_x,t+5h_0k_x/4]\), and \(z=t+2h_0k_x\).
Semiconvexity with \(\lambda=(y-t)/(z-t)\in[1/2,5/8]\) gives
\[
 (1-\lambda)J(t)\ge J(y)-\lambda J(z)
          -C_{\sigma_0}\lambda(1-\lambda)(z-t)^2/2 .
\]
Taking first \(\eta_1,\sigma_0\) small, then \(h_0\), then \(\sigma\),
proves \(J(t)\ge-\eta D/2\) uniformly at sufficiently large depths.
The product lower bound absorbs polynomial factors; on the remaining
compact use the simple wall contact and nondegenerate interior contacts.
Thus
\begin{equation}\label{eq:every-cell}
 U(t)\ge c_\eta e^{-(B+\eta)t^{2/3}}
                    \dist(t,\{r_i\})^2,\quad t\ge0 .
\end{equation}
In particular the internal contact curvature \(\kappa_i:=U''(r_i)\), \(i>0\), satisfies
\(\kappa_i\ge2c_\eta e^{-(B+\eta)r_i^{2/3}}\).

\subsubsection{Localized inverse and exact weighted cardinal sources}

For a finite double-jet output
\(G=H\sum_i(A_i\delta_{r_i}-D_i\delta'_{r_i})\),
\(D_0=0\), the following uniform readout
holds for every \(b\ge0,\eta>0\):
\begin{equation}\label{eq:cardinal-inverse}
 |A_i|+|D_i|/g_i\le
 Ce^{(B/2+\eta)r_i^{2/3}}\|M_iG\|_w+
 Ce^{-c_0r_i^2}\|e^{-bv}G\|_w,\qquad
 M_i(t)=\ind_{t\ge0}e^{-(t-r_i)^2/(4T^2)}.
\end{equation}
We prove it to include the arbitrarily weak
global-norm remainder. For separated real
frequencies \(\lambda_i\) of gaps at least one,
put \(S(y)=\sum_i(A_i+y B_i)e^{-iy\lambda_i}\).
Choose \(\widehat h(\omega)=(1+\cos(2\pi\omega))
\ind_{[-1/2,1/2]}\), and \(\psi=(K^2-y^2)|h(y)|^2\)
with \(K>2\pi\). Its Fourier transform and first
two derivatives vanish for \(|\omega|\ge1\),
as the first two Fourier derivatives of \(h\)
are integrable in square. Plancherel gives
\(\|y h\|^2/\|h\|^2=4\pi^2/3\) and
\(\|y^2h\|^2/\|yh\|^2=4\pi^2\). Thus
\(\int\psi,\int y^2\psi>0\), and its
first moment is zero. Expanding
\(\int\psi|S|^2\) eliminates all cross terms
and the within-slot mixed term. Since
\(\psi\le0\) outside \([-K,K]\), this proves
\[
 |A_i|+|B_i|\le C_K\sup_{|y|\le K}|S(y)|.
\]
For the actual source packet the inverse-window
identity gives the explicit sum
\[
 D_{\sqrt{T^2+1}}\mu(x,\xi)=
 \sum_j e^{-(r_j-x)^2/(2(T^2+1))}
 [A_j-D_j(r_j-x)/(T^2+1)-i\xi D_j]e^{-i\xi(r_j-x)} .
\]
At \(x=r_i\) retain nodes in
\([(1-\rho)x,(1+\rho)x]\), whose minimum
gap is at least \(s_x=(1-\delta_0)/
(c((1+\rho)x)^{1/3})\).
Use \(\xi=y/s_x\) in the extraction
inequality. Choose \(K\downarrow2\pi\),
\(T\) large, and \(\rho,\delta_0\) small,
so \((1+T^{-2})K^2c^2(1+\rho)^{2/3}/
(2(1-\delta_0)^2)<B/2+\eta/2\).
Let \(M=\max_i e^{-(B/2+b+\eta)r_i^{2/3}}
(|A_i|+|D_i|/g_i)\).
All omitted source slots have total
packet cost \(CM e^{-c_0x^2}\) even
after inversion, by polynomial node
count and the fixed Gaussian distance
window. On the negative observation
axis the source envelope gives
\(|G(t)|\le CM(1+|t|)e^{-t^2/2}\);
hence that part of the observation
packet has the same Gaussian-small
cost. On the positive side
Cauchy--Schwarz bounds it by \(C\|M_iG\|_w\)
because \(w\) is bounded above and below
there. This gives the asserted inequality
with \(M\) in place of the weak norm.

For the finitely many shallow slots we
construct exact probes. The genus-one
canonical product \(D(z)=z\prod_{j>0}(1-z/r_j)e^{z/r_j}\) (cf.\ \cite{levin})
converges normally since \(\sum r_j^{-2}<\infty\).
Its growth on the plane is at most
\(e^{C(1+|z|)^p}\), for any fixed
\(4/3<p<2\), by splitting at \(2|z|\)
and summing the count bound (the
remaining quadratic tail has order \(4/3\)).
For a fixed node put \(D_i=D/(z-r_i)\),
\(d_i=D_i'(r_i)/D_i(r_i)\), and use
\begin{align*}
 V_i^0&=e^{-a_0(z-r_i)^2}
  (D_i(z)/D_i(r_i))^2(1-2d_i(z-r_i)),\\
 V_i^1&=e^{-a_0(z-r_i)^2}
  (D_i(z)/D_i(r_i))^2(z-r_i),\qquad 0<a_0<1/2 .
\end{align*}
These have the exact full-set cardinal
value and derivative data. The inverse
Gaussian image \(q(t)=\int\phi_1(y)V_i^j(t+iy)\dd y\)
satisfies \(Hq=V_i^j\) by the circular
complex Gaussian mean identity; absolute
Fubini holds by \(a_0<1/2\) and \(p<2\).
Shift the \(y\)-contour by
\(2ia_0(t-r_i)/(1-2a_0)\) in the
direction that completes the square.
The resulting absolute bound is
\(C_i e^{-a_0(t-r_i)^2/(1-2a_0)+C_i(1+|t|)^p}\).
Choose \(a_0\) sufficiently near \(1/2\)
to make \(q\in L^2(e^{2bv}/w)\) on
both sides, by the Gaussian exterior
bounds on \(f\).
These fixed probes bound the shallow
readouts by \(C\|e^{-bv}G\|_w\).
For deep slots,
\(\|M_iG\|_w\le C e^{b r_i^{2/3}}\|e^{-bv}G\|_w\);
multiply the local inequality by the
defining weight of \(M\) and absorb
the remote coefficient beyond a fixed
depth so it is at most \(M/2\).
Taking the maximum proves
\(M\le C\|e^{-bv}G\|_w\) and hence
\eqref{eq:cardinal-inverse}. The wall
uses only its value probe.

Hahn--Banach on the image of the finite
jet space in the product of the two
normed spaces in \eqref{eq:cardinal-inverse}
gives real dual sources \(q_i^0,q_i^1\)
representing \(A_i,D_i\) by unweighted
integration against \(G\). Riesz
representation, and the boundedness of
\(g_i\), give a decomposition with
\[
 \|q_{i,\rm loc}^j/M_i\|_{1/w}\le
 Ce^{(B/2+\eta)r_i^{2/3}},\qquad
 \|e^{bv}q_{i,\rm rem}^j\|_{1/w}
                                  \le Ce^{-c_0r_i^2}.
\]
The local quotient is zero for \(t<0\).
Thus \(Hq_i^0\) has value one at its
node, zero other values and all internal
derivatives zero; \(Hq_i^1\) has all
values zero and just the indicated
internal derivative one. For each fixed
complex compact, Gaussian Cauchy--Schwarz
bounds every fixed derivative by
\(C e^{(B/2+\eta)r_i^{2/3}-c_1 r_i^2}\).
Fix \(b=B\), and choose the constructions
with margins \(\eta\downarrow0\) on
successive sufficiently deep bands,
absorbing their fixed constants into
a second strict margin and their remote
remainders into \(e^{-r_i^{2/3}}\).
This yields a single family with
\(\limsup r_i^{-2/3}\log\|e^{dv}q_i^j\|_{1/w}
\le B/2+d\) for \(0\le d\le B\).
Consequently data with upper exponent
\(-B\) have a single exact interpolating
source \(\sum_i(a_iq_i^0+b_iq_i^1)\)
in every strict weighted dual space,
by absolute norm summation and the
polynomial node count. No curvature
lower estimate is used in this readout.

\subsubsection{Higher-slot retraction and analytic decay}

Fix a deep internal anchor \(x=r_i\),
\(k_x=x^{1/3},\,D=k_x^2\). Select all nodes
in scaled coordinate \(s=(r-x)/k_x\)
between adjacent-gap midpoints tending
to \(-A,A\), with \(A>Q\) fixed large.
Their consecutive gaps are uniformly
\((1+o(1))/(cD)\); put \(P_x(z)=\prod_l(z-s_l)\).
Write \(I(z)=\int_{-A}^A\log|z-s|\dd s\).
The normalized log product and the
one-factor-omitted product have upper
bound \(cI(z)+o(1)\) on compact sets.
At a node with its own factor removed,
and on the rectangle with the midpoint
vertical sides and horizontal heights
\(\pm Q\), the matching lower bound
holds. To verify these uniform bounds
truncate \(\log|\cdot|\) below at
\(\log h_0\) and use uniform Riemann
sums. At a midpoint or a node after
omitting itself the successive distances
are at least \(c_1j/D\); the discarded
negative log contribution is at most
\(Ch_0D+C\log D\) by the factorial
bound. Imaginary parts only increase
distances. Let \(D\to\infty\), then
\(h_0\downarrow0\).

For real \(s\in[-A,A]\), \(I(s)\ge I(0)\).
On a horizontal side the minimum is
at \(iQ\), and on a vertical side
it is at least \(I(A)-o(1)\). Direct
integration gives \(I(A)-I(0)=2A\log2\)
and \(I(iQ)-I(0)\to\pi Q\) as \(A\to\infty\).
Take \(A\) large so
\(2c(I(iQ)-I(0))-Q^2/2>B/2-\eta/4\)
and the analogous vertical bound.
The Hilbert-valued Gaussian column
\(K_{x+k_xz}=\phi_1(\cdot-x-k_xz)\)
has norm at most \(Ce^{k_x^2(\Im z)^2/2}\)
on this rectangle: on the exterior
observation axis use
\((t-X)^2\ge t^2\) for \(X\ge0\)
and \(\beta>0\).
Its Hermite interpolant \(\mathcal I\)
matches both value and scaled derivative
at every selected node. The contour
identity
\[
 K_{x+k_xz}-\mathcal I(z)=
 \frac{P_x(z)^2}{2\pi i}
 \oint\frac{K_{x+k_x\zeta}}{P_x(\zeta)^2(\zeta-z)}
                                                     \dd\zeta
\]
and the product estimates bound the
error by \(Ce^{-(B/2-\eta/2)D}\)
on the physical disk \(|k_x z|\le2\).
Cauchy's formula gives the same
exponent for each fixed physical
derivative at the anchor.
The scalar Hermite basis is
\(L_l=P_x/((z-s_l)P_x'(s_l))\),
\((1-2L_l'(s_l)(z-s_l))L_l^2\)
and \((z-s_l)L_l^2\).
The log bounds give \(|L_l|\le e^{o(D)}\)
on the target disk, and
\(|L_l'(s_l)|\le CD\log D\).
Cauchy, the factor \(k_x\) for the
scaled derivative datum, and the
\(O(D)\) slots give total physical
coefficient sum at most \(e^{\eta D}\).
This proves the claimed local
double-jet reconstruction for every
fixed higher derivative; finitely
many shallow anchors can use zero
reconstruction, with fixed finite
error. No wall derivative is needed.

Choose the margins diagonally on
increasing depth bands, as for
the cardinals, to obtain one
family with subexponential-in-\(v\)
coefficient sums, radius \(o(r_i)\)
and error exponent \(-B/2\).
For a weighted norm of index \(d<B/2\),
split observations at distance
\(\rho r_i\): inside multiply the
unweighted error by \(e^{d(1+\rho)^{2/3}v(r_i)}\);
outside the absolute Gaussian tails
of all columns give \(O(e^{-c_\rho r_i^2})\).
Let \(\rho\downarrow0\).
Thus multiplying by any tame coefficient
sequence and summing the residuals
converges absolutely in every strict
critical norm. The reconstructed
coefficients remain tame because
each receiving node is within
relative distance \(o(1)\) of its
contributing anchors, and their count
is polynomial. For each fixed order
this defines a linear retraction,
with finite sums at each receiving
node, independent of the perturbation
parameter.

Finally a tame finite-order nodal
source whose output belongs to the
critical spaces has the same inward
upper exponent \(-B/2\) for every
fixed real derivative. Its complex
unit-neighborhood Gaussian envelope
has exponent \(o(v)\). On a fixed
smaller disk truncate the Taylor
series at degree \(O(v)\) with
arbitrarily large constant to give
arbitrarily small exponential error;
the Legendre interior polynomial
derivative estimate from
Section~\ref{sec:localization}
costs only a polynomial times
the real local \(L^2\) norm.
The exterior ratios of its fixed
derivatives to \(f\) have polynomial
growth by the positive wall anchor
and the first positive gap, provided
the only wall slot is its value.
All arguments apply separately to
each fixed derivative order.
This completes Lemma~\ref{lem:wallsharp}.

\section{Critical stability of the Gaussian wall projection}\label{sec:response}
The wall geometry and cardinal estimates now permit a proof of critical weighted stability. Write \(s_i=\sqrt{\kappa_i/\tau_i}\) for internal nodes \(i>0\).

\subsection{The critical space and the mass-eliminated graph}

Let \(\mathcal H=L^2(w)\oplus\ell^2\), and let \(\mathcal S\) be the closed span of the mass columns \((H\delta_{r_i},0)\) together with the internal location columns \((-\!H\delta'_{r_i},s_i\mathbf e_i)\), where \(\mathbf e_i\) is the standard coordinate vector. Define the weighted norms and critical space by
\[
 \|(Z,p)\|_d^2=\int_\R e^{2dv(t)}w(t)|Z(t)|^2\dd t+
                    \sum_{i>0}e^{2dv(r_i)}|p_i|^2,\qquad
 \mathcal H_c=\bigcap_{0<d<B_*/2}\mathcal H_d.
\]
Here \(\mathcal H_d\) denotes the corresponding weighted output and sequence space.

\begin{theorem}[Critical weighted projection]\label{thm:CP}
The orthogonal projection \(P_{\mathcal S}\) preserves the critical space:
\begin{equation}\label{eq:CP}
 P_{\mathcal S}\mathcal H_c\subset\mathcal H_c .
\end{equation}
\end{theorem}

To isolate the position degrees of freedom, let \(\mathcal M\) denote the closed mass-only output span. Setting \(e_i=(I-P_{\mathcal M})(-H\delta'_{r_i})\) and letting \(T\) be the closed synthesis operator with columns \(e_i/s_i\) (for which finite sequences form a graph core), we obtain the orthogonal decomposition
\[
 \mathcal S=(\mathcal M\oplus\{0\})
                  \oplus\{(Tp,p):p\in\operatorname{Dom}T\}.
\]
Introduce the position resolvent \(\mathscr R=(I+T^*T)^{-1}\) and weighted sequence spaces \(X_d=\ell^2(e^{2dv(r_i)})\), \(X_c=\bigcap_{0<d<B_*/2}X_d\).

\subsection{Weighted mass projection and graph reduction}\label{app:graph}

We prove the reduction used in Section~\ref{sec:response}.
Write \(Y_d=L^2(e^{2dv}w)\) and
\(X_d=\ell^2(e^{2dv(r_i)})\), allowing signed \(d\).
The subscript \(c\) denotes the intersection of all
positive weights strictly below \(B/2\).

\subsubsection{Strong synthesis and the mass readout}

For an inward-supported nodal distribution \(\nu\) of
fixed finite order, with coefficients bounded by
\(Ce^{C(1+r_i)^{2/3}}\), suppose \(Z=H\nu\in L^2(w)\).
Then \(Z\) is a strong limit of compactly multiplied
sources \(H(m_j\nu)\), with \(0\le m_j\le1\),
\(m_j\to1\) locally smoothly. To see this, \(Z\in L^2\)
unweighted since \(w\) is comparable to one inward
and the source summation gives a Gaussian times a
polynomial on the negative axis. Take
\(g_a(u)=\exp[-au^2/(2(1+a))]\) for \(0<a<1\).
Completion of squares gives
\[
 H_{\sqrt{1+a}}(g_a\nu)(x)=(1+a)^{-1/2}
 e^{-ax^2/(2(1+a)^2)}Z(x/(1+a)).
\]
This tends strongly to \(Z\) by dilation continuity
and dominated convergence. For every fixed \(c_0>0\)
the sublinear source envelope, including derivatives
of \(g_a\) in the pairing, yields
\[
 |\widehat{g_a\nu}(\xi)|\le
 C_{c_0}a^{-M}(1+|\xi|)^M e^{C_1c_0^2/a}.
\]
Indeed the coefficients times the polynomial node
count are bounded by a constant times \(e^{c_0u}\);
reserve half the cutoff Gaussian for summation and
complete the square in the remainder. For any
fixed \(\delta>0\) choose \(c_0\) small enough that
\(2C_1c_0^2<\delta/4\). On \(\xi^2>\delta/a\) both
Gaussian output multipliers then give a norm tending
to zero; on its complement the difference of the
variance-one and variance-\(1+a\) multipliers is
bounded by \(e^{\delta/2}-1\) times the latter.
Plancherel, then \(\delta\downarrow0\), proves
\(H(g_a\nu)\to Z\) in \(L^2\).
For fixed \(a\), compact smooth cutoffs of this
Gaussian multiplier converge in output norm by
absolute source summation. Choose their radii
diagonally as \(a\downarrow0\).
The multipliers have uniformly bounded fixed
derivatives; the same negative-axis Gaussian
envelope is therefore uniform, square integrable
against \(w\) because \(\beta>0\).
Dominated convergence there and the boundedness of
\(w\) inward give the asserted strong synthesis.
In particular a value-only source with this envelope
and finite output energy belongs to \(\mathcal M\).

The proof of \eqref{eq:cardinal-inverse} with only
value slots is sharper. Replace the double-jet
frequency test by \(\widehat h=\cos(\pi\omega)
\ind_{[-1/2,1/2]}\) and \(\psi=(K^2-y^2)|h|^2\),
now \(K>\pi\). Its positive integral and Fourier
support give the same extraction inequality for
\(\sum A_j e^{-iy\lambda_j}\) with no linear slot.
The inverse exponent is \(\pi^2c^2/2=B/8\).
The identical remote-error absorption with the
same fixed shallow value probes yields
\begin{equation}\label{eq:single-slot}
 |A_i|\le C e^{(B/8+\eta)v(r_i)}\|M_iG\|_w
        +Ce^{-c_1r_i^2}\|e^{-bv}G\|_w
\end{equation}
for every \(b\ge0\). The local estimate before
absorption is valid for any normally convergent
source with a fixed sublinear exponential envelope,
with the envelope constant replacing the global
norm in the Gaussian-small error.
By applying the readouts to differences of finite
approximants, every output in the closed mass
span has a unique value-source representation
with exponent at most \(B/8+\eta\). The analogous
double-jet argument gives for each \((Z,p)\in\mathcal S\)
\[
 Z=H\sum_i(a_i\delta_{r_i}-b_i\delta'_{r_i}),
             \qquad p_i=s_i b_i,\quad b_0=0 .
\]
Indeed the coefficients converge separately under
Hilbert convergence; their common sublinear envelope
gives local normal convergence of the Gaussian
series. Uniqueness follows from Gaussian injectivity
on such sources, or the exact dual cardinal tests
with the compact synthesis just proved.
This also proves closability of the finite position
operator after mass elimination: if \(p^{(n)}\to0\)
and \(T_0p^{(n)}\to Z\), then \((Z,0)\in\mathcal S\)
and the limiting source is value-only, so \(Z\in\mathcal M\).
Since \(Z\perp\mathcal M\), \(Z=0\).
Thus the finite position synthesis is closable, with the finite sequences as a core for its closure, and the asserted orthogonal decomposition follows.

\subsubsection{Mass projection throughout the critical range}

We prove \(\|P_{\mathcal M}F\|_{Y_d}\le C_d\|F\|_{Y_d}\)
for \(0<d<B/2\). It suffices to prove a uniform estimate
for projections on arbitrary finite prefixes of the
mass columns and then use ordinary Hilbert convergence
and Fatou. Normalize \(\|F\|_{Y_d}\le1\), and write
\(Z=H\nu\) for such a finite projection. Then
\(\|Z\|_w\le1\), and \eqref{eq:single-slot} gives a
uniform coefficient envelope. Use the unsaturated
weight \(W(t)=e^{dv(t)}\) on the inward line and
\(W=1\) outside, and let \(X=WZ\), \(S=\|X\|_2\).
For a finite source \(S\) is always finite, even
though it need not yet be uniformly bounded.
The source test \(H(W^2\nu)\) is in the same
finite mass span. Put \(a(t)=(\log W^2)'(t)
=(4d/3)(1+t)^{-1/3}\) inward.
The exact exponential tilt is
\[
 H(e^{a(t)(u-t)}\nu)(t)=e^{a(t)^2/2}Z(t+a(t)).
\]

We justify the local-shift approximation in relative
norm. On a block \(R\le t\le2R\) set \(T_R=R^{1/3}\).
For \(j\le m=\lceil D_1T_R^2\rceil\) the signed
Gaussian moments \(M_j(t)=\langle\nu,(u-t)^j
\phi_1(t-u)\rangle\), on the inner half of a length
\(2T_R\) interval \(I\), satisfy
\begin{equation}\label{eq:graph-moments}
 \|M_j\|_{L^2(I/2)}\le (C T_R)^j
                [\|Z\|_{L^2(I)}+C\sqrt{T_R}e^{-c_2 T_R^2}].
\end{equation}
The absolute Gaussian coefficient envelope bounds
the entire \(Z\) on a radius-\(4T_R\) disk by
\(e^{C T_R^2}\). Truncate its Taylor series at \(m\);
choosing \(D_1\) large gives arbitrary prescribed
\(c_2\) in the remainder on radius \(3T_R/2\).
The Legendre derivative inequality
\(\int(1-x^2)^j|q^{(j)}|^2\le (2m)^{2j}\int |q|^2\)
of Section~\ref{sec:localization}, followed by
restriction to the inner half, gives derivative
norms at most \((C m/T_R)^j\) times the stated norm
and error. Cauchy on radius \(T_R/4\) gives the
same bound for the analytic remainder's derivatives,
since \(j!\le m^j\). The exact moment identity
\(M_j=\sum_{l\le j/2}j!Z^{(j-2l)}/
(2^l l!(j-2l)!)\) adds only an \(e^{Cj}\) factor
because \(j\le m=O(T_R^2)\). This proves
\eqref{eq:graph-moments} with no extra growing
prefactor.

For \(|h|\le K T_R\), \(K\) fixed, the analytic
function \(W(t+h)^2/W(t)^2-e^{a(t)h}\)
has zero constant and linear terms, and modulus
at most \(C_K T_R^{-2}\), since
\((\log W^2)''=O(R^{-4/3})\) also on that disk.
Its Taylor coefficients through \(m-1\) are
at most \(C_K T_R^{-2}(K T_R)^{-j}\).
Apply \eqref{eq:graph-moments}, choosing \(K\)
large after \(D_1\); the weights vary by a bounded
factor on each doubled observation interval.
The Taylor remainder is controlled absolutely:
for \(j\le m+1\) the coefficient envelope implies
\[
 \sum_i|a_i|(1+|r_i-t|)^j e^{-(r_i-t)^2/4}
           \le e^{C_3 T_R^2} C_4^{j+1}\sqrt{j!},
\]
by reserving Gaussian distance decay for the
polynomial node count and maximizing the remaining
Gaussian moment. On \(|r_i-t|\le KT_R/2\)
the remainder contributes a polynomial times
\(e^{C_3 T_R^2}(C_5\sqrt{D_1}/K)^m\).
On the complement the actual weight ratio is
bounded by \(e^{2d|r_i-t|^{2/3}}\) and the
local exponential by \(e^{C|r_i-t|/T_R}\).
Reserve a factor \(e^{-c_3K^2T_R^2}\) of the
Gaussian and sum the same absolute moments
for the Taylor terms. Increasing \(K\) absorbs
all fixed stretched-exponential factors,
including \(W(t)\).
Cover the block by length-\(T_R\) inner intervals
with bounded overlap of doubled intervals and
sum dyadic blocks. We have proved uniformly
in the finite source
\[
 \left\|\frac{H(W^2\nu)}W-X(\cdot+a(\cdot))\right\|_{L^2([R,\infty))}
        \le C R^{-2/3} S+Ce^{-c_4R^{2/3}} .
\]
Here the multiplicative factor
\(e^{a^2/2}W(t)/W(t+a)=1+O(R^{-2/3})\)
was included, and the shift map has derivative
between \(1/2\) and 2. The same moment bound
for \(j=1\) gives on each enlarged block
\(\|X'\|_{L^2([R/2,3R])}\le
C R^{1/3}\|X\|_{L^2([R/4,4R])}
+Ce^{-c_4R^{2/3}}\).
On bounded depths and outside, absolute Gaussian
summation bounds \(H(W^2\nu)\) uniformly in
the weighted norm, hence
\(\|H(W^2\nu)/W\|_w\le C(1+S)\).

For the lower correlation bound choose
\(K_*>Q/2\) so that \(4dK_*/3<\pi/2\)
(possible since \(Q^3=3\pi/2\)).
Fix a sufficiently wide Gaussian observation
window \(\psi_0\) of \(L^2\) norm one,
variance parameter \(T_0^2\), such that
\(T_0^2K_*^2/(2(T_0^2+1))>B/8+\eta\)
for some \(\eta>0\).
By \eqref{eq:single-slot} and the inequality
\(W(x)/W(t)\le C e^{d|x-t|^{2/3}}\),
\(W(r_i)|a_i|\le C(1+S)e^{(B/8+\eta)v(r_i)}\).
The exact Gaussian window transform now gives
\[
 W(x)|\widehat{\psi_0(\cdot-x)Z}(\xi)|
 \le C(1+S)(1+x)^C
 e^{(B/8+\eta)x^{2/3}
                -T_0^2\xi^2/[2(T_0^2+1)]}.
\]
Integrate its square over \(x\ge R\),
\(|\xi|>K_*x^{1/3}\): the strict margin
makes it \(o_R(1)(1+S)^2\).
Replace \(W(x)Z(t)\) by \(X(t)\)
under the window: the integrated squared
error is \(o_R(1)S^2\) by dominated
convergence in \(t-x\), using the
weight ratio and \(a(t)\to0\).
Next replace \(\psi_0\) by a real compact
smooth unit-norm window \(\psi\), with
arbitrarily small \(L^2\) difference; the
integrated squared error is at most
\(\|\psi-\psi_0\|_2^2 S^2\) by Fubini.
For \(X_x=\psi(\cdot-x)X\), Plancherel gives
\[
 \langle X_x,X_x(\cdot+a(x))\rangle
  =(2\pi)^{-1}\int\cos(a(x)\xi)|\widehat X_x(\xi)|^2\dd\xi.
\]
The cosine is uniformly positive on the
retained band. Thus its integral over
\(x\ge R\) is bounded below by
\(c_d S^2-C_R-o_R(1)(1+S)^2
-C\|\psi-\psi_0\|_2^2 S^2\).
The bounded-depth loss is uniform by the
unweighted coefficient bound.
Unfreeze the shift by setting \(x=t+s\)
in the window integral. The product
\(\psi(-s)\psi(a(t+s)-s)\) can be
replaced by \(\psi(-s)^2\) at cost
\(O(R^{-1/3})S^2\) by the window
derivative and the bounded shift Jacobian.
On a block of depth \(R'\), the shift
difference is \(O_\psi(R'^{-4/3})\);
the fundamental theorem of calculus
and the derivative norm just proved
give \(O(R'^{-1})\) relative block
error. Summing blocks and using
\(\int\psi^2=1\), choose the window
approximation first and then \(R\) large.
The result is
\(\int_R^\infty X(t)X(t+a(t))\dd t
\ge c'_d S^2-C_R\).
On this tail \(w=1+o_R(1)\), so the
shift approximation and the uniform
compact/exterior bound give
\[
 \langle Z,H(W^2\nu)\rangle_w\ge c''_d S^2-C_R .
\]
By finite-dimensional projection this
equals \(\langle F,H(W^2\nu)\rangle_w
\le C(1+S)\).
Absorption bounds \(S\) uniformly.
Pass to the infinite mass projection
by Fatou, proving the claim. This
finite-section proof avoids bounded
saturation weights altogether.

\subsubsection{Signed-weight heat interpolation}

The value-only version of the Hermite
construction in Section~\ref{app:cardinals}
approximates \(K'_i\) by value columns
\(A_i\), with tame coefficients, relative
stencil radius \(o(r_i)\), and residual
\(E_i=K'_i-A_i\) of upper norm exponent
\(-B/8\). Indeed use one product in the
Lagrange contour formula and strip
height \(Q/2\), giving
\(c\pi Q/2-(Q/2)^2/2=B/8\).
The same coefficient estimates and
diagonal choice apply.

For an actual graph vector \((Z,p)\)
with \(Z\in Y_d,\ p\in X_e\),
\(-B/2<d<e<B/2\), its source coefficients
have the uniform bound
\begin{equation}\label{eq:graph-coeff}
 |a_i|+|b_i|\le C_\eta(\|Z\|_{Y_d}+\|p\|_{X_e})
 e^{(q+\eta)v(r_i)},\qquad
 q=\max(B/8-d,B/2-e).
\end{equation}
The double-jet readout first gives
exponent \(B/2-d+\eta\), using a
weak norm index at least \(-d\)
if needed. The curvature lower bound
and polynomial mass give \(b_i\)
exponent \(q_b=B/2-e\).
Subtract \(\sum b_iE_i\) from \(Z\).
The result is a value-only source,
with reconstructed coefficients of
exponent \(q_b\), by relative stencil
locality. On a fixed-width Gaussian
observation window at \(x\), the
subtracted output has norm at most
\(C_\eta\|p\|_{X_e}
e^{(q_b-B/8+\eta)v(x)}\):
on nearby relative-depth anchors
use the residual norm, on the
others use Gaussian distance and
the tame stencil envelope.
Apply the single-slot local estimate
to the value-only difference with
the previously bounded global source
envelope for its remote error. This
gives \eqref{eq:graph-coeff},
including the finitely many shallow
slots.

For graph forcing \((F,h)\), with
\(F\perp\mathcal M\), suppose additionally
\(F\in Y_e,\ h\in X_e\).
The normal potential \(V=H[w(Z-F)]\)
has zero values and derivative data
\(s_i(h_i-p_i)\). The complex envelope
on the depth-\(x\) strip of height
\(Qx^{1/3}\) has exponent \(-d+B/2\).
The derivative data have exponent
\(-e-B/2\) by the upper curvature
bound. Divide by the local squared
Blaschke product of Section~\ref{app:cardinals}.
Its full and one-factor-omitted
moduli cost \(e^{-(B-o(1))v(x)}\)
after squaring on a fixed physical
disk. Its derivative at each selected
node has inverse square cost at
most \(e^{(B+o(1))v(x)}\), by the
same lower product estimate with
the nearest factor omitted.
Subtract the simple and double
Laurent principal parts of the
divided potential; here only simple
parts remain since the values vanish.
Their coefficients have exponent
at most \(B/2-e\). The analytic
remainder is bounded on the strip
disk boundary by the original
complex envelope and the sum of
these parts. Multiplying back
gives
\[
 |V(x)|\le C_\eta N e^{-(d+B/2-\eta)v(x)},\quad
 N=\|Z\|_{Y_d}+\|F\|_{Y_e}
                      +\|p\|_{X_e}+\|h\|_{X_e}.
\]
The same bound holds for fixed
derivatives by Cauchy. Consequently
\[
 H_{\sqrt2}\nu=HF_+ +E,\quad F_+=\ind_{t\ge0}F,
\]
where \(E\) has that upper inward
exponent. Indeed expand \(V=H[w(Z-F)]\),
use \(w-1=O(e^{-(B/2-\eta)v})\) inward,
and bound the exterior convolutions
by Gaussian separation and the
strict weight integrability.
On the negative axis \(E\) has
a Gaussian envelope, by the displayed
identity and the source bound.

We next record an exact local heat interpolation
avoiding an inverse cost for the forcing.
Use the variance convention in this
paragraph \(H_j^{\rm var}=H_{\sqrt j}\).
For fixed \(R_0>2\) set
\(a_j=1-j/R_0,\ t_j=j/a_j\), \(j=1,2\),
and \(\chi_x(u)=e^{-(u-x)^2/(2R_0)}\).
Completion of squares gives
\[
 H_{t_j}^{\rm var}(\chi_x\nu)=W_j^x H_j^{\rm var}\nu,
 \quad W_j^xG(t)=\sqrt{a_j}e^{-a_j(t-x)^2/(2R_0)}
                                     G(x+a_j(t-x)).
\]
It also gives
\(H_{t_2-t_1}^{\rm var} W_1^x F_+
=W_2^x HF_+\), by integrating the
Gaussian kernels (valid under the
signed norm by Gaussian window
domination). Thus
\[
 H_{t_2-t_1}^{\rm var}(W_1^x Z-W_1^x F_+)=W_2^x E.
\]
The right side has unweighted norm
at most \(C_\eta N e^{-(d+B/2-\eta)v(x)}\),
and \(W_1^xF_+\) at most \(CN e^{-ev(x)}\).
For every fixed \(t_0>0\),
\(\|H_{t_0}^{\rm var}(\chi_x\nu)\|_2
\le C_\eta N e^{(q+\eta)v(x)}\)
by \eqref{eq:graph-coeff} and Gaussian
summation (cutoff derivatives are
fixed Gaussian-polynomial factors).
Split the Fourier norm at
\(\xi^2=2k v(x)/(t_2-t_1)\).
Below this frequency use the
right side at cost \(e^{kv(x)}\)
plus the direct forcing norm.
Above it use the earlier heat output
at cost \(e^{-(t_1-t_0)kv(x)/(t_2-t_1)}\).
Take \(R_0\) large and \(t_0\) small
to make the latter ratio close to one,
and balance at \(k=(d+B/2+q)/2>0\).
This gives any strict local output
decay below \((d+B/2-q)/2\).
Summing unit windows with a strict
margin proves the bootstrap
\begin{equation}\label{eq:graph-bootstrap}
 \|Z\|_{Y_{d_1}}\le CN,\quad
 d_1<\min(d+3B/16,(d+e)/2).
\end{equation}

Suppose now \(\mathscr R X_c\subset X_c\).
By the closed graph theorem on this
Fr\'echet space and self-adjointness,
for any \(0<r<B/2\) there is
\(r\le r'<B/2\) with
\(\|\mathscr R h\|_{X_{-r'}}\le
C\|h\|_{X_{-r}}\) on finite vectors.
Fix \(r'<r''<B/2\).
We claim \(\|T\mathscr R h\|_{Y_{-r''}}
\le C\|h\|_{X_{-r}}\).
Otherwise normalize a finite sequence
of pure-position inputs so the
left norm is one and the right
tends to zero. Their graph
outputs have improved signed
weight by \eqref{eq:graph-bootstrap}
with \(d=-r'',e=-r'\), hence tightness
in the original negative norm.
Their source envelopes from
\eqref{eq:graph-coeff} give compact
local analytic convergence after
diagonal extraction and uniform
exterior Gaussian domination.
The limit has norm one, a value-only
source since every position coefficient
tends to zero, and both zero value
and derivative pairings by continuity
of the Gaussian dual tests in the
signed norm. For such a limit apply
the single-slot local readout at its
current weight \(d>-B/2\), with the
inherited global envelope. The exact
double-zero division gives potential
exponent \(-d-B/2\); the same heat
interpolation with \(F=0\) and
\(q=B/8-d\) improves the output
by any strict amount below \(3B/16\).
It works also for negative \(q\),
with balancing frequency still positive.
Iterate until the limit is unweighted.
Strong synthesis then puts it in
\(\mathcal M\), and the zero value
pairings make it orthogonal to
\(\mathcal M\), a contradiction.
This proves the cross-block bound.
By duality \((T\mathscr R)^*\)
maps \(Y_c\) into \(X_c\).
The full graph position is
\(\mathscr R h+(T\mathscr R)^*F\),
where \(F\) is the mass-eliminated
output forcing. It is critical,
and \eqref{eq:graph-bootstrap}
iterates from the unweighted graph
solution to every strict critical
weight. Adding the mass projection proves the exact equivalence
\[
 P_{\mathcal S}\mathcal H_c\subset\mathcal H_c
                  \quad\Longleftrightarrow\quad
                      \mathscr R X_c\subset X_c.
\]
It remains to prove the position assertion.

\subsection{Deterministic local precision}

For any finite consecutive internal section \(F\), let \(C_F\) denote the physical Gram matrix of \(\{e_i/s_i\}_{i\in F}\) and set \(P_F=C_F^{-1}\). Gaussian Gram minors on ordered complete jets are nonnegative by continuous Cauchy--Binet and the confluent exponential determinant (remove the positive Gaussian factors). Schur elimination of a finite prefix of mass columns then gives checkerboard signs for the position minors: a derivative slot crosses one value slot at each subsequent node. Positive position rescaling does not change these signs. Passing to the increasing mass-space limit preserves total nonnegativity after checkerboard conjugation. Every finite principal position Gram is positive definite by the uniqueness of the source readout in Section~\ref{app:graph}; complementary minors therefore give total nonnegativity of \(P_F\). If strictness is needed for ratios, approximate \(P_F\) by \(E_\delta P_F E_\delta\), where \(E_\delta\) is the exponential of a symmetric tridiagonal matrix with positive off-diagonals, multiplied in the exponent by \(\delta>0\). Its ordered minors are positive because each additive compound is an irreducible Metzler matrix on the ordered subsets. Cauchy--Binet and positivity of the principal minors of \(P_F\) prove strict total positivity of the approximation. Along any adverse sequence of finite sections choose \(\delta\) by finite-dimensional continuity to preserve the Rayleigh estimates and the local normalized-entry and trace errors to arbitrary accuracy.
The derivative cardinals, multiplied by \(s_i\) and projected onto the closed span of the mass-eliminated position columns, furnish full-set biorthogonal vectors \(\psi_i\). Hence
\begin{equation}\label{eq:precisionlimit}
 (P_F)_{ij}=\langle\Pi_F\psi_i,\Pi_F\psi_j\rangle,\qquad
 P^\infty_{ij}=\langle\psi_i,\psi_j\rangle,
\end{equation}
where \(\Pi_F\) is projection onto the finite position span. For \(i\notin F\), \(\Pi_F\psi_i=0\). Along increasing prefixes the zero-padded embeddings thus increase in quadratic-form order and converge entrywise to \(P^\infty\); all its finite principal matrices are positive definite by biorthogonality and totally nonnegative by the minor limits.

We next derive the deterministic local law for \(P^\infty\), since a typical-center law sampled in curvature rather than physical length does not suffice here. At an arbitrary deterministic deep center \(x\), set \(k_x=x^{1/3}\), \(s=(t-x)/k_x\), and
\[
 b_0(t)=\exp\!\left(\frac{2B_*}{3}s-\frac{Ks^2}{2k_x^2}\right),
 \qquad b(t)=b_0(t)\operatorname{sech}(\eta s),
 \qquad E=\int_\R b|f-1|^2\dd t,
\]
with fixed large \(K\) and small \(\eta>0\), and write \(\varsigma_i=(r_i-x)/k_x\) for the mesoscopic node coordinate. The gap probe and sharp wall bounds give \(\log E/k_x^2\to-B_*\), and the localized Gaussian Fourier probability concentrates at \((t/x,\xi^2/k_x^2)=(1,B_*)\) to within arbitrarily small fixed margins once the auxiliary window is chosen sufficiently wide before letting \(x\to\infty\). For every function \(F\) real on the real line and holomorphic on a sufficiently wide fixed complex strip, bounded there by \(C_F\operatorname{sech}(\eta\Re s)\), applying the first-contact equation to \(b_0F\) after smooth relative truncation yields
\begin{equation}\label{eq:complexshift}
 \int_\R \frac{\Im F(s-iQ)}{\operatorname{sech}(\eta s)}
                                      \dd\rho_x(s)\longrightarrow0,
 \qquad
 \rho_x(\dd s)=E^{-1}b(t)|f(t)-1|^2\dd t.
\end{equation}
We first prove this identity and the second-contact pairing.

\subsubsection{Curvature pairing and local precision estimates}

Throughout this local argument \(B=B_*\), \(Q=\sqrt B\), \(k=x^{1/3}\), \(D=k^2\), and all limits are at arbitrary deterministic \(x\to\infty\). Write \(H^{[j]}\) for Gaussian convolution of variance \(j\). All estimates with an exponential margin allow an arbitrarily small fixed loss in the exponent.

First, on the Voronoi cell of \(r_i\),
\begin{equation}\label{eq:cell-relative}
 0\le U(t)\le C_\delta r_i^\delta\kappa_i g_i^2
 \qquad(\delta>0,\ i\ \text{large}),
\end{equation}
where \(g_i=r_{i+1}-r_i\). To see this, factor the real double zeros in \(x+[-Mk,Mk]\), with fixed \(M>4\), from \(U\), and denote the logarithm of the positive remaining quotient by \(J_x\). The finite signed-division argument and the uniform local count in Section~\ref{app:cardinals} give \(J_x''\ge-C_M\) on the middle half of this interval. By \eqref{eq:every-cell} and the upper derivative bound, the logarithm of \(U/\operatorname{dist}(t,\{r_i\})^2\), divided by \(D\), tends uniformly to \(-B\) there, including its removable values at zeros. The logarithmic product of the other factors, after scaling distances by \(k\), divided by \(D\), tends uniformly to \(2c_*\int_{-M}^M\log|s-y|\dd y\), with \(s=(t-x)/k\). Indeed the local gaps are uniformly asymptotic to \(1/(c_* k)\); remove the nearest factor and bound the omitted logarithmic singularity at radius \(h\) by \(O(h|\log h|)+o(1)\), using these two-sided gap bounds. Thus, after an additive constant, \(J_x(x+ks)/D\) converges uniformly to
\(-B-2c_*\int_{-M}^M\log|s-y|\dd y\).
Its semiconvexity gives convergence of the scaled derivative on compact interior intervals: add \(C_Ms^2/2\) and squeeze the derivative of the resulting convex function between its two difference quotients. At \(x=r_i\) this implies \(g_iJ_x'(x)=o(1)\), with variation \(o(1)\) on the microscopic cell. In the coordinate \(z=(t-r_i)/g_i\), write the remaining local factors as
\[
 \prod_{l\ne i}(1-z/\xi_{il})e^{z/\xi_{il}},
 \qquad \xi_{il}=(r_l-r_i)/g_i.
\]
They converge uniformly on compact disks to \(\sin(\pi z)/(\pi z)\): fixed factors converge and the remaining logarithmic series is bounded by \(C\sum_{|l-i|>m}|l-i|^{-2}\). The paired sum of the removed linear terms is \(o(\log x)\), since \(\xi_{i,i+j}/j\to1\) and \(\xi_{i,i-j}/(-j)\to1\) uniformly throughout the fixed mesoscopic window of width \(Mk\), and the two numbers of factors have ratio tending to one. Normalizing at the double zero by \(\kappa_i/2\) proves \eqref{eq:cell-relative}. In particular
\(\int_{\text{cell}} U\le C_\delta x^\delta k^{-2}\tau_i\kappa_i\) at comparable depth, using the sharp mass and gap asymptotics.

Put \(\nu=\tau-\dd t,\ \delta_f=H\nu=f-1,\ N=\Phi(f)-\delta_f\). Inward \(N\) and each fixed derivative have exponent at most \(-B\) by the quadratic vanishing and Lemma~\ref{lem:wallsharp}. The negative observation part is Gaussian-integrable in each heat pairing. Choose \(K\) large in the definition of \(b_0\) above. Its macroscopic exponent is \(-DV(t/x)\), where
\(V(y)=K(y-1)^2/2-(2B/3)(y-1)\).
Then \(V(y)+By^{2/3}\) has its unique minimum \(B\) at \(1\) on \(y\ge0\), and \(V>B\) outside a fixed small relative neighborhood of 1. The upper energy exponent follows by the wall decay estimate. The lower exponent follows by the bandlimited gap probe and weighted Cauchy--Schwarz on a fixed Gaussian window centered at the nearest gap; on that window the reciprocal weight is bounded by a Gaussian times a fixed constant. A strict improvement over \(-B\) would contradict the sharp gap exponent by the same inverse-window inequality as in Section~\ref{app:spectral}. This gives \(E=\exp[-BD+o(D)]\).

We give the relative-energy calculation for the two contact identities. Let \(b_s\) be the convolution of \(b\) with the normalized Gaussian of variance \(V_0^2/2\), with fixed auxiliary width \(V_0>1\). The positive window identity \eqref{eq:positive-symbol}, applied to \(\nu\), represents \(\int b_s\delta_f^2\) as the integral of
\[
 S_0(X,\xi)=\bar b(X)a^{-1/2}e^{-\xi^2/a},
 \qquad a=1-V_0^{-2},\qquad
 \bar b=H^{[1/2]}b,
\]
against the squared Gaussian-window transform of \(\nu\) (with its Plancherel measure). The smoothed weights are \(1+o(1)\) times \(b\) on comparable depths, by the logarithmic derivative bound \(O(k^{-1})\). The Gaussian tails outside the central relative region have a strict exponent margin. The inverse-window formula \eqref{eq:inverse-window}, applied also to \(H^{[2]}\nu\), whose inward exponent is \(-B\) by \(H^{[2]}\nu=U-HN\), gives the same concentration argument as Section~\ref{app:rigidity}: the mass outside any fixed neighborhood of \(X/x=1,\ |\xi|/k=Q\) is \(o(E)\) when \(V_0\) is chosen sufficiently large before \(x\to\infty\). Here the lower energy exponent is essential. Polynomial frequency factors are allowed, since the absolute window bound is polynomial and the Gaussian factor at \(|\xi|>Ck\) beats \(E\) for sufficiently large \(C\). The mesoscopic position marginal agrees, against every bounded Lipschitz function \(\varphi\), with \(\rho_x\): apply the positive identity to \(b(t)\varphi((t-x)/k)\) and use the \(O(k^{-1})\) smoothing error on comparable depths.

For \(g=b_0F(s)\) as above, let \(g_s\) be smoothed in the same way. The signed window symbol for
\(L_j=\int g_s(t)(H^{[2]}\nu)^{(j)}(t)\nu(\dd t)\),
\(j=1,2\), is
\[
 S_j=\Re\int \frac{e^{-i\xi h-ah^2/4}}{\sqrt{4\pi}}\,
             P_j(h)g(X+h/2)\dd h,\qquad
 P_1(h)=-h/2,\quad P_2(h)=h^2/4-1/2.
\]
This follows by multiplying the two input-window factors and Fourier transforming the remaining Gaussian in their difference \(h\); the derivative of the variance-two kernel supplies \(P_j\). For \(|\xi|\le Ck\), shift \(h\) to \(h-2i\xi/a\). On bounded scaled frequency and comparable-depth intervals, the symbol divided by \(k^jS_0\) has leading term
\[
 \Re\left[
 (i\xi/(ak))^j
 e^{-i(2B/3-K(X/x-1))\xi/(ak)}
 \frac{F((X-x)/k-i\xi/(ak))}
      {\operatorname{sech}(\eta(X-x)/k)}
 \right].
\]
The error is \(o(1)\) uniformly there: Taylor-expand the real Gaussian integration variable divided by \(k\), using the bounded strip ratios of \(F\) and its derivatives and the exact quadratic exponent of \(b_0\). On the high-frequency tail stop the shift at \(\pm2iCk/a\), within the fixed analytic strip (choose \(\eta\) sufficiently small); the remaining linear exponential decay beats any fixed polynomial times \(E\) by increasing \(C\). This justifies the use of concentration also for the signed symbols. Since \((2B/3)Q=\pi\), their limits, divided respectively by \(QkE\) and \(Bk^2E\), are
\[
 \int\frac{\Im F(s-iQ)}{\operatorname{sech}(\eta s)}\dd\rho_x(s)+o(1),
 \qquad
 \int\frac{\Re F(s-iQ)}{\operatorname{sech}(\eta s)}\dd\rho_x(s)+o(1),
\]
where the limsup of the error is made arbitrarily small by first taking \(V_0\) large. This order of limits does not require convergence at a predetermined window width.

Use a smooth relative cutoff excluding the wall and equal to one near \(x\). All cutoff errors have strict exponential margins. Replacing \(H^{[2]}\nu\) by \(U\) in these pairings costs \(O(E)\), including for \(j=1,2\): integrate the differentiated Gaussian against the translation-bounded nodal measure and use \(|N|\le C\delta_f^2\) inward, with the local weight ratio bounded by a fixed Gaussian-integrable function. The exterior part is Gaussian-small by separation and the weighted exterior integrability. Set \(F=\operatorname{sech}(\eta s)\) in the second pairing, and write \(S=\sum_i b(r_i)\tau_i\kappa_i\). The Lebesgue contribution, after two integrations by parts, is bounded by \(C x^\delta k^{-4}S+o(E)\), by \eqref{eq:cell-relative} and \(|b_s''|\le Ck^{-2}b\) on the comparable region. Thus \(S=O(k^2E)\), and the same cell estimate gives \(\int bU=O(x^\delta E)\). In the first pairing the Lebesgue contribution is consequently \(O(x^\delta E/k)=o(kE)\) for \(\delta<2/3\). The nodal first derivative vanishes exactly. This proves \eqref{eq:complexshift}. For general \(F\) the second pairing now gives
\[
 \frac{\sum_i b_0(r_i)F(\varsigma_i)\tau_i\kappa_i}{Bk^2E}
   =\int\frac{\Re F(s-iQ)}{\operatorname{sech}(\eta s)}
                               \dd\rho_x(s)+o(1).
\]

Testing \eqref{eq:complexshift} with \(F(s)=\operatorname{sech}(\eta s)\tanh(\delta s)\) yields tightness: the imaginary part of the shifted \(\operatorname{sech}\) ratio carries the sign of \(s\) and stays bounded away from zero on both far tails, while shifting \(\tanh\) alters it by \(O(\delta)\), whence \(\limsup\rho_x(|s|\ge1/\delta)=O(\delta)\). For any weak limit \(\rho\), set \(\sigma=\rho/\operatorname{sech}(\eta s)\). Gaussian tests in \eqref{eq:complexshift} force every Gaussian convolution of \(\sigma\) to be real on both \(\Im z=0\) and \(\Im z=Q\); Schwarz reflection gives period \(2iQ\), and its growth \(Ce^{\eta|\Re z|}\) on a period strip makes both punctures removable under \(e^{\pi z/Q}\) whenever \(\eta Q/\pi<1\). The convolution is therefore constant, whence Gaussian injectivity forces \(\sigma\) to be a constant multiple of Lebesgue measure and
\[
 \rho_x\Rightarrow\frac{\eta}{\pi}\operatorname{sech}(\eta s)\dd s.
\]
The second-contact pairing yields the identical normalized law for the curvature measure
\[
 \sum_i\tau_i\kappa_i b(r_i)\delta_{\varsigma_i}.
\] Deweighting on compact windows and testing a fixed Gaussian envelope \(b^{[W]}=b_0 e^{-s^2/(2W^2)}\) then produces the curvature probability limit \(N(0,W^2)\).

Using the weak limit just established, applying the last identity to \(F=e^{-s^2/(2W^2)}\) and its bounded Fourier modulations gives the claimed curvature probability law; the shifted Gaussian integrals equal the real integrals by contour translation. The derivative-energy version of the positive symbol follows by multiplying the Gaussian kernels differentiated \(j\) times. The top power in the difference variable is \((-1)^jh^{2j}/2^{2j}\), and all other terms contain lower powers or derivatives of the smoothed weight. Shifting the contour as above gives the leading multiplier \((\xi/a)^{2j}\). Thus, writing \(E_j=\int b^{[W]}|\delta_f^{(j)}|^2\), we have
\begin{equation}\label{eq:precision-energies}
 E_j\sim (Qk)^{2j} E_0,\qquad
 \sum_i b^{[W]}(r_i)\tau_i\kappa_i\sim E_1.
\end{equation}
The same computation with fixed polynomial spatial factors gives the corresponding Gaussian spatial moments. Errors are dominated by the strict frequency and relative-depth tails just established.

Now form the normalized square-root packet \(a_i\propto\sqrt{\tau_i\kappa_i b^{[W]}(r_i)}\) with the same fixed relative cutoff, and set \(a_i(\omega)=a_i e^{i\omega\varsigma_i}\). The direct translated packet together with the exact two-potential dual construction yields, on every finite section \(F\) containing the packet,
\[
 \limsup a(\omega)^*C_Fa(\omega)
        \le e^{B_*/(2W^2)}\cosh(2Q\omega),
 \qquad
 \limsup a(\omega)^*P_Fa(\omega)
        \le e^{B_*/(2W^2)}\operatorname{sech}(2Q\omega).
\]
We prove these bounds before using them.

\subsubsection{Direct and inverse Rayleigh bounds}

Write \(A=\sqrt{b^{[W]}}=C_x\exp[-(t-c_x)^2/(2R)]\), so \(R\sim2W^2k^2\), \(C_x=O_W(1)\), and \(c_x=x+O_W(k)\). Let \(J(t)=A(t)e^{i\mu(t-c_x)}\), \(\mu=\omega/k\), and \(p_i=\sqrt{\tau_i\kappa_i}J(r_i)\chi(r_i/x)\) with the fixed relative cutoff above. Then \(\|p\|^2\sim E_1\) by \eqref{eq:precision-energies}. For \(A_*=C_xe^{-(t-c_x)^2/(2R_*)}\), \(R_*=R\) or \(R+2\), exact Gaussian completion gives, with \(r_*=1-1/R_*\),
\[
 H^{[1/r_*]}(A_*\nu^{(j)})(t)
 =C_x\sqrt{r_*}\,e^{-r_*(t-c_x)^2/(2R_*)}
              \delta_f^{(j)}(c_x+r_*(t-c_x)).
\]
By the derivative and spatial moment formulas, its squared norm is asymptotic to \(E_j\); its normalized Fourier energy at scale \(k\) concentrates at \(\pm Q\), with equal masses. Indeed its second and fourth moments follow by differentiating the displayed identity and using \eqref{eq:precision-energies}, and it is real. Changing the variance back to 1 contributes the squared-norm multiplier \(e^{(1/r_*-1)\xi^2}\), with limit \(e^{B/(2W^2)}\). The absolute norm of the corresponding variance-\(1/2\) output is polynomial in \(x\) for fixed \(W,j\), by the translation bound and the Gaussian envelope; hence \(|\xi|>Ck\) has a strict exponent margin, also after the variance change and bounded scaled exponential modulations. These facts justify the Fourier moment limits with such multipliers. The term \(H(A_*'\nu)\) has norm \(o(k\sqrt{E_0})\): the heat identity for multiplication by \(t-c_x\), together with the spatial and derivative moments, bounds its norm by \(O_W(k\sqrt{E_0}/R_*)\). The same estimate holds with the scaled modulation multipliers.

A mass-corrected representative of the position packet is \(-H[(J\chi)\nu']\), since its source has derivative coefficients \(p_i/s_i\) and the product derivative contributes only value slots. Its mass-orthogonal projection has norm no greater than its own. Fourier modulation shifts the frequency by \(\mu\), so its squared norm divided by \(E_1\) tends to \(e^{B/(2W^2)}\cosh(2Q\omega)\). Replacing the cutoff and the weight \(w\) costs \(o(E_1)\) in squared norm, by the strict relative-depth tails and \(w\to1\) inward. This proves the direct Rayleigh inequality.

For the inverse bound construct two dual sources \(q_j^0,\ j=0,1\), whose heat potentials are \(J(H^{[2]}\nu)^{(j)}\). Multiply the variance-two kernel by \(J\) and complete its square; writing \(r=R/(R+2)>1/2\), the resulting variance is \(2r\), the complex center is \(c_x+r(u-c_x)+2ir\mu\), and the scalar is
\[
 C_x\sqrt r\exp[-(u-c_x)^2/(2(R+2))
                           +ir\mu(u-c_x)-r\mu^2].
\]
Reduce that variance by 1 to obtain \(q_j^0\), which is a square-integrable Gaussian integral against \(\nu^{(j)}\). Let \(V_j\) be the centered Fourier transform of \(A_*\nu^{(j)}\) with \(R_*=R+2\). Fourier transformation of the reduced-variance kernel and the substitution \(\zeta=r(\xi-\mu)\) give, for any real \(h\),
\[
 \|q_1^0+ihQkq_0^0\|_2^2
 =e^{\mu^2}\int |V_1(\zeta)+ihQkV_0(\zeta)|^2
 e^{-(2r-1)\zeta^2/r^2+2\mu\zeta/r}\frac{\dd\zeta}{2\pi}.
\]
Since \(V_1=i\zeta V_0-\widehat{A_*'\nu}\) and
\((2r-1)/r^2=1-4/R^2\), the preceding Fourier limits yield, after division by \(E_1\),
\[
 e^{B/(2W^2)}
 \bigl((1+h)^2e^{2Q\omega}+(1-h)^2e^{-2Q\omega}\bigr)/2.
\]
The minimum is \(e^{B/(2W^2)}\operatorname{sech}(2Q\omega)\).

We next replace these two linear heat potentials by \(J U^{(j)}\) at the complete nodal jets. This step must be relative to \(\sqrt{E_1}\), not merely an absolute small-error estimate. Cut \(N\) smoothly to a fixed small relative neighborhood of \(x\), obtaining \(N_c\). Complete the square for \(J(HN_c)^{(j)}\) as above, now with \(r=R/(R+1)\) and variance \(r\). Its centered Fourier transform is \(e^{-r\xi^2/2+r\mu\xi}\widehat M_j(\xi)\), where \(M_j\) is the compactly supported affine image of \(N_c^{(j)}\) multiplied by the Gaussian envelope and phase. The bounded height of the envelope, the inward exponent of \(N\), and its small relative support give
\(\|M_j\|_1+\|M_j\|_2\le e^{-(B/2+\delta)D}\)
for some fixed \(\delta>0\). Set \(a=k^{-2}\) and \(m=\lceil C D\rceil\). For sufficiently large fixed \(W\), \(a>1-r\). The correction with Fourier multiplier
\[
 e^{(1-r)\xi^2/2+r\mu\xi}
       [1-(1-e^{-a\xi^2/2})^m]
\]
acting on \(M_j\) has norm bounded by \(m\exp[r^2\mu^2/(2(a-1+r))]\|M_j\|_2\), hence a polynomial times this exponentially small norm. Its heat potential leaves residual multiplier \(e^{-r\xi^2/2+r\mu\xi}(1-e^{-a\xi^2/2})^m\). Split at \(|\xi|=C_1k\); first increase \(C_1\), then \(C\). This makes each fixed derivative of the residual \(O(e^{-HD})\) for any prescribed \(H\). The finite binomial expansion is a signed sum of Gaussian kernels of bounded variance, with coefficient sum at most \(2^m\), so outside a slightly larger relative neighborhood the residual has Gaussian spatial tails with prefactor \(e^{O(D)}\).

Use the full-set cardinals of Lemma~\ref{lem:wallsharp} to remove the residual nodal values and derivatives exactly. Their norms are at most \(C_\eta e^{(B/2+\eta)v(r_i)}\), where the number of nodes in comparable-depth windows grows only polynomially. Taking \(H\) sufficiently large on the relative neighborhood and using the Gaussian tails elsewhere makes the repair \(o(\sqrt{E_0})\) in dual norm. The uncut nonlinear source differs from \(N_c\) by a Gaussian-small heat potential in a smaller relative neighborhood; away from it the factor \(J\) has superexponential decay on the \(D\)-scale. The negative-axis part of \(q_j^0\) is likewise superexponentially small, by its explicit Gaussian completion, including the negative Lebesgue background of \(\nu\). For the nonlinear correction one may first restrict the small unweighted source to the positive axis: the resulting heat error at inward nodes is bounded by its small norm times \(e^{-c r_i^2}\), and is repaired by the same cardinals. Thus all duals can be made legitimate in \(L^2(1/w)\), including the exterior where \(1/w\) may grow. Finally remove the wall value \(J(0)U'(0)\) from the \(j=1\) potential and replace its derivative data by the cutoff data; these changes are supported away from the central relative region and incur the same negligible cost. We obtain exact value data zero for both duals, interior derivative data zero for \(q_0\) and \(J(r_i)\chi(r_i/x)\kappa_i\) for \(q_1\). Their weighted norms obey the same limiting formula as the two linear sources, since \(w\to1\) in the central region and all repairs are \(o(\sqrt{E_0})\). Consequently \((q_1+ihQkq_0)/w\) pairs with the mass-eliminated position columns as \(p_i\), exactly. The minimum-norm solution of these finite prescribed pairings has squared norm \(p^*P_Fp\). Taking the minimizing \(h\) proves the inverse Rayleigh inequality uniformly over all finite sections containing the packet.

\subsubsection{From packet bounds to the local precision law}

Sending \(W\to\infty\) along a sufficiently slow diagonal gives \(W\sum_{\varsigma_i\in J}a_i^2\to|J|/\sqrt{2\pi}\) on bounded \(s\)-intervals. Writing \(P=P_F\) and \(d_\omega=\operatorname{sech}(2Q\omega)\), spectral Cauchy--Schwarz and the two Rayleigh bounds imply
\[
 \|(P^{1/2}-P^{-1/2})a\|=O(W^{-1}),
 \qquad
 \|(P^{1/2}-\sqrt{d_\omega})a(\omega)\|=O_H(W^{-1})
 \quad (|\omega|\le H).
\]
To strengthen this into a local residual bound, set \(\mu_i=a_i^2\), \(a_S=\ind_S a\), and \(X_S=\sum_{i\in S}a_i(Pa)_i\). Entrywise positivity gives \(\|P^{1/2}a_S\|^2\le X_S\), and the first residual implies \(X_S\le\mu(S)+O(W^{-1})\sqrt{X_S}\). Testing against all vectors dominated entrywise by \(a_S\) yields
\[
 \sum_{i\in S}\mu_i
 \left|\sum_j P_{ij}\frac{a_j}{a_i}e^{i\omega(\varsigma_j-\varsigma_i)}-d_\omega\right|
 \le C_H W^{-1}\bigl(\sqrt{\mu(S)}+W^{-1}\bigr),
\]
summed over positive-amplitude nodes. On any fixed central interval we have \(\mu(S)=O(W^{-1})\), so the right-hand side is \(o(W^{-1})\) rather than merely \(O(W^{-1})\).

Normalizing the rows yields the reversible transition kernel \(P_{ij}a_j/(Pa)_i\) with stationary measure proportional to \(a_i(Pa)_i\). Conditional row Fourier convergence on fixed windows follows from the localized bound above, identifying the limiting jump density \((4Q)^{-1}\operatorname{sech}(\pi s/(4Q))\). Stationarity selects a central good row placing vanishing mass on local bad rows. By total positivity, the likelihood ratio of any two rows is monotone in the column and can be bracketed by interval mass ratios on either side; since good rows form a fine net under the positive limiting jump density, nonnegative log rectangular cross-ratios bracket arbitrary rows by good ones, proving uniform convergence of the normalized correlations to the \(\operatorname{sech}\) kernel on all fixed local product windows. To rule out hidden trace on low-amplitude bad nodes, set \(c_i=a_i/\sqrt{P_{ii}}\). Good-row ratios give \(c_i/c_{i_*}\to1\) with positive finite good trace, and because the good probability of a fixed central interval is \(\Theta(W^{-1})\), one has \(c_{i_*}\ge c/\sqrt W\). Positivity of the correlation kernel and the good trace bound then give \((Pa)_j/\sqrt{P_{jj}}\ge c_H c_{i_*}\) at every local node; since the normalized pointwise residual is at most \(C/W\), it follows that \(c_j\ge c'_H c_{i_*}\), whence the central row's negligible bad probability forces negligible bad trace .

Passing these uniform finite-section limits to \(P^\infty\) via \eqref{eq:precisionlimit}, set \(v_i=v(r_i)\), \(b_i=P^\infty_{ii}\), \(R_{ij}=P^\infty_{ij}/\sqrt{b_i b_j}\), \(c=4Q/3\), \(\gamma=\pi/(2c)=B_*/4\), and \(p_0=1/(2c)\), noting the Jacobian factor \(2/3\) in the coordinate change. At every deterministic center \(y\to\infty\), on fixed windows,
\begin{equation}\label{eq:locprecision}
 R_{ij}-\operatorname{sech}\bigl(\gamma(v_i-v_j)\bigr)\to0
 \text{ uniformly},\qquad
 \sum_j b_j\delta_{v_j-y}\ \Rightarrow\ p_0\dd v
 \text{ locally}.
\end{equation}
The limiting kernel density \(p(v)=p_0\operatorname{sech}(\gamma v)\) has Fourier multiplier \(\operatorname{sech}(c\omega)\) and exponential moment \(\sec(ca)\) for \(|a|<\gamma\).

\subsection{Ordinary precision intervals and positive renewal}

The \(\mathrm{TP}_2\) inequality \(R_{il}\le R_{ij}R_{jl}\) for \(i<j<l\) remains valid even when some entries vanish. Chaining sufficiently large fixed \(v\)-steps via \eqref{eq:locprecision} and the vanishing deep gaps yields, for every \(\delta>0\),
\[
 0\le R_{ij}\le C_\delta e^{-(\gamma-\delta)|v_i-v_j|}.
\]
Because unit-bin diagonal masses are uniformly bounded by \eqref{eq:locprecision}, we obtain
\[
 \sum_j b_j R_{ij}e^{a(v_j-v_i)}\longrightarrow\sec(ca)
 \qquad (i\to\infty,\ |a|<\gamma),
\]
with a uniform finite bound across all \(i\). Applying the weighted Schur test with weights \(\sqrt{b_i}\) shows that \(P^\infty\) is a bounded positive operator on \(\ell^2\).

Consider a principal interval \([i,j]\) of \(P^\infty\) with interior matrix \(D\) and stretched length \(\Delta=v_j-v_i\). Whenever \(F\) is continuous on the bounded spectral interval and \(F(s)/s\) extends continuously to \(s=0\), the local law \eqref{eq:locprecision} and the global correlation tail imply the uniform trace limit
\begin{equation}\label{eq:trace}
 \frac{\operatorname{tr}F(D)}{\Delta}\longrightarrow
 \frac{1}{2\pi}\int_\R F\bigl(\operatorname{sech}(c\omega)\bigr)\dd\omega
 \qquad (\Delta\to\infty).
\end{equation}
Indeed, for monomials a cyclic trace integrates products of normalized correlations against diagonal trace measures: fixed local windows converge by \eqref{eq:locprecision}, their complement has arbitrarily small uniform row-sum tail, and fixed shallow or endpoint strips carry bounded trace and do not affect the length rate; polynomial approximation to \(F(s)/s\) then establishes \eqref{eq:trace}.

Write \(h=P^\infty_{ij}\), \(l=P^\infty_{I,i}\), and \(r=P^\infty_{I,j}\), where \(I=(i,j)\) denotes the interior index set. For fixed \(0<z<z_0<\min(1,\|P^\infty\|^{-1})\), define the positive normalized bridge
\[
 G_z(i,j)=\frac{h+z\,l^t(I-zD)^{-1}r}{\sqrt{b_i b_j}},
\]
which expands as a nonnegative sum over paths from \(i\) to \(j\) with intermediate vertices in \(I\). The weight of an \(m\)-step path is
\[
 z^{m-1}\prod_{\nu=1}^m R_{k_{\nu-1},k_\nu}
             \prod_{\nu=1}^{m-1}b_{k_\nu}.
\] On every interval containing no vanishing adjacent correlation,
\begin{equation}\label{eq:bridge}
 \Delta^{-1}\log G_z(i,j)\longrightarrow -c^{-1}\arccos z.
\end{equation}
For the upper bound, choose \(0<a'<a(z):=c^{-1}\arccos z\), so that \(\sec(ca')<1/z\); the tilted deep row sum eventually falls strictly below \(1/z\), allowing us to bound the final normalized edge and sum the resulting geometric series, while any fixed shallow head contributes at most a constant factor via the block resolvent and summable correlation tail.

For the lower bound, observe that the continuum tilted step density \(q_z(v)=ze^{a(z)v}p(v)\) has unit mass, strictly positive mean, finite variance, and exponential tails. Across a segment of large fixed length \(W_1\), put \(d_1=W_1^{2/3}\) and let \(m_z>0\) be the mean of \(q_z\). Take an entrance jump in \([d_1,d_1+1]\), then \(\lfloor(W_1-2d_1)/m_z\rfloor\) independent increments with density \(q_z\). Kolmogorov's maximal inequality bounds the probability that any centered partial sum exceeds \(d_1/2\) in absolute value by \(O(W_1/d_1^2)=o(1)\). On its complement the central path stays inside the segment, and its final point is at distance \(O(d_1)\) from the right endpoint. An exit jump reaches that endpoint (or a fixed-width junction band there). The explicit tilted hyperbolic-secant density gives lower bounds \(\exp[-O(d_1)]\) for the entrance probability and the exit density; undoing the tilt bounds this path-length contribution below by \(\exp[-a(z)W_1-O(W_1^{2/3})]\). At fixed \(W_1\), the discrete path integral converges uniformly by \eqref{eq:locprecision}. Concatenating segments of length in \([W_1,W_1+1]\) and summing over junction bands of positive trace mass (rather than individual prescribed nodes) incurs a fixed positive factor per segment and a per-unit-length loss of \(O(W_1^{-1/3})\). Choosing \(W_1\) first, then the deep cutoff, and finally sending \(\Delta\to\infty\)---joining any finite shallow prefix along an adjacent positive path at bounded cost---proves \eqref{eq:bridge}.

\subsection{Centered cross pressure and the global inverse}

Write \(\Delta=v_j-v_i\). For a strictly totally positive principal interval, put \(A=rl^t/h-D\), where \(D,h,l,r\) are as above. The bordered determinant identity (cf.\ \cite{fallatjohnson}) gives positivity of all minors of \(A\), so its eigenvalues are positive. The determinant lemma gives
\[
 h\det(I+zA)=\sqrt{b_i b_j}\,G_z(i,j)\det(I-zD).
\]
Let \(\langle F\rangle=(2\pi)^{-1}\int_\R F(\operatorname{sech}(c\omega))\dd\omega\).
Taking differences of logarithms at two positive fugacities in the interval of \eqref{eq:bridge}, we obtain from \eqref{eq:trace}--\eqref{eq:bridge}
\[
 \Delta^{-1}\log\frac{\det(I+zA)}{\det(I+z'A)}
 \longrightarrow
 \left\langle\log\frac{1+z\lambda}{1+z'\lambda}\right\rangle .
\]
Here we used \(a(z)=c^{-1}\arccos z\) and
\[
 \left\langle\log\frac{1+z\lambda}{1-z\lambda}\right\rangle
       =c^{-1}\arcsin z .
\]
The last identity follows by differentiation and the substitution \(u=\sinh(c\omega)\), followed by integration from zero.

For clarity, the centered convergence determines the cross spectrum even if some eigenvalues diverge. Convexity in \(\log z\) and secant bounds give convergence of the derivatives, i.e., of
\(\Delta^{-1}\sum_{\lambda\in\operatorname{spec} A} z\lambda/(1+z\lambda)\), to \(\langle z\lambda/(1+z\lambda)\rangle\).
The compact measures
\[
 \Delta^{-1}\sum_{\lambda\in\operatorname{spec} A}
       \frac{\lambda}{1+\lambda}\,\delta_{\lambda/(1+\lambda)}
\]
have bounded total mass by the derivative at any one fixed positive fugacity. Every weak limit has the prescribed integrals against \(z/[1+(z-1)s]\) for \(z\) in an open interval. Analytic uniqueness on \(z>0\) and Taylor expansion at \(z=1\) determine every polynomial moment, hence the limit is exactly the corresponding compactification of the local spectrum.

We now estimate the endpoint inverse directly, without a separate unsigned cofactor estimate. Fix \(z_0\) in the positive fugacity interval. The endpoint cofactor of \(I+P^\infty_{[i,j]}\) has absolute value \(h|\det(I-A)|\). Since \(P^\infty_{[i,j]}\) is positive semidefinite, its endpoint Schur complement after adding the interior identity is positive semidefinite; consequently
\(\det(I+P^\infty_{[i,j]})\ge\det(I+D)\).
The determinant lemma at \(z_0\) therefore gives
\begin{equation}\label{eq:cofactor-fugacity}
 \left|\bigl((I+P^\infty)_{[i,j]}^{-1}\bigr)_{ij}\right|
 \le \sqrt{b_i b_j}\,G_{z_0}(i,j)
 \frac{\det(I-z_0 D)}{\det(I+D)}
 \prod_{\lambda\in\operatorname{spec} A}
                    \frac{|1-\lambda|}{1+z_0\lambda}.
\end{equation}
The logarithm of the last factor, divided by \(\lambda/(1+\lambda)\), is continuous in the compactified coordinate at zero and infinity, with a negative logarithmic singularity at \(\lambda=1\). Truncating the logarithm below at \(-M\), applying the compact measure convergence and then letting \(M\to\infty\) gives the corresponding upper limit of the log product per unit length. The diagonal factors \(b_i,b_j\) are uniformly bounded. Thus \eqref{eq:trace}, \eqref{eq:bridge} and \eqref{eq:cofactor-fugacity} imply the upper decay exponent
\[
 \begin{split}
 -a(z_0)
 +\left\langle\log\frac{1-z_0\lambda}{1+\lambda}\right\rangle
 +\left\langle\log\frac{|1-\lambda|}{1+z_0\lambda}\right\rangle
 &= -a(z_0)-c^{-1}\arcsin z_0-\gamma\\
 &= -2\gamma=-B_*/2,
 \end{split}
\]
where
\(\langle\log((1-\lambda)/(1+\lambda))\rangle
=(2\pi)^{-1}\int_\R 2\log|\tanh(c\omega/2)|\dd\omega=-\gamma\)
by the odd-power logarithmic series. In particular this estimate does not require the unknown direct pivot \(h\) to have its own limiting decay rate.

For a merely totally nonnegative interval, a vanishing adjacent correlation splits it into blocks by \(\mathrm{TP}_2\), so the endpoint inverse is zero. Otherwise the positive bridge is strictly positive. Along any sequence of such intervals with \(\Delta\to\infty\), use the strictly totally positive approximation \(E_\delta P^\infty_{[i,j]}E_\delta\) described above. Choose \(\delta\) by finite-dimensional continuity so that the positive log bridges and the trace log determinants on exhausting compact positive fugacity intervals change by at most \(1\), the diagonal bounds persist, and the inverse endpoint entry changes by at most \(e^{-2\gamma\Delta}/n\) on the \(n\)-th interval. Centering eliminates the approximating pivot before passage to the limit. Hence the same exponent holds and, for every \(0<d_1<B_*/2\),
\begin{equation}\label{eq:endpointinverse}
 \left|\bigl((I+P^\infty)_{[i,j]}^{-1}\bigr)_{ij}\right|
 \le C_{d_1}e^{-d_1(v_j-v_i)} .
\end{equation}
For bounded lengths the uniform inverse norm suffices.

To pass to the full inverse use \(M=I+P^\infty\), \(K_0=1+\|P^\infty\|\), and the elementary inverse deletion identity
\[
 (M_J^{-1})_{ij}=(M_{J\setminus\{k\}}^{-1})_{ij}
       +\frac{(M_J^{-1})_{ik}(M_J^{-1})_{kj}}{(M_J^{-1})_{kk}},
 \qquad i,j\ne k .
\]
Every principal inverse has norm at most one and diagonal at least \(1/K_0\). Starting from \([i,j]\), add left endpoints \(k=i-1,\ldots,1\); \eqref{eq:endpointinverse} bounds the \(kj\) factor in each increment. Thus the prefix inverse entry with right endpoint \(j\) is bounded by \(C(1+v_i)^p e^{-d_1(v_j-v_i)}\) using the polynomial cumulative node count. Now add right endpoints \(k=j+1,\ldots,N\); use this prefix bound for the \(ik\) factor, and sum the exponential tail against the polynomial count. This proves uniformly in \(N\)
\[
 |(M_{[1,N]}^{-1})_{ij}|\le C(1+\max(v_i,v_j))^{3p}
                               e^{-d_1|v_i-v_j|}.
\]
Prefix inverses converge strongly by the positive Galerkin limit. For \(d<d_1<B_*/2\) and \(d<e<B_*/2\), conjugation by \(e^{dv_i-ev_j}\) gives a Hilbert--Schmidt kernel by the two strict margins and polynomial count. Hence \(M^{-1}X_c\subset X_c\).

Finally, note that \(P_F\) in \eqref{eq:precisionlimit} is the inverse of the finite primal Gram rather than a compression of \(P^\infty\). Its zero-padded embeddings form an increasing family of positive quadratic forms bounded above by the bounded operator \(P^\infty\), and therefore converge strongly. By the graph-core Galerkin limit and the resolvent identity,
\[
 \mathscr R=(I+T^*T)^{-1}
      =P^\infty(I+P^\infty)^{-1}=I-(I+P^\infty)^{-1}.
\]
Hence \(\mathscr R X_c\subset X_c\), and the graph equivalence establishes Theorem~\ref{thm:CP}.

\section{All-order capacity expansion}\label{sec:allorder}

Return to the physical normalization \(k=k_\alpha\) and the inward wall coordinates of Section~\ref{sec:wall-pressure}. Set \(\epsilon=L^{-1}\).

\subsection{Formal bulk symbol}

The exact Mittag--Leffler output of Section~\ref{sec:ML} yields the entire balanced bulk symbol directly from Stirling's expansion:
\[
 \mathcal B_\alpha(q)=
 \exp\left[-\sum_{n\ge1}
 \frac{4^{2n-1}B_{2n}}{2n(2n-1)}
 \left(\sum_{j=0}^{2n-1}\alpha^{-j}\right)q^{2n-1}\right],
 \qquad b_m^{\rm out}=[q^m]\mathcal B_\alpha(q),
\]
where \(B_{2n}\) denotes the \(2n\)-th Bernoulli number. In absolute observation coordinates \(t_0=2\sqrt y\) with \(j(t_0)=2/t_0\), the formal root density is \(k\,\mathcal B_\alpha(t_0^{-2})\) (at \(\alpha=1\), the inner geometric sum simplifies to \(2n\)). Up to its constant term, the integrated bulk mass takes the form
\[
 k\left[\epsilon^{-1}
       -\sum_{m\ge1}\frac{b_m^{\rm out}}{2m-1}\epsilon^{2m-1}\right],
\]
which represents a smooth reference primitive rather than a sharp discrete count cutoff.

\subsection{All-order smooth reference and exact wall separation}\label{app:balanced}

For use in the moving-wall analysis we require a smooth
positive reference input, not just an output moment
sequence. On the central window \(|h|=|t-u|\le\delta t\),
expand the exact Poisson logarithmic rate and the
Stirling prefactor through any fixed order \(J-1\).
The coefficient at inverse order \(j\) is a polynomial
in \(h\) of parity \(j\), times \(K(h)=\phi(h)^\alpha\).
Taylor's remainder is bounded by \(C_Jt^{-J}\) times
a fixed polynomial times a reduced Gaussian in \(h\):
choose \(\delta>0\) small and use the exponential
remainder bound after expanding the logarithm.
Outside the central window the global rate inequality
gives the same estimate with a reduced Gaussian exponent.
This is uniform after integration against any common
unit-interval mass bound.

For a smooth density with even inverse-power symbol,
expand its factors at \(t-h\) on this window and
integrate the Gaussian-polynomial coefficients.
Parity removes the odd orders. The reference root
symbol therefore starts at \(k\) and contains only
even inverse powers. The row expansion is obtained
by multiplying by the reference root symbol to power
\(1-\alpha\), expanding \(t=u+h\), and summing.
With a smooth fractional central cutoff, Euler summation
at fixed high order \(m\) costs \(O(u^{-m})\):
each derivative in the real-count variable supplies
\(2/t=O(u^{-1})\) times a derivative in \(h\), and
the latter has uniformly bounded Gaussian-polynomial
integral. The remote errors are Gaussian-small.
At Shannon apply this to the powered kernel times
the logarithm, controlled on the remote region by
the exact rate and Stirling prefactor. This proves
the even row expansion to any fixed order.

If the first different input coefficient is \(kb u^{-2n}\),
then the powered reference ratio differs by
\(b t^{-2n}+O(t^{-2n-2})\), and its root ratio by
\((b/\alpha)t^{-2n}+O(t^{-2n-2})\).
The row defect difference is
\[
 -\frac b\alpha u^{-2n}+O(u^{-2n-2})
\]
because the normalized leading Gaussian row integral
is one. The logarithmic Shannon limit gives the same
formula. Hence the coefficients of the positive smooth
input reference can be chosen successively to cancel
all even row coefficients. To realize the resulting
formal series choose a fixed smooth cutoff \(\chi\)
equal to zero on \([0,1]\), one on \([2,\infty)\),
with values in \([0,1]\), and set
\[
 \rho(u)=k\left(1+\sum_{n\ge1}
           b_n^{\rm in}u^{-2n}\chi(u/R_n)\right).
\]
Choose \(R_n\uparrow\infty\) sufficiently large that
the term has sup norm at most \(2^{-n-2}\) and
\[
 \sup_{u>0}u^{2m+j}
   |\partial_u^j(b_n^{\rm in}u^{-2n}\chi(u/R_n))|
                    \le2^{-n}
 \quad(0\le m<n,\ 0\le j\le n).
\]
This is possible by scaling, since \(2m-2n<0\).
The series is locally finite and bounded above
and below by positive constants. At each fixed
truncation and derivative order, all sufficiently
late terms have summable seminorms at the next
symbol order, so the claimed differentiated
asymptotic expansion holds. Its row defect is
\(O_N(u^{-N})\) for every \(N\).

The explicit ML reference and the smooth reference have
identical output symbols: a first differing relative root
coefficient \(b t^{-2n}\) would give a row defect
difference \(-b u^{-2n}\), contradicting their flat rows.
Both output symbols have even powers by Stirling or the
preceding construction. Thus, writing \(v_y^\rho\) for the
smooth reference root, \(v_y^\rho/r_{\alpha,y}-1\)
is \(O_N(t_y^{-N})\) at every fixed order.
Stirling's formula in \eqref{eq:ML} gives its entire
formal symbol \(\mathcal B_\alpha\) of
the preceding formal bulk calculation. No smoothness of the ML
realizing measure is needed.

By square comparability and the critical ML tail,
the actual optimizing families have \(O_N(R^{-N})\)
interior entropy relative to \(v^\rho\).
The compact recovery result of
Section~\ref{sec:localization} applies to the new
baseline \(\rho\dd u\) as follows. Use its difference
from the actual input in the signed transform, with
the ML normalization in the analytic moment estimate.
The signed-output norm on the core is superalgebraically
small, since the smooth and ML root symbols agree to
every algebraic order, and the removed exterior input
has Gaussian-small output. The two normalizations are
boundedly comparable; the weighted signed Taylor terms
in the commutator estimate therefore have arbitrarily
high algebraic decay. The absolute remainder and
off-core estimates are unchanged. On the core the
entropy itself has arbitrary algebraic decay, so the
absolute entropy difference of the replacement is
superalgebraically small. The changed source, now
\(O_N(u^{-N})\), has superalgebraically small integral
away from the walls, with the usual exponential small
factor near the walls. For the fixed left wall these
estimates apply to the same optimizing measure because
\[
 E_P^\rho(\xi)=E_P^r(\xi)+\sum_y(r_{\alpha,y}-v_y^\rho).
\]
The additive identity follows from the algebraic
reference change as above. Hence the compact trimming
of the sigmoid proves, for any fixed \(N\), an
\(O_N(R^{-N})\) energy cost when replacing the input
beyond depth \(2R\) by \(\rho\dd u\).

Now fix \(0<\theta<1\), set \(R=L^\theta\), and let
\(\mathcal A_L\) consist of the positive measures
\(\omega\) on \([0,L]\) equal to \(\rho\dd u\) below
\(L-2R\), with a fixed sufficiently large uniform
unit-interval mass bound. The bound is chosen larger
than that of the optimizers and the baseline combined.
Put \(V_y^\rho=v_y^\rho e^{-c(t_y-L)_+^2}\),
\(Z_L^\rho=\sum_yV_y^\rho\), and
\[
 \mathcal R_L^\rho(\omega)=
 \sum_y\left[\frac{\alpha(p_y^\omega)^{1/\alpha}
                    -(v_y^\rho)^{1-\alpha}p_y^\omega}
                   {\alpha-1}-V_y^\rho\right],
 \quad p_y^\omega=T_\alpha\omega(y).
\]
The Shannon summand is \(p_y^\omega(1-\log(p_y^\omega/
v_y^\rho))-V_y^\rho\). The expression is exactly the
upper taper source minus the entropy, by the same
linear cancellation as for \eqref{eq:energy}.
Its supremum \(H_L\) on \(\mathcal A_L\) is finite
by the source and local mass bounds.

Cut the exact finite optimum into \(\rho\) beyond
depth \(2R\) of each wall, with disjoint retained
supports, at superalgebraically small energy cost.
Let \(\xi_L\) be its left part extended by the
full right baseline to the infinite half-line;
let \(\omega_L\) be its right part extended by
the baseline on \([0,L-2R)\). The first measure
is zero below the physical lower endpoint;
the auxiliary second measure includes the reference
there. The powered output of the cut finite input is
exactly
\[
 p_y^{\rm cut}=T_\alpha\xi_L(y)+T_\alpha\omega_L(y)
                                      -(v_y^\rho)^\alpha .
\]
The left perturbation relative to the full reference
is supported below \(2R+2\sqrt a\), including the
removed fixed lower interval; the right perturbation
is supported above \(L-2R\), including the removed
exterior reference. On each half of the observation
domain the other perturbation has Gaussian-small
powered output, with an additional outward Gaussian
factor on the exterior. The entropy H\"older estimate
and the observation mass bounds therefore separate
the entropies with \(O(e^{-c'L^2})\) error.
The right taper source changes by the same order,
and the left source changes by \(O_N(L^{-N})\)
because its difference occurs only in the
superalgebraically balanced deep region.
Hence
\[
 J_\alpha(\mu_L)=Z_L^\rho+E_P^\rho(\xi_L)
                    +\mathcal R_L^\rho(\omega_L)+O_N(L^{-N}).
\]
This proves the upper bound with \(S_P^\rho,H_L\)
in place of the two energies.
Conversely cut a fixed maximizing left wall into
the reference, then glue it to any \(\omega\in\mathcal A_L\).
The same estimates hold uniformly over the fixed local
mass bound of this class. The input is positive and
physically admissible, and its left energy differs
from \(S_P^\rho\) by \(O_N(L^{-N})\).
Taking the supremum proves
\begin{equation}\label{eq:wall-separation}
 e^{C_\alpha}=Z_L^\rho+S_P^\rho+H_L+O_N(L^{-N})
                       \qquad\text{for every fixed }N .
\end{equation}
This identity reduces the actual problem to a single
moving wall before any assertion about its stationary
response. The only term depending on the fixed dark
current is \(S_P^\rho\).

For the coefficient readout, sum the root reference
with a smooth taper at \(L\), rather than a sharp
integer count cutoff. On the deep region the full
symbol can be integrated termwise at every prescribed
finite order. The cell quadrature error is
superalgebraically small: choose a smooth partition
separating the fixed left reference constant, and
apply the real-count Euler bound to the varying tail;
derivatives on the moving wall each cost \(O(L^{-1})\)
and the integrated Gaussian-polynomial derivatives
are bounded by at most a polynomial in \(L\).
Equivalently differentiate the smooth-taper sum in
\(L\), apply Euler summation in its moving Gaussian
window, and integrate the resulting expansion in \(L\).
The integration constant is fixed by the leading
two-wall limit; the smooth-taper terms cancel those
of the right functional. In particular the primitive
of the untapered root symbol contributes
\[
 k\left[L-\sum_{m\ge1}
       \frac{[q^m]\mathcal B_\alpha(q)}{2m-1}L^{1-2m}\right]
\]
up to an \(L\)-independent constant, coefficientwise.
This completes the reference and separation steps.

\subsection{Fixed wall operators}

Using the smooth reference \(\rho(u)\) just constructed, we now define the normalized wall operators.

The kernel expansion is explicit: with \(h=t_0-u\), the logarithm of the normalized powered kernel relative to \(\phi(h)^\alpha\) admits the formal series
\[
 -\alpha\sum_{n\ge3}\frac{h^n}{2n}t_0^{2-n}
 -\alpha\sum_{n\ge1}\frac{B_{2n}}{2n(2n-1)}
                      \left(\frac{4}{t_0^2}\right)^{2n-1},
\]
comprising the exact Taylor expansion of the Poisson rate together with the Stirling correction. Multiplying its exponential by \(\rho(u)/k\), dividing by \(\mathcal B_\alpha(t_0^{-2})^\alpha\), substituting \(t_0=\epsilon^{-1}-t/\sqrt\alpha\), \(u=\epsilon^{-1}-r/\sqrt\alpha\), and \(h=(r-t)/\sqrt\alpha\), expanding in \(\epsilon\), and applying Gaussian Hermite identities defines a single formal output operator and prefactor
\[
 \mathcal D_\epsilon=I+\sum_{j\ge1}\epsilon^j D_j,
 \qquad
 \mathcal A_\epsilon(t)=
 \mathcal B_\alpha\bigl((\epsilon^{-1}-t/\sqrt\alpha)^{-2}\bigr),
\]
where each \(D_j\) is a finite differential polynomial with polynomial coefficients satisfying \(D_j1=0\) by exact full-reference normalization, and \(\mathcal A_\epsilon\) is the root reference ratio.

\subsection{Critical chart and rooted trees}

Write \(\mathcal X=\mathcal S\cap\mathcal H_c\). Every tangent vector \(Y=(Z,p)\in\mathcal X\) has unique source coordinates \(a_i(Y),b_i(Y)\) with \(b_0=0\) and \(p_i=s_i b_i\), which by Lemma~\ref{lem:wallsharp} are tame: for every \(\eta>0\), their magnitudes are bounded by \(C_\eta e^{\eta r_i^{2/3}}\), a property preserved under fixed products and polynomial mass/gap denominators.

Fixing once and for all the local higher-slot reconstructions of Lemma~\ref{lem:wallsharp}, we build a formal chart tangent to the identity:
\[
 \tau(Y)=\sum_{i\ge0} m_i(Y)\delta_{r_i(Y)},
 \qquad
 f(Y)=H\tau(Y)=f+Z+\sum_{j\ge2}G_j(Y),
\]
whose degree-one mass and displacement coefficients are \(a_i(Y)\) and \(b_i(Y)/\tau_i\). At each homogeneous degree \(j\ge2\), the lower-degree atom expansion generates a finite-order nodal distribution \(N_j\); choosing its free double-jet part to be the negative local reconstruction of \(N_j\) expresses the degree-\(j\) output \(G_j\) as a sum of reconstruction residuals. By tameness and the weighted residual bounds, each \(G_j\) belongs to \(Y_c\), with fixed inward derivatives of log-upper exponent \(-B_*/2\) (up to arbitrary strict margins) and polynomial relative exterior bounds.

Define the formal response reward
\begin{equation}\label{eq:action}
 \mathcal F(\epsilon,Y)=
 -\int_\R \mathcal A_\epsilon(t)
 \bigl[\mathcal E(\mathcal D_\epsilon f(Y)(t))-
  \mathcal E(\mathcal D_\epsilon f(t))\bigr]\dd t.
\end{equation}
Every coefficient integral converges, as the inward integrands carry decaying chart variations while the exterior Gaussian anchor bounds their ratios to \(f\) polynomially.

We verify critical representability of the differentiated action, also for arbitrary polarized critical arguments. At fixed degree every coefficient \(q\) of
\[
 -\mathcal D_\epsilon^*
 [\mathcal A_\epsilon\Phi(\mathcal D_\epsilon f(Y))]
\]
is a finite differential polynomial. Inward, each term contains a decaying base or chart defect, since \(D_j1=0\) and \(\Phi(1)=0\); its exponent is therefore at most \(-B_*/2\), including fixed derivatives. On the exterior the polynomial relative bounds on the chart outputs give an envelope equal to a polynomial times \(1+|\log f|+f^{\beta-1}\). In particular, when \(\beta\ge2\), the constant contribution need not be in \(L^2(1/w)\). Its removal without compensation would change the equations (the formal adjoint on the constant output has the smooth input-reference multiplier, not generally 1).

The derivative of \eqref{eq:action} is a finite sum of pairings with \(Z_V\) and \(DG_j(Y)[V]\), \(j\ge2\). For the first, restrict \(q\) to the inward half-line, where it belongs to every strict critical dual space. On the exterior, the Gaussian value and derivative pairings at \(r_i\) are \(O(e^{-c r_i^2})\): use \((t-r_i)^2\ge t^2+r_i^2\) for \(t<0\) and the positive Gaussian integrability margin \(\beta>0\). Interpolate all these data (wall value only at zero) by the fixed full-set cardinal sources of Lemma~\ref{lem:wallsharp}. This gives an exact critical representative for the pairing, not a replacement of the actual potential. Both sums are absolutely convergent by tameness and the critical dual decay.

For the higher terms, write \(R_{ij}\) for the reconstructed Gaussian residual of the source slot \(\delta_{r_i}^{(j)}\), \(j\ge2\). Its weighted output norm has exponent at most \(-B_*/2\); outside every fixed relative neighborhood of \(r_i\) it is Gaussian-small by its local stencil and the tame coefficient sum. Thus
\[
 \limsup_{i\to\infty}r_i^{-2/3}
                  \log\left|\int qR_{ij}\right|\le-B_*.
\]
Indeed on \(|t-r_i|\le \rho r_i\) use Cauchy--Schwarz with the critical dual norm, at cost at most \(-(B_*/2-\eta)(1-\rho)^{2/3}r_i^{2/3}\) in addition to the residual exponent, and outside use Gaussian separation, with the same exterior integrability argument. Let \(\rho,\eta\downarrow0\). The differentiated chart coefficient is a linear combination of \(R_{ij}\) with coefficients linear in the input coordinates of \(V\). The coefficient matrices have tame absolute row and column sums, and connect deep nodes only at relative distance \(o(1)\): this holds at degree one, and persists under products, inverse mass factors and a fixed finite number of reconstruction stencils. Polynomial node counts absorb the finite sums into an arbitrary exponent margin; the same path argument with reversed endpoints proves the column bound, with only finitely many paths incident on any fixed shallow index. Collecting the preceding pairings therefore gives data \(A_i,D_i\) of exponent at most \(-B_*\) multiplying \(a_i(V),b_i(V)\). Interpolate them by the same cardinals, whose cost has exponent \(B_*/2\). Absolute convergence proves that the pairing equals \(\langle X,V\rangle_{\mathcal H}\) with \(X\in\mathcal H_c\). This applies coefficientwise after polarization; the projected representative is unique by density of the finite columns in \(\mathcal S\).

Expanding \(\mathcal F=\sum_{p\ge0,\,k\ge1}\epsilon^p\mathcal F_{p,k}(Y)\) in homogeneous degree \(k\), we have \(\mathcal F_{0,1}=0\) and \(\mathcal F_{0,2}(Y)=-\|Y\|_{\mathcal H}^2/2\), since the output Hessian is \(-w\), the quadratic source displacement pairs with \(U''(r_i)\) to yield the position penalty \(-\sum_i\kappa_i b_i^2/(2\tau_i)\), and the double-jet chart correction has vanishing contact pairing. For each index pair \((p,k)\) in
\[
 \mathcal I=\{(p,0):p\ge1\}\cup\{(p,1):p\ge1\}
                    \cup\{(p,k):p\ge0,\ k\ge2\},
\]
define \(T_{p,k}\) by projecting the polarized gradient of \(\mathcal F_{p,k+1}\) onto \(\mathcal S\). By Theorem~\ref{thm:CP}, every \(T_{p,k}\) maps critical arguments into \(\mathcal X\). The formal stationary series is then given explicitly by a sum over finite plane rooted trees:
\begin{equation}\label{eq:trees}
 Y(\epsilon)=\sum_{\mathfrak t}
                 \epsilon^{\sum_{v\in\mathfrak t}p_v}
                    T(\mathfrak t),
\end{equation}
where each vertex \(v\) carries a label \((p_v,k_v)\in\mathcal I\) with \(k_v\) ordered children, and \(T(\mathfrak t)\) is evaluated bottom-up from the leaves by applying \(T_{p_v,k_v}\) to its child values. For any fixed positive total label \(n\), every contributing tree has at most \(2n-1\) vertices (leaves and unary vertices carry positive labels, while branching vertices number at most leaves minus one), so each coefficient of \(Y(\epsilon)\) is a finite sum. Grouping trees by their root labels confirms \(Y=\sum_{(p,k)\in\mathcal I}\epsilon^p T_{p,k}(Y,\ldots,Y)\), which is the unique formal stationarity equation under the separated identity Hessian. Testing the chart derivative against elementary mass and location columns recovers the physical contact equations coefficientwise, as higher chart derivatives multiply lower-order contact residuals that already vanish.

Moreover, the actual potential coefficients of the formal stationary chart obey upper exponent \(-B_*+\eta\) for every \(\eta>0\) in the sense of Lemma~\ref{lem:wallsharp}. Indeed, the normal potential consists of a critical dual source plus an explicit exterior part with Gaussian-small inward convolution, giving upper exponent \(B_*/2-d\) on the complex strip of height \(Qr^{1/3}\) for every \(d<B_*/2\). By the formal contact equations, earlier potential derivatives, and tame displacements, the old-node value and derivative data have exponent \(-B_*\) up to arbitrary strict margins. Dividing by the local squared Blaschke product and subtracting its simple and double Laurent principal parts---for which the inverse nodal-product derivative costs at most \(e^{(B_*+\eta)r^{2/3}}\) while its square gains \(e^{-(B_*-\eta)r^{2/3}}\) on the target disk---leaves an analytic part of exponent \(-B_*/2-d\) and residue terms of exponent \(-B_*\) up to strict margins. Applying Cauchy's estimates on a fixed physical disk and letting \(d\uparrow B_*/2\) closes the induction at every fixed degree, using the original contact row rather than its interpolating replacement by the same strip estimate used in Section~\ref{app:graph}.

\subsection{Positive realization and concave upper comparison}

To pass from formal stationarity to the true optimized capacity value at any prescribed order \(N\), retain the formal stationary masses and positions through degree \(M\ge N+3\) and set \(R=(K\log(1/\epsilon))^{3/2}\) for a large fixed constant \(K\). Because the coefficient sequences are tame, the relative mass and gap-normalized displacement coefficients through \(2R+1\) are \(O(\epsilon^{-\delta})\) for every sufficiently small fixed \(\delta>0\) after adjusting the exponent margin. Since the perturbations start at degree one, the actual changes are \(O(\epsilon^{1-\delta})=o(1)\). Hence the finite polynomial atom path remains positive and strictly ordered with the boundary node fixed.

Let \(\chi_R\) be a Gevrey-\(3/2\) cutoff equal to \(1\) on \([0,R]\) and \(0\) beyond \(2R\), with \(0\le\chi_R\le1\) and \(\|\chi_R^{(j)}\|_\infty\le C^{j+1}R^{-j}(j!)^{3/2}\). Such a cutoff is obtained by normalizing the integral of the bump \(\exp[-1/(s(1-s))^2]\) on \((0,1)\); Cauchy estimates on disks of radius a small fixed multiple of the distance to the endpoints give the stated derivative bound after maximizing the exponential. Apply the cutoff to the entire measure difference between the finite atom path and the base wall. The resulting convex replacement is positive, and its Taylor coefficients are exactly \(\chi_R\mu_j\) for the full degree-\(j\) source distributions \(\mu_j\), including their differentiated slots.

We now derive the cutoff estimate for an arbitrary fixed-order tame nodal source \(\mu\) with critical output \(Z=H\mu\). On comparable-depth observation windows take \(T=R^{1/3}\), \(m=\lceil D_0R^{2/3}\rceil\). The signed Gaussian moments satisfy \eqref{eq:graph-moments}, with an arbitrary fixed exponential remainder margin: the same proof applies to higher slots, since differentiation in the source variable to a fixed order costs only polynomial factors in the Gaussian bound on the complex disk. Taylor-expand the cutoff through degree \(m-1\). By the moment estimate the \(j\)-th term costs at most \((Cm/(TR))^j\sqrt{j!}\) times the local output norm and its exponentially small remainder. Consecutive factors have ratio \(O(R^{-1/3})\) for \(j\le m\); the output norm is stretched-exponentially small by criticality. In the absolute Taylor remainder the Gaussian moments of order \(m\) cost \(C^m\sqrt{m!}\), times \(e^{CR^{2/3}}\) from the tame coefficients and polynomial counting. The cutoff contributes another \(\sqrt{m!}(C/R)^m\). Differentiation of the Taylor test by the fixed source order changes only polynomial factors and finitely shifts the remainder degree. Hence the error is bounded by
\[
 \operatorname{poly}(R)e^{CR^{2/3}}(C/R)^m m!
      =\exp[-cR^{2/3}\log R+O(R^{2/3})].
\]
Summing overlapping windows proves the energy bound for the cutoff tail. Away from comparable depths, either the unchanged output tail or Gaussian separation applies. Local analytic interpolation as in Section~\ref{app:graph} gives the same stretched-exponential estimate in each fixed derivative norm (one may decrease its exponent); on \(t<0\), extracting the exterior base Gaussian gives \(O(e^{-cR^2})\) times a fixed polynomial because the tail source is supported beyond \(R\). Thus the output of \((1-\chi_R)\mu\) is \(O(e^{-cR^{2/3}})\) in all the finitely many norms needed here. The argument applies also to the base deviation, including its Lebesgue part by the unit-interval bound.

Choose \(K\) large enough to make all these tail errors \(O(\epsilon^{M+2})\) simultaneously. Taylor's formula at the finitely many changed atoms, through depth \(2R+1\), now gives
\[
 H\lambda_\epsilon=f+\sum_{n=1}^M\epsilon^nG_n
                                +O(\epsilon^{M+1-\delta})
\]
in inward uniform and energy norms, including the required fixed derivatives. Every remainder is a fixed finite product of tame coefficients, inverse masses and fixed derivatives of the Gaussian and cutoff, times at least \(\epsilon^{M+1}\); the polynomial number of changed nodes is absorbed in the arbitrarily small loss \(\delta\), chosen after \(K\). Exterior bounds hold relative to a polynomial times \(f\): the wall is fixed with uniformly positive mass, and all moved interior nodes remain at positive distance from it. The Gaussian identity after factoring out the wall Gaussian bounds their relative derivatives polynomially. The trial has a uniform unit-interval mass bound by the small relative changes in masses and gaps and the convex replacement.

Cut the unchanged base deviation to the reference at depth \(R_L=L^\theta\), well beyond \(2R\), using Section~\ref{app:balanced}, and multiply by \(\rho/k\) to obtain the positive physical trial. We justify the uniform row approximation on source depths up to \(4R_L\). On the observation strip of width \(5R_L\) expand the normalized kernel, reference and adjoint through order \(M\). Each remainder is bounded by \(\epsilon^{M+1}\) times a fixed polynomial in observation coordinate and separation, with the Gaussian envelope. This follows from the exact rate expansion above and Taylor's theorem: on the outward observation half-line the higher rate excess is nonnegative, so the remainder for its exponential is bounded by the corresponding power of the excess, with the leading Gaussian retained. Large separations are Gaussian-small; on the power strip the remaining polynomial losses are \(O(L^{C_M\theta})\). Inserting the realized output and its fixed derivatives justifies the finite differential operators. Inward the scalar Taylor expansion is uniform by the positive lower bound on \(f\). Outward, the output is comparable to its base Gaussian, since all fixed relative perturbation bounds are polynomial and \(\theta\) is chosen sufficiently small. The scalar Taylor remainder for the derivative of the reward has the same relative error times a polynomial times \(f^{\beta-1}+1+|\log f|\). This is integrable against the adjoint Gaussian uniformly in the inward source, even if the raw gradient is not in the inverse Hessian norm: \(\beta>0\) leaves a strictly positive Gaussian exponent. Real-count derivatives on this strip cost \(O(\epsilon)\) per derivative, by \(t_0=2\sqrt y\); high fixed-order Euler summation, with the just-established derivative and tail estimates, gives an error smaller than the desired order. Integration by parts yields the formal differential adjoint, with no boundary terms by Gaussian domination.

Outside the inward observation strip the normalized trial output equals the reference ratio \(1\) up to superalgebraic error, by separation from the deviation strip through \(2R_L\); the balanced reference row treats the small counts as in Section~\ref{app:balanced}. For the far outward count tail use the uniformly positive wall atom: \(p_y\ge cW_y(b)^\alpha\). For \(y\ge b\), the ratio \(W_y(s)/W_y(b)\) is nonincreasing in \(y\) when \(s\le b\), and at \(y=\lceil b\rceil\) is at most \(C\exp[-c(L-u)^2]\), \(u=2\sqrt s\), by the exact Poisson rate inequality. If \(\beta<1\), multiplication by \(W_y(s)^\alpha\) bounds the possibly negative power \(p_y^{\beta-1}\) by \(C W_y(b)\exp[-c\alpha(L-u)^2]\); if \(\beta\ge1\), use the upper kernel envelope and the wall lower anchor (for the Shannon logarithm the additional factor is polynomial-logarithmic in the count). The reference term obeys the same Gaussian or Poisson Chernoff tail bounds. Hence the sums beyond the outward strip are superalgebraic, uniformly in the source. For sources deeper than \(4R_L\), split the observation at \(3R_L\): either the normalized ratio differs superalgebraically little from 1 or the kernel has a Gaussian separation from the source, with the preceding outward-tail estimate. The entire row there is superalgebraically small.

Combining these estimates proves that on the power strip the exact normalized cost row differs from \(U+\sum_{n=1}^M\epsilon^nU_n\) by \(O(\epsilon^{M+1-\delta-C_M\theta})\). The same Taylor estimates for the trial objective itself (including the observation Jacobian) hold after increasing the finite constant \(C_M\) to account for the strip length. Choose \(\theta,\delta\) sufficiently small to obtain \(O(\epsilon^{M+1-1/2})\). These are finite-order estimates at the constructed trial, not a uniform Taylor expansion at arbitrary optimizers.

It remains to establish the concave upper certificate. Beyond the logarithmic cutoff, all formal row coefficients are negligible at the target order. Inside any retained cell, the every-cell lower bound ensures that the ratio of each fixed potential derivative bound to the base curvature \(\kappa_i\) is tame, so any negative point of the formal cost must lie within \(O(\epsilon^{1/2-\delta})\) of an old contact, where the perturbed curvature remains at least \(\kappa_i/2\). By the formal contact equations, the moved contact has value and derivative residual \(O(\epsilon^{M+1-\delta}e^{-(B_*-\eta)r_i^{2/3}})\); completing the square bounds the magnitude of a negative minimum by the absolute value residual plus the squared derivative residual divided by \(\kappa_i\). The latter term is \(O(\epsilon^{2M+2-3\delta})\) by tameness. Because the boundary node has strictly positive one-sided slope and zero displacement, compact off-contact regions have strictly positive base cost, the same residual bound holds at trial atoms, and the potential is negligible across the transition, choosing \(\theta\) and \(\delta\) sufficiently small gives for the exact physical cost row \(U_\epsilon^{\rm true}\)
\[
 \sup\bigl[-U_\epsilon^{\rm true}\bigr]_+
       =O(\epsilon^{M+1-1/2}),\qquad
 \int |U_\epsilon^{\rm true}|\dd\lambda_\epsilon
       =O(L\epsilon^{M+1-1/2}).
\]
By concavity, any competing right-wall measure achieves objective at most the trial value minus the pairing of \(U_\epsilon^{\rm true}\) with competitor minus trial. Since every admissible competitor in the wall reduction has total physical mass \(O(L)\), the optimality gap is bounded by \(O(L\epsilon^{M+1-1/2})=o(\epsilon^N)\), without assuming differentiability of the true optimizing atom law in \(\epsilon\).

\subsection{Coefficient readout}

Combining the frozen wall reward with the rooted-tree response correction now determines every capacity coefficient directly from the fixed equilibrium. With \(k=k_\alpha\) and \(B=B_\alpha(a)\) from Lemma~\ref{lem:walls}, define the formal frozen free mass
\[
 \begin{split}
 \mathscr M_{\rm fr}(\epsilon;a)
 ={}&k(\epsilon^{-1}+B)
    -k\sum_{m\ge1}\frac{b_m^{\rm out}}{2m-1}\epsilon^{2m-1}\\
 &+\frac{k}{\sqrt\alpha}\int_\R
 \bigl\{\mathcal A_\epsilon(t)
 [1-\beta\mathcal E(\mathcal D_\epsilon f(t))
                          -\ind_{\{t\ge0\}}]\\
 &\hspace{35mm}-[1-\beta\mathcal E(f(t))
                          -\ind_{\{t\ge0\}}]\bigr\}\dd t,
 \end{split}
\]
evaluated coefficientwise; the step subtraction is legitimate once the smooth reference taper cancels between the frozen wall reward and the bulk primitive, every fixed coefficient is absolutely integrable, and the constant term uses the physical two-wall excess \(B_\alpha(a)\).

By formal stationarity, the envelope identity yields the response value
\[
 \mathcal V(\epsilon)=
 \sum_{n\ge1}\frac{\epsilon^n}{n}
   [\epsilon^{n-1}]\partial_\epsilon
                         \mathcal F\bigl(\epsilon,Y(\epsilon)\bigr),
\]
where \(\partial_\epsilon\) holds the second argument fixed prior to substitution---equivalently, attaching a scalar root \(\mathcal F_{p,k}\) with weight \(p/n\) to ordered response trees of total label \(n-p\), with no extra factorials. Converting from normalized loss to physical free mass multiplies by \(k\beta/\sqrt\alpha\) (since \(\qf(k^\alpha s)=k[1-\beta\mathcal E(s)]\) and the observation Jacobian is \(1/\sqrt\alpha\)), whence
\begin{equation}\label{eq:allmass}
 \boxed{\mathscr M_\alpha(\epsilon;a)
   =\mathscr M_{\rm fr}(\epsilon;a)
                   +\frac{k_\alpha\beta}{\sqrt\alpha}\mathcal V(\epsilon).}
\end{equation}
The arbitrary-order positive realization and concave upper comparison prove that \eqref{eq:allmass} is the true asymptotic expansion of \(e^{C_\alpha(A,a)}\); multiplying by \(\epsilon/k_\alpha\) and taking the formal logarithm establishes \eqref{eq:maincap}. In particular, every positive-power free-mass coefficient depends solely on the fixed right-wall equilibrium and \(\alpha\), and is independent of the dark current \(a\).

Variational cancellation further implies that truncating \(Y(\epsilon)\) at degree \(m\) alters the formal wall value only at degree \(2m+2\) or higher; consequently, computing the capacity coefficient of \(L^{-N}\) requires only response trees of order at most \(\lfloor(N-1)/2\rfloor\) (even though the positive-realization proof may retain higher-degree terms).

The quadratic response coefficient is
\[
 [\epsilon^2]\mathcal V(\epsilon)=\tfrac12\|T_{1,0}\|_{\mathcal H}^2.
\]
Indeed \(Y(\epsilon)=\epsilon T_{1,0}+O(\epsilon^2)\) formally, and the degree-two value is the linear forcing pairing minus half the squared norm. In physical free mass this coefficient is multiplied by \(k_\alpha\beta/\sqrt\alpha\).

\subsection{First algebraic correction}

In this subsection return to the outward observation coordinate \(z\) and write \(Q(z)=P(z)^\beta\) as in Section~\ref{sec:wallmass}. To read off the \(O(L^{-1})\) free-mass correction, set \(A_1=(\partial_z^3+3\alpha\partial_z)/(6\alpha^2)\). The first variation of the moving right-wall energy is
\[
 {\cal J}_1(P)=\int_\R \qf'(P)A_1P\dd z
       =-\frac{k}{2\alpha}+
          \frac{2\alpha-1}{12\alpha}\int_\R \frac{(Q')^3}{Q^2}\dd z,
\]
which follows from \(\int_\R \qf'(P)P'\dd z=-k\) and two integrations by parts giving \(\int_\R \qf'(P)P'''\dd z=\tfrac12\int_\R \qf'''(P)(P')^3\dd z\); inward decay and the positive outward Gaussian anchor justify both integrations for every fixed \(\alpha>0\). The optimized expansion's linear term in \(L^{-1}\) is the frozen first variation because the response value starts at quadratic order. The coefficient \([q]\mathcal B_\alpha(q)=c_0-D_\alpha=-(\alpha+1)/(3\alpha)\) of the balanced root reference contributes \(-k(c_0-D_\alpha)/L\) through its bulk primitive. Together with \({\cal J}_1(P)/L\), this gives \(\gamma_\alpha=(2\alpha-1)/(6\alpha)\bigl[1+(2k)^{-1}\int (Q')^3/Q^2\bigr]\).

\subsection{Capacity derivatives without differentiating the optimizing support}

\begin{proof}[Proof of Theorem~\ref{thm:capderivative}]
Fix \(\alpha,a\), and parametrize the admissible input by \(z\in[0,1]\), \(s=a+Az\). For a fixed law \(P\) of \(z\) put \(w_y=W_y(s)\), \(m_y=\int w_y^\alpha\dd P\), \(q_y=m_y^{1/\alpha}\), and \(F=\sum_yq_y\). Except at the constant zero-intensity law (whose information is identically zero), \(q_y>0\) for every \(y\). On the positive stratum let \(d_y=\partial_A\log w_y=z(y/s-1)\) and \(e_y=\partial_A^2\log w_y=-yz^2/s^2\). Then
\[
 |d_y|\le(y+b)/A,\qquad |e_y|\le y/A^2 .
\]
At a zero intensity with \(y=0\) the derivatives are zero; its vanishing terms at positive counts are constant. With \(\langle\cdot\rangle_y\) denoting the probability average under \(w_y^\alpha\dd P/m_y\), differentiation gives
\[
 (\log q_y)'=\langle d_y\rangle_y,\qquad
 (\log q_y)''=\langle e_y\rangle_y+\alpha\operatorname{Var}_y(d_y).
\]
The corresponding identity for \(\log F\) adds the variance of \((\log q_y)'\) under \(q_y/F\) to the average of \((\log q_y)''\). The normalized \(q_y/F\) is stochastically dominated by \(\operatorname{Pois}(b)\): indeed \(q_{y+1}\le bq_y/(y+1)\), so its likelihood ratio to \(W_y(b)\) decreases in \(y\), and covariance with any increasing function is nonpositive. Consequently for \(\alpha\ne1\),
\[
 \left|\partial_A^2 I_\alpha(P)\right|
 \le C_\alpha (1+b)^2/A^2,
\]
uniformly in \(P\). All differentiations follow from the displayed bounds and \(q_y\le b^y/y!\) on compact \(A\)-intervals.

At Shannon, write \(q_y=\int w_y\dd P\). Differentiation of the entropy difference gives
\[
 I_1''=\sum_y\left(\int w_y''\log w_y\dd P-q_y''\log q_y\right)
 +\sum_y\left(\int(w_y')^2/w_y\dd P-(q_y')^2/q_y\right).
\]
The second sum is nonnegative by Cauchy--Schwarz. By \(|w_y''|\le A^{-2}[(y+b)^2+y]w_y\), the same bound for \(q_y''\), and \(-t\log t\le C\sqrt t\) on \([0,1]\), the first sum is bounded below by \(-C(1+b)^3/A^2\). Indeed, for any conditional law or its mixture \(p_y\), Cauchy--Schwarz bounds \(\sum_y(1+y+b)^2\sqrt{p_y}\) by
\[
 \left(\sum_y(1+y)^{-2}\right)^{1/2}
 \left(\sum_y(1+y)^2(1+y+b)^4p_y\right)^{1/2}
 \le C(1+b)^3.
\]
The factorial bounds justify differentiation, with zero terms interpreted by continuity.

On a compact positive \(A\)-interval the first derivatives of the objectives are continuous jointly in \(A,P\) near any nondegenerate optimizing law. This follows by the same factorial bounds, moment continuity at each count and, for Shannon, the bound on \(-t\log t\); a positive-intensity mass anchor bounds the finitely many denominators locally away from zero. Weak compactness and uniqueness imply weak continuity of the optimizers in the fixed coordinate \(z\). Comparing the objectives of the optimizers at \(A\) and \(A+h\) in both directions therefore proves continuous envelope differentiability, without differentiating the law.

On the unit neighborhood of a sufficiently large \(A\), the uniform lower curvature bounds above give \(I_\alpha(P)''\ge-K\) for every law, with \(K=O_{\alpha,a}(1+A)\). The supremum of \(I_\alpha(P)+Kt^2/2\) over the fixed probability space is convex in \(t\). Its secant inequalities give
\[
 \frac{C(A)-C(A-h)}h-\frac{Kh}{2}
 \le C'(A)\le
 \frac{C(A+h)-C(A)}h+\frac{Kh}{2},\qquad 0<h<1.
\]
Take \(h=L^{-N-5}\) and use \eqref{eq:maincap} through degree \(2N+7\). Dividing the three value remainders by \(h\) costs \(o(L^{-N-2})\); the explicit finite comparison function has second derivative \(O(L^{-4})\) and \(Kh=O(L^{-N-3})\). Thus both secants give its derivative with error \(o(L^{-N-2})\). Since \(L'=2/L\), keeping degrees through \(N\) yields the claimed expansion.
\end{proof}

\section{Discussion}

Full fixed-current peak monotonicity at \(\alpha=1\), beyond the binary phase, remains open; any sequence of reversals with \(a\to\infty\) must start at \(A/\sqrt a\to\infty\) by Theorem~\ref{thm:largecurrent}; the high-order reverse transitions show that its extension to all finite orders is false. The remaining asymptotic counting questions are the left-half density for \(2<\alpha<3\), the full density for \(1/3<\alpha<1/2\) and at \(\alpha=3\), and matching upper bounds outside \((1/3,3]\).

\section*{Acknowledgments}

AI assistance (GPT-6.2 Thinking) was used in the mathematical development and preparation of this manuscript.


\begin{thebibliography}{99}
\raggedright
\bibitem{aboufaycal} I. C. Abou-Faycal, M. D. Trott, and S. Shamai (Shitz), \emph{The capacity of discrete-time memoryless Rayleigh-fading channels}, IEEE Trans. Inf. Theory \textbf{47}(4) (2001), 1290--1301.
\bibitem{arimoto} S. Arimoto, \emph{Information measures and capacity of order \(\alpha\) for discrete memoryless channels}, in Topics in Information Theory, Colloq. Math. Soc. J\'anos Bolyai \textbf{16} (1977), 41--52.
\bibitem{atarweissman} R. Atar and T. Weissman, \emph{Mutual information, relative entropy, and estimation in the Poisson channel}, IEEE Trans. Inf. Theory \textbf{58}(3) (2012), 1302--1318.
\bibitem{barletta} L. Barletta, A. Dytso, and S. Shamai (Shitz), \emph{Improved bounds on the number of support points of the capacity-achieving input for amplitude constrained Poisson channels}, Proc. IEEE Int. Symp. Inf. Theory (ISIT), 2024, 3630--3635; \href{https://arxiv.org/abs/2401.05045}{arXiv:2401.05045}.
\bibitem{bradyverdu} D. Brady and S. Verd\'u, \emph{The asymptotic capacity of the direct detection photon channel with a bandwidth constraint}, Proc. 28th Allerton Conf. Commun., Control Comput. (1990), 691--700.
\bibitem{BL} H. J. Brascamp and E. H. Lieb, \emph{On extensions of the Brunn--Minkowski and Pr\'ekopa--Leindler theorems, including inequalities for log concave functions, and with an application to the diffusion equation}, J. Funct. Anal. \textbf{22} (1976), 366--389.
\bibitem{cao0} J. Cao, S. Hranilovic, and J. Chen, \emph{Capacity and nonuniform signaling for discrete-time Poisson channels}, J. Opt. Commun. Netw. \textbf{5}(4) (2013), 329--337.
\bibitem{cao1} J. Cao, S. Hranilovic, and J. Chen, \emph{Capacity-achieving distributions for the discrete-time Poisson channel---Part I: General properties and numerical techniques}, IEEE Trans. Commun. \textbf{62}(1) (2014), 194--202, \href{https://doi.org/10.1109/TCOMM.2013.112513.130142}{doi:10.1109/TCOMM.2013.112513.130142}.
\bibitem{cao2} J. Cao, S. Hranilovic, and J. Chen, \emph{Capacity-achieving distributions for the discrete-time Poisson channel---Part II: Binary inputs}, IEEE Trans. Commun. \textbf{62}(1) (2014), 203--213, \href{https://doi.org/10.1109/TCOMM.2013.112513.130143}{doi:10.1109/TCOMM.2013.112513.130143}.
\bibitem{chanhk} T. H. Chan, S. Hranilovic, and F. R. Kschischang, \emph{Capacity-achieving probability measure for conditionally Gaussian channels with bounded inputs}, IEEE Trans. Inf. Theory \textbf{51}(6) (2005), 2073--2088.
\bibitem{cheraghchi} M. Cheraghchi and J. Ribeiro, \emph{Improved upper bounds and structural results on the capacity of the discrete-time Poisson channel}, IEEE Trans. Inf. Theory \textbf{65}(7) (2019), 4052--4068.
\bibitem{cheraghchipositive} M. Cheraghchi and J. Ribeiro, \emph{Non-asymptotic capacity upper bounds for the discrete-time Poisson channel with positive dark current}, IEEE Commun. Lett. \textbf{25}(12) (2021), 3829--3832, \href{https://doi.org/10.1109/LCOMM.2021.3120706}{doi:10.1109/LCOMM.2021.3120706}.
\bibitem{csiszar} I. Csisz\'ar, \emph{Generalized cutoff rates and R\'enyi's information measures}, IEEE Trans. Inf. Theory \textbf{41}(1) (1995), 26--34.
\bibitem{davis} M. H. A. Davis, \emph{Capacity and cut-off rate for Poisson-type channels}, IEEE Trans. Inf. Theory \textbf{26}(6) (1980), 710--715.
\bibitem{dytsobarletta} A. Dytso, L. Barletta, and S. Shamai (Shitz), \emph{Properties of the support of the capacity-achieving distribution of the amplitude-constrained Poisson noise channel}, IEEE Trans. Inf. Theory \textbf{67}(11) (2021), 7050--7066.
\bibitem{dytsopoor} A. Dytso and H. V. Poor, \emph{Estimation in Poisson noise: Properties of the conditional mean estimator}, IEEE Trans. Inf. Theory \textbf{66}(7) (2020), 4304--4323.
\bibitem{dytsoyagli} A. Dytso, S. Yagli, H. V. Poor, and S. Shamai (Shitz), \emph{The capacity achieving distribution for the amplitude constrained additive Gaussian channel: An upper bound on the number of mass points}, IEEE Trans. Inf. Theory \textbf{66}(4) (2020), 2006--2022.
\bibitem{fahs} J. Fahs and I. Abou-Faycal, \emph{On properties of the support of capacity-achieving distributions for additive noise channel models with input cost constraints}, IEEE Trans. Inf. Theory \textbf{64}(2) (2018), 1178--1198.
\bibitem{fallatjohnson} S. M. Fallat and C. R. Johnson, \emph{Totally Nonnegative Matrices}, Princeton University Press, Princeton, NJ, 2011.
\bibitem{gaussianshannon} L. Fan, J. Zou, J. Gao, and J. Wang, \emph{Support transitions and the high-amplitude counting law for the peak-constrained scalar Gaussian channel}, \href{https://arxiv.org/abs/2612.08808}{arXiv:2612.08808}, 2026.
\bibitem{gaussian} L. Fan, J. Zou, J. Gao, and J. Wang, \emph{Universality of support transitions and counting laws for Sibson mutual information over the peak-constrained scalar Gaussian channel}, \href{https://arxiv.org/abs/2612.13487}{arXiv:2612.13487}, 2026.
\bibitem{firdaus} I. M. T. H. Firdaus, L. Barletta, and A. Dytso, \emph{An \(A^{4/3}\) lower bound on the support cardinality of the amplitude-constrained AWGN channel}, \href{https://arxiv.org/abs/2612.01667}{arXiv:2612.01667}, 2026.
\bibitem{gorenflo} R. Gorenflo, A. A. Kilbas, F. Mainardi, and S. V. Rogosin, \emph{Mittag-Leffler Functions, Related Topics and Applications}, 2nd ed., Springer, Berlin, 2020.
\bibitem{hoverdu} S.-W. Ho and S. Verd\'u, \emph{Convexity/concavity of R\'enyi entropy and \(\alpha\)-mutual information}, Proc. IEEE Int. Symp. Inf. Theory (ISIT), 2015, 745--749.
\bibitem{huangmeyn} J. Huang and S. P. Meyn, \emph{Characterization and computation of optimal distributions for channel coding}, IEEE Trans. Inf. Theory \textbf{51}(7) (2005), 2336--2351.
\bibitem{kabanov} Y. M. Kabanov, \emph{The capacity of a channel of the Poisson type}, Theory Probab. Appl. \textbf{23}(1) (1978), 143--147.
\bibitem{karlin} S. Karlin, \emph{Total Positivity, Vol.~I}, Stanford University Press, Stanford, CA, 1968.
\bibitem{karlinmcgregor} S. Karlin and J. McGregor, \emph{Coincidence probabilities}, Pacific J. Math. \textbf{9}(4) (1959), 1141--1164.
\bibitem{lapidothmoser03} A. Lapidoth and S. M. Moser, \emph{Capacity bounds via duality with applications to multiple-antenna systems on flat-fading channels}, IEEE Trans. Inf. Theory \textbf{49}(10) (2003), 2426--2467.
\bibitem{lapidothmoser} A. Lapidoth and S. M. Moser, \emph{On the capacity of the discrete-time Poisson channel}, IEEE Trans. Inf. Theory \textbf{55}(1) (2009), 303--322, \href{https://doi.org/10.1109/TIT.2008.2008121}{doi:10.1109/TIT.2008.2008121}.
\bibitem{lapidothlow} A. Lapidoth, J. H. Shapiro, V. Venkatesan, and L. Wang, \emph{The discrete-time Poisson channel at low input powers}, IEEE Trans. Inf. Theory \textbf{57}(6) (2011), 3260--3272.
\bibitem{levin} B. Ya. Levin, \emph{Lectures on Entire Functions}, Transl. Math. Monogr. \textbf{150}, American Mathematical Society, Providence, RI, 1996.
\bibitem{martinez} A. Martinez, \emph{Spectral efficiency of optical direct detection}, J. Opt. Soc. Amer. B \textbf{24}(4) (2007), 739--749.
\bibitem{mceliece} R. J. McEliece, E. R. Rodemich, and A. L. Rubin, \emph{The practical limits of photon communication}, Jet Propulsion Laboratory, Deep Space Network Progress Report 42-55 (November--December 1979), 63--67, published February 15, 1980.
\bibitem{pollard} H. Pollard, \emph{The completely monotonic character of the Mittag-Leffler function \(E_a(-x)\)}, Bull. Amer. Math. Soc. \textbf{54}(12) (1948), 1115--1116.
\bibitem{schoenberg} I. J. Schoenberg, \emph{On P\'olya frequency functions. I. The totally positive functions and their Laplace transforms}, J. Analyse Math. \textbf{1}(1) (1951), 331--374.
\bibitem{shamai} S. Shamai (Shitz), \emph{Capacity of a pulse amplitude modulated direct detection photon channel}, IEE Proc. I (Commun., Speech Vision) \textbf{137}(6) (1990), 424--430.
\bibitem{shamaibardavid} S. Shamai (Shitz) and I. Bar-David, \emph{The capacity of average and peak-power-limited quadrature Gaussian channels}, IEEE Trans. Inf. Theory \textbf{41}(4) (1995), 1060--1071.
\bibitem{shamailapidoth} S. Shamai (Shitz) and A. Lapidoth, \emph{Bounds on the capacity of a spectrally constrained Poisson channel}, IEEE Trans. Inf. Theory \textbf{39}(1) (1993), 19--29.
\bibitem{sibson} R. Sibson, \emph{Information radius}, Z. Wahrscheinlichkeitstheorie verw. Gebiete \textbf{14} (1969), 149--160.
\bibitem{simonml} T. Simon, \emph{Mittag-Leffler functions and complete monotonicity}, Integral Transforms Spec. Funct. \textbf{26}(1) (2015), 36--50, \href{https://doi.org/10.1080/10652469.2014.965704}{doi:10.1080/10652469.2014.965704}.
\bibitem{smith} J. G. Smith, \emph{The information capacity of amplitude- and variance-constrained scalar Gaussian channels}, Inf. Control \textbf{18}(3) (1971), 203--219.
\bibitem{tchamkerten} A. Tchamkerten, \emph{On the discreteness of capacity-achieving distributions}, IEEE Trans. Inf. Theory \textbf{50}(11) (2004), 2773--2778.
\bibitem{thangaraj} A. Thangaraj, G. Kramer, and G. B\"ocherer, \emph{Capacity bounds for discrete-time, amplitude-constrained, additive white Gaussian noise channels}, IEEE Trans. Inf. Theory \textbf{63}(7) (2017), 4172--4182.
\bibitem{verdu15} S. Verd\'u, \emph{\(\alpha\)-mutual information}, Proc. Information Theory and Applications Workshop (ITA), 2015, 1--6.
\bibitem{verdu21} S. Verd\'u, \emph{Error exponents and \(\alpha\)-mutual information}, Entropy \textbf{23}(2) (2021), 199.
\bibitem{wangawgn} H. Wang, \emph{Super-linear growth of the capacity-achieving input support for the amplitude-constrained AWGN channel}, \href{https://arxiv.org/abs/2510.20723}{arXiv:2510.20723}, 2025.
\bibitem{wangwornell} L. Wang and G. W. Wornell, \emph{A refined analysis of the Poisson channel in the high-photon-efficiency regime}, IEEE Trans. Inf. Theory \textbf{60}(7) (2014), 4299--4311.
\bibitem{wyner} A. D. Wyner, \emph{Capacity and error exponent for the direct detection photon channel---Parts I and II}, IEEE Trans. Inf. Theory \textbf{34}(6) (1988), 1449--1471.
\end{thebibliography}
\end{document}